\documentclass[11pt]{article}
\usepackage[margin=1in]{geometry}

\usepackage[T1]{fontenc}
\usepackage{lmodern}
\usepackage{amsmath,amssymb,amsthm,mathtools}
\allowdisplaybreaks %
\usepackage{thmtools}
\usepackage{bm}
\usepackage{graphicx}
\usepackage{booktabs}
\usepackage{longtable}
\usepackage{enumitem}
\usepackage{array}
\usepackage{xcolor}
\usepackage[numbers,sort&compress]{natbib}
\usepackage[colorlinks=true,linkcolor=blue!50!black,citecolor=blue!50!black,urlcolor=blue!50!black]{hyperref}
\usepackage[capitalise,noabbrev]{cleveref}
\makeatletter\g@addto@macro\appendix{\crefalias{section}{appendix}\crefalias{subsection}{appendix}%
  \crefalias{subsubsection}{appendix}}\makeatother

\graphicspath{{figures/}}
\usepackage{pgfplots}
\usepackage{pgfplotstable}
\pgfplotsset{compat=1.18}
\usetikzlibrary{pgfplots.groupplots,arrows.meta,positioning,calc,shapes.geometric}
\usetikzlibrary{external}
\newcommand{\tikzfigpad}[2]{\hspace*{#1}\input{tikz/sub_reductions}\hspace*{#2}}
\newcommand{\tikzfig}[1]{\IfFileExists{figs/#1-0.pdf}{\includegraphics{figs/#1-0.pdf}}{\input{tikz/#1}}}
\usepackage{tikz-network}

\definecolor{cBlue}{HTML}{2A78D6}
\definecolor{cOrange}{HTML}{EB6834}
\definecolor{cAqua}{HTML}{1BAF7A}
\definecolor{cYellow}{HTML}{EDA100}
\definecolor{cMagenta}{HTML}{E87BA4}
\definecolor{cInk}{HTML}{0B0B0B}
\definecolor{cInkTwo}{HTML}{52514E}
\definecolor{cGrid}{HTML}{E4E3DF}

\pgfplotsset{paper/.style={
  width=\linewidth, height=0.42\linewidth, axis line style={cInkTwo}, tick style={cInkTwo},
  major grid style={cGrid}, grid=major, label style={font=\small}, tick label style={font=\footnotesize},
  legend style={font=\footnotesize, draw=none, fill=none}, legend cell align=left}}

\providecommand{\figdatadir}{data}
\newcommand{\figdata}[1]{\figdatadir/#1.csv}
\newcommand{\figmeta}[3]{%
  \pgfplotstableread[col sep=comma]{\figdata{#2_meta}}\figmetatable
  \pgfplotstablegetrowsof{\figmetatable}\pgfmathtruncatemacro\figmetan{\pgfplotsretval-1}%
  \def#1{??}%
  \foreach \i in {0,...,\figmetan}{%
    \pgfplotstablegetelem{\i}{key}\of\figmetatable\edef\figmetak{\pgfplotsretval}%
    \def\figmetawant{#3}%
    \ifx\figmetak\figmetawant\pgfplotstablegetelem{\i}{value}\of\figmetatable\global\let#1\pgfplotsretval\fi}}
\pgfplotsset{modediv/.style={colormap={modediv}{rgb255(0)=(42,120,214) rgb255(1)=(255,255,255) rgb255(2)=(235,104,52)},
  point meta min=-1, point meta max=1}}

\pgfplotsset{nuseq/.style={colormap={nuseq}{rgb255(0)=(214,212,206) rgb255(1)=(237,161,0) rgb255(2)=(235,104,52)
    rgb255(3)=(150,40,20)}, point meta min=0, point meta max=3},
  piseq/.style={colormap={piseq}{rgb255(0)=(42,120,214) rgb255(1)=(190,190,186) rgb255(2)=(235,104,52)},
    point meta min=0.4, point meta max=1}}

\DeclareRobustCommand{\R}[1]{\ifcsname r@#1\endcsname\csname r@#1\endcsname\else\textbf{??#1??}\fi}
\expandafter\def\csname r@ac-add-false-1e2\endcsname{33}
\expandafter\def\csname r@ac-add-false-1e3\endcsname{2}
\expandafter\def\csname r@ac-add-false-3e3\endcsname{8}
\expandafter\def\csname r@ac-add-miss-1e2\endcsname{14}
\expandafter\def\csname r@ac-add-miss-1e3\endcsname{2}
\expandafter\def\csname r@ac-add-miss-3e3\endcsname{5}
\expandafter\def\csname r@ac-dc-false-max\endcsname{47}
\expandafter\def\csname r@ac-dc-miss-max\endcsname{9}
\expandafter\def\csname r@ac-dc-miss-min\endcsname{3}
\expandafter\def\csname r@ac-dc-p99-max\endcsname{1.2}
\expandafter\def\csname r@ac-dc-p99-min\endcsname{0.6}
\expandafter\def\csname r@ac-dfmax-1e2\endcsname{0.18}
\expandafter\def\csname r@ac-kb-10k\endcsname{98, 120, 140}
\expandafter\def\csname r@ac-kb-200\endcsname{65, 80, 94}
\expandafter\def\csname r@ac-kb-2000\endcsname{29, 35, 41}
\expandafter\def\csname r@ac-margin-100\endcsname{1.5}
\expandafter\def\csname r@ac-pairs-10k\endcsname{151}
\expandafter\def\csname r@ac-points\endcsname{32}
\expandafter\def\csname r@ac-ratio-1e2-max\endcsname{21}
\expandafter\def\csname r@ac-ratio-1e2-min\endcsname{7}
\expandafter\def\csname r@ac-ratio-1e3-max\endcsname{191}
\expandafter\def\csname r@ac-ratio-1e3-min\endcsname{60}
\expandafter\def\csname r@ac-ratio-3e3-max\endcsname{65}
\expandafter\def\csname r@ac-ratio-3e3-min\endcsname{19}
\expandafter\def\csname r@ac-sw1-false-1e2\endcsname{52}
\expandafter\def\csname r@ac-sw1-false-dc\endcsname{10}
\expandafter\def\csname r@ac-sw1-miss-1e2\endcsname{55}
\expandafter\def\csname r@ac-sw1-miss-dc\endcsname{47}
\expandafter\def\csname r@ac-sw10-1e2\endcsname{293}
\expandafter\def\csname r@ac-sw10-1e3\endcsname{49}
\expandafter\def\csname r@ac-sw10-3e3\endcsname{118}
\expandafter\def\csname r@ac-sw10-dc\endcsname{47}
\expandafter\def\csname r@ac-sw100-1e2\endcsname{23}
\expandafter\def\csname r@ac-sw100-1e3\endcsname{19}
\expandafter\def\csname r@ac-sw100-3e3\endcsname{19}
\expandafter\def\csname r@ac-sw100-dc\endcsname{18}
\expandafter\def\csname r@ac-sw95-false-1e2\endcsname{2,186}
\expandafter\def\csname r@ac-sw95-false-1e3\endcsname{2,132}
\expandafter\def\csname r@ac-sw95-false-3e3\endcsname{2,132}
\expandafter\def\csname r@ac-sw95-false-dc\endcsname{2,122}
\expandafter\def\csname r@ac-sw95-miss-1e2\endcsname{4}
\expandafter\def\csname r@ac-sw95-miss-1e3\endcsname{5}
\expandafter\def\csname r@ac-sw95-miss-3e3\endcsname{4}
\expandafter\def\csname r@ac-sw95-miss-dc\endcsname{6}
\expandafter\def\csname r@ac-tau-max\endcsname{1.20}
\expandafter\def\csname r@ac-tau-min\endcsname{0.70}
\expandafter\def\csname r@ac-viol-10k\endcsname{772}
\expandafter\def\csname r@ac-viol-200\endcsname{27}
\expandafter\def\csname r@ac-viol-2000\endcsname{6,033}
\expandafter\def\csname r@ad-1e2-med\endcsname{65}
\expandafter\def\csname r@ad-1e2-med-c3\endcsname{95}
\expandafter\def\csname r@ad-1e2-min\endcsname{15}
\expandafter\def\csname r@ad-1e3-med\endcsname{97}
\expandafter\def\csname r@ad-3e3-med\endcsname{88}
\expandafter\def\csname r@ad-3e3-med-c3\endcsname{98}
\expandafter\def\csname r@ad-cost-max\endcsname{1.11}
\expandafter\def\csname r@ad-cost-med\endcsname{0.83}
\expandafter\def\csname r@ad-cost-min\endcsname{0.70}
\expandafter\def\csname r@ad-cost-under1\endcsname{25}
\expandafter\def\csname r@ad-fixed-c1\endcsname{1043}
\expandafter\def\csname r@ad-fixed-c1x\endcsname{976}
\expandafter\def\csname r@ad-fixed-c1y\endcsname{854}
\expandafter\def\csname r@ad-fixed-c3\endcsname{478}
\expandafter\def\csname r@ad-fixed-grids\endcsname{26}
\expandafter\def\csname r@ad-grids\endcsname{28}
\expandafter\def\csname r@ad-h-1e2-med\endcsname{29}
\expandafter\def\csname r@ad-h-1e2-med-c3\endcsname{92}
\expandafter\def\csname r@ad-h-1e2-min\endcsname{7}
\expandafter\def\csname r@ad-h-1e3-med\endcsname{87}
\expandafter\def\csname r@ad-h-3e3-med\endcsname{66}
\expandafter\def\csname r@ad-h-3e3-med-c3\endcsname{97}
\expandafter\def\csname r@ad-h-cost-max\endcsname{1.19}
\expandafter\def\csname r@ad-h-cost-med\endcsname{0.96}
\expandafter\def\csname r@ad-h-cost-min\endcsname{0.71}
\expandafter\def\csname r@ad-h-cost-under1\endcsname{16}
\expandafter\def\csname r@ad-h-fixed-c1\endcsname{2254}
\expandafter\def\csname r@ad-h-fixed-c1x\endcsname{2144}
\expandafter\def\csname r@ad-h-fixed-c1y\endcsname{2066}
\expandafter\def\csname r@ad-h-fixed-c3\endcsname{633}
\expandafter\def\csname r@ad-h-fixed-grids\endcsname{26}
\expandafter\def\csname r@ad-h-never\endcsname{36}
\expandafter\def\csname r@ad-h-never-c1y\endcsname{2}
\expandafter\def\csname r@ad-h-never-c3\endcsname{35}
\expandafter\def\csname r@ad-h-never-grids\endcsname{8}
\expandafter\def\csname r@ad-invalid\endcsname{0}
\expandafter\def\csname r@ad-ladder\endcsname{7}
\expandafter\def\csname r@ad-never\endcsname{22}
\expandafter\def\csname r@ad-never-c1y\endcsname{0}
\expandafter\def\csname r@ad-never-c3\endcsname{21}
\expandafter\def\csname r@ad-never-grids\endcsname{7}
\expandafter\def\csname r@ad-sets\endcsname{15,937}
\expandafter\def\csname r@ad-wrong\endcsname{0}
\expandafter\def\csname r@bc-above-3d\endcsname{0.03}
\expandafter\def\csname r@bc-max-cell\endcsname{0.96}
\expandafter\def\csname r@bc-max-kr\endcsname{0.94}
\expandafter\def\csname r@bc-med-3c\endcsname{\ensuremath{-6.4}}
\expandafter\def\csname r@bc-med-3d\endcsname{\ensuremath{-5.7}}
\expandafter\def\csname r@bc-pairs\endcsname{2.9}
\expandafter\def\csname r@bc-rows\endcsname{1848}
\expandafter\def\csname r@bd-cheb-max\endcsname{37,096}
\expandafter\def\csname r@bd-cheb-min\endcsname{115}
\expandafter\def\csname r@bd-floor-max\endcsname{19}
\expandafter\def\csname r@bd-floor-min\endcsname{7}
\expandafter\def\csname r@bd-grids\endcsname{17}
\expandafter\def\csname r@bd-nmax\endcsname{78,478}
\expandafter\def\csname r@bd-sample\endcsname{500}
\expandafter\def\csname r@bd-viol\endcsname{0}
\expandafter\def\csname r@bd-worst-max\endcsname{0.9997}
\expandafter\def\csname r@bd-worst-min\endcsname{0.27}
\expandafter\def\csname r@cd-cheb-ratio-med\endcsname{4.0}
\expandafter\def\csname r@cd-grids\endcsname{33}
\expandafter\def\csname r@cd-invalid\endcsname{0}
\expandafter\def\csname r@cd-pi-ratio-med\endcsname{0.80}
\expandafter\def\csname r@cd-rate-max\endcsname{0.45}
\expandafter\def\csname r@cd-rate-med\endcsname{0.28}
\expandafter\def\csname r@cd-rate-min\endcsname{0.09}
\expandafter\def\csname r@cfm-log-max\endcsname{6.0}
\expandafter\def\csname r@cfm-log-min\endcsname{2.7}
\expandafter\def\csname r@cfm-max\endcsname{3,807}
\expandafter\def\csname r@cfm-min\endcsname{54}
\expandafter\def\csname r@cfm-ratio-max\endcsname{33}
\expandafter\def\csname r@cfm-ratio-med\endcsname{13}
\expandafter\def\csname r@cfm-ratio-min\endcsname{3.8}
\expandafter\def\csname r@cfm-sk-max\endcsname{6.4}
\expandafter\def\csname r@cfm-sk-min\endcsname{1.3}
\expandafter\def\csname r@ct-grids\endcsname{33}
\expandafter\def\csname r@ct-invalid\endcsname{0}
\expandafter\def\csname r@ct-med-max\endcsname{$1.6\cdot 10^{-3}$}
\expandafter\def\csname r@ct-med-min\endcsname{$1.0\cdot 10^{-8}$}
\expandafter\def\csname r@ct-med-rho\endcsname{\ensuremath{-0.86}}
\expandafter\def\csname r@ct-worst-max\endcsname{0.96}
\expandafter\def\csname r@ct-worst-min\endcsname{0.35}
\expandafter\def\csname r@cx-c0-1e2\endcsname{75}
\expandafter\def\csname r@cx-c0-1e3\endcsname{36}
\expandafter\def\csname r@cx-c1-1e2\endcsname{42}
\expandafter\def\csname r@cx-c1-1e2-under10\endcsname{5}
\expandafter\def\csname r@cx-c1-1e3\endcsname{4}
\expandafter\def\csname r@cx-c1-1e3-under10\endcsname{18}
\expandafter\def\csname r@cx-c3-1e2\endcsname{0.93}
\expandafter\def\csname r@cx-c3-1e3\endcsname{0.00}
\expandafter\def\csname r@defl-hops-max\endcsname{207}
\expandafter\def\csname r@defl-hops-min\endcsname{29}
\expandafter\def\csname r@defl-saving-max\endcsname{32.9}
\expandafter\def\csname r@defl-saving-median\endcsname{4}
\expandafter\def\csname r@defl-saving-min\endcsname{1.1}
\expandafter\def\csname r@defl-saving-rho\endcsname{0.66}
\expandafter\def\csname r@diam-max\endcsname{126}
\expandafter\def\csname r@diam-min\endcsname{14}
\expandafter\def\csname r@dim-a\endcsname{0.81}
\expandafter\def\csname r@dim-a-d\endcsname{2.46}
\expandafter\def\csname r@dim-a-hi\endcsname{0.87}
\expandafter\def\csname r@dim-a-lo\endcsname{0.74}
\expandafter\def\csname r@dim-b\endcsname{\ensuremath{-0.87}}
\expandafter\def\csname r@dim-b-d\endcsname{2.29}
\expandafter\def\csname r@dim-b-hi\endcsname{\ensuremath{-0.84}}
\expandafter\def\csname r@dim-b-lo\endcsname{\ensuremath{-0.89}}
\expandafter\def\csname r@dim-below\endcsname{0}
\expandafter\def\csname r@dim-c0-max\endcsname{4.82}
\expandafter\def\csname r@dim-c0-med\endcsname{1.82}
\expandafter\def\csname r@dim-c0-min\endcsname{0.91}
\expandafter\def\csname r@dim-c0-rho\endcsname{0.80}
\expandafter\def\csname r@dim-c0-span\endcsname{5.3}
\expandafter\def\csname r@dim-fit\endcsname{1.25}
\expandafter\def\csname r@dim-grids\endcsname{37}
\expandafter\def\csname r@dim-lw-max\endcsname{172}
\expandafter\def\csname r@dim-lw-min\endcsname{62}
\expandafter\def\csname r@dim-lw-span\endcsname{2.8}
\expandafter\def\csname r@dim-max\endcsname{3.05}
\expandafter\def\csname r@dim-max-grid\endcsname{pglib4661sdet}
\expandafter\def\csname r@dim-med\endcsname{2.31}
\expandafter\def\csname r@dim-min\endcsname{1.99}
\expandafter\def\csname r@dim-points\endcsname{209}
\expandafter\def\csname r@dim-pooled\endcsname{0.85}
\expandafter\def\csname r@dim-pooled-d\endcsname{2.34}
\expandafter\def\csname r@dim-pooled-d-hi\endcsname{2.42}
\expandafter\def\csname r@dim-pooled-d-lo\endcsname{2.27}
\expandafter\def\csname r@dim-pooled-hi\endcsname{0.88}
\expandafter\def\csname r@dim-pooled-lo\endcsname{0.83}
\expandafter\def\csname r@dim-pw-max\endcsname{103}
\expandafter\def\csname r@dim-pw-min\endcsname{20}
\expandafter\def\csname r@dim-pw-span\endcsname{5.1}
\expandafter\def\csname r@dim-q1\endcsname{2.19}
\expandafter\def\csname r@dim-q3\endcsname{2.52}
\expandafter\def\csname r@dim-re-dd\endcsname{0.005}
\expandafter\def\csname r@dim-re-gap\endcsname{0.5}
\expandafter\def\csname r@dim-re-grids\endcsname{14}
\expandafter\def\csname r@dl-eq-med\endcsname{73}
\expandafter\def\csname r@dl-eq-min\endcsname{49}
\expandafter\def\csname r@dl-h-eq-med\endcsname{75}
\expandafter\def\csname r@dl-h-eq-min\endcsname{42}
\expandafter\def\csname r@dl-h-kap-low\endcsname{0.74}
\expandafter\def\csname r@dl-h-kap-low-rank\endcsname{3}
\expandafter\def\csname r@dl-h-kap-max\endcsname{1.08}
\expandafter\def\csname r@dl-h-kap-min\endcsname{0.08}
\expandafter\def\csname r@dl-h-le-med\endcsname{99.8}
\expandafter\def\csname r@dl-h-le-min\endcsname{98}
\expandafter\def\csname r@dl-h-need-low\endcsname{$7.1\cdot 10^{-4}$}
\expandafter\def\csname r@dl-h-need-med\endcsname{$3.2\cdot 10^{-3}$}
\expandafter\def\csname r@dl-h-r2-k\endcsname{69}
\expandafter\def\csname r@dl-h-r2-m\endcsname{14}
\expandafter\def\csname r@dl-h-r2-s\endcsname{1}
\expandafter\def\csname r@dl-h-r2-sets\endcsname{15,842}
\expandafter\def\csname r@dl-h-rank-med\endcsname{96.9}
\expandafter\def\csname r@dl-h-s-low\endcsname{16}
\expandafter\def\csname r@dl-h-s-low-rank\endcsname{12}
\expandafter\def\csname r@dl-h-s-med\endcsname{13}
\expandafter\def\csname r@dl-h-s-next\endcsname{245}
\expandafter\def\csname r@dl-kap-low\endcsname{0.58}
\expandafter\def\csname r@dl-kap-low-rank\endcsname{4}
\expandafter\def\csname r@dl-kap-max\endcsname{0.69}
\expandafter\def\csname r@dl-kap-min\endcsname{0.07}
\expandafter\def\csname r@dl-le-med\endcsname{99.8}
\expandafter\def\csname r@dl-le-min\endcsname{96}
\expandafter\def\csname r@dl-need-low\endcsname{$1.1\cdot 10^{-3}$}
\expandafter\def\csname r@dl-need-med\endcsname{$9.2\cdot 10^{-3}$}
\expandafter\def\csname r@dl-r2-k\endcsname{67}
\expandafter\def\csname r@dl-r2-m\endcsname{9}
\expandafter\def\csname r@dl-r2-s\endcsname{2}
\expandafter\def\csname r@dl-r2-sets\endcsname{15,842}
\expandafter\def\csname r@dl-rank-med\endcsname{99.1}
\expandafter\def\csname r@dl-s-low\endcsname{16}
\expandafter\def\csname r@dl-s-low-rank\endcsname{15}
\expandafter\def\csname r@dl-s-med\endcsname{17}
\expandafter\def\csname r@dl-s-next\endcsname{245}
\expandafter\def\csname r@dt-diff-max\endcsname{3}
\expandafter\def\csname r@dt-flow-fewer\endcsname{2}
\expandafter\def\csname r@dt-flow-max\endcsname{32}
\expandafter\def\csname r@dt-flow-med-e2\endcsname{13}
\expandafter\def\csname r@dt-flow-med-e3\endcsname{10}
\expandafter\def\csname r@dt-flow-med-e4\endcsname{6}
\expandafter\def\csname r@dt-hops-max-e2\endcsname{205}
\expandafter\def\csname r@dt-hops-max-e3\endcsname{293}
\expandafter\def\csname r@dt-hops-max-e4\endcsname{383}
\expandafter\def\csname r@dt-hops-min-e2\endcsname{22}
\expandafter\def\csname r@dt-hops-min-e3\endcsname{31}
\expandafter\def\csname r@dt-hops-min-e4\endcsname{41}
\expandafter\def\csname r@dt-ratio-min\endcsname{0.96}
\expandafter\def\csname r@dt-rows\endcsname{75}
\expandafter\def\csname r@e1-frac-max\endcsname{50\%}
\expandafter\def\csname r@e1-frac-min\endcsname{5\%}
\expandafter\def\csname r@ek-dmax\endcsname{92}
\expandafter\def\csname r@ek-dmed\endcsname{13}
\expandafter\def\csname r@ek-h-dmax\endcsname{95}
\expandafter\def\csname r@ek-h-dmed\endcsname{14}
\expandafter\def\csname r@ek-h-mid-med\endcsname{0.001}
\expandafter\def\csname r@ek-h-outside\endcsname{0}
\expandafter\def\csname r@ek-h-outside-grids\endcsname{0}
\expandafter\def\csname r@ek-h-outside-pct\endcsname{0.0}
\expandafter\def\csname r@ek-h-pair-grids\endcsname{26}
\expandafter\def\csname r@ek-h-pairs\endcsname{377,147}
\expandafter\def\csname r@ek-h-t1-med\endcsname{0.08}
\expandafter\def\csname r@ek-h-t3-med\endcsname{0.88}
\expandafter\def\csname r@ek-h-t3-top\endcsname{18}
\expandafter\def\csname r@ek-mid-med\endcsname{0.001}
\expandafter\def\csname r@ek-outside\endcsname{0}
\expandafter\def\csname r@ek-outside-grids\endcsname{0}
\expandafter\def\csname r@ek-outside-pct\endcsname{0.0}
\expandafter\def\csname r@ek-pair-grids\endcsname{26}
\expandafter\def\csname r@ek-pairs\endcsname{285,125}
\expandafter\def\csname r@ek-t1-med\endcsname{0.04}
\expandafter\def\csname r@ek-t3-med\endcsname{0.89}
\expandafter\def\csname r@ek-t3-top\endcsname{21}
\expandafter\def\csname r@ek2-corr\endcsname{0.90}
\expandafter\def\csname r@ek2-dom-pct\endcsname{45}
\expandafter\def\csname r@ek2-gap-dom-max\endcsname{0.016}
\expandafter\def\csname r@ek2-gap-dom-med\endcsname{0.003}
\expandafter\def\csname r@ek2-gap-rest-med\endcsname{0.030}
\expandafter\def\csname r@ek2-h-corr\endcsname{0.94}
\expandafter\def\csname r@ek2-h-dom-pct\endcsname{23}
\expandafter\def\csname r@ek2-h-gap-dom-max\endcsname{0.028}
\expandafter\def\csname r@ek2-h-gap-dom-med\endcsname{0.003}
\expandafter\def\csname r@ek2-h-gap-rest-med\endcsname{0.069}
\expandafter\def\csname r@ek2-h-sets\endcsname{2,160}
\expandafter\def\csname r@ek2-sets\endcsname{949}
\expandafter\def\csname r@ek3-sand-grids\endcsname{33}
\expandafter\def\csname r@ek3-sand-sets\endcsname{18,697}
\expandafter\def\csname r@ek3-sand-viol\endcsname{0}
\expandafter\def\csname r@ek5-added-med\endcsname{1.1}
\expandafter\def\csname r@ek5-cap-max\endcsname{31}
\expandafter\def\csname r@ek5-cap-med\endcsname{30}
\expandafter\def\csname r@ek5-cols-deeper\endcsname{6}
\expandafter\def\csname r@ek5-early-hi\endcsname{76}
\expandafter\def\csname r@ek5-early-lo\endcsname{5}
\expandafter\def\csname r@ek5-gain-med\endcsname{1.26}
\expandafter\def\csname r@ek5-gain-p90\endcsname{13.7}
\expandafter\def\csname r@ek5-h-added-med\endcsname{4.9}
\expandafter\def\csname r@ek5-h-cols-deeper\endcsname{25}
\expandafter\def\csname r@ek5-h-early-hi\endcsname{66}
\expandafter\def\csname r@ek5-h-early-lo\endcsname{4}
\expandafter\def\csname r@ek5-h-gain-med\endcsname{1.01}
\expandafter\def\csname r@ek5-h-gain-p90\endcsname{5.7}
\expandafter\def\csname r@ek5-h-kap-all\endcsname{0.37}
\expandafter\def\csname r@ek5-h-kap-never\endcsname{3883.2}
\expandafter\def\csname r@ek5-h-need-med\endcsname{3.7}
\expandafter\def\csname r@ek5-h-need2-pct\endcsname{17}
\expandafter\def\csname r@ek5-h-never-inf\endcsname{27}
\expandafter\def\csname r@ek5-h-saved-med\endcsname{8.6}
\expandafter\def\csname r@ek5-h-sets-deeper\endcsname{13}
\expandafter\def\csname r@ek5-kap-all\endcsname{0.30}
\expandafter\def\csname r@ek5-kap-never\endcsname{1938.3}
\expandafter\def\csname r@ek5-need-med\endcsname{5.4}
\expandafter\def\csname r@ek5-need2-pct\endcsname{8}
\expandafter\def\csname r@ek5-never-inf\endcsname{19}
\expandafter\def\csname r@ek5-saved-med\endcsname{18.4}
\expandafter\def\csname r@ek5-sets-deeper\endcsname{3}
\expandafter\def\csname r@ek5-sets-deeper-low\endcsname{32}
\expandafter\def\csname r@ek5-sets-per-col\endcsname{2.2}
\expandafter\def\csname r@ek5-solve-x\endcsname{47}
\expandafter\def\csname r@genb-blocks\endcsname{2,061}
\expandafter\def\csname r@genb-kron\endcsname{$8.8\cdot 10^{-16}$}
\expandafter\def\csname r@genb-legs\endcsname{$4.1\cdot 10^{-12}$}
\expandafter\def\csname r@genb-n1\endcsname{$6.2\cdot 10^{-12}$}
\expandafter\def\csname r@genb-n1-count\endcsname{120}
\expandafter\def\csname r@genb-proj\endcsname{$1.5\cdot 10^{-14}$}
\expandafter\def\csname r@grids-depth\endcsname{38}
\expandafter\def\csname r@grids-screen\endcsname{33}
\expandafter\def\csname r@gt-bd-other\endcsname{six}
\expandafter\def\csname r@gt-bd-rte\endcsname{19}
\expandafter\def\csname r@gt-blocks-ok\endcsname{2,335}
\expandafter\def\csname r@gt-clusters\endcsname{2,335}
\expandafter\def\csname r@gt-fam-activsg\endcsname{six}
\expandafter\def\csname r@gt-fam-gb\endcsname{one}
\expandafter\def\csname r@gt-fam-ieee\endcsname{one}
\expandafter\def\csname r@gt-fam-pegase\endcsname{three}
\expandafter\def\csname r@gt-fam-pglib\endcsname{16}
\expandafter\def\csname r@gt-fam-polish\endcsname{seven}
\expandafter\def\csname r@gt-fam-rte\endcsname{four}
\expandafter\def\csname r@gt-grids\endcsname{38}
\expandafter\def\csname r@gt-kappa-max\endcsname{6,060}
\expandafter\def\csname r@gt-kappa-min\endcsname{115}
\expandafter\def\csname r@gt-kron-total\endcsname{2,595}
\expandafter\def\csname r@gt-loaded\endcsname{seven}
\expandafter\def\csname r@gt-loaded-grids\endcsname{three}
\expandafter\def\csname r@gt-neg-grids\endcsname{12}
\expandafter\def\csname r@gt-neg-total\endcsname{2,427}
\expandafter\def\csname r@gt-negedge-grids\endcsname{11}
\expandafter\def\csname r@gt-nonpassive\endcsname{60}
\expandafter\def\csname r@gt-nonpassive-grids\endcsname{seven}
\expandafter\def\csname r@gt-reduced-max-frac\endcsname{5.5}
\expandafter\def\csname r@gt-star-grids\endcsname{six}
\expandafter\def\csname r@gt-zero-total\endcsname{two}
\expandafter\def\csname r@hd-above-r0p5\endcsname{31}
\expandafter\def\csname r@hd-above-r1\endcsname{26}
\expandafter\def\csname r@hd-above2-r0p5\endcsname{20}
\expandafter\def\csname r@hd-above2-r1\endcsname{18}
\expandafter\def\csname r@hd-ratio-max-r0p5\endcsname{6.8}
\expandafter\def\csname r@hd-ratio-max-r1\endcsname{5.2}
\expandafter\def\csname r@hd-ratio-med-r0p5\endcsname{2.14}
\expandafter\def\csname r@hd-ratio-med-r1\endcsname{1.55}
\expandafter\def\csname r@hd-ratio-min-r0p5\endcsname{0.41}
\expandafter\def\csname r@hd-ratio-min-r1\endcsname{0.31}
\expandafter\def\csname r@hops-max-r0p5\endcsname{205}
\expandafter\def\csname r@hops-max-r1\endcsname{157}
\expandafter\def\csname r@hops-min-r0p5\endcsname{29}
\expandafter\def\csname r@hops-min-r1\endcsname{22}
\expandafter\def\csname r@il-dc-cheb\endcsname{0.054}
\expandafter\def\csname r@il-dc-dmax\endcsname{48}
\expandafter\def\csname r@il-dc-eps\endcsname{$9.7\cdot 10^{-4}$}
\expandafter\def\csname r@il-dc-k\endcsname{140}
\expandafter\def\csname r@il-dc-kappa\endcsname{1,349}
\expandafter\def\csname r@il-dc-n\endcsname{9,807}
\expandafter\def\csname r@il-dc-rate\endcsname{0.24}
\expandafter\def\csname r@il-dc-rate-pi\endcsname{0.24}
\expandafter\def\csname r@il-ex-abs-rho\endcsname{0.75}
\expandafter\def\csname r@il-ex-bridges\endcsname{9}
\expandafter\def\csname r@il-ex-col-rho\endcsname{\ensuremath{-0.001}}
\expandafter\def\csname r@il-ex-eps\endcsname{$9.2\cdot 10^{-3}$}
\expandafter\def\csname r@il-ex-eps1\endcsname{$1.8\cdot 10^{-2}$}
\expandafter\def\csname r@il-ex-k\endcsname{32}
\expandafter\def\csname r@il-ex-k1\endcsname{32}
\expandafter\def\csname r@il-ex-kappa\endcsname{142}
\expandafter\def\csname r@il-ex-pairs\endcsname{17,391}
\expandafter\def\csname r@il-ex-pill-min\endcsname{0.17}
\expandafter\def\csname r@il-ex-r\endcsname{1}
\expandafter\def\csname r@il-ex-ratio-max\endcsname{0.79}
\expandafter\def\csname r@il-ex-ratio-med\endcsname{0.017}
\expandafter\def\csname r@il-ex-uniform-ratio-med\endcsname{0.010}
\expandafter\def\csname r@il-fl-p-actual\endcsname{103}
\expandafter\def\csname r@il-fl-p-chebad\endcsname{106}
\expandafter\def\csname r@il-fl-p-diam\endcsname{23}
\expandafter\def\csname r@il-fl-p-floor\endcsname{11}
\expandafter\def\csname r@il-fl-s-actual\endcsname{29}
\expandafter\def\csname r@il-fl-s-cheba\endcsname{48}
\expandafter\def\csname r@il-fl-s-chebad\endcsname{32}
\expandafter\def\csname r@il-fl-s-diam\endcsname{14}
\expandafter\def\csname r@il-fl-s-floor\endcsname{7}
\expandafter\def\csname r@il-mg-below-eps\endcsname{2}
\expandafter\def\csname r@il-mg-bridges\endcsname{561}
\expandafter\def\csname r@il-mg-eps1\endcsname{$1.9\cdot 10^{-2}$}
\expandafter\def\csname r@il-mg-eps2\endcsname{$9.7\cdot 10^{-3}$}
\expandafter\def\csname r@il-mg-k\endcsname{106}
\expandafter\def\csname r@il-mg-lines\endcsname{1,430}
\expandafter\def\csname r@il-mg-nocert\endcsname{2}
\expandafter\def\csname r@il-mg-r\endcsname{7}
\expandafter\def\csname r@il-mg-two-lower\endcsname{830}
\expandafter\def\csname r@il-mg-two-nonpos\endcsname{2}
\expandafter\def\csname r@il-n1-bd1\endcsname{1.06}
\expandafter\def\csname r@il-n1-bd2\endcsname{0.61}
\expandafter\def\csname r@il-n1-dist\endcsname{0}
\expandafter\def\csname r@il-n1-err1\endcsname{0.22}
\expandafter\def\csname r@il-n1-err2\endcsname{0.23}
\expandafter\def\csname r@il-n1-lam\endcsname{2.67}
\expandafter\def\csname r@il-n1-lam1\endcsname{2.45}
\expandafter\def\csname r@il-n1-lam2\endcsname{2.90}
\expandafter\def\csname r@il-n1-lodf\endcsname{1.00}
\expandafter\def\csname r@il-n1-pikk\endcsname{0.95}
\expandafter\def\csname r@il-n1-tau\endcsname{0.053}
\expandafter\def\csname r@il-n1-tau1\endcsname{0.058}
\expandafter\def\csname r@il-n1-tau2\endcsname{0.049}
\expandafter\def\csname r@iv-count-ok\endcsname{all}
\expandafter\def\csname r@iv-eigs\endcsname{15}
\expandafter\def\csname r@iv-err-max\endcsname{3.0\times 10^{-4}}
\expandafter\def\csname r@iv-grids\endcsname{4}
\expandafter\def\csname r@law-cases\endcsname{90}
\expandafter\def\csname r@law-cavity-hi\endcsname{1.27}
\expandafter\def\csname r@law-cavity-lo\endcsname{0.50}
\expandafter\def\csname r@law-cavity-med\endcsname{1.11}
\expandafter\def\csname r@law-cavity-n2\endcsname{89}
\expandafter\def\csname r@law-cavity-spread\endcsname{2.6}
\expandafter\def\csname r@law-cavity-w2\endcsname{99}
\expandafter\def\csname r@law-cell-hi\endcsname{1.49}
\expandafter\def\csname r@law-cell-lo\endcsname{0.63}
\expandafter\def\csname r@law-cell-med\endcsname{1.15}
\expandafter\def\csname r@law-cell-n2\endcsname{90}
\expandafter\def\csname r@law-cell-spread\endcsname{2.4}
\expandafter\def\csname r@law-cell-w2\endcsname{100}
\expandafter\def\csname r@law-close\endcsname{$9.8\cdot 10^{-6}$}
\expandafter\def\csname r@law-exact-hi\endcsname{1.10}
\expandafter\def\csname r@law-exact-lo\endcsname{0.89}
\expandafter\def\csname r@law-exact-med\endcsname{1.03}
\expandafter\def\csname r@law-exact-n2\endcsname{90}
\expandafter\def\csname r@law-exact-spread\endcsname{1.2}
\expandafter\def\csname r@law-exact-w2\endcsname{100}
\expandafter\def\csname r@law-factored-hi\endcsname{3.43}
\expandafter\def\csname r@law-factored-lo\endcsname{0.28}
\expandafter\def\csname r@law-factored-med\endcsname{1.24}
\expandafter\def\csname r@law-factored-n2\endcsname{81}
\expandafter\def\csname r@law-factored-spread\endcsname{12.1}
\expandafter\def\csname r@law-factored-w2\endcsname{90}
\expandafter\def\csname r@law-grids\endcsname{30}
\expandafter\def\csname r@law-kb-max\endcsname{6{,}070}
\expandafter\def\csname r@law-kb-med\endcsname{848}
\expandafter\def\csname r@law-kb-min\endcsname{40}
\expandafter\def\csname r@law-ku-max\endcsname{254}
\expandafter\def\csname r@law-ku-med\endcsname{103}
\expandafter\def\csname r@law-ku-min\endcsname{34}
\expandafter\def\csname r@law-ku-span\endcsname{7.6}
\expandafter\def\csname r@law-law-hi\endcsname{34.41}
\expandafter\def\csname r@law-law-lo\endcsname{1.06}
\expandafter\def\csname r@law-law-med\endcsname{9.35}
\expandafter\def\csname r@law-law-n2\endcsname{12}
\expandafter\def\csname r@law-law-spread\endcsname{32.5}
\expandafter\def\csname r@law-law-w2\endcsname{13}
\expandafter\def\csname r@law-medium-hi\endcsname{1.67}
\expandafter\def\csname r@law-medium-lo\endcsname{0.53}
\expandafter\def\csname r@law-medium-med\endcsname{1.14}
\expandafter\def\csname r@law-medium-n2\endcsname{90}
\expandafter\def\csname r@law-medium-spread\endcsname{3.2}
\expandafter\def\csname r@law-medium-w2\endcsname{100}
\expandafter\def\csname r@law-neg-grids\endcsname{9}
\expandafter\def\csname r@law-neg-pct\endcsname{2.8}
\expandafter\def\csname r@law-place-down\endcsname{71}
\expandafter\def\csname r@law-place-max\endcsname{2.14}
\expandafter\def\csname r@law-place-med\endcsname{0.72}
\expandafter\def\csname r@law-place-min\endcsname{0.33}
\expandafter\def\csname r@law-place-span\endcsname{6.5}
\expandafter\def\csname r@law-seed-cases\endcsname{90}
\expandafter\def\csname r@law-seed-down-max\endcsname{72}
\expandafter\def\csname r@law-seed-down-min\endcsname{68}
\expandafter\def\csname r@law-seed-flip-max\endcsname{1.23}
\expandafter\def\csname r@law-seed-flips\endcsname{11}
\expandafter\def\csname r@law-seed-max\endcsname{1.70}
\expandafter\def\csname r@law-seed-med\endcsname{1.21}
\expandafter\def\csname r@law-seed-n\endcsname{10}
\expandafter\def\csname r@law-shuf-max\endcsname{41.5}
\expandafter\def\csname r@law-shuf-med\endcsname{9.6}
\expandafter\def\csname r@law-shuf-min\endcsname{2.5}
\expandafter\def\csname r@law-shuf-span\endcsname{16.3}
\expandafter\def\csname r@law-top-max\endcsname{1.02}
\expandafter\def\csname r@lg-hops-a\endcsname{29}
\expandafter\def\csname r@lg-hops-c\endcsname{48}
\expandafter\def\csname r@lg-mpnn-a\endcsname{0.0057}
\expandafter\def\csname r@lg-mpnn-a-short\endcsname{0.035}
\expandafter\def\csname r@lg-mpnn-c\endcsname{0.0036}
\expandafter\def\csname r@lg-mult\endcsname{10}
\expandafter\def\csname r@lg-std-max\endcsname{0.35}
\expandafter\def\csname r@lg-std-min\endcsname{0.11}
\expandafter\def\csname r@lg-steps\endcsname{20{,}000}
\expandafter\def\csname r@lg-valdrop-a-max\endcsname{21}
\expandafter\def\csname r@lg-valdrop-a-min\endcsname{15}
\expandafter\def\csname r@lg-valdrop-c-max\endcsname{5}
\expandafter\def\csname r@lw-c1-1e3\endcsname{4}
\expandafter\def\csname r@lw-c1-1e3-exact\endcsname{4}
\expandafter\def\csname r@lw-c1-1e3-worse\endcsname{11}
\expandafter\def\csname r@lw-cost-max\endcsname{5.5}
\expandafter\def\csname r@lw-cost-med\endcsname{1.54}
\expandafter\def\csname r@lw-cost-min\endcsname{0.91}
\expandafter\def\csname r@lw-grids\endcsname{28}
\expandafter\def\csname r@lw-hops-max\endcsname{4.5}
\expandafter\def\csname r@lw-hops-med\endcsname{1.63}
\expandafter\def\csname r@lw-invalid\endcsname{0}
\expandafter\def\csname r@lw-need-looser\endcsname{7}
\expandafter\def\csname r@lw-need-never\endcsname{1}
\expandafter\def\csname r@lw-need-same\endcsname{16}
\expandafter\def\csname r@lw-need-same-looser\endcsname{23}
\expandafter\def\csname r@lw-need-tighter\endcsname{4}
\expandafter\def\csname r@lw-ratio-max\endcsname{20}
\expandafter\def\csname r@lw-ratio-med\endcsname{2.7}
\expandafter\def\csname r@lw-ratio-min\endcsname{1.3}
\expandafter\def\csname r@n-max\endcsname{78,478}
\expandafter\def\csname r@n-min\endcsname{118}
\expandafter\def\csname r@na-badpair\endcsname{three}
\expandafter\def\csname r@na-chains\endcsname{255}
\expandafter\def\csname r@na-neither\endcsname{six}
\expandafter\def\csname r@na-neither-grids\endcsname{two}
\expandafter\def\csname r@na-stars\endcsname{2,164}
\expandafter\def\csname r@nk-checks\endcsname{113,373}
\expandafter\def\csname r@nk-cut-pct\endcsname{56}
\expandafter\def\csname r@nk-cut2-far\endcsname{39}
\expandafter\def\csname r@nk-cut2-near\endcsname{47}
\expandafter\def\csname r@nk-cut3-far\endcsname{52}
\expandafter\def\csname r@nk-cut3-near\endcsname{60}
\expandafter\def\csname r@nk-cut5-far\endcsname{65}
\expandafter\def\csname r@nk-cut5-near\endcsname{76}
\expandafter\def\csname r@nk-cut8-far\endcsname{78}
\expandafter\def\csname r@nk-cut8-near\endcsname{87}
\expandafter\def\csname r@nk-frel-max\endcsname{0.25}
\expandafter\def\csname r@nk-frel-min\endcsname{0.06}
\expandafter\def\csname r@nk-grids\endcsname{38}
\expandafter\def\csname r@nk-mu2-max\endcsname{0.21}
\expandafter\def\csname r@nk-mu2-min\endcsname{0.19}
\expandafter\def\csname r@nk-mu3-max\endcsname{0.16}
\expandafter\def\csname r@nk-mu3-min\endcsname{0.14}
\expandafter\def\csname r@nk-mu5-max\endcsname{0.12}
\expandafter\def\csname r@nk-mu5-min\endcsname{0.10}
\expandafter\def\csname r@nk-mu8-max\endcsname{0.09}
\expandafter\def\csname r@nk-mu8-min\endcsname{0.07}
\expandafter\def\csname r@nk-q90-max\endcsname{52}
\expandafter\def\csname r@nk-q90-min\endcsname{11}
\expandafter\def\csname r@nk-ratio-max\endcsname{0.9998}
\expandafter\def\csname r@nk-ratio-med-max\endcsname{0.36}
\expandafter\def\csname r@nk-ratio-med-min\endcsname{0.29}
\expandafter\def\csname r@nk-rel2-far\endcsname{2.4}
\expandafter\def\csname r@nk-rel2-max\endcsname{2.4}
\expandafter\def\csname r@nk-rel2-min\endcsname{2.2}
\expandafter\def\csname r@nk-rel2-near\endcsname{2.2}
\expandafter\def\csname r@nk-rel3-far\endcsname{3.0}
\expandafter\def\csname r@nk-rel3-max\endcsname{3.0}
\expandafter\def\csname r@nk-rel3-min\endcsname{2.8}
\expandafter\def\csname r@nk-rel3-near\endcsname{2.9}
\expandafter\def\csname r@nk-rel5-far\endcsname{3.8}
\expandafter\def\csname r@nk-rel5-max\endcsname{4.0}
\expandafter\def\csname r@nk-rel5-min\endcsname{3.7}
\expandafter\def\csname r@nk-rel5-near\endcsname{4.0}
\expandafter\def\csname r@nk-rel8-far\endcsname{4.2}
\expandafter\def\csname r@nk-rel8-max\endcsname{5.5}
\expandafter\def\csname r@nk-rel8-min\endcsname{4.1}
\expandafter\def\csname r@nk-rel8-near\endcsname{5.5}
\expandafter\def\csname r@nk-sets\endcsname{86,728}
\expandafter\def\csname r@nks-c20-few\endcsname{8}
\expandafter\def\csname r@nks-c20-none\endcsname{2}
\expandafter\def\csname r@nks-c3c-c1-1e3\endcsname{12}
\expandafter\def\csname r@nks-c3c-c1-1e4\endcsname{0}
\expandafter\def\csname r@nks-c3c-c10-1e3\endcsname{97}
\expandafter\def\csname r@nks-c3c-c10-1e4\endcsname{73}
\expandafter\def\csname r@nks-c3c-c2-1e3\endcsname{39}
\expandafter\def\csname r@nks-c3c-c2-1e4\endcsname{9}
\expandafter\def\csname r@nks-c3c-c20-1e3\endcsname{100}
\expandafter\def\csname r@nks-c3c-c20-1e4\endcsname{98}
\expandafter\def\csname r@nks-c3c-c3-1e3\endcsname{57}
\expandafter\def\csname r@nks-c3c-c3-1e4\endcsname{20}
\expandafter\def\csname r@nks-c3c-c5-1e3\endcsname{79}
\expandafter\def\csname r@nks-c3c-c5-1e4\endcsname{40}
\expandafter\def\csname r@nks-c3c-r1-1e3\endcsname{6}
\expandafter\def\csname r@nks-c3c-r1-1e4\endcsname{2}
\expandafter\def\csname r@nks-c3c-r10-1e3\endcsname{94}
\expandafter\def\csname r@nks-c3c-r10-1e4\endcsname{53}
\expandafter\def\csname r@nks-c3c-r2-1e3\endcsname{26}
\expandafter\def\csname r@nks-c3c-r2-1e4\endcsname{6}
\expandafter\def\csname r@nks-c3c-r20-1e3\endcsname{100}
\expandafter\def\csname r@nks-c3c-r20-1e4\endcsname{88}
\expandafter\def\csname r@nks-c3c-r3-1e3\endcsname{39}
\expandafter\def\csname r@nks-c3c-r3-1e4\endcsname{15}
\expandafter\def\csname r@nks-c3c-r5-1e3\endcsname{69}
\expandafter\def\csname r@nks-c3c-r5-1e4\endcsname{26}
\expandafter\def\csname r@nks-c3d-c1-1e3\endcsname{0}
\expandafter\def\csname r@nks-c3d-c1-1e4\endcsname{0}
\expandafter\def\csname r@nks-c3d-c10-1e3\endcsname{63}
\expandafter\def\csname r@nks-c3d-c10-1e4\endcsname{16}
\expandafter\def\csname r@nks-c3d-c2-1e3\endcsname{3}
\expandafter\def\csname r@nks-c3d-c2-1e4\endcsname{0}
\expandafter\def\csname r@nks-c3d-c20-1e3\endcsname{98}
\expandafter\def\csname r@nks-c3d-c20-1e4\endcsname{42}
\expandafter\def\csname r@nks-c3d-c3-1e3\endcsname{6}
\expandafter\def\csname r@nks-c3d-c3-1e4\endcsname{0}
\expandafter\def\csname r@nks-c3d-c5-1e3\endcsname{21}
\expandafter\def\csname r@nks-c3d-c5-1e4\endcsname{2}
\expandafter\def\csname r@nks-c3d-r1-1e3\endcsname{0}
\expandafter\def\csname r@nks-c3d-r1-1e4\endcsname{0}
\expandafter\def\csname r@nks-c3d-r10-1e3\endcsname{43}
\expandafter\def\csname r@nks-c3d-r10-1e4\endcsname{4}
\expandafter\def\csname r@nks-c3d-r2-1e3\endcsname{3}
\expandafter\def\csname r@nks-c3d-r2-1e4\endcsname{0}
\expandafter\def\csname r@nks-c3d-r20-1e3\endcsname{94}
\expandafter\def\csname r@nks-c3d-r20-1e4\endcsname{15}
\expandafter\def\csname r@nks-c3d-r3-1e3\endcsname{6}
\expandafter\def\csname r@nks-c3d-r3-1e4\endcsname{0}
\expandafter\def\csname r@nks-c3d-r5-1e3\endcsname{9}
\expandafter\def\csname r@nks-c3d-r5-1e4\endcsname{0}
\expandafter\def\csname r@nks-clean-c1-1e3\endcsname{28}
\expandafter\def\csname r@nks-clean-c1-1e4\endcsname{28}
\expandafter\def\csname r@nks-clean-c10-1e3\endcsname{19}
\expandafter\def\csname r@nks-clean-c10-1e4\endcsname{28}
\expandafter\def\csname r@nks-clean-c2-1e3\endcsname{27}
\expandafter\def\csname r@nks-clean-c2-1e4\endcsname{28}
\expandafter\def\csname r@nks-clean-c20-1e3\endcsname{22}
\expandafter\def\csname r@nks-clean-c20-1e4\endcsname{26}
\expandafter\def\csname r@nks-clean-c3-1e3\endcsname{25}
\expandafter\def\csname r@nks-clean-c3-1e4\endcsname{28}
\expandafter\def\csname r@nks-clean-c5-1e3\endcsname{22}
\expandafter\def\csname r@nks-clean-c5-1e4\endcsname{28}
\expandafter\def\csname r@nks-clean-r1-1e3\endcsname{27}
\expandafter\def\csname r@nks-clean-r1-1e4\endcsname{28}
\expandafter\def\csname r@nks-clean-r10-1e3\endcsname{24}
\expandafter\def\csname r@nks-clean-r10-1e4\endcsname{28}
\expandafter\def\csname r@nks-clean-r2-1e3\endcsname{28}
\expandafter\def\csname r@nks-clean-r2-1e4\endcsname{28}
\expandafter\def\csname r@nks-clean-r20-1e3\endcsname{22}
\expandafter\def\csname r@nks-clean-r20-1e4\endcsname{28}
\expandafter\def\csname r@nks-clean-r3-1e3\endcsname{27}
\expandafter\def\csname r@nks-clean-r3-1e4\endcsname{28}
\expandafter\def\csname r@nks-clean-r5-1e3\endcsname{24}
\expandafter\def\csname r@nks-clean-r5-1e4\endcsname{28}
\expandafter\def\csname r@nks-grids\endcsname{28}
\expandafter\def\csname r@nks-kmax\endcsname{20}
\expandafter\def\csname r@nks-n-c1\endcsname{28}
\expandafter\def\csname r@nks-n-c10\endcsname{28}
\expandafter\def\csname r@nks-n-c2\endcsname{28}
\expandafter\def\csname r@nks-n-c20\endcsname{26}
\expandafter\def\csname r@nks-n-c3\endcsname{28}
\expandafter\def\csname r@nks-n-c5\endcsname{28}
\expandafter\def\csname r@nks-n-r1\endcsname{28}
\expandafter\def\csname r@nks-n-r10\endcsname{28}
\expandafter\def\csname r@nks-n-r2\endcsname{28}
\expandafter\def\csname r@nks-n-r20\endcsname{28}
\expandafter\def\csname r@nks-n-r3\endcsname{28}
\expandafter\def\csname r@nks-n-r5\endcsname{28}
\expandafter\def\csname r@nks-never-c1\endcsname{0}
\expandafter\def\csname r@nks-never-c10\endcsname{0}
\expandafter\def\csname r@nks-never-c2\endcsname{0}
\expandafter\def\csname r@nks-never-c20\endcsname{0}
\expandafter\def\csname r@nks-never-c3\endcsname{0}
\expandafter\def\csname r@nks-never-c5\endcsname{0}
\expandafter\def\csname r@nks-never-r1\endcsname{0}
\expandafter\def\csname r@nks-never-r10\endcsname{0}
\expandafter\def\csname r@nks-never-r2\endcsname{0}
\expandafter\def\csname r@nks-never-r20\endcsname{0}
\expandafter\def\csname r@nks-never-r3\endcsname{0}
\expandafter\def\csname r@nks-never-r5\endcsname{0}
\expandafter\def\csname r@nks-sets\endcsname{32}
\expandafter\def\csname r@p-b-ratio\endcsname{528}
\expandafter\def\csname r@p-bd-cheb\endcsname{694}
\expandafter\def\csname r@p-bd-diam\endcsname{23}
\expandafter\def\csname r@p-bd-eps-max\endcsname{0.88}
\expandafter\def\csname r@p-bd-eps-min\endcsname{0.62}
\expandafter\def\csname r@p-bd-fin-max\endcsname{735}
\expandafter\def\csname r@p-bd-fin-min\endcsname{48}
\expandafter\def\csname r@p-bd-fin-of\endcsname{1,430}
\expandafter\def\csname r@p-bd-floor\endcsname{11}
\expandafter\def\csname r@p-bd-floor10\endcsname{$1.3\cdot 10^{-2}$}
\expandafter\def\csname r@p-bd-n2-max\endcsname{0.97}
\expandafter\def\csname r@p-bd-n2-min\endcsname{0.96}
\expandafter\def\csname r@p-bd-one-max\endcsname{11}
\expandafter\def\csname r@p-bd-two-max\endcsname{1,390}
\expandafter\def\csname r@p-bd-two-min\endcsname{750}
\expandafter\def\csname r@p-bridges\endcsname{561}
\expandafter\def\csname r@p-e1-dpi-min\endcsname{1.00}
\expandafter\def\csname r@p-e1-half-dpi\endcsname{1.00}
\expandafter\def\csname r@p-e1-half-r\endcsname{676}
\expandafter\def\csname r@p-e1-med-max\endcsname{$4.5\cdot 10^{-5}$}
\expandafter\def\csname r@p-e1-p99-max\endcsname{0.054}
\expandafter\def\csname r@p-e1-p99-min\endcsname{0.035}
\expandafter\def\csname r@p-e3b-k10\endcsname{0.99}
\expandafter\def\csname r@p-e3c-r10-k10\endcsname{$8.3\cdot 10^{-1}$}
\expandafter\def\csname r@p-kappa-a\endcsname{$6.0\cdot 10^{3}$}
\expandafter\def\csname r@p-kappa-a-r10\endcsname{$1.0\cdot 10^{3}$}
\expandafter\def\csname r@p-kappa-a-r50\endcsname{198}
\expandafter\def\csname r@p-kappa-l\endcsname{$6.9\cdot 10^{4}$}
\expandafter\def\csname r@p-kappa-ratio\endcsname{11}
\expandafter\def\csname r@p-m\endcsname{1,991}
\expandafter\def\csname r@p-min-margin\endcsname{0.0019}
\expandafter\def\csname r@p-n\endcsname{1,354}
\expandafter\def\csname r@p-n2\endcsname{1,981,045}
\expandafter\def\csname r@p-n3\endcsname{$1.3\cdot 10^{9}$}
\expandafter\def\csname r@pd-case118-test\endcsname{32}
\expandafter\def\csname r@pd-gb-defl-hi\endcsname{0.38}
\expandafter\def\csname r@pd-gb-plain-hi\endcsname{0.82}
\expandafter\def\csname r@pd-grids\endcsname{5}
\expandafter\def\csname r@pd-hops-max\endcsname{25}
\expandafter\def\csname r@pd-hops-min\endcsname{2}
\expandafter\def\csname r@pd-kb-far-max\endcsname{163}
\expandafter\def\csname r@pd-kb-far-min\endcsname{98}
\expandafter\def\csname r@pd-kb-near-max\endcsname{32}
\expandafter\def\csname r@pd-kb-near-min\endcsname{29}
\expandafter\def\csname r@pd-m-hi-far-max\endcsname{0.053}
\expandafter\def\csname r@pd-m-hi-far-min\endcsname{0.033}
\expandafter\def\csname r@pd-m10-max\endcsname{0.14}
\expandafter\def\csname r@pd-m10-min\endcsname{0.042}
\expandafter\def\csname r@pd-r10-max\endcsname{12}
\expandafter\def\csname r@pd-r10-min\endcsname{3}
\expandafter\def\csname r@pd-w-hi-far-max\endcsname{0.45}
\expandafter\def\csname r@pd-w-hi-far-min\endcsname{0.26}
\expandafter\def\csname r@pd-w-hi-near-max\endcsname{0.013}
\expandafter\def\csname r@pd-w-hi-near-min\endcsname{0.011}
\expandafter\def\csname r@pd-w-lo-max\endcsname{0.99}
\expandafter\def\csname r@pd-w-lo-min\endcsname{0.62}
\expandafter\def\csname r@pd-w10-max\endcsname{0.81}
\expandafter\def\csname r@pd-w10-min\endcsname{0.19}
\expandafter\def\csname r@pd-warm-cold-max\endcsname{0.04}
\expandafter\def\csname r@pl-br-e-clev\endcsname{8.4}
\expandafter\def\csname r@pl-br-e-fine\endcsname{1.2}
\expandafter\def\csname r@pl-br-e-own\endcsname{3.4}
\expandafter\def\csname r@pl-br-fine-bridge\endcsname{100}
\expandafter\def\csname r@pl-br-half-err-16\endcsname{0.188}
\expandafter\def\csname r@pl-br-half-err-4\endcsname{0.133}
\expandafter\def\csname r@pl-br-half-err-8\endcsname{0.138}
\expandafter\def\csname r@pl-br-lines\endcsname{3.1}
\expandafter\def\csname r@pl-br-own-err-16\endcsname{0.190}
\expandafter\def\csname r@pl-br-own-err-4\endcsname{0.143}
\expandafter\def\csname r@pl-br-own-err-8\endcsname{0.156}
\expandafter\def\csname r@pl-br-rel\endcsname{0.20}
\expandafter\def\csname r@pl-br-share-16\endcsname{2}
\expandafter\def\csname r@pl-br-share-4\endcsname{8}
\expandafter\def\csname r@pl-br-share-8\endcsname{4}
\expandafter\def\csname r@pl-br-weaker\endcsname{16}
\expandafter\def\csname r@pl-br-weight\endcsname{4.6}
\expandafter\def\csname r@pl-cases\endcsname{90}
\expandafter\def\csname r@pl-cav-corr\endcsname{0.92}
\expandafter\def\csname r@pl-cav-err\endcsname{0.114}
\expandafter\def\csname r@pl-cg-a0-abs-16\endcsname{0.615}
\expandafter\def\csname r@pl-cg-a0-abs-4\endcsname{0.220}
\expandafter\def\csname r@pl-cg-a0-abs-8\endcsname{0.414}
\expandafter\def\csname r@pl-cg-a0-absslope-max\endcsname{2.04}
\expandafter\def\csname r@pl-cg-a0-absslope-min\endcsname{1.10}
\expandafter\def\csname r@pl-cg-a0-corr-16\endcsname{0.78}
\expandafter\def\csname r@pl-cg-a0-corr-4\endcsname{0.93}
\expandafter\def\csname r@pl-cg-a0-corr-8\endcsname{0.85}
\expandafter\def\csname r@pl-cg-a0-err-16\endcsname{0.319}
\expandafter\def\csname r@pl-cg-a0-err-4\endcsname{0.167}
\expandafter\def\csname r@pl-cg-a0-err-8\endcsname{0.244}
\expandafter\def\csname r@pl-cg-a0-sign-16\endcsname{73}
\expandafter\def\csname r@pl-cg-a0-sign-4\endcsname{82}
\expandafter\def\csname r@pl-cg-a0-sign-8\endcsname{76}
\expandafter\def\csname r@pl-cg-a0-slope-16\endcsname{0.48}
\expandafter\def\csname r@pl-cg-a0-slope-4\endcsname{1.01}
\expandafter\def\csname r@pl-cg-a0-slope-8\endcsname{0.71}
\expandafter\def\csname r@pl-cg-abs-null\endcsname{2.23}
\expandafter\def\csname r@pl-cg-cd-abs-16\endcsname{0.219}
\expandafter\def\csname r@pl-cg-cd-abs-4\endcsname{0.118}
\expandafter\def\csname r@pl-cg-cd-abs-8\endcsname{0.160}
\expandafter\def\csname r@pl-cg-cd-corr-16\endcsname{0.85}
\expandafter\def\csname r@pl-cg-cd-corr-4\endcsname{0.91}
\expandafter\def\csname r@pl-cg-cd-corr-8\endcsname{0.88}
\expandafter\def\csname r@pl-cg-cd-err-16\endcsname{0.182}
\expandafter\def\csname r@pl-cg-cd-err-4\endcsname{0.101}
\expandafter\def\csname r@pl-cg-cd-err-8\endcsname{0.136}
\expandafter\def\csname r@pl-cg-cd-sign-16\endcsname{89}
\expandafter\def\csname r@pl-cg-cd-sign-4\endcsname{93}
\expandafter\def\csname r@pl-cg-cd-sign-8\endcsname{91}
\expandafter\def\csname r@pl-cg-cd-slope-16\endcsname{1.13}
\expandafter\def\csname r@pl-cg-cd-slope-4\endcsname{1.09}
\expandafter\def\csname r@pl-cg-cd-slope-8\endcsname{1.10}
\expandafter\def\csname r@pl-cg-cf-abs-16\endcsname{0.193}
\expandafter\def\csname r@pl-cg-cf-abs-4\endcsname{0.124}
\expandafter\def\csname r@pl-cg-cf-abs-8\endcsname{0.128}
\expandafter\def\csname r@pl-cg-cf-corr-16\endcsname{0.79}
\expandafter\def\csname r@pl-cg-cf-corr-4\endcsname{0.85}
\expandafter\def\csname r@pl-cg-cf-corr-8\endcsname{0.82}
\expandafter\def\csname r@pl-cg-cf-err-16\endcsname{0.201}
\expandafter\def\csname r@pl-cg-cf-err-4\endcsname{0.115}
\expandafter\def\csname r@pl-cg-cf-err-8\endcsname{0.136}
\expandafter\def\csname r@pl-cg-cf-sign-16\endcsname{88}
\expandafter\def\csname r@pl-cg-cf-sign-4\endcsname{94}
\expandafter\def\csname r@pl-cg-cf-sign-8\endcsname{91}
\expandafter\def\csname r@pl-cg-cf-slope-16\endcsname{0.97}
\expandafter\def\csname r@pl-cg-cf-slope-4\endcsname{0.88}
\expandafter\def\csname r@pl-cg-cf-slope-8\endcsname{0.97}
\expandafter\def\csname r@pl-cg-ch-abs-16\endcsname{0.255}
\expandafter\def\csname r@pl-cg-ch-abs-4\endcsname{0.179}
\expandafter\def\csname r@pl-cg-ch-abs-8\endcsname{0.185}
\expandafter\def\csname r@pl-cg-ch-corr-16\endcsname{0.86}
\expandafter\def\csname r@pl-cg-ch-corr-4\endcsname{0.92}
\expandafter\def\csname r@pl-cg-ch-corr-8\endcsname{0.90}
\expandafter\def\csname r@pl-cg-ch-err-16\endcsname{0.154}
\expandafter\def\csname r@pl-cg-ch-err-4\endcsname{0.095}
\expandafter\def\csname r@pl-cg-ch-err-8\endcsname{0.124}
\expandafter\def\csname r@pl-cg-ch-sign-16\endcsname{90}
\expandafter\def\csname r@pl-cg-ch-sign-4\endcsname{94}
\expandafter\def\csname r@pl-cg-ch-sign-8\endcsname{91}
\expandafter\def\csname r@pl-cg-ch-slope-16\endcsname{1.16}
\expandafter\def\csname r@pl-cg-ch-slope-4\endcsname{1.14}
\expandafter\def\csname r@pl-cg-ch-slope-8\endcsname{1.15}
\expandafter\def\csname r@pl-cg-clev-abs-16\endcsname{0.191}
\expandafter\def\csname r@pl-cg-clev-abs-4\endcsname{0.120}
\expandafter\def\csname r@pl-cg-clev-abs-8\endcsname{0.125}
\expandafter\def\csname r@pl-cg-clev-corr-16\endcsname{0.81}
\expandafter\def\csname r@pl-cg-clev-corr-4\endcsname{0.82}
\expandafter\def\csname r@pl-cg-clev-corr-8\endcsname{0.82}
\expandafter\def\csname r@pl-cg-clev-err-16\endcsname{0.164}
\expandafter\def\csname r@pl-cg-clev-err-4\endcsname{0.119}
\expandafter\def\csname r@pl-cg-clev-err-8\endcsname{0.127}
\expandafter\def\csname r@pl-cg-clev-logn-abs-16\endcsname{0.236}
\expandafter\def\csname r@pl-cg-clev-logn-slope-16\endcsname{1.10}
\expandafter\def\csname r@pl-cg-clev-shuf-abs-16\endcsname{0.291}
\expandafter\def\csname r@pl-cg-clev-shuf-slope-16\endcsname{1.10}
\expandafter\def\csname r@pl-cg-clev-sign-16\endcsname{90}
\expandafter\def\csname r@pl-cg-clev-sign-4\endcsname{94}
\expandafter\def\csname r@pl-cg-clev-sign-8\endcsname{91}
\expandafter\def\csname r@pl-cg-clev-slope-16\endcsname{0.97}
\expandafter\def\csname r@pl-cg-clev-slope-4\endcsname{0.86}
\expandafter\def\csname r@pl-cg-clev-slope-8\endcsname{0.96}
\expandafter\def\csname r@pl-cg-fine-abs-16\endcsname{0.198}
\expandafter\def\csname r@pl-cg-fine-abs-4\endcsname{0.162}
\expandafter\def\csname r@pl-cg-fine-abs-8\endcsname{0.174}
\expandafter\def\csname r@pl-cg-fine-corr-16\endcsname{0.62}
\expandafter\def\csname r@pl-cg-fine-corr-4\endcsname{0.73}
\expandafter\def\csname r@pl-cg-fine-corr-8\endcsname{0.69}
\expandafter\def\csname r@pl-cg-fine-err-16\endcsname{0.162}
\expandafter\def\csname r@pl-cg-fine-err-4\endcsname{0.154}
\expandafter\def\csname r@pl-cg-fine-err-8\endcsname{0.172}
\expandafter\def\csname r@pl-cg-fine-sign-16\endcsname{91}
\expandafter\def\csname r@pl-cg-fine-sign-4\endcsname{94}
\expandafter\def\csname r@pl-cg-fine-sign-8\endcsname{94}
\expandafter\def\csname r@pl-cg-fine-slope-16\endcsname{0.80}
\expandafter\def\csname r@pl-cg-fine-slope-4\endcsname{0.78}
\expandafter\def\csname r@pl-cg-fine-slope-8\endcsname{0.85}
\expandafter\def\csname r@pl-cg-half-abs-16\endcsname{0.170}
\expandafter\def\csname r@pl-cg-half-abs-4\endcsname{0.113}
\expandafter\def\csname r@pl-cg-half-abs-8\endcsname{0.136}
\expandafter\def\csname r@pl-cg-half-corr-16\endcsname{0.70}
\expandafter\def\csname r@pl-cg-half-corr-4\endcsname{0.82}
\expandafter\def\csname r@pl-cg-half-corr-8\endcsname{0.79}
\expandafter\def\csname r@pl-cg-half-err-16\endcsname{0.152}
\expandafter\def\csname r@pl-cg-half-err-4\endcsname{0.132}
\expandafter\def\csname r@pl-cg-half-err-8\endcsname{0.150}
\expandafter\def\csname r@pl-cg-half-sign-16\endcsname{88}
\expandafter\def\csname r@pl-cg-half-sign-4\endcsname{96}
\expandafter\def\csname r@pl-cg-half-sign-8\endcsname{93}
\expandafter\def\csname r@pl-cg-half-slope-16\endcsname{0.88}
\expandafter\def\csname r@pl-cg-half-slope-4\endcsname{0.86}
\expandafter\def\csname r@pl-cg-half-slope-8\endcsname{0.94}
\expandafter\def\csname r@pl-cp-corr\endcsname{0.17}
\expandafter\def\csname r@pl-cp-err\endcsname{0.34}
\expandafter\def\csname r@pl-ex-bd-16\endcsname{703}
\expandafter\def\csname r@pl-ex-bd-4\endcsname{1150}
\expandafter\def\csname r@pl-ex-bd-8\endcsname{873}
\expandafter\def\csname r@pl-ex-cav\endcsname{\ensuremath{-0.89}}
\expandafter\def\csname r@pl-ex-cells-16\endcsname{125}
\expandafter\def\csname r@pl-ex-cells-4\endcsname{500}
\expandafter\def\csname r@pl-ex-cells-8\endcsname{250}
\expandafter\def\csname r@pl-ex-cg-a0-16\endcsname{\ensuremath{-0.54}}
\expandafter\def\csname r@pl-ex-cg-a0-4\endcsname{\ensuremath{-0.80}}
\expandafter\def\csname r@pl-ex-cg-a0-8\endcsname{\ensuremath{-0.59}}
\expandafter\def\csname r@pl-ex-cg-clev-16\endcsname{\ensuremath{-0.55}}
\expandafter\def\csname r@pl-ex-cg-clev-4\endcsname{\ensuremath{-0.77}}
\expandafter\def\csname r@pl-ex-cg-clev-8\endcsname{\ensuremath{-0.68}}
\expandafter\def\csname r@pl-ex-cg-fine-16\endcsname{\ensuremath{-0.49}}
\expandafter\def\csname r@pl-ex-cg-fine-4\endcsname{\ensuremath{-0.66}}
\expandafter\def\csname r@pl-ex-cg-fine-8\endcsname{\ensuremath{-0.62}}
\expandafter\def\csname r@pl-ex-cg-half-16\endcsname{\ensuremath{-0.46}}
\expandafter\def\csname r@pl-ex-cg-half-4\endcsname{\ensuremath{-0.69}}
\expandafter\def\csname r@pl-ex-cg-half-8\endcsname{\ensuremath{-0.60}}
\expandafter\def\csname r@pl-ex-ema\endcsname{\ensuremath{-0.30}}
\expandafter\def\csname r@pl-ex-kr-16\endcsname{\ensuremath{-1.00}}
\expandafter\def\csname r@pl-ex-kr-4\endcsname{\ensuremath{-0.94}}
\expandafter\def\csname r@pl-ex-kr-8\endcsname{\ensuremath{-0.96}}
\expandafter\def\csname r@pl-ex-l64\endcsname{\ensuremath{-0.46}}
\expandafter\def\csname r@pl-ex-m64\endcsname{\ensuremath{-0.30}}
\expandafter\def\csname r@pl-ex-meas\endcsname{\ensuremath{-0.87}}
\expandafter\def\csname r@pl-ex-meas-real\endcsname{0.08}
\expandafter\def\csname r@pl-ex-meas-shuf\endcsname{0.95}
\expandafter\def\csname r@pl-ex-v-classes\endcsname{31}
\expandafter\def\csname r@pl-ex-v-cls\endcsname{\ensuremath{-0.53}}
\expandafter\def\csname r@pl-ex-v-eta\endcsname{0.35}
\expandafter\def\csname r@pl-ex-v-real\endcsname{\ensuremath{-0.95}}
\expandafter\def\csname r@pl-ex-v-share\endcsname{0.56}
\expandafter\def\csname r@pl-grids\endcsname{30}
\expandafter\def\csname r@pl-hi\endcsname{0.76}
\expandafter\def\csname r@pl-kr-cases\endcsname{356}
\expandafter\def\csname r@pl-kr-corr\endcsname{0.99}
\expandafter\def\csname r@pl-kr-corr-16\endcsname{0.89}
\expandafter\def\csname r@pl-kr-corr-4\endcsname{0.99}
\expandafter\def\csname r@pl-kr-corr-8\endcsname{0.96}
\expandafter\def\csname r@pl-kr-err\endcsname{0.046}
\expandafter\def\csname r@pl-kr-err-16\endcsname{0.127}
\expandafter\def\csname r@pl-kr-err-4\endcsname{0.046}
\expandafter\def\csname r@pl-kr-err-8\endcsname{0.079}
\expandafter\def\csname r@pl-kr-grids\endcsname{34}
\expandafter\def\csname r@pl-kr-lev-cases\endcsname{84}
\expandafter\def\csname r@pl-kr-mmax\endcsname{4{,}000}
\expandafter\def\csname r@pl-kr-share-0p5\endcsname{0.95}
\expandafter\def\csname r@pl-kr-share-1\endcsname{0.93}
\expandafter\def\csname r@pl-kr-share-2\endcsname{0.88}
\expandafter\def\csname r@pl-kr-slope\endcsname{0.99}
\expandafter\def\csname r@pl-kr-viol\endcsname{0}
\expandafter\def\csname r@pl-l64-corr\endcsname{0.83}
\expandafter\def\csname r@pl-l64-err\endcsname{0.21}
\expandafter\def\csname r@pl-l64-sign\endcsname{87}
\expandafter\def\csname r@pl-l64-slope\endcsname{1.02}
\expandafter\def\csname r@pl-lh-held-16\endcsname{0.179}
\expandafter\def\csname r@pl-lh-held-4\endcsname{0.130}
\expandafter\def\csname r@pl-lh-held-8\endcsname{0.157}
\expandafter\def\csname r@pl-lh-held-w-16\endcsname{0.161}
\expandafter\def\csname r@pl-lh-held-w-4\endcsname{0.117}
\expandafter\def\csname r@pl-lh-held-w-8\endcsname{0.126}
\expandafter\def\csname r@pl-lh-pick-16\endcsname{22}
\expandafter\def\csname r@pl-lh-pick-4\endcsname{51}
\expandafter\def\csname r@pl-lh-pick-8\endcsname{56}
\expandafter\def\csname r@pl-lh-splits\endcsname{20{,}000}
\expandafter\def\csname r@pl-lh-wide-pick-16\endcsname{10}
\expandafter\def\csname r@pl-lh-wide-pick-4\endcsname{4}
\expandafter\def\csname r@pl-lh-wide-pick-8\endcsname{16}
\expandafter\def\csname r@pl-lo\endcsname{\ensuremath{-1.11}}
\expandafter\def\csname r@pl-m64-corr\endcsname{0.82}
\expandafter\def\csname r@pl-m64-err\endcsname{0.25}
\expandafter\def\csname r@pl-m64-sign\endcsname{70}
\expandafter\def\csname r@pl-m64-slope\endcsname{1.05}
\expandafter\def\csname r@pl-neg\endcsname{71}
\expandafter\def\csname r@pl-null\endcsname{0.42}
\expandafter\def\csname r@pl-p1-corr\endcsname{0.57}
\expandafter\def\csname r@pl-p1-err\endcsname{0.48}
\expandafter\def\csname r@pl-p1-sign\endcsname{66}
\expandafter\def\csname r@pl-p1-slope\endcsname{0.14}
\expandafter\def\csname r@pl-p4-corr\endcsname{0.55}
\expandafter\def\csname r@pl-p4-err\endcsname{0.31}
\expandafter\def\csname r@pl-p4-sign\endcsname{78}
\expandafter\def\csname r@pl-p4-slope\endcsname{0.63}
\expandafter\def\csname r@pl-p6-corr\endcsname{0.67}
\expandafter\def\csname r@pl-p6-err\endcsname{0.29}
\expandafter\def\csname r@pl-p6-sign\endcsname{70}
\expandafter\def\csname r@pl-p6-slope\endcsname{0.64}
\expandafter\def\csname r@pl-sp-bias-16\endcsname{0.020}
\expandafter\def\csname r@pl-sp-bias-4\endcsname{0.002}
\expandafter\def\csname r@pl-sp-bias-8\endcsname{0.014}
\expandafter\def\csname r@pl-sp-dev-16\endcsname{0.21}
\expandafter\def\csname r@pl-sp-dev-4\endcsname{0.30}
\expandafter\def\csname r@pl-sp-dev-8\endcsname{0.23}
\expandafter\def\csname r@pl-sp-dir\endcsname{6.7\times 10^{-16}}
\expandafter\def\csname r@pl-sp-eq-16\endcsname{0.089}
\expandafter\def\csname r@pl-sp-eq-4\endcsname{0.159}
\expandafter\def\csname r@pl-sp-eq-8\endcsname{0.114}
\expandafter\def\csname r@pl-sp-full-16\endcsname{0.050}
\expandafter\def\csname r@pl-sp-full-4\endcsname{0.077}
\expandafter\def\csname r@pl-sp-full-8\endcsname{0.062}
\expandafter\def\csname r@pl-sp-grids\endcsname{30}
\expandafter\def\csname r@pl-sp-lev\endcsname{0.70}
\expandafter\def\csname r@pl-sp-lines\endcsname{45{,}632}
\expandafter\def\csname r@pl-sp-pos-max\endcsname{18}
\expandafter\def\csname r@pl-sp-pos-min\endcsname{16}
\expandafter\def\csname r@pl-sp-thom\endcsname{2.2\times 10^{-12}}
\expandafter\def\csname r@pl-sp-two-16\endcsname{0.64}
\expandafter\def\csname r@pl-sp-two-4\endcsname{0.38}
\expandafter\def\csname r@pl-sp-two-8\endcsname{0.53}
\expandafter\def\csname r@pl-sp-width-max\endcsname{3.6}
\expandafter\def\csname r@pl-sp-width-min\endcsname{1.7}
\expandafter\def\csname r@pl-sw-cases\endcsname{36}
\expandafter\def\csname r@pl-sw-exact\endcsname{7.5\times 10^{-14}}
\expandafter\def\csname r@pl-sw-gain-max\endcsname{3.00}
\expandafter\def\csname r@pl-sw-gain-med\endcsname{1.98}
\expandafter\def\csname r@pl-sw-gain-min\endcsname{1.44}
\expandafter\def\csname r@pl-sw-gal-max\endcsname{12.16}
\expandafter\def\csname r@pl-sw-gal-med\endcsname{4.44}
\expandafter\def\csname r@pl-sw-gal-med-16\endcsname{6.74}
\expandafter\def\csname r@pl-sw-gal-med-4\endcsname{2.65}
\expandafter\def\csname r@pl-sw-gal-min\endcsname{1.39}
\expandafter\def\csname r@pl-sw-grids\endcsname{6}
\expandafter\def\csname r@pl-sw-rs-max\endcsname{5.65}
\expandafter\def\csname r@pl-sw-rs-med\endcsname{3.14}
\expandafter\def\csname r@pl-sw-rs-min\endcsname{1.55}
\expandafter\def\csname r@pl-sw-rs-viol\endcsname{1.2\times 10^{-15}}
\expandafter\def\csname r@pl-sw-ser-max\endcsname{10.10}
\expandafter\def\csname r@pl-sw-ser-med\endcsname{6.65}
\expandafter\def\csname r@pl-sw-ser-min\endcsname{2.28}
\expandafter\def\csname r@pl-sw-viol\endcsname{2\times 10^{-15}}
\expandafter\def\csname r@pl-toy-bd\endcsname{14}
\expandafter\def\csname r@pl-toy-cells\endcsname{6}
\expandafter\def\csname r@pl-toy-d-exact\endcsname{+0.59}
\expandafter\def\csname r@pl-toy-d-gal\endcsname{+1.35}
\expandafter\def\csname r@pl-toy-d-kron\endcsname{+0.68}
\expandafter\def\csname r@pl-toy-d-rs\endcsname{+0.44}
\expandafter\def\csname r@pl-toy-d-ser\endcsname{+0.21}
\expandafter\def\csname r@pl-toy-ex-np\endcsname{4}
\expandafter\def\csname r@pl-toy-ex-nq\endcsname{6}
\expandafter\def\csname r@pl-toy-ex-omi\endcsname{3/16}
\expandafter\def\csname r@pl-toy-ex-omj\endcsname{3/16}
\expandafter\def\csname r@pl-toy-ex-rs\endcsname{27/16}
\expandafter\def\csname r@pl-toy-ex-ser\endcsname{23/8}
\expandafter\def\csname r@pl-toy-ex-ui\endcsname{1/4}
\expandafter\def\csname r@pl-toy-ex-uj\endcsname{7/16}
\expandafter\def\csname r@pl-toy-ex-w\endcsname{1}
\expandafter\def\csname r@pl-toy-m\endcsname{38}
\expandafter\def\csname r@pl-toy-n\endcsname{24}
\expandafter\def\csname r@pl-toy-pl-gal\endcsname{0.0633}
\expandafter\def\csname r@pl-toy-pl-kron\endcsname{0.0523}
\expandafter\def\csname r@pl-toy-pl-mu\endcsname{0.0466}
\expandafter\def\csname r@pl-toy-pl-rs\endcsname{0.0428}
\expandafter\def\csname r@pl-toy-pl-ser\endcsname{0.0309}
\expandafter\def\csname r@pl-toy-sh-gal\endcsname{0.2436}
\expandafter\def\csname r@pl-toy-sh-kron\endcsname{0.1037}
\expandafter\def\csname r@pl-toy-sh-mu\endcsname{0.0839}
\expandafter\def\csname r@pl-toy-sh-rs\endcsname{0.0663}
\expandafter\def\csname r@pl-toy-sh-ser\endcsname{0.0383}
\expandafter\def\csname r@pl-v-eta-max\endcsname{0.54}
\expandafter\def\csname r@pl-v-eta-med\endcsname{0.27}
\expandafter\def\csname r@pl-v-eta-min\endcsname{0.04}
\expandafter\def\csname r@pl-v-flat\endcsname{8}
\expandafter\def\csname r@pl-v-flat-max\endcsname{0.90}
\expandafter\def\csname r@pl-v-flat-med\endcsname{0.61}
\expandafter\def\csname r@pl-v-flat-min\endcsname{0.53}
\expandafter\def\csname r@pl-v-grids\endcsname{38}
\expandafter\def\csname r@pl-v-high\endcsname{4}
\expandafter\def\csname r@pl-v-high-max\endcsname{0.80}
\expandafter\def\csname r@pl-v-high-min\endcsname{\ensuremath{-1.00}}
\expandafter\def\csname r@pl-v-low-1\endcsname{26}
\expandafter\def\csname r@pl-v-low-5\endcsname{19}
\expandafter\def\csname r@pl-v-r2-max\endcsname{0.33}
\expandafter\def\csname r@pl-v-share-1-max\endcsname{1.57}
\expandafter\def\csname r@pl-v-share-1-med\endcsname{0.97}
\expandafter\def\csname r@pl-v-share-1-min\endcsname{0.31}
\expandafter\def\csname r@pl-v-share-5-max\endcsname{1.65}
\expandafter\def\csname r@pl-v-share-5-med\endcsname{0.69}
\expandafter\def\csname r@pl-v-share-5-min\endcsname{0.29}
\expandafter\def\csname r@pl-v-slope-max\endcsname{1.89}
\expandafter\def\csname r@pl-v-slope-med\endcsname{1.10}
\expandafter\def\csname r@pl-v-slope-min\endcsname{0.11}
\expandafter\def\csname r@plain-hops-max\endcsname{2,207}
\expandafter\def\csname r@plain-hops-min\endcsname{72}
\expandafter\def\csname r@s-b-ratio\endcsname{102}
\expandafter\def\csname r@s-bd-cheb\endcsname{115}
\expandafter\def\csname r@s-bd-diam\endcsname{14}
\expandafter\def\csname r@s-bd-eps-max\endcsname{$2.9\cdot 10^{-3}$}
\expandafter\def\csname r@s-bd-eps-min\endcsname{$1.4\cdot 10^{-7}$}
\expandafter\def\csname r@s-bd-fin-max\endcsname{177}
\expandafter\def\csname r@s-bd-fin-min\endcsname{177}
\expandafter\def\csname r@s-bd-fin-of\endcsname{177}
\expandafter\def\csname r@s-bd-floor\endcsname{7}
\expandafter\def\csname r@s-bd-floor10\endcsname{$1.3\cdot 10^{-4}$}
\expandafter\def\csname r@s-bd-n2-max\endcsname{0.79}
\expandafter\def\csname r@s-bd-n2-min\endcsname{0.73}
\expandafter\def\csname r@s-bd-one-max\endcsname{0.13}
\expandafter\def\csname r@s-bd-two-max\endcsname{$5.9\cdot 10^{-2}$}
\expandafter\def\csname r@s-bd-two-min\endcsname{$1.9\cdot 10^{-6}$}
\expandafter\def\csname r@s-bridges\endcsname{9}
\expandafter\def\csname r@s-e1-dpi-min\endcsname{0.98}
\expandafter\def\csname r@s-e1-half-dpi\endcsname{0.98}
\expandafter\def\csname r@s-e1-half-r\endcsname{58}
\expandafter\def\csname r@s-e1-med-max\endcsname{$3.2\cdot 10^{-3}$}
\expandafter\def\csname r@s-e1-p99-max\endcsname{0.75}
\expandafter\def\csname r@s-e1-p99-min\endcsname{0.61}
\expandafter\def\csname r@s-e3b-k10\endcsname{0.74}
\expandafter\def\csname r@s-e3c-r10-k10\endcsname{$5.4\cdot 10^{-3}$}
\expandafter\def\csname r@s-kappa-a\endcsname{317}
\expandafter\def\csname r@s-kappa-a-r10\endcsname{14}
\expandafter\def\csname r@s-kappa-a-r50\endcsname{2.14}
\expandafter\def\csname r@s-kappa-l\endcsname{$1.9\cdot 10^{3}$}
\expandafter\def\csname r@s-kappa-ratio\endcsname{6}
\expandafter\def\csname r@s-m\endcsname{186}
\expandafter\def\csname r@s-min-margin\endcsname{0.053}
\expandafter\def\csname r@s-n\endcsname{118}
\expandafter\def\csname r@sc-bad\endcsname{5}
\expandafter\def\csname r@sc-bad-over-max\endcsname{30}
\expandafter\def\csname r@sc-bad-over-min\endcsname{4}
\expandafter\def\csname r@sc-grids\endcsname{33}
\expandafter\def\csname r@sc-kappa-slope\endcsname{\ensuremath{-1.5}}
\expandafter\def\csname r@sc-kratio-1e3\endcsname{1.43}
\expandafter\def\csname r@sc-kratio-1e4\endcsname{1.86}
\expandafter\def\csname r@sc-kratio-3e3\endcsname{1.22}
\expandafter\def\csname r@sc-max-big\endcsname{15}
\expandafter\def\csname r@sc-need-10k\endcsname{\ensuremath{3\cdot10^{-3}}}
\expandafter\def\csname r@sc-need-1e2\endcsname{7}
\expandafter\def\csname r@sc-need-1e3\endcsname{4}
\expandafter\def\csname r@sc-need-1e4\endcsname{8}
\expandafter\def\csname r@sc-need-1e4-grids\endcsname{\ident{pglib8387pegase}, \ident{polish2383wp}, \ident{polish2736sp}, \ident{polish2737sop}, \ident{polish2746wop}, \ident{polish2746wp}, \ident{polish3012wp}, \ident{polish3375wp}}
\expandafter\def\csname r@sc-need-200\endcsname{\ensuremath{10^{-2}}}
\expandafter\def\csname r@sc-need-2000\endcsname{\ensuremath{10^{-2}}}
\expandafter\def\csname r@sc-need-3e2\endcsname{2}
\expandafter\def\csname r@sc-need-3e3\endcsname{7}
\expandafter\def\csname r@sc-need-loose\endcsname{9}
\expandafter\def\csname r@sc-need-never\endcsname{0}
\expandafter\def\csname r@sc-never-grid\endcsname{}
\expandafter\def\csname r@sc-p99-small\endcsname{21}
\expandafter\def\csname r@sc-rho-kappa\endcsname{\ensuremath{-0.88}}
\expandafter\def\csname r@sc-sane\endcsname{28}
\expandafter\def\csname r@sd-between\endcsname{\ensuremath{-1.2}}
\expandafter\def\csname r@sd-ci-hi\endcsname{0.23}
\expandafter\def\csname r@sd-ci-lo\endcsname{\ensuremath{-0.09}}
\expandafter\def\csname r@sd-const-max\endcsname{882}
\expandafter\def\csname r@sd-const-min\endcsname{7}
\expandafter\def\csname r@sd-const-spread\endcsname{1.43}
\expandafter\def\csname r@sd-eps-pred\endcsname{15}
\expandafter\def\csname r@sd-eps-range\endcsname{2.9}
\expandafter\def\csname r@sd-kappa-range\endcsname{6.0}
\expandafter\def\csname r@sd-per-below\endcsname{0}
\expandafter\def\csname r@sd-per-n\endcsname{28}
\expandafter\def\csname r@sd-points\endcsname{109}
\expandafter\def\csname r@sd-slope\endcsname{0.06}
\expandafter\def\csname r@ta-activsg200-cold-defl\endcsname{0.013}
\expandafter\def\csname r@ta-activsg200-cold-plain\endcsname{0.024}
\expandafter\def\csname r@ta-activsg200-defl-hit\endcsname{49}
\expandafter\def\csname r@ta-activsg200-defl-kb\endcsname{0.0043}
\expandafter\def\csname r@ta-activsg200-defl-kmax\endcsname{0.0032}
\expandafter\def\csname r@ta-activsg200-defl-kmax-hops\endcsname{161}
\expandafter\def\csname r@ta-activsg200-floor\endcsname{0.085}
\expandafter\def\csname r@ta-activsg200-kappa-0\endcsname{724.9}
\expandafter\def\csname r@ta-activsg200-kappa-r\endcsname{601.2}
\expandafter\def\csname r@ta-activsg200-kb-0\endcsname{72}
\expandafter\def\csname r@ta-activsg200-kb-r\endcsname{65}
\expandafter\def\csname r@ta-activsg200-kmax-r\endcsname{2.5}
\expandafter\def\csname r@ta-activsg200-n\endcsname{200}
\expandafter\def\csname r@ta-activsg200-pd\endcsname{0.88}
\expandafter\def\csname r@ta-activsg200-pd-seed-max\endcsname{0.88}
\expandafter\def\csname r@ta-activsg200-pd-seed-min\endcsname{0.85}
\expandafter\def\csname r@ta-activsg200-plain-hit\endcsname{49}
\expandafter\def\csname r@ta-activsg200-plain-kb\endcsname{0.0038}
\expandafter\def\csname r@ta-activsg200-r\endcsname{1}
\expandafter\def\csname r@ta-activsg2000-cold-defl\endcsname{0.027}
\expandafter\def\csname r@ta-activsg2000-cold-plain\endcsname{0.028}
\expandafter\def\csname r@ta-activsg2000-defl-hit\endcsname{none}
\expandafter\def\csname r@ta-activsg2000-defl-kb\endcsname{0.016}
\expandafter\def\csname r@ta-activsg2000-defl-kmax\endcsname{0.012}
\expandafter\def\csname r@ta-activsg2000-defl-kmax-hops\endcsname{71}
\expandafter\def\csname r@ta-activsg2000-floor\endcsname{0.070}
\expandafter\def\csname r@ta-activsg2000-kappa-0\endcsname{2,992}
\expandafter\def\csname r@ta-activsg2000-kappa-r\endcsname{114.5}
\expandafter\def\csname r@ta-activsg2000-kb-0\endcsname{145}
\expandafter\def\csname r@ta-activsg2000-kb-r\endcsname{29}
\expandafter\def\csname r@ta-activsg2000-kmax-r\endcsname{2.5}
\expandafter\def\csname r@ta-activsg2000-n\endcsname{2,000}
\expandafter\def\csname r@ta-activsg2000-pd\endcsname{2.5}
\expandafter\def\csname r@ta-activsg2000-pd-seed-max\endcsname{2.6}
\expandafter\def\csname r@ta-activsg2000-pd-seed-min\endcsname{2.4}
\expandafter\def\csname r@ta-activsg2000-plain-half\endcsname{0.015}
\expandafter\def\csname r@ta-activsg2000-plain-half-hops\endcsname{73}
\expandafter\def\csname r@ta-activsg2000-plain-hit\endcsname{145}
\expandafter\def\csname r@ta-activsg2000-plain-kb\endcsname{0.04}
\expandafter\def\csname r@ta-activsg2000-r\endcsname{10}
\expandafter\def\csname r@ta-beyond-max\endcsname{27}
\expandafter\def\csname r@ta-beyond-min\endcsname{19}
\expandafter\def\csname r@ta-dropped-max\endcsname{22}
\expandafter\def\csname r@ta-floor-max\endcsname{0.108}
\expandafter\def\csname r@ta-floor-min\endcsname{0.070}
\expandafter\def\csname r@ta-gain-max\endcsname{0.23}
\expandafter\def\csname r@ta-gain-min\endcsname{0.05}
\expandafter\def\csname r@ta-pegase1354-cold-defl\endcsname{0.020}
\expandafter\def\csname r@ta-pegase1354-cold-plain\endcsname{0.032}
\expandafter\def\csname r@ta-pegase1354-defl-hit\endcsname{106}
\expandafter\def\csname r@ta-pegase1354-defl-kb\endcsname{0.0092}
\expandafter\def\csname r@ta-pegase1354-defl-kmax\endcsname{0.0076}
\expandafter\def\csname r@ta-pegase1354-defl-kmax-hops\endcsname{263}
\expandafter\def\csname r@ta-pegase1354-floor\endcsname{0.108}
\expandafter\def\csname r@ta-pegase1354-kappa-0\endcsname{5,984}
\expandafter\def\csname r@ta-pegase1354-kappa-r\endcsname{1,580}
\expandafter\def\csname r@ta-pegase1354-kb-0\endcsname{205}
\expandafter\def\csname r@ta-pegase1354-kb-r\endcsname{106}
\expandafter\def\csname r@ta-pegase1354-kmax-r\endcsname{2.5}
\expandafter\def\csname r@ta-pegase1354-n\endcsname{1,354}
\expandafter\def\csname r@ta-pegase1354-pd\endcsname{1.4}
\expandafter\def\csname r@ta-pegase1354-pd-seed-max\endcsname{1.4}
\expandafter\def\csname r@ta-pegase1354-pd-seed-min\endcsname{1.3}
\expandafter\def\csname r@ta-pegase1354-plain-hit\endcsname{154}
\expandafter\def\csname r@ta-pegase1354-plain-kb\endcsname{0.013}
\expandafter\def\csname r@ta-pegase1354-r\endcsname{7}
\expandafter\def\csname r@ta-samples\endcsname{4,352}
\expandafter\def\csname r@ta-seed-spread-max\endcsname{18}
\expandafter\def\csname r@ta-seeds\endcsname{3}
\expandafter\def\csname r@ta-sens-best\endcsname{0.068}
\expandafter\def\csname r@ta-sens-best-hops\endcsname{36}
\expandafter\def\csname r@ta-sens-best-med\endcsname{0.019}
\expandafter\def\csname r@ta-sens-floor\endcsname{0.131}
\expandafter\def\csname r@tie-grids\endcsname{12}
\expandafter\def\csname r@tie-merged-max\endcsname{0.68}
\expandafter\def\csname r@tie-merged-min\endcsname{0.59}
\expandafter\def\csname r@tie-n\endcsname{68}
\expandafter\def\csname r@tie-orig-max\endcsname{0.34}
\expandafter\def\csname r@tie-orig-min\endcsname{0.15}
\expandafter\def\csname r@tie-w-max\endcsname{11{,}000}
\expandafter\def\csname r@tie-w-min\endcsname{1{,}400}
\expandafter\def\csname r@tl-act-max\endcsname{3.30}
\expandafter\def\csname r@tl-act-min\endcsname{1.56}
\expandafter\def\csname r@tl-band-c-max\endcsname{1.10}
\expandafter\def\csname r@tl-band-c-min\endcsname{0.59}
\expandafter\def\csname r@tl-band-hi-gap\endcsname{1.48}
\expandafter\def\csname r@tl-band-lo-gap\endcsname{2.15}
\expandafter\def\csname r@tl-band-n\endcsname{4,096}
\expandafter\def\csname r@tl-band-ok\endcsname{every}
\expandafter\def\csname r@tl-band-rmax\endcsname{3,213}
\expandafter\def\csname r@tl-bc-c-first\endcsname{18.5}
\expandafter\def\csname r@tl-bc-c-last\endcsname{146}
\expandafter\def\csname r@tl-bc-doubling\endcsname{3.3}
\expandafter\def\csname r@tl-bc-g-n\endcsname{4,096}
\expandafter\def\csname r@tl-bc-g1\endcsname{18.5}
\expandafter\def\csname r@tl-bc-g16\endcsname{518}
\expandafter\def\csname r@tl-bc-n-max\endcsname{38,416}
\expandafter\def\csname r@tl-bc-n-min\endcsname{1,296}
\expandafter\def\csname r@tl-bc-slope-r2\endcsname{1.609}
\expandafter\def\csname r@tl-bc-slope-r32\endcsname{1.475}
\expandafter\def\csname r@tl-bc-slope-r8\endcsname{1.604}
\expandafter\def\csname r@tl-bc-vol-max\endcsname{20}
\expandafter\def\csname r@tl-bc-vol-min\endcsname{0.06}
\expandafter\def\csname r@tl-bd-max\endcsname{34.4}
\expandafter\def\csname r@tl-bd-min\endcsname{1.06}
\expandafter\def\csname r@tl-bd-spread\endcsname{32}
\expandafter\def\csname r@tl-bhi-max\endcsname{140}
\expandafter\def\csname r@tl-bhi-med\endcsname{4.09}
\expandafter\def\csname r@tl-bhi-min\endcsname{1.24}
\expandafter\def\csname r@tl-bhi-worst-grid\endcsname{24464~goc}
\expandafter\def\csname r@tl-binvalid\endcsname{0}
\expandafter\def\csname r@tl-blo-max\endcsname{0.83}
\expandafter\def\csname r@tl-blo-med\endcsname{0.34}
\expandafter\def\csname r@tl-blo-min\endcsname{0.12}
\expandafter\def\csname r@tl-c-down\endcsname{1}
\expandafter\def\csname r@tl-c-max\endcsname{2.05}
\expandafter\def\csname r@tl-c-med\endcsname{1.02}
\expandafter\def\csname r@tl-c-min\endcsname{0.40}
\expandafter\def\csname r@tl-c-multi\endcsname{38}
\expandafter\def\csname r@tl-c-spread\endcsname{5.2}
\expandafter\def\csname r@tl-c-up\endcsname{32}
\expandafter\def\csname r@tl-cases\endcsname{113}
\expandafter\def\csname r@tl-cb-max\endcsname{35.2}
\expandafter\def\csname r@tl-cb-min\endcsname{0.57}
\expandafter\def\csname r@tl-cb-spread\endcsname{61}
\expandafter\def\csname r@tl-cd-max\endcsname{5.12}
\expandafter\def\csname r@tl-cd-min\endcsname{0.36}
\expandafter\def\csname r@tl-cp-max\endcsname{9.40}
\expandafter\def\csname r@tl-cp-med\endcsname{2.57}
\expandafter\def\csname r@tl-cp-min\endcsname{1.26}
\expandafter\def\csname r@tl-dbl-max\endcsname{14.2}
\expandafter\def\csname r@tl-dbl-med\endcsname{4.20}
\expandafter\def\csname r@tl-dbl-min\endcsname{1.95}
\expandafter\def\csname r@tl-drift10-act\endcsname{\ensuremath{-0.08}}
\expandafter\def\csname r@tl-drift10-act-k\endcsname{6}
\expandafter\def\csname r@tl-drift10-fac\endcsname{2.7}
\expandafter\def\csname r@tl-drift10-fam\endcsname{\ensuremath{-0.16}}
\expandafter\def\csname r@tl-drift10-hi\endcsname{\ensuremath{-0.10}}
\expandafter\def\csname r@tl-drift10-k\endcsname{37}
\expandafter\def\csname r@tl-drift10-lo\endcsname{\ensuremath{-0.25}}
\expandafter\def\csname r@tl-drift10-nmin\endcsname{200}
\expandafter\def\csname r@tl-drift10-slope\endcsname{\ensuremath{-0.16}}
\expandafter\def\csname r@tl-drift100-act\endcsname{\ensuremath{-0.02}}
\expandafter\def\csname r@tl-drift100-act-k\endcsname{4}
\expandafter\def\csname r@tl-drift100-fac\endcsname{2.3}
\expandafter\def\csname r@tl-drift100-fam\endcsname{\ensuremath{-0.14}}
\expandafter\def\csname r@tl-drift100-hi\endcsname{\ensuremath{-0.16}}
\expandafter\def\csname r@tl-drift100-k\endcsname{31}
\expandafter\def\csname r@tl-drift100-lo\endcsname{\ensuremath{-0.32}}
\expandafter\def\csname r@tl-drift100-nmin\endcsname{2,000}
\expandafter\def\csname r@tl-drift100-slope\endcsname{\ensuremath{-0.23}}
\expandafter\def\csname r@tl-gk-c-first\endcsname{1.1}
\expandafter\def\csname r@tl-gk-c-last\endcsname{8.78}
\expandafter\def\csname r@tl-gk-doubling\endcsname{3.3}
\expandafter\def\csname r@tl-gk-g-n\endcsname{3,282}
\expandafter\def\csname r@tl-gk-g1\endcsname{20}
\expandafter\def\csname r@tl-gk-g16\endcsname{792}
\expandafter\def\csname r@tl-gk-n-max\endcsname{29,526}
\expandafter\def\csname r@tl-gk-n-min\endcsname{366}
\expandafter\def\csname r@tl-gk-ratio\endcsname{5.00}
\expandafter\def\csname r@tl-gk-slope-r2\endcsname{1.466}
\expandafter\def\csname r@tl-gk-slope-r32\endcsname{1.463}
\expandafter\def\csname r@tl-gk-slope-r8\endcsname{1.465}
\expandafter\def\csname r@tl-gk-vol-max\endcsname{20}
\expandafter\def\csname r@tl-gk-vol-min\endcsname{5.1}
\expandafter\def\csname r@tl-grids\endcsname{38}
\expandafter\def\csname r@tl-hi-max\endcsname{15.3}
\expandafter\def\csname r@tl-hi-med\endcsname{2.89}
\expandafter\def\csname r@tl-hi-med-big\endcsname{4.04}
\expandafter\def\csname r@tl-hi-med-small\endcsname{2.27}
\expandafter\def\csname r@tl-hi-min\endcsname{1.36}
\expandafter\def\csname r@tl-hop-hi-max\endcsname{3.9}
\expandafter\def\csname r@tl-hop-hi-med\endcsname{1.70}
\expandafter\def\csname r@tl-hop-lo-med\endcsname{0.65}
\expandafter\def\csname r@tl-hop-sh-max\endcsname{2.6}
\expandafter\def\csname r@tl-kron-cases\endcsname{36}
\expandafter\def\csname r@tl-kron-free-all\endcsname{12}
\expandafter\def\csname r@tl-kron-free-cut\endcsname{34}
\expandafter\def\csname r@tl-kron-free-indef\endcsname{6}
\expandafter\def\csname r@tl-kron-free-min\endcsname{\ensuremath{-0.34}}
\expandafter\def\csname r@tl-kron-free-n\endcsname{72}
\expandafter\def\csname r@tl-kron-grids\endcsname{12}
\expandafter\def\csname r@tl-kron-grouped-n\endcsname{72}
\expandafter\def\csname r@tl-lo-max\endcsname{0.73}
\expandafter\def\csname r@tl-lo-med\endcsname{0.42}
\expandafter\def\csname r@tl-lo-min\endcsname{0.32}
\expandafter\def\csname r@tl-map-cell-max\endcsname{401}
\expandafter\def\csname r@tl-map-cell-min\endcsname{399}
\expandafter\def\csname r@tl-map-cell-ratio\endcsname{5.2}
\expandafter\def\csname r@tl-map-diam\endcsname{30}
\expandafter\def\csname r@tl-map-hop2\endcsname{62}
\expandafter\def\csname r@tl-map-hop20\endcsname{21}
\expandafter\def\csname r@tl-map-hop32\endcsname{18}
\expandafter\def\csname r@tl-map-k2\endcsname{551}
\expandafter\def\csname r@tl-map-k20\endcsname{63}
\expandafter\def\csname r@tl-map-k32\endcsname{45}
\expandafter\def\csname r@tl-map-lawhop2\endcsname{51}
\expandafter\def\csname r@tl-map-lawhop20\endcsname{21}
\expandafter\def\csname r@tl-map-lawhop32\endcsname{18}
\expandafter\def\csname r@tl-map-len2\endcsname{32}
\expandafter\def\csname r@tl-map-len20\endcsname{10}
\expandafter\def\csname r@tl-map-len32\endcsname{8}
\expandafter\def\csname r@tl-map-m\endcsname{2,667}
\expandafter\def\csname r@tl-map-n\endcsname{2,000}
\expandafter\def\csname r@tl-map-rhi\endcsname{100}
\expandafter\def\csname r@tl-map-rlo\endcsname{10}
\expandafter\def\csname r@tl-map-sub\endcsname{1,250}
\expandafter\def\csname r@tl-mode-s\endcsname{24}
\expandafter\def\csname r@tl-mode0-len\endcsname{48}
\expandafter\def\csname r@tl-mode0-q\endcsname{0.00456}
\expandafter\def\csname r@tl-mode1-len\endcsname{21.5}
\expandafter\def\csname r@tl-mode1-q\endcsname{0.0232}
\expandafter\def\csname r@tl-mode2-len\endcsname{9.6}
\expandafter\def\csname r@tl-mode2-q\endcsname{0.114}
\expandafter\def\csname r@tl-mode3-len\endcsname{4.8}
\expandafter\def\csname r@tl-mode3-q\endcsname{0.425}
\expandafter\def\csname r@tl-mumax-min\endcsname{1.917}
\expandafter\def\csname r@tl-n-max\endcsname{78,478}
\expandafter\def\csname r@tl-n-min\endcsname{118}
\expandafter\def\csname r@tl-n-span\endcsname{665}
\expandafter\def\csname r@tl-nr-max\endcsname{7,848}
\expandafter\def\csname r@tl-nr-min\endcsname{20}
\expandafter\def\csname r@tl-pg-max\endcsname{4.82}
\expandafter\def\csname r@tl-pg-min\endcsname{0.91}
\expandafter\def\csname r@tl-points\endcsname{209}
\expandafter\def\csname r@tl-pred-a\endcsname{2.4}
\expandafter\def\csname r@tl-pred-c\endcsname{1.04}
\expandafter\def\csname r@tl-pred-law-hop\endcsname{1.43}
\expandafter\def\csname r@tl-pred-law-in\endcsname{62}
\expandafter\def\csname r@tl-pred-law-max\endcsname{2.05}
\expandafter\def\csname r@tl-pred-law-med\endcsname{1.18}
\expandafter\def\csname r@tl-pred-law-spread\endcsname{4.0}
\expandafter\def\csname r@tl-pred-sets-hop\endcsname{1.32}
\expandafter\def\csname r@tl-pred-sets-in\endcsname{85}
\expandafter\def\csname r@tl-pred-sets-max\endcsname{1.74}
\expandafter\def\csname r@tl-pred-sets-med\endcsname{1.08}
\expandafter\def\csname r@tl-pred-sets-spread\endcsname{2.3}
\expandafter\def\csname r@tl-rad-max\endcsname{3.59}
\expandafter\def\csname r@tl-rad-med\endcsname{1.64}
\expandafter\def\csname r@tl-rad-min\endcsname{0.40}
\expandafter\def\csname r@tl-rho-max\endcsname{1.11}
\expandafter\def\csname r@tl-rho-med\endcsname{0.61}
\expandafter\def\csname r@tl-rho-min\endcsname{0.26}
\expandafter\def\csname r@tl-sh-max\endcsname{6.77}
\expandafter\def\csname r@tl-sh-med\endcsname{2.63}
\expandafter\def\csname r@tl-sh-min\endcsname{1.36}
\expandafter\def\csname r@tl-shi-max\endcsname{33.7}
\expandafter\def\csname r@tl-shi-med\endcsname{7.26}
\expandafter\def\csname r@tl-shi-min\endcsname{2.05}
\expandafter\def\csname r@tl-slo-max\endcsname{0.048}
\expandafter\def\csname r@tl-slo-med\endcsname{0.022}
\expandafter\def\csname r@tl-slo-min\endcsname{0.006}
\expandafter\def\csname r@tl-slope\endcsname{0.85}
\expandafter\def\csname r@tl-sq-doubling\endcsname{3.9}
\expandafter\def\csname r@tl-sq-g-n\endcsname{4,096}
\expandafter\def\csname r@tl-sq-g1\endcsname{20}
\expandafter\def\csname r@tl-sq-g16\endcsname{1,960}
\expandafter\def\csname r@tl-sq-max\endcsname{0.80}
\expandafter\def\csname r@tl-sq-min\endcsname{0.69}
\expandafter\def\csname r@tl-sq-n-max\endcsname{65,536}
\expandafter\def\csname r@tl-sq-n-min\endcsname{1,024}
\expandafter\def\csname r@tl-sq-slope-r2\endcsname{1.013}
\expandafter\def\csname r@tl-sq-slope-r32\endcsname{1.002}
\expandafter\def\csname r@tl-sq-slope-r8\endcsname{1.008}
\expandafter\def\csname r@tl-sq-vol-max\endcsname{20}
\expandafter\def\csname r@tl-sq-vol-min\endcsname{2.1}
\expandafter\def\csname r@tl-top-bip\endcsname{35}
\expandafter\def\csname r@tl-top-cert-max\endcsname{1.98}
\expandafter\def\csname r@tl-top-cert-med\endcsname{1.95}
\expandafter\def\csname r@tl-top-cert-min\endcsname{1.83}
\expandafter\def\csname r@tl-top-cert-min2\endcsname{1.87}
\expandafter\def\csname r@tl-top-cut-med\endcsname{3}
\expandafter\def\csname r@tl-top-del\endcsname{1.48}
\expandafter\def\csname r@tl-top-factor-max\endcsname{4.3}
\expandafter\def\csname r@tl-top-hop-max\endcsname{2.1}
\expandafter\def\csname r@tl-top-map-cert\endcsname{1.926}
\expandafter\def\csname r@tl-top-map-cut\endcsname{17}
\expandafter\def\csname r@tl-top-map-mu\endcsname{1.983}
\expandafter\def\csname r@tl-top-map-size\endcsname{100}
\expandafter\def\csname r@tl-top-mu-max\endcsname{1.997}
\expandafter\def\csname r@tl-top-size-max\endcsname{966}
\expandafter\def\csname r@tl-top-size-med\endcsname{28}
\expandafter\def\csname r@tl-top-size-min\endcsname{10}
\expandafter\def\csname r@tl-top-tree\endcsname{18}
\expandafter\def\csname r@tl-top-tri\endcsname{1.54}
\expandafter\def\csname r@tl-ud-max\endcsname{1.25}
\expandafter\def\csname r@tl-ud-min\endcsname{0.86}
\expandafter\def\csname r@tl-ud-spread\endcsname{1.5}
\expandafter\def\csname r@tl-xd-max\endcsname{3,292}
\expandafter\def\csname r@tl-xd-min\endcsname{9}
\expandafter\def\csname r@tn-above-n\endcsname{12}
\expandafter\def\csname r@tn-cfgs\endcsname{8}
\expandafter\def\csname r@tn-cold-best-max\endcsname{0.398}
\expandafter\def\csname r@tn-cold-best-min\endcsname{0.027}
\expandafter\def\csname r@tn-gd-n\endcsname{18}
\expandafter\def\csname r@tn-grids\endcsname{9}
\expandafter\def\csname r@tn-grids-first\endcsname{4}
\expandafter\def\csname r@tn-grids-new\endcsname{5}
\expandafter\def\csname r@tn-hard-b75-max\endcsname{0.0237}
\expandafter\def\csname r@tn-hard-b75-min\endcsname{0.0186}
\expandafter\def\csname r@tn-hard-frac-max\endcsname{12}
\expandafter\def\csname r@tn-hard-max\endcsname{0.76}
\expandafter\def\csname r@tn-hard-min\endcsname{0.52}
\expandafter\def\csname r@tn-hit-all-n\endcsname{6}
\expandafter\def\csname r@tn-hit-kb-n\endcsname{7}
\expandafter\def\csname r@tn-kappa-max\endcsname{6,060}
\expandafter\def\csname r@tn-kappa-min\endcsname{115}
\expandafter\def\csname r@tn-kb-max\endcsname{207}
\expandafter\def\csname r@tn-kb-min\endcsname{29}
\expandafter\def\csname r@tn-kb-miss-max\endcsname{0.0206}
\expandafter\def\csname r@tn-late-ratio-max\endcsname{1.26}
\expandafter\def\csname r@tn-late-ratio-min\endcsname{1.06}
\expandafter\def\csname r@tn-late-wkb-max\endcsname{0.0119}
\expandafter\def\csname r@tn-loss-med-max\endcsname{3.0}
\expandafter\def\csname r@tn-loss-med-min\endcsname{1.3}
\expandafter\def\csname r@tn-ls-dev-max\endcsname{10}
\expandafter\def\csname r@tn-ls-more-grid\endcsname{pegase1354, polish2383wp, rte6468, pegase13659}
\expandafter\def\csname r@tn-med-gain-max\endcsname{4.1}
\expandafter\def\csname r@tn-med-gain-min\endcsname{2.3}
\expandafter\def\csname r@tn-meet-gridp\endcsname{7}
\expandafter\def\csname r@tn-meet-polish\endcsname{4}
\expandafter\def\csname r@tn-meet-rte\endcsname{5}
\expandafter\def\csname r@tn-runs-n\endcsname{144}
\expandafter\def\csname r@tn-seed-hops-max\endcsname{10}
\expandafter\def\csname r@tn-seed-max\endcsname{66}
\expandafter\def\csname r@tn-seed-med\endcsname{8}
\expandafter\def\csname r@tn-untied-best\endcsname{4}
\expandafter\def\csname r@tn-untied-worst\endcsname{8}
\expandafter\def\csname r@tn-w75-max\endcsname{0.040}
\expandafter\def\csname r@tn-w75-min\endcsname{0.019}
\expandafter\def\csname r@tn-wkb-frac-max\endcsname{8}
\expandafter\def\csname r@tn-wkb-ratio-max\endcsname{1.26}
\expandafter\def\csname r@tn-wkb-ratio-min\endcsname{0.65}
\expandafter\def\csname r@tp-defl-warm-at-kb\endcsname{0.0052}
\expandafter\def\csname r@tp-defl-warm-hit\endcsname{29}
\expandafter\def\csname r@tp-grid\endcsname{activsg2000}
\expandafter\def\csname r@tp-hit-ratio\endcsname{3.8}
\expandafter\def\csname r@tp-kappa-defl\endcsname{114.5}
\expandafter\def\csname r@tp-kappa-plain\endcsname{2,992}
\expandafter\def\csname r@tp-kb-defl\endcsname{29}
\expandafter\def\csname r@tp-kb-plain\endcsname{145}
\expandafter\def\csname r@tp-ls-gain-kb\endcsname{32}
\expandafter\def\csname r@tp-ls-gain-prev\endcsname{1.9}
\expandafter\def\csname r@tp-plain-cold-floor\endcsname{0.18}
\expandafter\def\csname r@tp-plain-kmax\endcsname{181}
\expandafter\def\csname r@tp-plain-warm-at-kb\endcsname{0.19}
\expandafter\def\csname r@tp-plain-warm-hit\endcsname{109}
\expandafter\def\csname r@tp-plain-warm-prev\endcsname{73}
\expandafter\def\csname r@tp-ratio-at-kb\endcsname{37}
\expandafter\def\csname r@tr-wall-h\endcsname{11}
\expandafter\def\csname r@tw-kappa-activsg2000-base\endcsname{114.5}
\expandafter\def\csname r@tw-kappa-activsg2000-shuffle\endcsname{284.8}
\expandafter\def\csname r@tw-kappa-activsg2000-unit\endcsname{107.6}
\expandafter\def\csname r@tw-kappa-pegase1354-base\endcsname{1,580}
\expandafter\def\csname r@tw-kappa-pegase1354-shuffle\endcsname{738.4}
\expandafter\def\csname r@tw-kappa-pegase1354-unit\endcsname{194.8}
\expandafter\def\csname r@tw-kb-activsg2000-base\endcsname{29}
\expandafter\def\csname r@tw-kb-activsg2000-shuffle\endcsname{45}
\expandafter\def\csname r@tw-kb-activsg2000-unit\endcsname{28}
\expandafter\def\csname r@tw-kb-pegase1354-base\endcsname{106}
\expandafter\def\csname r@tw-kb-pegase1354-shuffle\endcsname{72}
\expandafter\def\csname r@tw-kb-pegase1354-unit\endcsname{37}
\expandafter\def\csname r@tw-n-new\endcsname{4}
\expandafter\def\csname r@tw-place-activsg2000\endcsname{0.40}
\expandafter\def\csname r@tw-place-pegase1354\endcsname{2.14}
\expandafter\def\csname r@tw-ratio-max\endcsname{0.61}
\expandafter\def\csname r@tw-ratio-min\endcsname{0.48}
\expandafter\def\csname r@tw-spread-activsg2000\endcsname{2.65}
\expandafter\def\csname r@tw-spread-pegase1354\endcsname{3.79}
\expandafter\def\csname r@tw-sqrt-dev-max\endcsname{2}
\expandafter\def\csname r@tw-w75-max\endcsname{0.0237}
\expandafter\def\csname r@tw-w75-min\endcsname{0.0122}
\expandafter\def\csname r@tw-wkb-max\endcsname{0.0061}
\expandafter\def\csname r@tw-wkb-min\endcsname{0.0042}
\expandafter\def\csname r@v-absdeg-hops-max\endcsname{17}
\expandafter\def\csname r@v-absdeg-hops-min\endcsname{11}
\expandafter\def\csname r@v-absdeg-max\endcsname{1.44}
\expandafter\def\csname r@v-absdeg-min\endcsname{1.27}
\expandafter\def\csname r@v-base-max\endcsname{20.6}
\expandafter\def\csname r@v-base-min\endcsname{0.68}
\expandafter\def\csname r@v-grids\endcsname{10}
\expandafter\def\csname r@v-pass5-dev\endcsname{0.8}
\expandafter\def\csname r@v-signed-mumax-max\endcsname{2.89}
\expandafter\def\csname r@v-unit-max\endcsname{1.3}
\expandafter\def\csname r@v-unit-min\endcsname{0.63}
\expandafter\def\csname r@wt-apred-chain\endcsname{2.00}
\expandafter\def\csname r@wt-apred-delaunay\endcsname{0.64}
\expandafter\def\csname r@wt-apred-lattice\endcsname{1.01}
\expandafter\def\csname r@wt-apred-max\endcsname{2.00}
\expandafter\def\csname r@wt-apred-min\endcsname{0.64}
\expandafter\def\csname r@wt-apred-pend\endcsname{1.02}
\expandafter\def\csname r@wt-apred-tree\endcsname{2.00}
\expandafter\def\csname r@wt-apred-tri\endcsname{0.68}
\expandafter\def\csname r@wt-bench-big-exact\endcsname{50}
\expandafter\def\csname r@wt-bench-big-n\endcsname{78{,}478}
\expandafter\def\csname r@wt-bench-cav-max\endcsname{4.25}
\expandafter\def\csname r@wt-bench-cav-min\endcsname{1.05}
\expandafter\def\csname r@wt-bench-grids\endcsname{10}
\expandafter\def\csname r@wt-bench-med-faster\endcsname{1}
\expandafter\def\csname r@wt-bench-med-max\endcsname{2.94}
\expandafter\def\csname r@wt-bench-med-min\endcsname{0.92}
\expandafter\def\csname r@wt-c2-far-min\endcsname{3.6}
\expandafter\def\csname r@wt-c2-graphs\endcsname{7}
\expandafter\def\csname r@wt-c2-mass-max\endcsname{0.08}
\expandafter\def\csname r@wt-c2-near-max\endcsname{0.09}
\expandafter\def\csname r@wt-c2-pair-max\endcsname{0.02}
\expandafter\def\csname r@wt-c2-pair-v1\endcsname{1.7}
\expandafter\def\csname r@wt-c2-pos\endcsname{17}
\expandafter\def\csname r@wt-c2-rel-max\endcsname{14}
\expandafter\def\csname r@wt-c2-rel-med\endcsname{4.9}
\expandafter\def\csname r@wt-c2-rel-min\endcsname{0.3}
\expandafter\def\csname r@wt-c2-s-max\endcsname{0.02}
\expandafter\def\csname r@wt-c2-windows\endcsname{28}
\expandafter\def\csname r@wt-c2-z-max\endcsname{1.6}
\expandafter\def\csname r@wt-c2-z2\endcsname{28}
\expandafter\def\csname r@wt-cav-grids\endcsname{34}
\expandafter\def\csname r@wt-cav-logn-corr\endcsname{0.98}
\expandafter\def\csname r@wt-cav-logn-err\endcsname{0.07}
\expandafter\def\csname r@wt-cav-logn-slope\endcsname{0.96}
\expandafter\def\csname r@wt-cav-real-corr\endcsname{0.98}
\expandafter\def\csname r@wt-cav-real-err\endcsname{0.08}
\expandafter\def\csname r@wt-cav-real-slope\endcsname{0.97}
\expandafter\def\csname r@wt-cav-rows\endcsname{136}
\expandafter\def\csname r@wt-cav-shuf-corr\endcsname{0.99}
\expandafter\def\csname r@wt-cav-shuf-err\endcsname{0.06}
\expandafter\def\csname r@wt-cav-shuf-slope\endcsname{0.97}
\expandafter\def\csname r@wt-cav-topo\endcsname{1.6}
\expandafter\def\csname r@wt-cf-cases\endcsname{39}
\expandafter\def\csname r@wt-cf-max\endcsname{3.3}
\expandafter\def\csname r@wt-cf-meas-max\endcsname{15.8}
\expandafter\def\csname r@wt-cf-meas-min\endcsname{1.05}
\expandafter\def\csname r@wt-cf-min\endcsname{0.05}
\expandafter\def\csname r@wt-cf-vac\endcsname{19}
\expandafter\def\csname r@wt-cf-viol\endcsname{0}
\expandafter\def\csname r@wt-corr-amax\endcsname{0.58}
\expandafter\def\csname r@wt-corr-amin\endcsname{\ensuremath{-0.11}}
\expandafter\def\csname r@wt-corr-corr\endcsname{0.57}
\expandafter\def\csname r@wt-corr-max\endcsname{0.36}
\expandafter\def\csname r@wt-corr-med\endcsname{\ensuremath{-0.03}}
\expandafter\def\csname r@wt-corr-min\endcsname{\ensuremath{-0.11}}
\expandafter\def\csname r@wt-cubic-etamax\endcsname{0.3}
\expandafter\def\csname r@wt-cubic-etamin\endcsname{0.02}
\expandafter\def\csname r@wt-cubic-gap\endcsname{314}
\expandafter\def\csname r@wt-cubic-max\endcsname{0.08}
\expandafter\def\csname r@wt-cubic-min\endcsname{0.06}
\expandafter\def\csname r@wt-ex-apred\endcsname{1.45}
\expandafter\def\csname r@wt-ex-cut\endcsname{0.0314}
\expandafter\def\csname r@wt-ex-exact-diff\endcsname{0.04}
\expandafter\def\csname r@wt-ex-foster\endcsname{1.50}
\expandafter\def\csname r@wt-ex-lev-err\endcsname{3}
\expandafter\def\csname r@wt-ex-levels\endcsname{11}
\expandafter\def\csname r@wt-ex-logn-aimp\endcsname{1.44}
\expandafter\def\csname r@wt-ex-logn-cav\endcsname{0.91}
\expandafter\def\csname r@wt-ex-logn-ema\endcsname{0.78}
\expandafter\def\csname r@wt-ex-logn-mass\endcsname{+0.57}
\expandafter\def\csname r@wt-ex-logn-meas\endcsname{0.84}
\expandafter\def\csname r@wt-ex-logn-sigma\endcsname{1.08}
\expandafter\def\csname r@wt-ex-logn-star\endcsname{\ensuremath{-0.21}}
\expandafter\def\csname r@wt-ex-pend-nu\endcsname{0.3}
\expandafter\def\csname r@wt-ex-pend-numax\endcsname{0.12}
\expandafter\def\csname r@wt-ex-pend-share\endcsname{17}
\expandafter\def\csname r@wt-ex-pi-nonpend\endcsname{0.70}
\expandafter\def\csname r@wt-ex-pimean\endcsname{0.75}
\expandafter\def\csname r@wt-ex-pinu\endcsname{0.72}
\expandafter\def\csname r@wt-ex-real-aimp\endcsname{0.14}
\expandafter\def\csname r@wt-ex-real-cav\endcsname{0.08}
\expandafter\def\csname r@wt-ex-real-ema\endcsname{0.48}
\expandafter\def\csname r@wt-ex-real-mass\endcsname{+0.12}
\expandafter\def\csname r@wt-ex-real-meas\endcsname{0.08}
\expandafter\def\csname r@wt-ex-real-sigma\endcsname{1.08}
\expandafter\def\csname r@wt-ex-real-star\endcsname{\ensuremath{-0.36}}
\expandafter\def\csname r@wt-ex-second\endcsname{0.85}
\expandafter\def\csname r@wt-ex-shuf-aimp\endcsname{1.63}
\expandafter\def\csname r@wt-ex-shuf-cav\endcsname{0.97}
\expandafter\def\csname r@wt-ex-shuf-ema\endcsname{0.78}
\expandafter\def\csname r@wt-ex-shuf-mass\endcsname{+0.57}
\expandafter\def\csname r@wt-ex-shuf-meas\endcsname{0.95}
\expandafter\def\csname r@wt-ex-shuf-sigma\endcsname{1.08}
\expandafter\def\csname r@wt-ex-shuf-star\endcsname{\ensuremath{-0.21}}
\expandafter\def\csname r@wt-ex-sigma\endcsname{1.08}
\expandafter\def\csname r@wt-fam\endcsname{12}
\expandafter\def\csname r@wt-fam-nmax\endcsname{10{,}960}
\expandafter\def\csname r@wt-fam-nmin\endcsname{9{,}976}
\expandafter\def\csname r@wt-far-lat-hi\endcsname{0.093}
\expandafter\def\csname r@wt-far-lat-lo\endcsname{0.016}
\expandafter\def\csname r@wt-far-mu-hi\endcsname{0.14}
\expandafter\def\csname r@wt-far-mu-lo\endcsname{0.015}
\expandafter\def\csname r@wt-fit-max\endcsname{1.27}
\expandafter\def\csname r@wt-fit-med\endcsname{0.94}
\expandafter\def\csname r@wt-fit-min\endcsname{0.52}
\expandafter\def\csname r@wt-kurt-max\endcsname{6.3}
\expandafter\def\csname r@wt-kurt-min\endcsname{1.9}
\expandafter\def\csname r@wt-leaf-max\endcsname{41}
\expandafter\def\csname r@wt-leaf-min\endcsname{0}
\expandafter\def\csname r@wt-ln05-corr\endcsname{0.97}
\expandafter\def\csname r@wt-ln05-max\endcsname{1.24}
\expandafter\def\csname r@wt-ln05-med\endcsname{1.06}
\expandafter\def\csname r@wt-ln05-min\endcsname{0.87}
\expandafter\def\csname r@wt-ln1-corr\endcsname{0.98}
\expandafter\def\csname r@wt-ln1-max\endcsname{1.26}
\expandafter\def\csname r@wt-ln1-med\endcsname{1.06}
\expandafter\def\csname r@wt-ln1-min\endcsname{0.90}
\expandafter\def\csname r@wt-ln2-corr\endcsname{0.93}
\expandafter\def\csname r@wt-ln2-max\endcsname{1.48}
\expandafter\def\csname r@wt-ln2-med\endcsname{0.97}
\expandafter\def\csname r@wt-ln2-min\endcsname{0.73}
\expandafter\def\csname r@wt-ma-inst\endcsname{2{,}000}
\expandafter\def\csname r@wt-ma-viol\endcsname{$1.3\cdot 10^{-10}$}
\expandafter\def\csname r@wt-meas-logn-med\endcsname{2.2}
\expandafter\def\csname r@wt-meas-real-med\endcsname{2.1}
\expandafter\def\csname r@wt-meas-shuf-med\endcsname{2.3}
\expandafter\def\csname r@wt-med-logn-corr\endcsname{0.91}
\expandafter\def\csname r@wt-med-logn-err\endcsname{0.20}
\expandafter\def\csname r@wt-med-logn-slope\endcsname{0.98}
\expandafter\def\csname r@wt-med-real-corr\endcsname{0.95}
\expandafter\def\csname r@wt-med-real-err\endcsname{0.16}
\expandafter\def\csname r@wt-med-real-slope\endcsname{0.97}
\expandafter\def\csname r@wt-med-shuf-corr\endcsname{0.87}
\expandafter\def\csname r@wt-med-shuf-err\endcsname{0.21}
\expandafter\def\csname r@wt-med-shuf-slope\endcsname{0.97}
\expandafter\def\csname r@wt-null-above\endcsname{0}
\expandafter\def\csname r@wt-null-below\endcsname{2}
\expandafter\def\csname r@wt-null-cases\endcsname{40}
\expandafter\def\csname r@wt-null-grids\endcsname{10}
\expandafter\def\csname r@wt-null-hom-cases\endcsname{40}
\expandafter\def\csname r@wt-planar-a-118\endcsname{1.0}
\expandafter\def\csname r@wt-planar-a-max\endcsname{1.8}
\expandafter\def\csname r@wt-planar-a-min\endcsname{1.3}
\expandafter\def\csname r@wt-planar-max\endcsname{3.26}
\expandafter\def\csname r@wt-planar-med\endcsname{1.56}
\expandafter\def\csname r@wt-planar-min\endcsname{0.96}
\expandafter\def\csname r@wt-real-all\endcsname{34}
\expandafter\def\csname r@wt-real-amax\endcsname{1.75}
\expandafter\def\csname r@wt-real-amin\endcsname{1.26}
\expandafter\def\csname r@wt-real-cases\endcsname{60}
\expandafter\def\csname r@wt-real-corr\endcsname{0.62}
\expandafter\def\csname r@wt-real-grids\endcsname{30}
\expandafter\def\csname r@wt-real-max\endcsname{1.34}
\expandafter\def\csname r@wt-real-med\endcsname{1.07}
\expandafter\def\csname r@wt-real-min\endcsname{0.93}
\expandafter\def\csname r@wt-real-pmax\endcsname{1.59}
\expandafter\def\csname r@wt-real-pmin\endcsname{1.23}
\expandafter\def\csname r@wt-sigma-ln1\endcsname{0.99}
\expandafter\def\csname r@wt-t3-corr\endcsname{0.17}
\expandafter\def\csname r@wt-t3-max\endcsname{3.47}
\expandafter\def\csname r@wt-t3-med\endcsname{1.37}
\expandafter\def\csname r@wt-t3-min\endcsname{0.75}
\expandafter\def\csname r@wt-top-real-max\endcsname{1.02}
\expandafter\def\csname r@wt-top-synth-max\endcsname{1.35}
\expandafter\def\csname r@wt-top-synth-min\endcsname{1.01}
\expandafter\def\csname r@wt-toy-chain-a\endcsname{2.00}
\expandafter\def\csname r@wt-toy-chain-foster\endcsname{2.00}
\expandafter\def\csname r@wt-toy-chain-m\endcsname{5}
\expandafter\def\csname r@wt-toy-chain-n\endcsname{6}
\expandafter\def\csname r@wt-toy-ladder-a\endcsname{1.43}
\expandafter\def\csname r@wt-toy-ladder-foster\endcsname{1.38}
\expandafter\def\csname r@wt-toy-ladder-m\endcsname{16}
\expandafter\def\csname r@wt-toy-ladder-n\endcsname{12}
\expandafter\def\csname r@wt-toy-lat-bd-max\endcsname{0.70}
\expandafter\def\csname r@wt-toy-lat-bd-min\endcsname{0.67}
\expandafter\def\csname r@wt-toy-lat-in-max\endcsname{0.57}
\expandafter\def\csname r@wt-toy-lat-in-min\endcsname{0.54}
\expandafter\def\csname r@wt-toy-lattice-a\endcsname{1.22}
\expandafter\def\csname r@wt-toy-lattice-foster\endcsname{1.25}
\expandafter\def\csname r@wt-toy-lattice-m\endcsname{24}
\expandafter\def\csname r@wt-toy-lattice-n\endcsname{16}
\expandafter\def\csname r@wt-toy-pend-nu\endcsname{3}
\expandafter\def\csname r@wt-toy-pendant-a\endcsname{1.24}
\expandafter\def\csname r@wt-toy-pendant-foster\endcsname{1.44}
\expandafter\def\csname r@wt-toy-pendant-m\endcsname{32}
\expandafter\def\csname r@wt-toy-pendant-n\endcsname{24}
\expandafter\def\csname r@wt-toy-rail-max\endcsname{0.73}
\expandafter\def\csname r@wt-toy-rail-min\endcsname{0.71}
\expandafter\def\csname r@wt-toy-rung-max\endcsname{0.59}
\expandafter\def\csname r@wt-toy-rung-min\endcsname{0.58}

\newcommand{\Reals}{\mathbb{R}}

\newcommand{\kr}{\kappa_r}
\newcommand{\Kb}{K_b}

\newcommand{\diag}{\operatorname{diag}}

\DeclareMathOperator{\dist}{dist}

\declaretheorem[style=plain]{theorem}
\declaretheorem[style=plain, sibling=theorem]{lemma}
\declaretheorem[style=plain, sibling=theorem]{proposition}
\declaretheorem[style=plain, sibling=theorem]{corollary}
\declaretheorem[style=definition, sibling=theorem]{definition}

\makeatletter
\addtotheorempostheadhook{%
  \addtocontents{toc}{\protect\contentsline{thmentry}{\thmt@thmname~\csname the\thmt@envname\endcsname
    \ifx\@empty\thmt@shortoptarg\else\protect\thmtformatoptarg{\thmt@shortoptarg}\fi}{\thepage}{\@currentHref}}}
\newcommand*\l@thmentry{\@dottedtocline{2}{3.8em}{0em}}
\makeatother

\newif\ifdraft \draftfalse

\newcommand{\fixed}[1]{#1}
\newcommand{\ident}[1]{\texttt{#1}}

\newlist{assumptions}{enumerate}{1}
\setlist[assumptions]{label=\textup{(A\arabic*)}, ref=A\arabic*, leftmargin=3.2em}

\newcommand{\gridtabsep}{\setlength{\tabcolsep}{3pt}}
\newcommand{\stackhead}[1]{\begin{tabular}[b]{@{}r@{}}#1\end{tabular}}  %
\pgfplotstableset{
  grids layout/.style={int detect, 1000 sep={\mathord{,}},
    every head row/.style={before row={\toprule
      & & \multicolumn{4}{c}{In the file} & \multicolumn{2}{c}{Reductions} & \multicolumn{4}{c}{DC model} \\
      \cmidrule(lr){3-6}\cmidrule(lr){7-8}\cmidrule(lr){9-12}}, after row=\midrule}},
  grids kappa/.style={fixed, precision=0, 1000 sep={\mathord{,}}},
  dims layout/.style={int detect, 1000 sep={\mathord{,}},
    every head row/.style={before row=\toprule, after row=\midrule}, every last row/.style={after row=\bottomrule}},
}
\newcommand{\Bg}{\bm{\mathfrak B}}
\newcolumntype{M}{>{\raggedright\arraybackslash}p{0.62\linewidth}}

\newcommand{\gridS}{IEEE 118-bus system}
\newcommand{\gridP}{PEGASE 1354-bus system}
\newsavebox{\glancebox}

\newcommand{\subboxw}{3.0cm}
\newcommand{\subboxh}{2.5cm}
\newcommand{\subsep}{1.0cm}
\pgfplotsset{sublegend/.style={legend cell align=left, legend style={font=\tiny, draw=none, fill=none, inner sep=1pt, row sep=-2pt},
  legend image code/.code={\draw[mark repeat=2, mark phase=2, ##1] plot coordinates {(0cm,0cm) (0.15cm,0cm) (0.3cm,0cm)};}}}
\pgfplotsset{subpanel/.style={paper, scale only axis, width=\subboxw, height=\subboxh, label style={font=\footnotesize},
    tick label style={font=\scriptsize}, title style={font=\footnotesize, yshift=-3pt},
    xlabel shift=-3pt, sublegend,
    yticklabel style={inner xsep=1.5pt}, ylabel style={at={(ticklabel cs:0.5)}, anchor=near ticklabel, inner sep=0pt}},
  group/scoregroup/.style={group size=4 by 1, horizontal sep=\subsep, vertical sep=1.8cm},
  mapbar/.style={scale only axis, width=\mapW, height=\mapH, hide axis, xmin=0, xmax=1, ymin=0, ymax=1,
    title style={font=\footnotesize, yshift=-3pt}, colorbar,
    colorbar style={at={(parent axis.north east)}, anchor=north west, xshift=0.1cm, width=0.13cm,
      tick label style={font=\scriptsize}, axis line style={cInkTwo}, tick style={cInkTwo}}}}
\newcommand{\pflabel}[1]{\phantomsection\label{pf:#1}}
\newcommand{\pfref}[1]{\hyperref[pf:#1]{the proof of \cref*{#1}}}
\newcommand{\Pfref}[1]{\hyperref[pf:#1]{The proof of \cref*{#1}}}

\title{What sets the depth of a graph neural network on a power grid:\\ topology, line weights and their arrangement}
\author{Nikhil Ravi\\ Durable Electric Power, Texas, USA\\ \href{mailto:nravi@durablepwr.com}{\texttt{nravi@durablepwr.com}}}
\date{}

\begin{document}
\maketitle

\begin{abstract}
Graph neural networks have been proposed for power flow and outage screening, with their number of layers chosen by
trial. Each layer of a linear message-passing network that repeats the grid's Laplacian adds one degree to a
polynomial filter in it; the depth such a network needs is therefore the order of a filter that approximates the
inverse of the Laplacian. Classical
approximation theory shows that this order grows as the square root of a condition number taken once the few
eigenvectors with eigenvalues near zero are treated apart, but what sets this number on a real grid is unexplained, and filter-based outage factors lack
error bounds. We write the condition number exactly as the product of a part set by the grid's topology and three factors
set by its line weights, one for the largest eigenvalue, one for their spread and one for how they are arranged
across the grid. We derive a model for each,
one of them an effective-medium equation from condensed-matter physics in which each line's leverage replaces
the lattice constant. We further prove (i) exact error formulas for outages of any size, (ii) per-line error bounds
that certify each screened flow, and (iii) a lower bound on the number of hops that any message-passing model
requires, trained or not. Tested on real and synthetic grids, the topology model and the effective-medium equation
together give between half and twice the exact condition number in every case, and on the grids where we train them,
nonlinear networks started from the filter require close to the predicted depth. The depth can thus be predicted from
the grid's data before any training.
\end{abstract}

\section{Introduction}\label{sec:intro}

Contingency screening asks, for each outage in a long list, whether any of the lines that remain is overloaded. Under
the DC model of power flow, line outage distribution factors (LODFs) give the flows after an outage from those before
it. They are computed once for a topology and then reused \citep[Section~VIII-B]{stott2009dc}, from solves with the
Laplacian of the grid, the matrix that power engineers call the DC bus
susceptance matrix. Graph neural networks have
been proposed to stand in for such solves and for power flow itself
\citep{donnot2018guided,nakiganda2023gnn,bolz2023gcn,yang2026phypro,lin2023powerflownet}. A screen is decided by its
worst line, since one overload missed is one contingency missed. The networks, however, are usually judged by their
median or mean error, and their number of layers has been chosen by trial or by validation. A recent benchmark of
depth, on AC power flow without outages, found two or three rounds of message passing best and left the relation
between the depth and the spectrum of the grid as a hypothesis to test \citep{clerici2026benchmarking}.

For a linear network the depth has a classical answer. Each layer of a linear message-passing network that repeats
the Laplacian multiplies by it once, so the network is a polynomial filter in the Laplacian whose order is its number
of layers, and its output at a bus depends only on the buses within as many hops as it has layers
\citep{hammond2011wavelets}. The LODFs, like the other sensitivities of the DC model, apply the inverse of the
Laplacian, so the depth such a network needs is the order of a filter that approximates that inverse. Chebyshev
polynomials give an order that suffices for a given accuracy, and it grows as the square root of a condition number
of the Laplacian \citep[Theorem~6.25]{saad2003iterative}. \citet{defferrard2016chebnet} built graph convolutions of a
fixed order from the same polynomials. On a grid this condition number is large, because the Laplacian has a few eigenvalues
close to zero. Their eigenvectors, the smoothest modes of the grid, change little from bus to bus. A deflated filter
treats these few modes exactly and the rest with a polynomial, as deflated Krylov methods do for linear systems
\citep{nicolaides1987deflation,saad2000deflated}, and its order is set by the deflated condition number, the ratio of
the largest to the smallest eigenvalue left to the polynomial. Networks for power flow are usually much shallower than
the order a deflated filter needs on the worst line, and judged by the median error they can look accurate at a depth
where the worst line is still far from the accuracy a screen needs. The classical answer turns a question about the network into one
about the grid, but it says nothing about what in the grid sets the deflated condition number.

What sets the deflated condition number on a grid is the first of three gaps, and without it the depth cannot be set
before training. With unit weights and no deflation, the ratio of the largest to the smallest nonzero eigenvalue has
been studied as the quantity that governs synchronization on random networks \citep{motter2005paradox}, the cavity
method predicts the spectrum of a sparse graph \citep{rogers2008cavity}, and spectral coarsening keeps a given
spectrum \citep{loukas2019coarsening}, but none of these predicts the smallest eigenvalues of one irregular weighted
graph from the weights of its lines. The second gap is an error bound for LODFs computed with a filter, without which
a screen run with a filter cannot be checked line by line. Graph signal processing on power grids has chosen the graph
operator and the class of filter and left the order free \citep{ramakrishna2021gridgsp,sami2024gsp}, and the screens
that certify that no overload is missed start from the dense matrix of single-outage LODFs
\citep{turitsyn2012n2,kaplunovich2016n2}. The third gap is a lower bound on the number of hops, without which nothing
limits how few hops a trained network could use. The receptive field of a message-passing network, the set of buses
within as many hops as it has layers, has given lower bounds on depth for graph problems in general
\citep{loukas2019depth}, but not a bound on the error of the flows.

For the first gap we borrow the effective-medium equation of condensed-matter physics, which
\citet{bruggeman1935berechnung} wrote for mixtures and \citet{kirkpatrick1973percolation} for a lattice of random
conductances. On a lattice every line enters that equation through one constant set by the number of lines at a bus;
on a grid we give each line its own term, its leverage, the share of a unit current between its ends that the line
itself carries. In the order of the sections, our contributions are the following.
\begin{enumerate}
\item \emph{A prediction of the depth} (\cref{sec:law}). We write the deflated condition number exactly as a part set
by the topology times three factors set by the weights, one for the largest eigenvalue, one for the spread of the
weights and one for their correlation with the topology (\cref{def:factors}). Eigenvalues of subgraphs bound the deflated condition
number from both sides (\cref{thm:cells}). We model the topology part by a power law, the spread by the leverage
effective medium (\cref{thm:medium}), and the correlation by Kron reduction, which eliminates every bus outside a
chosen set (\cref{thm:kron-ritz}). On our test grids, the power law and the effective medium
together give between half and twice the exact deflated condition number in every case (\cref{sec:law-model}).
\item \emph{Exact errors and certificates for LODFs computed with a filter} (\cref{sec:depth-nk,sec:depth-cert}). We
prove an exact error formula for outages of any size (\cref{thm:nk}), and per-line bounds that certify each screened
flow and let a screen choose the depth for each outage set (\cref{prop:3c,prop:3d,prop:adaptive}).
\item \emph{A floor on the hops} (\cref{sec:depth-locality}). Every message-passing model, linear or not and trained or
not, needs at least as many hops as the distance over which the exact sensitivities stay above the target accuracy
(\cref{thm:locality}).
\item \emph{Tests on trained networks} (\cref{sec:exp}). On the grids where we train them, nonlinear networks started
from the deflated filter needed close to the predicted depth on the worst line, and their depth changed with each
factor as the predicted depth did. Against AC power flow, on the grids we could test, the error of the DC model
outweighed that of the filter at the accuracies a screen needed.
\end{enumerate}

The depth of a network for the DC problem can therefore be set from the grid's data before training. Such a network
would treat the smoothest modes exactly in a branch that acts on the whole grid at once, as the deflated filter does,
give the rest the predicted number of local layers, and be judged by its error on the worst line.

\paragraph{Related work.}
Neural networks that predict the state of a grid after an outage were first trained on single outages and tested on
pairs \citep{donnot2018guided,donnot2018anticipating}, and later networks were tested on unseen double and triple
outages \citep{nakiganda2023gnn}. Two approaches add guarantees: an input-convex classifier with no false negatives by
construction \citep{christianson2024icnn}, and conformal intervals around a foundation model, whose coverage is
statistical \citep{alcantara2026trustworthiness}. Our certificates hold for every pattern of power injections under the
DC model and need no training data. Lower bounds on depth have also come from commute times, for networks with bounded
weights \citep{digiovanni2023oversquashing}. Spatio-spectral networks add to message passing a filter on the smoothest
modes, and treating these modes spectrally lowers the error of the polynomial part at a rate algebraic in its order
\citep{geisler2024spatio}; for the inverse of a Laplacian the rate is exponential and set by the deflated condition
number, which makes the depth a property of the grid. In graph signal processing on power grids, voltages have been
modelled as the output of a low-pass filter of the admittance matrix \citep{ramakrishna2021gridgsp}, filters have been
learned whose taps carry over across topologies \citep{wu2025universal}, and outages have been ranked by the energy of
a filtered flow change \citep{sami2024gsp}. The algebra of outages of several lines is settled
\citep{alsac1983compensation,guler2007glodf}. Certified screens bound the flow after a pair of outages by single-outage
LODFs \citep{turitsyn2012n2,kaplunovich2016n2}, audited screens bound the rate of violations among the outages they
skip with a given confidence \citep{manoharan2026audited}, and polynomial LODFs approximate the exact LODFs of several
outages \citep{cremer2025polynomial}; our certificates are deterministic and need only a sparse filter and a few
eigenvectors. Negative reactances have been handled by deciding when the susceptance matrix stays definite
\citep{ding2019negative} or what its inertia is \citep{chen2021signed}, with the negative lines kept in the model,
whereas we remove them by Kron reduction (\cref{sec:grids}). In network synchronization the eigenvalue ratio of
unit-weight random networks depends mainly on their mean degree \citep{motter2005paradox}, and a mean-field
approximation separates the topology from the weights on dense random networks \citep{zhou2006universality}; our
factorization is exact on one given graph. Last, localized coarse spaces solve elliptic problems with error estimates
\citep{malqvist2014localization}, but have not been applied to a power grid.

\section{Sensitivities, filters and the grids}\label{sec:setup}

\subsection{The grid and its sensitivities}\label{sec:sens}

We model a grid as a graph whose vertices are buses and whose edges are lines. We write $\mathcal V$ for the set of its $n$
buses and $\mathcal E$ for the set of its $m$ lines, where a line is any series element, a transmission line or a
transformer.\footnote{Scalars are italic, vectors bold lowercase, matrices bold capitals and sets calligraphic. For a
family of vectors, such as the eigenvectors $\bm v_j$ below, the entry index comes first, so $v_{ij}$ is the entry at bus
$i$ of $\bm v_j$, as in the matrix whose columns are the family. For index sets $\mathcal S$ and $\mathcal T$,
$\bm X_{\mathcal S\mathcal T}$ is the submatrix of $\bm X$ with rows in $\mathcal S$ and columns in $\mathcal T$, and
$\bm X^+$ is the Moore--Penrose pseudoinverse of $\bm X$.} Each line $e$ carries a fixed but arbitrary orientation,
from bus $i$ to bus $j$, and the incidence matrix $\bm C \in \Reals^{n\times m}$ has the column
$\bm c_e = \mathbf 1_i - \mathbf 1_j$, where $\mathbf 1_i$ is the indicator vector of bus $i$. The distance
$\dist(\ell, k)$ between two lines is the smallest number of lines on a path from an endpoint of $\ell$ to an endpoint
of $k$, so that two lines with a common bus are at distance zero.

We work with the direct-current (DC) model of power flow, which neglects line resistances and reactive power, holds
bus voltage magnitudes at their nominal values and takes the angle differences across lines to be small. Each line $e$
is then described by its susceptance $b_e$, the reciprocal of its reactance. With $\bm B = \diag(\bm b)$, the weighted
Laplacian of the grid is $\bm L = \bm C\bm B\bm C^\top$, and a vector $\bm p$ of net bus injections with
$\mathbf 1^\top\bm p = 0$ produces the bus angles $\bm\theta = \bm L^+\bm p$ and the line flows
$\bm f = \bm B\bm C^\top\bm\theta$. Contingency screening computes the flows after each outage in a long list, to find the outages that overload a line. LODFs make it fast, because they are computed
once for a topology and then reused \citep[Section~VIII-B]{stott2009dc}. The error of the DC model varies from system
to system and from case to case \citep[Sections~I and~XIII]{stott2009dc}, and \cref{sec:exp} measures it in a screen
against AC power flow.

The theory rests on four standing assumptions, and each statement names those it uses.
\begin{assumptions}
  \item\label{as:dc} \emph{DC power flow}, as described above.
  \item\label{as:positive} \emph{Positive weights.} Every susceptance is positive, $b_e > 0$. Some grid files violate
  this, and \cref{sec:grids} replaces their lines of negative susceptance by an equivalent model whose weights are
  positive definite blocks, exact except at the few transformers whose model \cref{sec:grids} changes.
  \item\label{as:connected} \emph{Connectivity.} The grid is connected, so that together with \eqref{as:positive} the
  null space of $\bm L$ is spanned by the vector of ones \citep[Theorem~2.1]{mohar1991laplacian}.
  \item\label{as:nocut} \emph{No islanding.} No outage removes a \emph{cut set}, a set of lines whose removal disconnects the grid.
  Outages that island part of the grid change the set of buses that must balance, and our results do not cover
  them.
\end{assumptions}

The matrix $\bm\Psi = \bm B\bm C^\top\bm L^+$ of power transfer distribution factors maps every balanced
injection to its line flows, $\bm f = \bm\Psi\bm p$. The line-to-line sensitivity
$\bm\Psi\bm C$ gives in its entry $(\ell, k)$ the change in flow on line $\ell$ per unit of power transferred between
the endpoints of line $k$. It is not symmetric, and most of our arguments are simpler for a symmetric matrix similar to
it,
\begin{equation}\label{eq:pi-def}
  \bm\Pi = \bm B^{1/2}\bm C^\top\bm L^+\bm C\bm B^{1/2}, \qquad \bm\Psi\bm C = \bm B^{1/2}\,\bm\Pi\,\bm B^{-1/2} .
\end{equation}
Under \eqref{as:positive} and \eqref{as:connected}, $\bm\Pi$ is the orthogonal projector of rank $n - 1$ onto the
\emph{cut space} of the grid, the range of $\bm B^{1/2}\bm C^\top$, which holds the flows that bus angles can produce,
scaled line by line by $b_e^{-1/2}$. \Citet[Lemma~3]{spielman2011sparsification} showed that $\bm\Pi$ is a
projection in their work on graph sparsification, and we prove the full statement in our notation
(\cref{prop:projector}). The diagonal entry $\Pi_{kk}$ is the fraction of a unit transfer between the endpoints of line $k$ that flows through $k$ itself. The \emph{margin}
$\tau_k = 1 - \Pi_{kk}$ is the fraction that flows around $k$ through the rest of the grid, and it vanishes exactly
when $k$ is a \emph{bridge}, a cut set of one line (\cref{lem:margin}).

A contingency removes a set of lines $\mathcal O \subseteq \mathcal E$, the \emph{outage set}, and leaves the lines
$\mathcal R = \mathcal E \setminus \mathcal O$. With $\bm M_{\mathcal O} = \bm I - \bm\Pi_{\mathcal O\mathcal O}$, the
outage changes the flows on the remaining lines by
\begin{equation}\label{eq:glodf}
  \Delta\bm f_{\mathcal R} = \bm B_{\mathcal R}^{1/2}\,\bm\Lambda_{\mathcal O}\,\bm B_{\mathcal O}^{-1/2}\bm f_{\mathcal O},
  \qquad \bm\Lambda_{\mathcal O} = \bm\Pi_{\mathcal R\mathcal O}\bm M_{\mathcal O}^{-1},
\end{equation}
where $\bm f_{\mathcal O}$ holds the flows on the outaged lines before the outage, $\bm B_{\mathcal R}$ and $\bm B_{\mathcal O}$ are the diagonal blocks of $\bm B$ on the two sets and
$\bm\Lambda_{\mathcal O}$ holds the generalized LODFs in the scaling of \eqref{eq:pi-def}.
The formula is due to \citet{alsac1983compensation} and \citet{guler2007glodf}. \Cref{prop:glodf}
proves it again in this scaling, together with the criterion of \citet{guler2007island},
which states that $\bm M_{\mathcal O}$ is
positive definite if and only if $\mathcal O$ contains no cut set. \Cref{sec:depth} uses both directions of the criterion. For a single line, $\bm M_{\{k\}}$ is the margin $\tau_k$ and $\Lambda_{\ell k} = \Pi_{\ell k}/\tau_k$;
by \eqref{eq:glodf}, the conventional LODF is $\sqrt{b_\ell/b_k}\,\Lambda_{\ell k}$. A screen therefore needs
only the blocks $\bm\Pi_{\mathcal O\mathcal O}$ and $\bm\Pi_{\mathcal R\mathcal O}$ of the one matrix $\bm\Pi$, and
\cref{sec:depth} bounds the error in $\bm\Lambda_{\mathcal O}$ caused by an error in the entries of $\bm\Pi$.

\subsection{The normalized operator and deflation}\label{sec:normalized}

Let $\bm D = \diag(\bm L)$ hold the total susceptance at each bus. Our results are stated for the normalized Laplacian
\begin{equation}\label{eq:a-def}
  \bm A = \bm D^{-1/2}\bm L\bm D^{-1/2} = \widetilde{\bm C}\widetilde{\bm C}^\top,
  \qquad \widetilde{\bm C} = \bm D^{-1/2}\bm C\bm B^{1/2},
\end{equation}
from which \citet[Section~2.1]{kipf2017gcn} derive the graph convolutional network. Any symmetric diagonal scaling of
$\bm L$ keeps its sparsity pattern and leaves the sensitivities unchanged; in particular $\bm\Pi = \widetilde{\bm
C}^\top\bm A^+\widetilde{\bm C}$ (\cref{lem:scaling}). The scaling therefore changes neither the target $\bm\Pi$
nor which buses a polynomial in $\bm A$ couples; it does change the eigenvalues that such a polynomial must fit. We write $(\mu_j, \bm v_j)$ for the
eigenpairs of $\bm A$, with orthonormal $\bm v_j$, and call the eigenvectors $\bm v_j$ the \emph{modes} of the grid;
under \eqref{as:positive} and \eqref{as:connected}, $0 = \mu_1 < \mu_2 \le \dots \le \mu_n \le 2$
\citep[Lemma~1.7]{chung1997spectral}, which \cref{lem:spectrum} proves again. Each eigenvalue is the Rayleigh quotient of its mode: with $\bm x = \bm
D^{-1/2}\bm v_j$,
\begin{equation}\label{eq:rayleigh}
  \mu_j = \bm v_j^\top\bm A\bm v_j = \frac{\sum_{e} b_e (x_i - x_k)^2}{\sum_{i} D_{ii}\,x_i^2},
\end{equation}
where the sum in the numerator runs over the lines, $e$ joining buses $i$ and $k$. The numerator adds the squared
differences across the lines and the denominator the squared values, so for a mode with a small $\mu_j$ the vector
$\bm x$ changes little from bus to bus; we call such modes \emph{smooth}. Expanding the pseudoinverse in
these eigenpairs gives
\begin{equation}\label{eq:pi-modes}
  \bm\Pi = \sum_{j=2}^{n}\bm u_j\bm u_j^\top, \qquad \bm u_j = \mu_j^{-1/2}\,\widetilde{\bm C}^\top\bm v_j ,
\end{equation}
a sum of $n - 1$ orthogonal rank-one projectors, one for each mode with a nonzero eigenvalue. Every mode enters with weight one, so
dropping any of them leaves an error that is itself a projector, of spectral norm one. In $\bm A^+$, by contrast, the
smoothest modes carry the largest weights $\mu_j^{-1}$, and since $1/\mu$ grows without bound as $\mu$ approaches zero,
a polynomial in $\bm A$ of low degree fits these weights worst.

\emph{Deflating} $r$ modes means treating the $r$ smoothest modes with nonzero eigenvalues, $\bm v_2, \dots, \bm
v_{r+1}$, exactly and approximating $\bm A^+$ by a polynomial only on the rest of the spectrum. The deflated conjugate gradient
method of \citet{saad2000deflated} uses deflation in the same way, for linear systems with a few eigenvalues close to
zero. The
\emph{deflated condition number}, the ratio of the largest to the smallest eigenvalue left to the polynomial, is then
\begin{equation}\label{eq:kappa-def}
  \kr = \mu_n/\mu_{r+2} .
\end{equation}
When the deflated vectors are exact eigenvectors, $\kr$ is the condition number of the system that this method
solves, and \citet[Section~1]{frank2001deflation} call it the effective condition number of the deflated matrix.
We keep $r$ at \fixed{0.5\%} of the buses unless a result says otherwise.

\subsection{Filters, message passing and the depth}\label{sec:filters}

A spectral filter applies a function $h$ to the eigenvalues of $\bm A$. With a polynomial $h$ and $r$ deflated modes,
the filter's approximation of $\bm\Pi$ is
\begin{equation}\label{eq:deflated}
  \widehat{\bm\Pi} = \widetilde{\bm C}^\top h(\bm A)\,\widetilde{\bm C}
  + \sum_{j=2}^{r+1}\bigl(\mu_j^{-1} - h(\mu_j)\bigr)\widetilde{\bm C}^\top\bm v_j\bm v_j^\top\widetilde{\bm C} ,
\end{equation}
which reproduces the first $r$ terms of \eqref{eq:pi-modes} exactly, whatever $h$ is. Its error comes from the other
modes, through the \emph{spectral errors} $\delta_j = \mu_j h(\mu_j) - 1$, and its \emph{accuracy} is
$\varepsilon = \max_{j \ge r+2}|\delta_j|$. The filter has $K$ \emph{hops} when $h$ has degree $K - 1$. Since
$\widetilde{\bm C}^\top\bm A^{j}\widetilde{\bm C} = (\widetilde{\bm C}^\top\widetilde{\bm C})^{j+1}$, its polynomial
part is then a polynomial of degree $K$ in $\widetilde{\bm C}^\top\widetilde{\bm C}$, the matrix that couples each line
to the lines it shares a bus with, and each hop is one multiplication by this matrix.

\begin{lemma}[locality of polynomial filters; after \citet{hammond2011wavelets}]\label{lem:locality}
Let $h$ be a polynomial of degree $K - 1$. Then $\bigl(\widetilde{\bm C}^\top h(\bm A)\widetilde{\bm C}\bigr)_{\ell k}
= 0$ for every pair of lines $\ell$ and $k$ with $\dist(\ell, k) > K - 1$.
\end{lemma}

\Citet[Lemma~5.4]{hammond2011wavelets} prove it for the powers of a Laplacian, normalized or not, on the buses of a
graph, and a polynomial follows term by term; \pfref{lem:locality} adds only the step from a line to its two
endpoints. The lemma covers the polynomial part of
\eqref{eq:deflated} only, since the deflated part couples every pair of lines.

A message-passing network \citep{gilmer2017mpnn} updates the state of each bus from the states of its neighbours once
per layer. The polynomial part of a filter with $K$ hops is computed by $K - 1$ such updates with linear messages, the
products with $\bm A$, followed by a readout of each line from its two endpoints. With the Chebyshev recurrence of
\citet{defferrard2016chebnet}, each update needs only the two previous states. Conversely, the argument of the lemma
shows that the output on a line $\ell$ of any network with $K - 1$ updates and this readout, linear or not, does not
depend on the injections at buses more than $K - 1$ lines from both ends of $\ell$. We therefore measure the depth of a network in
hops, so that a network with $K - 1$ updates and this readout has depth $K$, the same as a filter with $K$ hops. By the same locality, a network of small depth cannot compute the deflated part
of \eqref{eq:deflated}, so we compute that part exactly. Its $r$ eigenvectors depend only on the topology and the
susceptances and are computed once, after which each input needs $r$ inner products over the whole grid.

How many hops suffice for a filter follows from a classical result of approximation theory. The residual
$\delta(\mu) = \mu h(\mu) - 1$ is a polynomial of degree $K$ with $\delta(0) = -1$, and among such polynomials the
largest value of $|\delta|$ on $[\mu_{r+2}, \mu_n]$ is smallest for a scaled Chebyshev polynomial
\citep[Theorem~6.25]{saad2003iterative}. The smallest $K$ for which that value is at most $\varepsilon$ is
\begin{equation}\label{eq:kb-def}
  \Kb(\varepsilon) = \left\lceil \frac{\operatorname{arccosh}(1/\varepsilon)}
  {\operatorname{arccosh}\bigl((\kr + 1)/(\kr - 1)\bigr)} \right\rceil
  \approx \tfrac12\sqrt{\kr}\,\ln(2/\varepsilon),
\end{equation}
where the approximation holds for large $\kr$ and small $\varepsilon$ (\cref{lem:chebyshev}). The same bound governs the conjugate gradient method \citep[Theorem~6.29]{saad2003iterative}, so
\eqref{eq:kb-def} bounds both the number of hops that suffice for a filter and the number of iterations that suffice for
that method. Everything specific to a grid enters
\eqref{eq:kb-def} through $\kr$.

\subsection{The grids}\label{sec:grids}

The results are checked against exact values on \R{gt-grids} grids with between \R{n-min} and \R{n-max} buses. They
come from seven sources, chosen to span different sizes, origins and operating conditions: the \gridS; a model of the
transmission network of Great Britain distributed with pandapower \citep{thurner2018pandapower};
\R{gt-fam-activsg} synthetic ACTIVSg grids, built by one construction \citep{birchfield2017synthetic};
\R{gt-fam-polish} snapshots of the Polish network distributed with MATPOWER \citep{zimmerman2011matpower};
\R{gt-fam-pegase} PEGASE and \R{gt-fam-rte} RTE models of European and French networks
\citep{fliscounakis2013contingency,josz2016acpf}; and \R{gt-fam-pglib} grids of the PGLib-OPF library
\citep{babaeinejadsarookolaee2019pglib}, most of them synthetic. We call a value \emph{exact} when its only error is a
numerical tolerance, a relative error below $\fixed{10^{-3}}$ for every eigenvalue, far below the precision of the
values we report (\cref{app:exact}). Over the set, $\kr$ ranges from \R{gt-kappa-min} to \R{gt-kappa-max}, and it
is not determined by size, since the smallest and the largest value both belong to grids of about two thousand buses. Not
every result uses every grid; each names the grids it uses.

On \R{gt-neg-grids} of the grids, \R{gt-neg-total} in-service lines have a negative reactance, which violates
\eqref{as:positive}. Almost all of them have an endpoint that carries no injection, inside the model of a three-winding
transformer or in a chain of lines in series. Eliminating buses with no injection, the \emph{Kron reduction} of the
grid \citep[Chapter~X]{kron1939tensor}, changes no other angle or flow. \Cref{app:genbranch} shows that it turns each group of eliminated buses into \emph{generalized branches}, whose weight is a positive definite block in place of a
positive scalar, so that every result carries over with the provisos of \cref{app:carry}. Kron reduction on graphs \citep{dorfler2013kron} and the multiport
description of such a group \citep{chen2021signed} are classical; using the block as a branch weight, so that a grid
with negative reactances keeps the projector $\bm\Pi$, is to our knowledge new. At \R{gt-nonpassive} transformers on
\R{gt-nonpassive-grids} grids the block is indefinite, and we change one reactance just enough to make the block positive definite; this is the one place where we change a grid. The reduced $\bm L$ can join two buses by an edge of negative
weight, and there $\bm D$ holds at each bus the sum of the absolute values of the off-diagonal entries in its row, which
keeps $\mu_n \le 2$ (\cref{app:carry}).

Three questions remain, which the next sections answer in turn.
What sets $\kr$ on a real grid (\cref{sec:law})? How
accurate is a filter with $K$ hops on each outage, how can a screen certify each flow it computes, and how few hops
can any message-passing model use (\cref{sec:depth})? Do trained nonlinear networks need the depth that
\eqref{eq:kb-def} gives a filter (\cref{sec:exp})?

\section{What sets the deflated condition number}\label{sec:law}

By \eqref{eq:kb-def}, about $\tfrac12\sqrt{\kr}\ln(2/\varepsilon)$ hops suffice for a filter with error
$\varepsilon$, so the deflated condition number sets the number of hops that suffice. Since $\kr$ varies widely across the test grids
and not with their size (\cref{sec:grids}), this section asks which properties of a grid set it.

The deflated condition number depends on a grid through its topology and through the weights of its lines, and the weights act through their spread and through their correlation with the topology. The section separates these effects and measures which of them
varies most from grid to grid.
\begin{itemize}
\item \Cref{sec:law-factors} writes $\kr$ exactly as a part set by the topology times three factors set by the weights.
\item \Cref{sec:law-topology} derives a power law in $n/r$ for the topological part and bounds it on any graph.
\item \Cref{sec:law-weights} models the effect of the spread with an effective medium from condensed-matter physics.
\item \Cref{sec:law-placement} bounds $\kr$ with a Kron-reduced network and predicts the correlation factor from it.
\item \Cref{sec:law-model} compares the product of the models with the exact $\kr$.
\end{itemize}

\subsection{The factorization}\label{sec:law-factors}

This subsection separates exactly the effects of the topology, of the spread of the weights and of the correlation
of the weights with the topology, by comparing the grid with the same graph under unit weights and under its own
weights shuffled over the lines.

For any weights $\bm y$ on the lines, let $\bm L(\bm y)$ be built as in
\cref{sec:normalized} with $\bm y$ in place of $\bm b$, and let $\bm D(\bm y)$ hold at each bus the sum of $|y_e|$
over its lines, which is the diagonal of $\bm L(\bm y)$ when no $y_e$ is negative and the degree of \cref{sec:grids}
when some are. Let $\bm A(\bm y)$ be built from them as in \cref{sec:normalized}, let $(\mu_j(\bm y), \bm v_j(\bm y))$ be the eigenpairs of $\bm A(\bm y)$, and let $\kr(\bm y) = \mu_n(\bm y)/\mu_{r+2}(\bm y)$. The
weight of the line $e$ from $i$ to $j$ is $w_e = -L_{ij}$, so that $\bm A(\bm w) = \bm A$ and $\kr(\bm w)$ is the
$\kr$ of \cref{sec:normalized}. On
\R{law-neg-grids} grids the reductions of \cref{sec:grids} leave edges with $w_e < 0$. The theorems of \cref{sec:law-weights,sec:law-placement} assume positive weights, so on these grids we apply them
to $|\bm w|$ and compare the outcome with the exact $\kr(\bm w)$, which exceeds $\kr(|\bm w|)$ by at most
\R{law-neg-pct}\%. Let $\bm w^{\mathrm{sh}}$ be $|\bm w|$ shuffled over the lines by one fixed random permutation.
The shuffle keeps the graph and the distribution of the weights and randomizes the assignment of the weights to the
lines, as in the null model of \citet{barrat2004architecture} for weighted networks.

\begin{definition}[factors of $\kr$]\label{def:factors}
The \emph{top factor}, the \emph{low factor} and the \emph{correlation factor} are
\begin{equation}\label{eq:law-factor-defs}
  \Phi_{\mathrm{top}} = \frac{\mu_n(\bm w)}{\mu_n(\mathbf 1)}, \quad
  \Phi_{\mathrm{low}}(\bm y) = \frac{\mu_{r+2}(\mathbf 1)}{\mu_{r+2}(\bm y)}, \quad
  \Phi_{\mathrm{corr}} = \frac{\Phi_{\mathrm{low}}(\bm w)}{\Phi_{\mathrm{low}}(\bm w^{\mathrm{sh}})}.
\end{equation}
The \emph{weight factor} is $\Phi_r = \Phi_{\mathrm{top}}\Phi_{\mathrm{low}}(\bm w) = \kr(\bm w)/\kr(\mathbf 1)$.
\end{definition}

Since $\Phi_{\mathrm{low}}(\bm w^{\mathrm{sh}})\,\Phi_{\mathrm{corr}} = \Phi_{\mathrm{low}}(\bm w)$, the definitions
give
\begin{equation}\label{eq:law-factors}
  \kr(\bm w) = \kr(\mathbf 1)\,\Phi_{\mathrm{top}}\,\Phi_{\mathrm{low}}(\bm w^{\mathrm{sh}})\,\Phi_{\mathrm{corr}}
\end{equation}
on any connected grid. Every $\mu_{r+2}$ in \eqref{eq:law-factor-defs} is positive there.
For $\mathbf 1$ and $\bm w^{\mathrm{sh}}$ this holds because the weights are positive, and for $\bm w$ because the reduced $\bm L$ is positive
semidefinite with kernel spanned by $\mathbf 1$ (\cref{prop:genbranch}).
The unit-weight $\kr(\mathbf 1)$ depends only on which buses are adjacent, and
the top factor compares the largest eigenvalue with and without the weights. The low factor
$\Phi_{\mathrm{low}}(\bm w^{\mathrm{sh}})$ measures the effect of the spread of the weights on the smallest undeflated
eigenvalue when the weights are uncorrelated with the topology, and the correlation factor measures the further
effect of their correlation with it; on the grids with negative edges it also carries the effect of the signs.

\Cref{fig:law}(a) shows the factors on the \R{law-grids} grids with at least a thousand buses. Over these grids at
$r/n = 0.5\%$, $1\%$ and $2\%$, \R{law-cases} cases in all, $\kr(\mathbf 1)$ lies between \R{law-ku-min} and
\R{law-ku-max}; the top factor is at most \R{law-top-max}; the spread multiplies $\kr$ by \R{law-shuf-min} to
\R{law-shuf-max}; and the correlation multiplies it by \R{law-place-min} to \R{law-place-max}, lowering it in
\R{law-place-down} of the cases. The low and correlation factors above use
the one permutation that defines $\bm w^{\mathrm{sh}}$. Across \R{law-seed-n} random permutations,
the largest value of $\Phi_{\mathrm{low}}(\bm w^{\mathrm{sh}})$, and with it of $\Phi_{\mathrm{corr}}$, is
\R{law-seed-med} times the smallest in the median case and \R{law-seed-max} times at most, while over the \R{law-cases} cases
$\Phi_{\mathrm{corr}}$ spans a factor of \R{law-place-span}. In \R{law-seed-flips} of the \R{law-seed-cases} cases the
permutation decides whether $\Phi_{\mathrm{corr}}$ is above or below one, and in each of them the reported value lies
between $1/\R{law-seed-flip-max}$ and \R{law-seed-flip-max}. The topology thus sets the scale of $\kr$, about a hundred, while the weights account
for most of its variation from grid to grid, chiefly through their spread.

\subsection{The topology}\label{sec:law-topology}

\Cref{sec:law-factors} found that the topology sets the scale of $\kr$ and the weights its variation from grid to
grid. This subsection asks how the topological part, $\kr(\mathbf 1)$, depends on $n$ and $r$. The answer decides whether deflation can keep a filter local as grids grow. We derive a power law in $n/r$ from a count of
smooth modes and prove it on the square lattice. The proof uses the regularity of the lattice, which a real grid
lacks, so we then bound $\kr$ from both sides on any graph by the eigenvalues of subgraphs and show which geometric
properties of a grid give the power law. Last, we fit the power law to the test grids and measure how tight the bounds are.

The scale of $\kr(\mathbf 1)$ follows from counting smooth modes. A mode whose values change smoothly over a distance of $\ell$ lines has a Rayleigh quotient of about $1/\ell^2$, because each difference across a line in \eqref{eq:rayleigh} is of order $1/\ell$ times the amplitude. A mesh of $n$ buses in
dimension $d$ holds about $n/\ell^d$ independent patterns of this kind, one per patch $\ell$ lines across. Deflating
$r$ modes removes all patterns down to the length $\ell$ at which $n/\ell^d \approx r$, so the smallest eigenvalue
left is $\mu_{r+2} \approx 1/\ell^2 \approx (r/n)^{2/d}$. The largest eigenvalue does not grow with the grid, since $\mu_n \le 2$ (\cref{sec:normalized}), so
\begin{equation}\label{eq:topo-law}
  \kr(\mathbf 1) \approx C_0\Bigl(\frac{n}{r}\Bigr)^{2/d}
\end{equation}
for an \emph{effective dimension} $d$ and a constant $C_0$ of the grid, both fitted to its spectrum. We call \eqref{eq:topo-law} the \emph{topology law}; it is
the graph analogue of the asymptotic count of eigenvalues that \citet{weyl1912asymptotische} established for partial
differential equations. By \eqref{eq:kb-def}, a filter on the unit-weight graph then needs about
$\tfrac12\sqrt{C_0}\,(n/r)^{1/d}\ln(2/\varepsilon)$ hops, a number that grows with the grid at a fixed $r$ but not
at a fixed share $r/n$. For the $s\times s$ square lattice, where $d = 2$, \cref{prop:lattice} proves the topology law, with $\kr(\mathbf 1)\,r/n$ between $1/\pi$ and $\pi/2$ as $r$ grows.

\begin{figure*}
\centering
\input{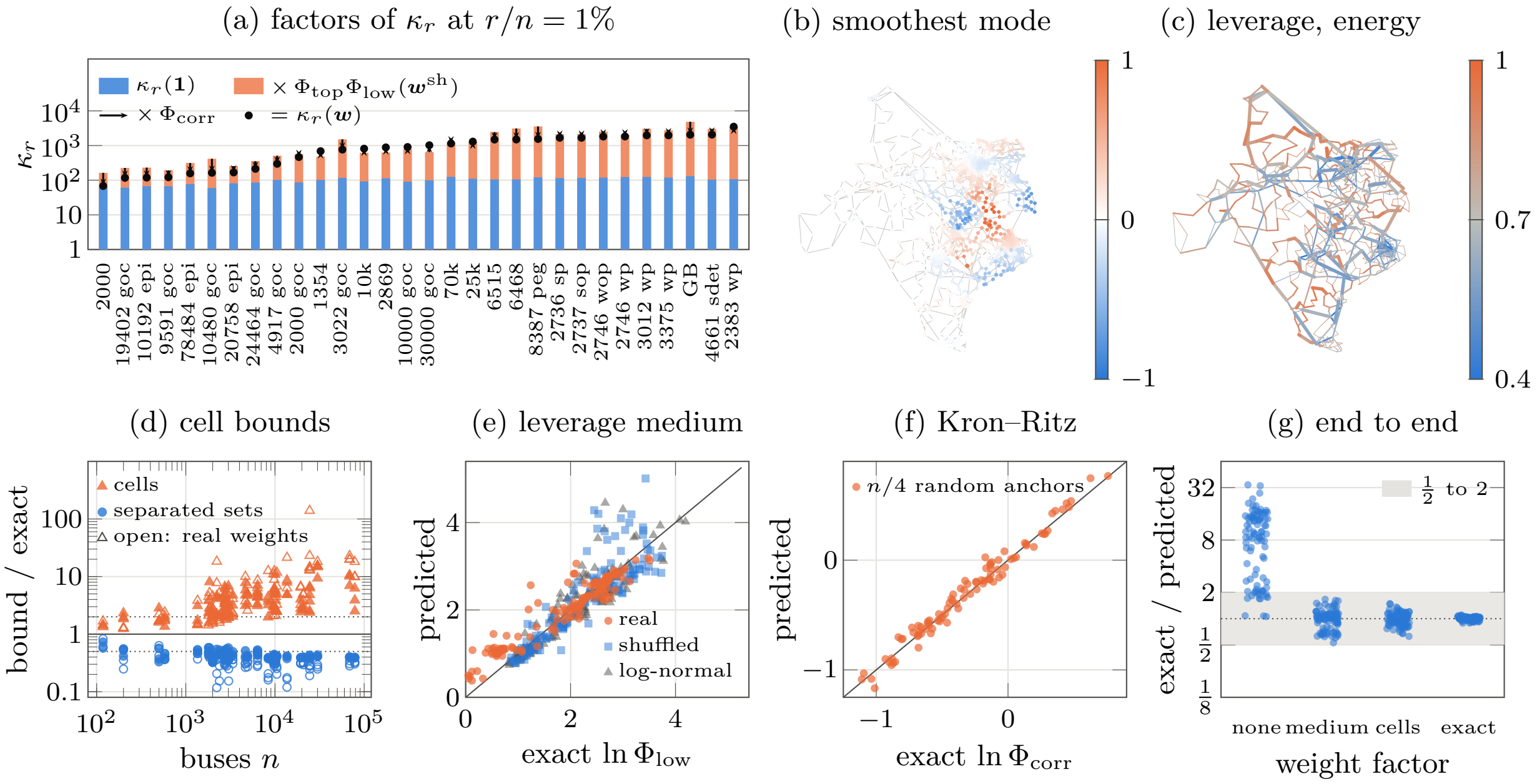}
\caption{The deflated condition number on the test grids: its factors; the smoothest mode and the leverages on one grid; and each bound
and model against the exact value. (a) The factors of \eqref{eq:law-factors} on the \R{law-grids} grids with at least
a thousand buses at $r/n = 1\%$, sorted by the exact $\kr$ and labelled as in \cref{tab:grids} (epi and peg for
epigrids and pegase), on a logarithmic axis, so the lengths of the segments multiply. Blue: $\kr(\mathbf 1)$. Orange, on top: the top factor times the low
factor of the shuffled weights. Arrow: the correlation factor, ending at the exact $\kr(\bm w)$ (dot). (b), (c) The
synthetic grid \ident{ACTIVSg2000}, each bus drawn at its substation. (b) The eigenvector of $\mu_{r+2}$ with unit
weights at $r/n = 1\%$, scaled so that its largest value is $\pm 1$. (c) Each line coloured by its leverage $\pi_e$
and drawn thin, medium or thick as its energy weight $\nu_e$ at $r/n = 1\%$ is below the mean, up to four times the
mean, or above. (d) The two sides of \cref{thm:cells} divided by the exact $\kr$, on all \R{tl-grids} grids at
$r/n = 0.5\%$, $1\%$ and $2\%$: cells (triangles) and separated sets (circles), filled for unit weights and open for
$\bm w$. (e) The medium \eqref{eq:medium-phi} against the exact $\ln\Phi_{\mathrm{low}}$, for real (orange),
shuffled (blue) and independent log-normal (grey) weights. (f) \Cref{thm:kron-ritz} with $n/4$ random anchors against
the exact $\ln\Phi_{\mathrm{corr}}$. (g) The exact $\kr(\bm w)$ over four predictions: the topology law fitted to each
grid with unit weights, and that law times the medium, times the homogenized cell graph \eqref{eq:cell-low} and times
the exact weight factor. Grey lines mark a perfect bound or
model, and dotted lines and the band mark one half and two; (e) and (f) have no fitted constant.}
\label{fig:law}
\end{figure*}

The count assumes that every bus lies in a uniform mesh, the same in every direction and at every scale. Real
grids have tree-like appendages, long corridors and dense urban meshes, so $d$ and $C_0$ are fitted to each grid. A bound on a particular grid needs a statement that holds on any graph.

Such a statement compares $\bm A$ with submatrices of $\bm L$ and $\bm D$. For a symmetric $\bm X$ and a positive definite
$\bm Y$, $\lambda_k(\bm X, \bm Y)$ is the $k$-th smallest eigenvalue of $\bm X\bm v = \lambda\bm Y\bm v$. For a set of
buses $\mathcal S$, the diagonal of $\bm L_{\mathcal S\mathcal S}$ is taken from $\bm L$ unchanged, so it includes the weights of the
edges that leave $\mathcal S$, while
$\bm L^{\mathrm{in}}_{\mathcal S}$ is the Laplacian of the edges with both ends in $\mathcal S$ alone. The sets of a partition of the buses are its \emph{cells}, and a cell is \emph{connected} if the edges with both ends in it connect its buses. Sets of buses are \emph{separated} if they are disjoint and no edge joins a bus of one to a bus of another.
\Cref{thm:cells} bounds $\mu_{r+2}$, and with it $\kr$, from both sides by the eigenvalues of subgraphs. Its upper bound allows
weights of either sign, its lower bound asks only that no edge between two cells be negative, and neither needs geometry.

\begin{theorem}[two-sided cell bound]\label{thm:cells}
Assume \eqref{as:connected}, let the edge weights be nonzero and of either sign, and let $\bm L$ be positive
semidefinite with $\ker\bm L = \operatorname{span}\{\mathbf 1\}$, as on every grid of \cref{sec:grids}, so that
$\bm D$ has a positive diagonal and $\mu_{r+2} > 0$.
\begin{enumerate}[label=(\alph*), ref=(\alph*)]
\item\label{it:cells-low} \emph{Cells bound $\mu_{r+2}$ from below.} Let $\mathcal P_1, \dots, \mathcal P_{r+1}$ be the cells of a partition of the buses such that every edge between two cells has a nonnegative weight, and let $\xi_1$ be the smallest eigenvalue
of all the pairs $(\bm L^{\mathrm{in}}_{\mathcal P_i}, \bm D_{\mathcal P_i\mathcal P_i})$ together once $r + 1$ zeros are removed.
Then $\mu_{r+2} \ge \xi_1$, so that $\kr \le \mu_n/\xi_1$ if $\xi_1 > 0$.
\item\label{it:cells-up} \emph{Separated sets bound $\mu_{r+2}$ from above.} Let $\mathcal S_1, \dots, \mathcal S_{r+2}$ be nonempty separated sets of buses, and let $\theta_i = \lambda_1(\bm L_{\mathcal
S_i\mathcal S_i}, \bm D_{\mathcal S_i\mathcal S_i})$. Then $\mu_{r+2} \le \max_i\theta_i$, so that $\kr \ge
\mu_n/\max_i\theta_i$.
\end{enumerate}
\end{theorem}

Both parts follow from the min--max theorem of \citet{fischer1905quadratische} and \citet{courant1920eigenwerte}
(\pfref{thm:cells}). The proof of \cref{thm:cells}\ref{it:cells-low} cuts the edges between cells, which can only lower the spectrum, and leaves $r + 1$ cells with at least one
zero eigenvalue each, so $\mu_{r+2} \ge \xi_1$. Each cell has exactly one zero, and $\xi_1 > 0$, if every cell is
connected and every edge inside a cell has a nonnegative weight. In \cref{thm:cells}\ref{it:cells-up}, $\theta_i$ is the smallest Rayleigh quotient $\bm x^\top\bm L\bm x/\bm x^\top\bm D\bm x$
over vectors $\bm x$ that are zero outside $\mathcal S_i$, since for such vectors the numerator and the denominator
involve only $\bm L_{\mathcal S_i\mathcal S_i}$ and $\bm D_{\mathcal S_i\mathcal S_i}$. The $r + 2$ minimizing vectors
have disjoint supports and so span a space of dimension $r + 2$. Because no edge joins two of the sets, two different
minimizing vectors give no cross term in the numerator or the denominator, so every vector in their span has a
Rayleigh quotient of at most $\max_i\theta_i$. The min--max theorem then gives $\mu_{r+2} \le \max_i\theta_i$.

\Cref{thm:cells}\ref{it:cells-low} is the argument of \citet[Theorem~2.2 and Section~3.1]{frank2001deflation}, who bound the effective condition number of
deflation by vectors constant on each cell with the smallest nonzero eigenvalue of the cells' Neumann problems. Their argument gives the lower bound
when every weight is positive; the theorem also allows weights of either sign inside a cell. \Cref{thm:cells}\ref{it:cells-up}
is a close relative of \citet[Lemma~2.3 of the arXiv version]{kwok2013improved}, which bounds the $k$-th
eigenvalue by twice the largest Rayleigh quotient of $k$ functions with disjoint supports, for positive weights. Asking that no edge join two supports removes the factor of two and the sign condition. We have not found the two-sided bound on $\kr$ stated in this form elsewhere; its two sides are computed on explicit subgraphs of each grid.

On the grids of \cref{sec:grids}, an edge of negative weight joins two buses that border one group of
eliminated buses. A partition that keeps the buses bordering each group in one cell therefore has no negative edge
between cells, and \cref{lem:kron-cells} shows that its $\xi_1$ is still positive if each cell is
connected through its lines and the generalized branches inside it.

Since \cref{thm:cells} does not involve $n/r$, we recover the topology law by bounding each side by the size of the cells and of the separated sets in the unit-weight graph. Extending the distance between lines of \cref{sec:sens}, write $\dist(i, j)$ for the fewest lines on a path between buses $i$ and $j$, $\mathcal B_s(i) = \{j : \dist(i, j) \le s\}$ for the ball of radius $s$ around $i$, and $\operatorname{vol}(\mathcal S) =
\sum_{i \in \mathcal S} D_{ii}$, which with unit weights is the sum of the degrees in $\mathcal S$. The \emph{radius} of a connected cell is the smallest $R$ such that some bus of the cell reaches every other bus of the
cell within $R$ edges of the cell.

\begin{corollary}[scaling form]\label{cor:scaling}
Assume \eqref{as:connected} and unit weights.
\begin{enumerate}[label=(\alph*), ref=(\alph*)]
\item\label{it:sc-low} Let $\rho \ge 2$ and $\eta \ge 1$, and let $\mathcal S_1, \dots, \mathcal S_{r+2}$ be sets as in
\cref{thm:cells}\ref{it:cells-up}, each containing a ball $\mathcal B_{\rho-1}(o_i)$ with
$\operatorname{vol}\mathcal B_{\rho-1}(o_i) \le \eta \operatorname{vol}\mathcal B_{\lfloor\rho/2\rfloor}(o_i)$.
Then $\kr(\mathbf 1) \ge \mu_n\rho^2/(4\eta)$.
\item\label{it:sc-up} Let $\mathcal P_1, \dots, \mathcal P_{r+1}$ be connected cells of radius at most $R$, and let $c_P$ be a
constant with $\lambda_2(\bm L^{\mathrm{in}}_{\mathcal P_i}, \bm D_{\mathcal P_i\mathcal P_i}) \ge 1/(c_P R^2)$ for every cell with at
least two buses. Then $\kr(\mathbf 1) \le c_P\,\mu_n R^2$.
\end{enumerate}
\end{corollary}

\Cref{cor:scaling}\ref{it:sc-up} follows from \cref{thm:cells}\ref{it:cells-low}, and the proof of \cref{cor:scaling}\ref{it:sc-low} bounds each $\theta_i$ by the Rayleigh quotient of a tent
that falls by one with each line of distance from $o_i$ (\pfref{cor:scaling}). The corollary turns the two bounds into the topology law,
provided that its constants stay bounded. Suppose that a grid can be covered by $r + 1$ cells whose radius is of
order $(n/r)^{1/d}$, the size a cell of $n/(r + 1)$ buses has in dimension $d$, with a bounded constant $c_P$, and
that it contains $r + 2$ separated balls of radius $\rho - 1$, with $\rho$ of the same order and a bounded doubling
ratio $\eta$. Then both sides of the corollary are of order $\mu_n (n/r)^{2/d}$. The hypothesis of \cref{cor:scaling}\ref{it:sc-up} is a
Poincar\'e inequality on each cell, since it states that every $\bm x$ on the cell with $\sum_i D_{ii}x_i = 0$ has
energy $\bm x^\top\bm L^{\mathrm{in}}_{\mathcal P_i}\bm x$ at least $\bm x^\top\bm D_{\mathcal P_i\mathcal P_i}\bm x/(c_P R^2)$. \Cref{cor:scaling}\ref{it:sc-up} is the graph counterpart of \citet[Theorem~4.1]{nicolaides1987deflation}, who deflated the
vectors constant on each subdomain of a finite-element mesh and, from a Poincar\'e inequality on each subdomain,
bounded the smallest remaining eigenvalue from below by a constant times the square of the ratio of the mesh width to
the subdomain diameter. We do not prove that real grids satisfy either hypothesis; we measure both constants on the
test grids below.

The lower bound of the topology law follows from the growth of balls alone. The graph has \emph{upper growth} of dimension $\gamma$ with constant $c_g$ if $\operatorname{vol}\mathcal B_s(i) \le c_g s^{\gamma}$ for every bus $i$ and every $s \ge 1$, and it is \emph{doubling} with
constant $\eta$ if $\operatorname{vol}\mathcal B_{2s}(i) \le \eta\operatorname{vol}\mathcal B_s(i)$ for every bus $i$
and every $s \ge 1$.

\begin{proposition}[growth gives the lower bound]\label{prop:growth}
Assume \eqref{as:connected} and unit weights, upper growth of dimension $\gamma$ with constant $c_g$ and doubling with
constant $\eta$. If $\rho \ge 2$ and $(r + 2)\,c_g(2\rho)^\gamma \le \operatorname{vol}\mathcal V$, then
$\kr(\mathbf 1) \ge \mu_n\rho^2/(4\eta)$. In particular, if $\operatorname{vol}\mathcal V \ge 8^\gamma c_g(r + 2)$, then $\kr(\mathbf 1) \ge
\mu_n\bigl(\operatorname{vol}\mathcal V/(c_g(r + 2))\bigr)^{2/\gamma}/(64\eta)$.
\end{proposition}

\Pfref{prop:growth} places $r + 2$ balls of radius $\rho - 1$ that no edge joins and applies \cref{cor:scaling}\ref{it:sc-low}. With $\gamma = 2$ the bound is a constant times $\mu_n n/r$, the lower bound of the topology law.
\Citet[Theorem~4.3]{chung1997eigenvalues} bound the same ratio from below with the Chebyshev polynomial behind
\eqref{eq:kb-def}, applied to sets that are far apart, but their bound is divided by the square of the logarithm of
the size of the grid. \Cref{prop:growth} removes that logarithm at the price of doubling.
\Citet[Theorem~1.5]{grigoryan2004eigenvalues} prove a bound of the same form on metric measure spaces whose measure has
no atoms, which excludes graphs. They take as a hypothesis a bound on capacity, the least energy of a function equal to
one on a ball and to zero outside the ball of twice its radius; on a graph, the tents of \cref{cor:scaling}\ref{it:sc-low} give
that bound.

The upper bound of the topology law cannot be obtained in the same way. A chain of small square lattices has upper
growth of dimension two and is doubling, yet on it $\kr(\mathbf 1)\,r/n$ grows without bound as $n$ grows, so no
argument from upper growth and doubling can give the upper bound (\cref{prop:chain}). The chain is
one-dimensional at large scales, so it has no cells whose radius is of order $(n/r)^{1/d}$. Even where such cells
exist, their constant $c_P$ can grow with the grid, as it does on the Sierpinski gasket (\cref{app:law-topology}).
The lower bound of the topology law is thus a theorem for any doubling grid of bounded growth, and the upper bound is
a property of the grids, which we measure.

With unit weights, $\mu_n$ lies between \R{tl-mumax-min} and \R{tl-top-mu-max} on the \R{tl-grids} test grids, so replacing it by $2$ changes $\kr(\mathbf 1)$ by at most
\R{tl-top-factor-max}\%. We fit the constants of the topology law to each grid from the slope and intercept of
$\ln\kr(\mathbf 1)$ against $\ln r$ over the values of $r$ computed up to $r/n = 5\%$. On the \R{dim-grids} grids with at least
three such points, $d$ lies between \R{dim-min} and \R{dim-max}, with median \R{dim-med}, and $C_0$ between
\R{dim-c0-min} and \R{dim-c0-max}; every computed point lies within a factor of \R{dim-fit} of its own grid's topology law
(\cref{tab:dims} lists the grids). The grids are thus close to two-dimensional, and the dimension of most lies above two. On \R{tl-c-up}
of the \R{tl-c-multi} grids, $\kr(\mathbf 1)\,r/n$ rises with $r$, so $\kr(\mathbf 1)$ grows more slowly than $n/r$,
as a dimension above two requires. \citet{silva2012local}, who measure dimension by how the number of nodes within a
given distance grows, report values in the same range, with an average local dimension that peaks at about $2.1$ on the
continental European grid and $2.7$ on the western US grid. The grids thus behave as meshes, unlike the random
networks studied in network synchronization, on which the same ratio with no mode deflated depends mainly on the mean
degree and not on the size of the network \citep{motter2005paradox}. The two constants move together across the grids, with a rank correlation of \R{dim-c0-rho}, so a grid of higher dimension, whose power of $n/r$ grows more slowly, has a larger
$C_0$. At $r/n = 1\%$ the power $(n/r)^{2/d}$ alone varies by a factor of \R{dim-pw-span} across the grids and $C_0$
by a factor of \R{dim-c0-span}, but their product, the value of the topology law, varies only from \R{dim-lw-min} to
\R{dim-lw-max}, a factor of \R{dim-lw-span}, on grids whose number of buses spans a factor of \R{tl-n-span}.

\Cref{fig:law}(d) shows how tight the bounds of \cref{thm:cells} are for cells and sets that are inexpensive to compute. We
take the cells from the graph partitioner METIS \citep{karypis1998multilevel}, improved by a greedy search, and the
separated sets from its parts with the buses along the cut removed (\cref{app:law-topology}). With unit weights the separated
sets give a median \R{tl-lo-med} of the exact $\kr(\mathbf 1)$ and the cells a median \R{tl-hi-med} times it. The cells are loosest on the largest grids, a median \R{tl-hi-med-big}
times the exact value above $10{,}000$ buses, because one poorly connected cell among hundreds sets $\xi_1$; a
rank-shifted form of the bound, in which a few poorly connected cells cost a few ranks instead of the whole bound, is
tighter (\cref{app:law-topology}). In hops,
the median lower side gives \R{tl-hop-lo-med} of the hops of the exact value and the median upper side
\R{tl-hop-hi-med} times as many. The ratio of the lower side to the exact value does not change systematically with
the size of the grid, so that, scaled by a single constant fitted on the other grids, it predicts $\kr(\mathbf 1)$
from the graph alone to within a factor of \R{tl-pred-sets-max} in every case, against \R{tl-pred-law-max} for $n/r$
scaled in the same way. Each grid's
own topology law comes closer, within a factor of \R{dim-fit}, but its $C_0$ and $d$ are fitted to the very values of
$\kr(\mathbf 1)$ it describes, so it cannot predict a grid whose spectrum has not been computed; the separated sets
need only the graph.

On the same cells and sets, the radii of the cells and of the balls are of the order of $(n/r)^{1/d}$, with $d$ the
grid's own, as the argument above requires. The $r + 2$ deepest separated sets each contain a ball of radius $\rho - 1$
with $\rho$ between \R{tl-rho-min} and \R{tl-rho-max} times $(n/r)^{1/d}$, and the doubling ratio there is at most
\R{tl-dbl-max}; the cells have a
radius between \R{tl-rad-min} and \R{tl-rad-max} times $(n/r)^{1/d}$, and $c_P$ lies between \R{tl-cp-min} and
\R{tl-cp-max}. With them, \cref{cor:scaling}\ref{it:sc-low} gives between \R{tl-slo-min} and \R{tl-slo-max} of the
exact $\kr(\mathbf 1)$, and \cref{cor:scaling}\ref{it:sc-up} between \R{tl-shi-min} and \R{tl-shi-max} times it, so the scaling
form is much looser than the bounds it comes from. It explains why $\kr(\mathbf 1)$ scales as a power of
$n/r$ but does not predict its value.

\Cref{fig:law}(b) shows what deflation does to the reach of a filter on one grid. It plots the smoothest mode left
after deflating $1\%$ of the modes of a synthetic grid of \R{tl-map-n} buses. The mode is near zero over the sparse
west and changes sign several times across the dense east, so it varies on the scale of a region, a small part of the
whole grid. With $\varepsilon = 10^{-2}$, \eqref{eq:kb-def} requires \R{tl-map-hop2} hops of a filter on this grid at
$r = 2$, more than the diameter of the grid, the largest distance between two of its buses, \R{tl-map-diam}, and \R{tl-map-hop20} hops at $r/n = 1\%$, the value in the panel, fewer than the diameter.

Deflation can therefore keep the polynomial part of a filter local as grids grow, but only if $r$ grows with $n$,
and with it the deflated part of \cref{sec:filters}. At a fixed $r$ the number
of hops grows as $(n/r)^{1/d}$, a little more slowly than $\sqrt n$ since most grids have $d$ above two, while at a fixed share $r/n$ it does not
grow, as the narrow range of the topology law across the test grids shows. Each grid follows its own topology law,
and \cref{thm:cells} bounds $\kr$ from both sides on every grid from the graph alone. With the real weights,
$\kr(\bm w)$ divided by its grid's topology law varies by a factor of \R{tl-bd-spread} across the grids and values of
$r$. This variation comes from the weights, chiefly from their spread over the lines, the subject of the next
subsection.

\subsection{The spread of the weights}\label{sec:law-weights}

\Cref{sec:law-topology} left a variation by a factor of \R{tl-bd-spread} in $\kr(\bm w)$ that the topology law does not explain, and \cref{sec:law-factors} found that the spread of the weights accounts for most of it.
This subsection asks how a spread of the weights, placed on the lines at random as in $\bm w^{\mathrm{sh}}$, changes $\kr$.
The top factor changes it little. Since $\mu_n \le 2$ for any weights (\cref{sec:normalized}), the top factor is at most $2/\mu_n(\mathbf 1)$, which is close to one because $\mu_n(\mathbf 1)$ is close to $2$ on every test grid.
\Cref{sec:law-factors} found it at most \R{law-top-max}.
The question is therefore how the spread lowers $\mu_{r+2}$, which the low factor $\Phi_{\mathrm{low}}(\bm w^{\mathrm{sh}})$ measures.
We answer it through two properties of each line, its leverage and its share of the smooth modes.
To second order in the spread we prove that the mean of the smooth eigenvalues falls, in relative terms, by an average of the leverages times the variance of the weights, up to remainders with explicit bounds.
This predicts the exponent of the low factor, and an effective medium from condensed-matter physics extends the prediction to larger spreads.

The low factor compares the smooth modes of a weighted pencil with those of the unit-weight one.
Let $\bm\varphi_a = \bm D(\mathbf 1)^{-1/2}\bm v_a(\mathbf 1)$, so that $\bm L(\mathbf 1)\bm\varphi_a = \mu_a(\mathbf 1)\bm D(\mathbf 1)\bm\varphi_a$ and $\bm\varphi_a^\top\bm D(\mathbf 1)\bm\varphi_a = 1$, and let $\mathcal W$ be a set of consecutive indices between $2$ and $r + 2$ that includes $r + 2$, chosen from the unit-weight pencil alone.
Under positive weights $\bm y$, the Rayleigh quotient of $\bm\varphi_a$ has the numerator $\sum_e y_e(\bm c_e^\top\bm\varphi_a)^2$, the \emph{energy} of the mode, and the denominator $\sum_e y_e(\varphi_{ia}^2 + \varphi_{ja}^2)$, its \emph{mass}, where the sums run over the lines $e$, each from a bus $i$ to a bus $j$.
The shares of a line in the energy and in the mass of the unit-weight modes are its \emph{energy weight} and its \emph{mass weight},
\begin{equation}\label{eq:energy-mass}
  \nu_e = \frac{\sum_{a \in \mathcal W} (\bm c_e^\top\bm \varphi_a)^2}{\sum_{a \in \mathcal W}\mu_a}, \qquad
  \omega_e = \frac{1}{|\mathcal W|}\sum_{a \in \mathcal W}\bigl(\varphi_{ia}^2 + \varphi_{ja}^2\bigr),
\end{equation}
with $\mu_a = \mu_a(\mathbf 1)$; both sum to one over the lines, and $\langle\cdot\rangle_\nu$ and $\langle\cdot\rangle_\omega$ are averages under them.
A line carries energy when the smooth modes differ across it, and mass when they are large at its ends.
The \emph{leverage} of a line is $\pi_e = \bm c_e^\top\bm L(\mathbf 1)^+\bm c_e$, the diagonal entry $\Pi_{ee}$ of \eqref{eq:pi-def} for unit weights.
It is the effective resistance between the ends of the line when every weight is one, so it is one on a bridge and small when many other paths join the ends, and it sums to $n - 1$ over the lines \citep{foster1949average}.

Summed over $\mathcal W$, the energy and the mass under $\bm y$ become $\langle y\rangle_\nu$ and $\langle y\rangle_\omega$ times their unit-weight values.
If the modes kept their shape, $\Phi_{\mathrm{low}}(\bm y)$ would therefore be about $\langle y\rangle_\omega/\langle y\rangle_\nu$, which is close to one for weights placed at random, since both are then averages of the same weights.
The weighted modes do not keep that shape.
A difference across a weak line costs little energy, so the modes that minimize the Rayleigh quotient under $\bm y$ concentrate their variation on weak lines and stay nearly constant across strong ones, which lowers their energy.
Effective-medium theory expresses this fall through the \emph{effective conductance}, the uniform weight that, placed on every line, carries the same current between distant buses as the weights $\bm y$.
We scale the energy of each smooth mode by the effective conductance and its mass, as before, by the mass mean $\langle y\rangle_\omega$.
Only the ratio of the two scalings matters, since scaling both by one uniform weight leaves $\bm D^{-1/2}\bm L\bm D^{-1/2}$ and its eigenvalues unchanged.
The low factor is therefore about the mass mean divided by the effective conductance.
For weights placed at random the mass mean is close to the arithmetic mean of the weights.
If $\ln y_e$ is normal with standard deviation $\sigma$, the arithmetic mean is $e^{\sigma^2/2}$ times the geometric mean, and the harmonic mean is $e^{-\sigma^2/2}$ times it.
On a chain of lines in series the effective conductance is the harmonic mean, so the low factor is about $e^{\sigma^2}$.
On the square lattice, which is its own dual, \citet[Section~5]{dykhne1971conductivity} showed that the effective conductance is the geometric mean when the weights take two values with equal probability, and his duality argument gives the same for any distribution of $\ln y_e$ symmetric about its mean, so the low factor is about $e^{\sigma^2/2}$.
Writing $\Phi_{\mathrm{low}} = \exp(a\sigma^2/2)$, the exponent $a$ is therefore $2$ on a chain and $1$ on the lattice.

Where a transmission grid lies between the two cases is set by the leverages of its lines, averaged with their energy weights.
For small independent fluctuations of the weights about one, with variance $\sigma_\zeta^2$, and for a set $\mathcal W$ whose unit-weight eigenvalues are separated from the others by a gap, we prove that the expected mean of the eigenvalues at the indices in $\mathcal W$ falls by the factor $1 - c_2\sigma_\zeta^2$ up to third-order terms, where $c_2$ is $\langle\pi\rangle_\nu$ plus five remainder terms that each have an explicit bound (\cref{prop:second-order}).
For log-normal weights divided by their mean, $\sigma_\zeta^2 = e^{\sigma^2} - 1$, which is about $\sigma^2$ for small $\sigma$.
If the second-order term dominates, the remainders are dropped, and $\mu_{r+2}$ falls as the mean of its window does, then $\ln\Phi_{\mathrm{low}} \approx \langle\pi\rangle_\nu\,\sigma^2$, so that $a = 2\langle\pi\rangle_\nu$.
On a tree every line is a bridge, so $\pi_e = 1$ and the predicted $a$ is $2$, as on the chain.
On the square torus all $2n$ lines are alike, so the sum $n - 1$ of the leverages gives $\pi_e = (n - 1)/(2n)$, and $a$ tends to $1$, as on the lattice.

The expansion holds only to second order in the spread and only for independent weights.
For larger spreads and for correlated weights, an effective-medium equation determines the uniform weight self-consistently.
\Citet{bruggeman1935berechnung} wrote the first such equation, for mixtures, and \citet{kirkpatrick1973percolation} derived the version for a lattice of random conductances, in which a factor $2/z$, with $z$ the number of lines at a bus, is the voltage across one line of the uniform medium when a unit current enters at one end and leaves at the other, times the weight of the line.
On an irregular graph that quantity differs from line to line, and with unit weights it is the leverage.
Kirkpatrick's more general derivation, through the Green's function of the uniform medium, gives each line its own such term before the symmetry of the lattice makes the terms equal \citep[Section~V]{kirkpatrick1973percolation}; the medium below keeps them line by line.

\begin{theorem}[leverage effective medium]\label{thm:medium}
Let $w_e > 0$, let $\nu_e \ge 0$ with $\sum_e\nu_e = 1$, and let $\pi_e \in (0, 1]$. Define, for $x > 0$,
\begin{equation}\label{eq:medium}
  \mathcal M(x) = \sum_e \nu_e\,\frac{w_e - x}{x + \pi_e(w_e - x)} .
\end{equation}
\begin{enumerate}[label=(\alph*)]
\item $\mathcal M$ is strictly decreasing, so it has exactly one root $w^\star$, and $\langle w^{-1}\rangle_\nu^{-1} \le
  w^\star \le \langle w\rangle_\nu$.
\item $w^\star$ is non-decreasing in every $w_e$ and non-increasing in every $\pi_e$.
\item If $\pi_e = 1$ for every line, as on a tree, then $w^\star = \langle w^{-1}\rangle_\nu^{-1}$, the series value.
  As $\pi_e \to 0$ on every line, $w^\star \to \langle w\rangle_\nu$, the parallel value. If $\pi_e = 2/z$ for every
  line, then \eqref{eq:medium} is Kirkpatrick's equation. If $\pi_e = 1/2$ for every line and $\ln w$ is symmetric
  under $\nu$ about $\ln g$ for some $g > 0$, then $w^\star = g$, Dykhne's geometric mean.
\end{enumerate}
\end{theorem}

All three parts follow from the form of one term of \eqref{eq:medium}, which decreases in $x$, increases in $w_e$ and decreases in $\pi_e$ (\pfref{thm:medium}).
\Cref{prop:medium-second} expands $w^\star$ to second order and shows that for independent weights its second-order coefficient is the energy-weighted leverage $\langle\pi\rangle_\nu$ of the exponent above, up to a relative correction of at most $2\max_e\nu_e + \|\bm\nu\|_2^2$.
With $w_e = y_e$ and the energy weights and leverages defined above, the root $w^\star$ approximates the effective conductance of the weights $\bm y$, so the low factor, about the mass mean divided by the effective conductance, is
\begin{equation}\label{eq:medium-phi}
  \ln\Phi_{\mathrm{low}}(\bm y) \approx \ln\langle y\rangle_\omega - \ln w^\star .
\end{equation}
The medium gives the series and the self-dual conductances exactly, but the step from the conductance to an eigenvalue in \eqref{eq:medium-phi} is approximate even on a tree.
On a path of three buses, for example, $\Phi_{\mathrm{low}} = 1$ for any two weights, while \eqref{eq:medium-phi} gives more than one whenever they differ (\cref{app:law-weights}).

\Citet{marchant1979effective} came closest to this form, writing the quantity in Kirkpatrick's derivation as the leverage of each line, noting that it differs from line to line on an irregular network, and replacing $z$ by the mean degree, a single value for the whole network.
He also showed that when the average leverage is one half, as at a mean degree of four, and the logarithms of the weights are symmetric about their mean, the weight of the medium is the geometric mean of the weights, the case $\pi_e = 1/2$ of part (c).
What is new is keeping the leverage of each line inside the equation, which makes the medium a property of one irregular graph, where earlier media were properties of an ensemble or a lattice, and the proof that the medium and the expansion have the same second-order coefficient $\langle\pi\rangle_\nu$, up to bounded corrections.
Replacing the weights by averages at each bus, instead of keeping the leverage of each line, loses the effect altogether.
For synchronization on weighted random networks in which every bus has many lines, \citet{zhou2006universality} replace the weight of each line into a bus by the bus's weighted degree divided by its number of lines.
Divided by its diagonal, which holds these weighted degrees, the approximated matrix has the eigenvalues of $\bm A(\mathbf 1)$, so under that approximation $\kr(\bm w) = \kr(\mathbf 1)$ for every $r$.

\Cref{fig:law}(c) shows the two ingredients of the exponent on the grid of panel (b).
Thick lines, which have large energy weights, have high and low leverage alike, so neither property alone sets the exponent.
With nothing fitted, the ratio of the measured to the predicted exponent has median \R{wt-ln1-med} on \R{wt-fam} synthetic families at $\sigma = 1$ and \R{wt-real-med} on \R{wt-real-grids} real grids with independent log-normal weights at each grid's own $\sigma$.

\Cref{fig:law}(e) compares \eqref{eq:medium-phi} with the exact $\ln\Phi_{\mathrm{low}}$ on \R{wt-cav-grids} grids at four values of $r/n$.
Before solving \eqref{eq:medium} for the real and the shuffled weights, we merge the two ends of every line heavier than $\fixed{e^{7}}$ times the median weight; such lines stand for bus ties or breakers of almost no impedance, and a few of them would distort the average (\cref{app:law-weights}).
For the shuffled weights the medium's median absolute error is \R{wt-med-shuf-err}, against a median $|\ln\Phi_{\mathrm{low}}|$ of \R{wt-meas-shuf-med}, and for the real weights it is \R{wt-med-real-err}, against \R{wt-meas-real-med}, with nothing fitted.
The cavity method \citep{rogers2008cavity}, which keeps every weight on its line and is exact on trees, does better on $\Phi_{\mathrm{low}}$, at \R{wt-cav-shuf-err} and \R{wt-cav-real-err}, yet misses $\mu_{r+2}(\mathbf 1)$ itself by a median factor of \R{wt-cav-topo}, because on a graph with loops it is an approximation, and the loops are what set the topology law.

The medium is least accurate in two cases that violate its assumptions.
Weights whose logarithm has heavy tails lie outside the second-order theory, and weights correlated in space bring $\Phi_{\mathrm{low}}$ close to one, since the scaling of $\bm D$ then cancels that of $\bm L$ over each region on which a smooth mode varies little.
The medium, built from statistics of single lines, does not predict this cancellation (\cref{app:law-weights}).

For weights placed at random, the spread thus raises $\kr$ by the low factor, which the medium \eqref{eq:medium-phi} predicts from the leverage, energy weight and mass weight of each line with nothing fitted.
For small spreads this factor is about $\exp(\langle\pi\rangle_\nu\sigma^2)$, whose exponent depends only on the unit-weight graph, through how much of the energy of the smooth modes runs through lines of high leverage.

\subsection{The correlation of the weights with the topology}\label{sec:law-placement}

The correlation factor $\Phi_{\mathrm{corr}}$ of \cref{sec:law-factors} compares the real weights with the same weights placed at random, so it measures the effect of where the weights are placed.
The medium of \cref{sec:law-weights} accounts for where a weight is placed only through statistics of its own line, its leverage and its energy and mass weights, and ignores the weights of the lines around it.
This subsection asks which property of a grid sets the correlation factor.
We find that a network on a subset of the buses predicts it.
A Kron reduction of the grid onto a set of its buses bounds the weight factor, and the ratio of that bound between the real and the shuffled weights predicts $\Phi_{\mathrm{corr}}$.
With one such bus in each cell of a partition, two cell graphs bound the reduction from both sides, and a third, whose weights combine the weight of each line between two cells with the media of the two cells, predicts $\Phi_{\mathrm{corr}}$ less closely.
A shuffle that moves each weight only among lines between the same pair of base voltages then tests how much of the correlation follows the voltage levels.

Choose a set $\mathcal A$ of $n_{\mathcal A}$ \emph{anchor} buses and order the buses as $(\mathcal A, \bar{\mathcal A})$, with $\bar{\mathcal A} = \mathcal V \setminus \mathcal A$.
With every block taken from $\bm L(\bm w)$, let
\begin{equation}\label{eq:kron-ritz-def}
  \bm E_{\mathcal A} = \begin{bmatrix} \bm I \\ -\bm L_{\bar{\mathcal A}\bar{\mathcal A}}^{-1}\bm L_{\bar{\mathcal
  A}\mathcal A}\end{bmatrix}, \qquad
  \bm S_{\mathcal A} = \bm E_{\mathcal A}^\top\bm L(\bm w)\bm E_{\mathcal A}, \qquad
  \bm D_{\mathcal A} = \bm E_{\mathcal A}^\top\bm D(\bm w)\bm E_{\mathcal A}.
\end{equation}
The columns of $\bm E_{\mathcal A}$ extend values on the anchors to every bus with no net current injected off the anchors.
The matrix $\bm S_{\mathcal A}$ is the Kron reduction onto the anchors, the operation behind the generalized branches of \cref{sec:grids}, and $\bm D_{\mathcal A}$ is the mass of the extended vectors.

\begin{theorem}[Kron--Ritz bound]\label{thm:kron-ritz}
Assume \eqref{as:connected} and $w_e > 0$ for every line, and let $\mathcal A$ be a nonempty set of anchors.
\begin{enumerate}[label=(\alph*), ref=(\alph*)]
\item\label{it:kr-lap} $\bm S_{\mathcal A}$ is a weighted Laplacian on $\mathcal A$, and $\bm D_{\mathcal A}$ is entrywise nonnegative
  and positive definite.
\item\label{it:kr-dir} For every $\bm g$, $\bm g^\top\bm S_{\mathcal A}\bm g = \min\{\bm x^\top\bm L(\bm w)\bm x : \bm x_{\mathcal A} =
  \bm g\}$, attained only at $\bm x = \bm E_{\mathcal A}\bm g$.
\item\label{it:kr-ritz} $\mu_k(\bm w) \le \lambda_k(\bm S_{\mathcal A}, \bm D_{\mathcal A})$ for every $k \le n_{\mathcal A}$.
\item\label{it:kr-mono} If $\mathcal A \subseteq \mathcal A'$, then $\lambda_k(\bm S_{\mathcal A'}, \bm D_{\mathcal A'}) \le
  \lambda_k(\bm S_{\mathcal A}, \bm D_{\mathcal A})$ for every $k \le n_{\mathcal A}$.
\end{enumerate}
\end{theorem}

\Pfref{thm:kron-ritz} applies the min--max theorem on the range of $\bm E_{\mathcal A}$, on which \cref{thm:kron-ritz}\ref{it:kr-dir}, the discrete Dirichlet principle, makes the Rayleigh quotient exactly that of the reduced pair.
With $k = r + 2$, \cref{thm:kron-ritz}\ref{it:kr-ritz} gives $\Phi_r \ge \Phi_{\mathrm{top}}\,\mu_k(\mathbf 1)/\lambda_k(\bm S_{\mathcal A}, \bm D_{\mathcal A})$, a bound that by \cref{thm:kron-ritz}\ref{it:kr-mono} does not decrease as anchors are added and that is exact at $\mathcal A = \mathcal V$.
That $\bm S_{\mathcal A}$ is a Laplacian is a known property of Kron reduction \citep{dorfler2013kron}, and the pair $(\bm S_{\mathcal A}, \bm D_{\mathcal A})$ is Guyan's reduction of a stiffness and a mass matrix \citep{guyan1965reduction}, for which \cref{thm:kron-ritz}\ref{it:kr-ritz} is the Rayleigh--Ritz bound.
What is new is the use, which bounds the weight factor, a ratio of two global spectral quantities, by an eigenvalue of a network on the anchors.
With the same anchors for the real and the shuffled weights, the top factors and $\mu_k(\mathbf 1)$ cancel from the ratio of the two bounds, which predicts
\begin{equation}\label{eq:kron-ritz-place}
  \ln\Phi_{\mathrm{corr}} \approx \ln\lambda_k\bigl(\bm S_{\mathcal A}(\bm w^{\mathrm{sh}}), \bm D_{\mathcal A}(\bm w^{\mathrm{sh}})\bigr) - \ln\lambda_k\bigl(\bm S_{\mathcal A}(\bm w), \bm D_{\mathcal A}(\bm w)\bigr).
\end{equation}
The ratio of two lower bounds is itself no bound, so its accuracy must be measured.
The reduction is global, since $\bm L_{\bar{\mathcal A}\bar{\mathcal A}}^{-1}$ couples every anchor to every bus, so \eqref{eq:kron-ritz-place} does not say which local arrangement of the weights sets the correlation factor.

A local version places one anchor in each cell of a partition of the buses into connected cells (\cref{sec:law-topology}).
The Kron reduction then lies, in the Loewner order, below the Galerkin cell graph $\bm P^\top\bm L(\bm w)\bm P$, where $\bm P$ is the indicator matrix of the cells, and above a series cell graph (\cref{thm:sandwich}).
The series cell graph puts each line between two cells in series with the resistance from each of its ends to the anchor of its cell, counted once for every line that leaves that cell.
The upper side is the Dirichlet principle of \cref{thm:kron-ritz}\ref{it:kr-dir} applied to vectors constant on each cell, and the lower side is its dual, Thomson's principle, which bounds the energy of the Kron reduction from below through any flow with no sources off the anchors.
\citet[Sec.~1.3.5 and Exercise~1.3.11]{doyle2000random} state both principles for a single effective resistance; here they bound the whole Kron reduction by graphs built from local data and, with the mass $\bm D_{\mathcal A}$ kept on every side, the eigenvalue of \cref{thm:kron-ritz}\ref{it:kr-ritz}.

On \R{pl-sw-cases} cases on \R{pl-sw-grids} grids, the series side lies a median \R{pl-sw-ser-med} times below the reduction and the Galerkin side \R{pl-sw-gal-med} times above it, a gap wider than the whole range of $\Phi_{\mathrm{corr}}$, from \R{law-place-min} to \R{law-place-max}.
A prediction of $\Phi_{\mathrm{corr}}$ needs a single weight for each line between two cells.
We obtain one by replacing each cell by a uniform medium and computing the current that each such line then carries, an approximation with no fitted parameter whose accuracy is measured below.
If every line of a connected graph has weight $w^\star$ except a line $e$ of weight $w_e$ and unit-weight leverage $\pi_e < 1$, the rest of the graph is a resistance $\pi_e/(w^\star(1 - \pi_e))$ between the ends of $e$, and a fixed source in series with that resistance drives through $e$ a current proportional to
\begin{equation}\label{eq:single-line}
  \iota_e = \Bigl(\frac{1 - \pi_e}{w_e} + \frac{\pi_e}{w^\star}\Bigr)^{-1},
\end{equation}
normalized so that $\iota_e = w^\star$ when $w_e = w^\star$ (\cref{prop:single-line}).
The \emph{homogenized cell graph} replaces each cell $p$ by the medium $w^\star_p$, the root of \eqref{eq:medium} for the lines inside the cell, and gives the line $e$ from cell $p$ to cell $q$ the weight
\begin{equation}\label{eq:cell-graph}
  \hat w_e = \Bigl(\frac{1 - \hat\pi_e}{w_e} + \frac{\hat\pi_e}{2}\Bigl(\frac{1}{w^\star_p} + \frac{1}{w^\star_q}\Bigr)\Bigr)^{-1},
\end{equation}
which splits the medium's resistance equally between the two cells, at a leverage $\hat\pi_e$ chosen next.
At $\hat\pi_e = 0$, \eqref{eq:cell-graph} gives each line its own weight, as the Galerkin cell graph does, and a positive $\hat\pi_e$ puts the line in series with part of the resistance of the two cells, as the series cell graph does.
In \eqref{eq:single-line}, $\pi_e$ is the leverage of the line in the graph that contains it, with the medium on every other line.
In the homogenized cell graph the line belongs to the cell graph, so by analogy we take $\hat\pi_e$ from the cell graph itself.
The weights $\hat w^0_e$ of \eqref{eq:cell-graph} at $\hat\pi_e = 1/2$, the average leverage at a mean degree of four, define a preliminary cell graph; with $\Omega^{\mathrm c}_{pq}$ the effective resistance between cells $p$ and $q$ in it, we set $\hat\pi_e = \hat w^0_e\,\Omega^{\mathrm c}_{pq}$.
Let $\hat{\bm L}(\bm y)$ be the Laplacian of the homogenized cell graph built from the weights $\bm y$.
With the mass $\bm P^\top\bm D(\bm y)\bm P$, the homogenized cell graph predicts at $k = r + 2$
\begin{equation}\label{eq:cell-low}
  \ln\Phi_{\mathrm{low}}(\bm y) \approx \ln\lambda_k\bigl(\hat{\bm L}(\mathbf 1), \bm P^\top\bm D(\mathbf 1)\bm P\bigr) - \ln\lambda_k\bigl(\hat{\bm L}(\bm y), \bm P^\top\bm D(\bm y)\bm P\bigr),
\end{equation}
and $\ln\Phi_{\mathrm{corr}}$ as the difference of this prediction between $\bm w$ and $\bm w^{\mathrm{sh}}$.

We score each prediction of $\ln\Phi_{\mathrm{corr}}$ on the \R{pl-cases} cases of \cref{sec:law-factors} by its median absolute error.
Predicting $\ln\Phi_{\mathrm{corr}} = 0$ has a median error of \R{pl-null}, and the medium \R{pl-p6-err}, so the medium captures little of the correlation.
With a quarter of the buses as random anchors, \eqref{eq:kron-ritz-place} has a median error of \R{pl-kr-err} and a correlation of \R{pl-kr-corr} with the exact value (\cref{fig:law}(f)).
The homogenized cell graph, on cells of about four buses, has a median error of \R{pl-cg-clev-err-4} and a correlation of \R{pl-cg-clev-corr-4}.

To test whether the correlation follows the voltage levels, we call the pair of base voltages at the two ends of a line its \emph{voltage class}.
On the \R{pl-v-low-1} grids where the real weights give a $\kr$ below $\fixed{0.8}$ times that of the shuffled ones at $r/n = 1\%$, shuffling the weights only within each voltage class keeps a median share of \R{pl-v-share-1-med} of the logarithm of that ratio.

A network on a quarter of the buses thus predicts the correlation factor closely, and the homogenized cell graph, which replaces each cell by its medium, predicts it less closely.
To that accuracy, the correlation factor is set by how the weight of each line between two cells compares with the media of the two cells.
On most grids where the correlation lowers $\kr$ strongly, the arrangement of the weights by voltage level accounts for the larger part of it.

\subsection{The model end to end}\label{sec:law-model}

\Cref{sec:law-topology,sec:law-weights,sec:law-placement} have each given a model of one part of $\kr$.
This subsection puts them back together and asks whether the product predicts $\kr$ from the graph and its weights.
By \eqref{eq:kb-def} the number of hops that suffice grows as $\sqrt{\kr}$, so a prediction within a factor of two of $\kr$ gives that number to within a factor of $\sqrt 2$.

By \cref{def:factors}, $\kr(\bm w) = \kr(\mathbf 1)\,\Phi_{\mathrm{top}}\,\Phi_{\mathrm{low}}(\bm w)$, in which $\Phi_{\mathrm{low}}(\bm w)$ measures the effect of both the spread and the correlation.
Taking $\kr(\mathbf 1)$ from the topology law \eqref{eq:topo-law} and the top factor as one (\cref{sec:law-weights}) gives the prediction
\begin{equation}\label{eq:law-model}
  \hat\kappa_r = C_0\Bigl(\frac{n}{r}\Bigr)^{2/d}\,\hat\Phi_{\mathrm{low}},
\end{equation}
where $\hat\Phi_{\mathrm{low}}$ is a prediction of $\Phi_{\mathrm{low}}(\bm w)$.
We take it from the medium \eqref{eq:medium-phi} at $\bm y = \bm w$, which accounts for the spread, or from the homogenized cell graph \eqref{eq:cell-low}, which also accounts for the arrangement of the weights between cells.
Neither has a fitted constant, so the only fitted constants of \eqref{eq:law-model} are $d$ and $C_0$, taken from the grid's unit-weight condition numbers.

\Cref{fig:law}(g) shows the exact $\kr$ divided by each prediction on the \R{law-cases} cases of \cref{sec:law-factors}.
The topology law alone is low in every case, by a median factor of \R{law-law-med} and a factor of at most \R{law-law-hi}.
With the medium, the ratio lies between \R{law-medium-lo} and \R{law-medium-hi} in every case.
With the homogenized cell graph, it lies between \R{law-cell-lo} and \R{law-cell-hi}.
With the exact weight factor, only the residual of the topology law is left, between \R{law-exact-lo} and \R{law-exact-hi}.

Put back together, the models thus give $\kr$ to within a factor of two in every case, and the number of hops to within a factor of $\sqrt 2$, from the graph and its weights once the topology law is fitted to the grid's unit weights.
The properties of a grid that set $\kr$ are its effective dimension and its constant $C_0$, which give the scale, and the spread of its weights, acting through the leverage of each line.
The correlation of the weights with the topology changes $\kr$ less than the spread does, and the cell graph, which accounts for it, predicts $\kr$ only slightly more closely than the medium, which captures little of it.

\section{Exact errors, certificates and a floor}\label{sec:depth}

By \eqref{eq:kb-def}, $\Kb(\varepsilon)$ hops suffice for a deflated filter with accuracy $\varepsilon$, and
\cref{sec:law} related $\kr$, and with it this number, to the topology and the weights of the grid. A screen, however,
decides for each outage set which remaining lines are overloaded, so it needs a bound on the error of each \emph{screened
flow}, the post-outage flow computed with $\widehat{\bm\Pi}$ in place of $\bm\Pi$. This section asks how the accuracy
of a filter bounds these errors, and how many hops any message-passing model needs.

Answering these questions takes three results. The error of each screened flow must be bounded in terms of the
accuracy of the filter, by quantities that come from the filter alone, since a screen never computes $\bm\Pi$.
It must then use these bounds line by line, to decide which pairs of a line and an outage set need no
exact solve and to choose the depth for each outage set. Last, the number of hops must be bounded from below for every
message-passing model, since \eqref{eq:kb-def} shows only that $\Kb(\varepsilon)$ hops suffice.
\begin{itemize}
\item \Cref{sec:depth-nk} proves the first. It shows that the error of a spectral filter has the eigenvectors of
$\bm\Pi$ and the spectral errors as eigenvalues, and from this writes the error of the generalized LODFs exactly,
bounds it on each remaining line, and gives a form of this bound that is computed from the filter.
\item \Cref{sec:depth-cert} proves the second. It gives per-line certificates computed from the filter, and uses them
to decide each pair and to choose the depth for each outage set.
\item \Cref{sec:depth-locality} proves the third, the locality floor, for every message-passing model, linear or not.
\end{itemize}

\subsection{The exact error of the generalized LODFs}\label{sec:depth-nk}

A screen computes the generalized LODFs from the filter, $\widehat{\bm\Lambda}_{\mathcal O} = \widehat{\bm\Pi}_{\mathcal R\mathcal O}\widehat{\bm M}_{\mathcal O}^{-1}$ with $\widehat{\bm M}_{\mathcal O} = \bm I - \widehat{\bm\Pi}_{\mathcal O\mathcal O}$, and from them the screened flows
\begin{equation}\label{eq:screened}
  \Delta\widehat{\bm f}_{\mathcal R} = \bm B_{\mathcal R}^{1/2}\,\widehat{\bm\Lambda}_{\mathcal O}\,\bm g, \qquad \bm g = \bm B_{\mathcal O}^{-1/2}\bm f_{\mathcal O},
\end{equation}
where $\bm f_{\mathcal O}$ holds the flows of the intact grid on the outaged lines, which a screen computes once and exactly.
Inverting $\widehat{\bm M}_{\mathcal O}$ amplifies the error of $\widehat{\bm\Pi}$.
For a single outage, $\widehat{\bm M}_{\{k\}}$ is the approximate margin $\widehat\tau_k = 1 - \widehat\Pi_{kk}$, and a filter that overestimates $\Pi_{kk}$ by more than $\tau_k$ makes it zero or negative, so that the screened flows of a line that is not a bridge are infinite or have the wrong sign.
This subsection asks how large the error of the screened flows can be, for an outage set of any size, given the accuracy $\varepsilon$ of the filter.

The error of the filter is the matrix $\bm\Xi = \widehat{\bm\Pi} - \bm\Pi$.
Expanding \eqref{eq:deflated} in the modes and subtracting \eqref{eq:pi-modes} gives
\begin{equation}\label{eq:error-modes}
  \bm\Xi = \sum_{j=r+2}^{n}\delta_j\,\bm u_j\bm u_j^\top ,
\end{equation}
the sum that defines $\bm\Pi$ with each mode weighted by its spectral error (\cref{lem:error} in \cref{app:depth}).
Each mode thus enters the error separately, the deflated ones with no error and every other one with its spectral error, which is at most $\varepsilon$ in modulus.
Since the vectors $\bm u_j$ are orthonormal, this bound carries over to every entry, block and quadratic form of $\bm\Xi$, each bounded by $\varepsilon$ times a matching quantity of $\bm\Pi$,
\begin{equation}\label{eq:error-bounds}
  |\Xi_{\ell k}| \le \varepsilon\sqrt{\Pi_{\ell\ell}\Pi_{kk}}, \qquad
  \|\bm\Xi_{\ell\mathcal S}\|_2 \le \varepsilon\sqrt{\Pi_{\ell\ell}\|\bm\Pi_{\mathcal S\mathcal S}\|_2}, \qquad
  (1 - \varepsilon)\bm\Pi \preceq \widehat{\bm\Pi} \preceq (1 + \varepsilon)\bm\Pi,
\end{equation}
for all lines $\ell$ and $k$ and every set of lines $\mathcal S$.
With the \emph{Chebyshev filter}, whose residual is the scaled Chebyshev polynomial of \cref{lem:chebyshev}, $\varepsilon$ is the bound of that lemma, so $\Kb(\varepsilon)$ hops, the number that \cref{sec:law} predicts from the graph and its weights, put every entry of $\bm\Pi$ within $\varepsilon\sqrt{\Pi_{\ell\ell}\Pi_{kk}}$ of its exact value.

The order in \eqref{eq:error-bounds} lets a filter raise $\Pi_{kk}$ by up to $\varepsilon\Pi_{kk}$, more than $\tau_k$ on every line whose margin is below $\varepsilon\Pi_{kk}$.
If every spectral error is at most zero, the upper end of the order tightens to $\widehat{\bm\Pi} \preceq \bm\Pi$, so that $\widehat\tau_k \ge \tau_k$ on every line and $\widehat{\bm M}_{\mathcal O} \succeq \bm M_{\mathcal O}$ for every outage set.
\Cref{lem:onesided} in \cref{app:depth} builds such a \emph{one-sided filter} with $2J$ hops from the square of the Chebyshev residual of degree $J$.
Its $\varepsilon$ is about twice that of the Chebyshev filter with the same hops, so for small $\varepsilon$ it needs about $\ln(4/\varepsilon)/\ln(2/\varepsilon)$ times as many hops, less than $1.2$ times for $\varepsilon \le 10^{-2}$.

\begin{theorem}[error of the generalized LODFs]\label{thm:nk}
Assume \eqref{as:dc} to \eqref{as:nocut} for the outage set $\mathcal O$, and let $\widehat{\bm\Pi}$ be a filter \eqref{eq:deflated} with accuracy $\varepsilon < 1$ and $\widehat{\bm M}_{\mathcal O}$ nonsingular.
\begin{enumerate}[label=(\alph*), ref=(\alph*)]
  \item\label{it:nk-identity} The error of the generalized LODFs satisfies
  \begin{equation}\label{eq:nk-error}
    \bigl(\widehat{\bm\Lambda}_{\mathcal O} - \bm\Lambda_{\mathcal O}\bigr)\bm M_{\mathcal O}
    = \bm\Xi_{\mathcal R\mathcal O} + \widehat{\bm\Lambda}_{\mathcal O}\bm\Xi_{\mathcal O\mathcal O} .
  \end{equation}
  \item\label{it:nk-bound} For every remaining line $\ell \in \mathcal R$,
  \begin{equation}\label{eq:nk-bound}
    \bigl\|\widehat{\bm\Lambda}_{\ell\mathcal O} - \bm\Lambda_{\ell\mathcal O}\bigr\|_2
    \le \varepsilon\,\frac{\sqrt{\Pi_{\ell\ell}\|\bm\Pi_{\mathcal O\mathcal O}\|_2}
    + \|\widehat{\bm\Lambda}_{\ell\mathcal O}\|_2\,\|\bm\Pi_{\mathcal O\mathcal O}\|_2}
    {\lambda_1(\bm M_{\mathcal O})},
  \end{equation}
  and the error of the screened flow on $\ell$ is
  $|\Delta\widehat f_\ell - \Delta f_\ell| \le \sqrt{b_\ell}\,\|\bm g\|_2$ times the right-hand side.
  \item\label{it:nk-computable} With $\overline\Pi_{xx} = \min\{1, \widehat\Pi_{xx}/(1 - \varepsilon)\}$ for a
  line $x$ and $\gamma_{\mathcal O} = \min\{1, \|\widehat{\bm\Pi}_{\mathcal O\mathcal O}\|_2/(1 - \varepsilon)\}$,
  \begin{equation}\label{eq:nk-computable}
    \Pi_{\ell\ell} \le \overline\Pi_{\ell\ell}, \qquad
    \|\bm\Pi_{\mathcal O\mathcal O}\|_2 \le \gamma_{\mathcal O}, \qquad
    \lambda_1(\bm M_{\mathcal O}) \ge \lambda_1(\widehat{\bm M}_{\mathcal O}) - \varepsilon\gamma_{\mathcal O},
  \end{equation}
  so \eqref{eq:nk-bound} with these three substitutions is a bound computed from $\widehat{\bm\Pi}$ and
  $\varepsilon$ alone, finite whenever $\lambda_1(\widehat{\bm M}_{\mathcal O}) > \varepsilon\gamma_{\mathcal O}$.
\end{enumerate}
For the one-sided filter, $\widehat{\bm M}_{\mathcal O}$ is positive definite under \eqref{as:nocut}, so it is nonsingular.
\end{theorem}

The identity follows by multiplying out the definitions, and the bounds follow from it and \eqref{eq:error-bounds} (\pfref{thm:nk}).
Two features of \eqref{eq:nk-error} make the bound hold near bridges.
Its right-hand side contains the computed $\widehat{\bm\Lambda}_{\mathcal O}$ in place of the unknown $\bm\Lambda_{\mathcal O}$, and the exact $\bm M_{\mathcal O}$ multiplies the error from the right, so the bound divides by $\lambda_1(\bm M_{\mathcal O})$ and holds with no condition that relates the margin to $\varepsilon$.
By the criterion of \citet{guler2007island}, $\lambda_1(\bm M_{\mathcal O})$ is positive whenever $\mathcal O$ contains no cut set.
A direct perturbation of $\bm M_{\mathcal O}^{-1}$ instead divides by $\lambda_1(\bm M_{\mathcal O}) - \|\bm\Xi_{\mathcal O\mathcal O}\|_2$ and gives no bound once the error reaches $\lambda_1(\bm M_{\mathcal O})$.
For a single outage, $\lambda_1(\bm M_{\{k\}}) = \tau_k$, and \eqref{eq:nk-bound} becomes $\varepsilon(\sqrt{\Pi_{\ell\ell}\Pi_{kk}} + |\widehat\Lambda_{\ell k}|\,\Pi_{kk})/\tau_k$, so an accuracy $\varepsilon$ in $\bm\Pi$ becomes an error of order $\varepsilon/\tau_k$ in the generalized LODFs.
Its computable form is finite exactly when $\widehat\tau_k > \varepsilon\overline\Pi_{kk}$, which holds on every line whose approximate margin exceeds $\varepsilon$, and a screen computes the generalized LODFs of the other lines exactly.

\begin{figure*}
\centering
\input{tikz/sub_nk}
\caption{The error of the two filters and the check of \cref{thm:nk}. (a) The spectral errors $\delta_j$ of the
Chebyshev filter (blue) and the one-sided filter (orange) with the same $\Kb(\fixed{10^{-2}}) = \R{il-ex-k}$ hops
on the \gridS{} with $r = \R{il-ex-r}$. The deflated mode (square) has none. The dashed lines mark
$\pm\varepsilon$ of the Chebyshev filter, \R{il-ex-eps}, and the $\varepsilon$ of the one-sided filter is \R{il-ex-eps1}. (b) On the
\gridP{} with $r = \R{il-mg-r}$ and $\Kb(\fixed{10^{-2}}) = \R{il-mg-k}$ hops, for each filter, the change of the margin of each
of the \R{il-mg-lines} lines that are not bridges, divided by the $\varepsilon$ of that filter, against the exact margin
divided by the $\varepsilon$ of the Chebyshev filter. In the shaded region the approximate margin is zero or negative.
(c), (d) Outage sets of \fixed{2}, \fixed{3}, \fixed{5} and \fixed{8} lines, pooled over the \R{nk-grids} grids at the
hops each grid needs for $\varepsilon \le \fixed{10^{-2}}$, against the smallest distance between two lines of the
set, counted in lines and zero for lines that share a bus. (c) The largest error of a row of the generalized LODFs,
divided by $\varepsilon$ and by the largest row norm of the exact ones, median over the sets. (d) The largest ratio
of that error to the bound \eqref{eq:nk-bound}, median over the sets (solid) and largest (dashed).
No point exceeds one.}
\label{fig:nk}
\end{figure*}

We check \cref{thm:nk} with the one-sided filter, which lowers no margin because its spectral errors are never positive (\cref{fig:nk}(a)).
On the \gridP{} with $\Kb(\fixed{10^{-2}})$ hops, the Chebyshev filter lowers \R{il-mg-two-lower} of the margins of its \R{il-mg-lines} lines that are not bridges and makes \R{il-mg-two-nonpos} of them zero or negative, while the one-sided filter with the same hops lowers none (\cref{fig:nk}(b)).
With the one-sided filter, the computable form of \eqref{eq:nk-bound} is finite on all but \R{il-mg-nocert} of these lines.

We compared the generalized LODFs of this filter with the exact ones on all \R{nk-grids} grids, at the hops each grid needs for $\varepsilon \le \fixed{10^{-1}}$, $\fixed{10^{-2}}$ and $\fixed{10^{-3}}$.
On each grid we took outage sets of \fixed{2}, \fixed{3}, \fixed{5} and \fixed{8} lines, each line at a chosen distance from the nearest other line of the set, and left out the sets that contain a cut set, which \eqref{as:nocut} excludes.
On the remaining \R{nk-checks} sets, counted once for each accuracy, no bound of \cref{thm:nk} is exceeded, neither \eqref{eq:nk-bound}, nor its computable form, nor the bound on the screened flows.
The largest ratio of an error to its bound is \R{nk-ratio-max}, and at $\varepsilon \le \fixed{10^{-2}}$ the median ratio lies between \R{nk-ratio-med-min} and \R{nk-ratio-med-max} at every distance and every size of the set (\cref{fig:nk}(d)), so the bound is attained almost exactly in the worst case and is about three times the error for a typical set.

The error grows with the size of the set and barely with the closeness of its lines (\cref{fig:nk}(c)).
The outage set enters \eqref{eq:nk-bound} only through $\lambda_1(\bm M_{\mathcal O})$, since the accuracy of the filter does not depend on which lines fail and $\bm M_{\mathcal O}$ is inverted exactly, and on the grids $1/\lambda_1(\bm M_{\mathcal O})$ grows in the same way (\cref{app:depth}).
\Citet{cremer2025polynomial} instead approximates the combination of the outages by truncated Taylor series and finds his error largest when the outaged lines are close, so he does not recommend his approximation for lines fewer than three lines apart.

An accuracy $\varepsilon$ of the filter thus bounds the error of every screened flow, for an outage set of any size, with a bound that divides by $\lambda_1(\bm M_{\mathcal O})$, which for a single outage is its margin.
The bound has a form computed from the filter, is never exceeded on the grids, and is about three times the error for a typical set.

\subsection{Per-line certificates}\label{sec:depth-cert}

\Cref{thm:nk} bounds the error of the screened flows in terms of $\|\bm g\|_2$, so its bound is the same for every vector $\bm g$ of a given norm, while a screen has one $\bm g$ for each outage set.
It must decide, for each pair of a remaining line and an outage set, whether the post-outage flow on the line exceeds its rating, and choose for each outage set how many hops the filter needs.
This subsection asks how a screen can decide each pair from the filter alone, and how many hops an outage set needs before all its pairs are decided.

Fix an outage set $\mathcal O$ and write $\bm y = \bm M_{\mathcal O}^{-1}\bm g$ and $\widehat{\bm y} = \widehat{\bm M}_{\mathcal O}^{-1}\bm g$.
By \eqref{eq:glodf} and \eqref{eq:screened}, the exact and screened flow changes on a remaining line $\ell$ are $\Delta f_\ell = \sqrt{b_\ell}\,\bm\Pi_{\ell\mathcal O}\bm y$ and $\Delta\widehat f_\ell = \sqrt{b_\ell}\,\widehat{\bm\Pi}_{\ell\mathcal O}\widehat{\bm y}$.
A \emph{certificate} is a bound on $|\Delta\widehat f_\ell - \Delta f_\ell|$ that a screen computes from the filter, $\varepsilon$ and $\bm g$ alone.
Both certificates below use $\widehat{\bm y}$ in their first term, where \cref{thm:nk} uses $\|\bm g\|_2/\lambda_1(\bm M_{\mathcal O})$, the largest value of $\|\bm y\|_2$ for a vector $\bm g$ of that norm.
Both assume $\|\widehat{\bm\Pi}_{\mathcal O\mathcal O}\|_2 < 1 - \varepsilon$, so that the quantity $\gamma_{\mathcal O}$ of \cref{thm:nk}\ref{it:nk-computable} equals $\|\widehat{\bm\Pi}_{\mathcal O\mathcal O}\|_2/(1 - \varepsilon) < 1$.

\begin{proposition}[a product certificate]\label{prop:3c}
Assume \eqref{as:dc} to \eqref{as:nocut} for the outage set $\mathcal O$, and let $\widehat{\bm\Pi}$ be a filter \eqref{eq:deflated} with accuracy $\varepsilon < 1$. If $\|\widehat{\bm\Pi}_{\mathcal O\mathcal O}\|_2 < 1 - \varepsilon$, then every remaining line $\ell$ satisfies
\begin{equation}\label{eq:cert-c}
  |\Delta\widehat f_\ell - \Delta f_\ell| \le \varepsilon\sqrt{b_\ell\Pi_{\ell\ell}}\;\chi_{\mathcal O},
  \qquad
  \chi_{\mathcal O} = \sqrt{\frac{\widehat{\bm y}^\top\widehat{\bm\Pi}_{\mathcal O\mathcal O}\widehat{\bm y}}{1 - \varepsilon}}
  + \frac{\gamma_{\mathcal O}^{3/2}\|\bm g\|_2}{(1 - \|\widehat{\bm\Pi}_{\mathcal O\mathcal O}\|_2)(1 - \gamma_{\mathcal O})} .
\end{equation}
\end{proposition}

With $\Pi_{\ell\ell} \le 1$, the certificate \eqref{eq:cert-c} (\pfref{prop:3c}) is computed from the filter alone, as the product of one number per line, $\sqrt{b_\ell}$, and one number per outage set, $\chi_{\mathcal O}$, which a screen computes with one small eigenvalue problem and one small solve per set.
Its proof replaces each entry $\Xi_{\ell k}$ by a bound that does not depend on $\ell$, so the certificate is the same on every line up to the factor $\sqrt{b_\ell}$, whether the line lies near the outage or far from it.
The second certificate keeps the generalized LODFs of line $\ell$ computed from the filter.

\begin{proposition}[a certificate that keeps the generalized LODFs]\label{prop:3d}
Under the assumptions of \cref{prop:3c}, let $\bar g = \|\bm g\|_2/(1 - \gamma_{\mathcal O})$, and $\overline\Pi_{kk} =
\min\{1, \widehat\Pi_{kk}/(1 - \varepsilon)\}$ as in \cref{thm:nk}. Then every remaining line $\ell$ satisfies
\begin{equation}\label{eq:cert-d}
  |\Delta\widehat f_\ell - \Delta f_\ell| \le \varepsilon\sqrt{b_\ell}\Bigl[\,\sum_{k \in \mathcal O}
  \overline\Pi_{kk}^{1/2}|\widehat y_k| + \gamma_{\mathcal O}\bar g\,\|\widehat{\bm\Lambda}_{\ell\mathcal O}\|_2
  + \frac{\varepsilon\gamma_{\mathcal O}\bar g}{1 - \|\widehat{\bm\Pi}_{\mathcal O\mathcal O}\|_2}
  \Bigl(\sum_{k \in \mathcal O}\overline\Pi_{kk}\Bigr)^{1/2}\Bigr].
\end{equation}
\end{proposition}

The middle term of \eqref{eq:cert-d} is proportional to the norm of $\widehat{\bm\Lambda}_{\ell\mathcal O}$, so it is small on every line whose screened flow depends little on the flows of the outaged lines.
\Cref{lem:third} in \cref{app:depth} sharpens the two terms that contain $\bar g$.

\begin{figure}
\centering
\input{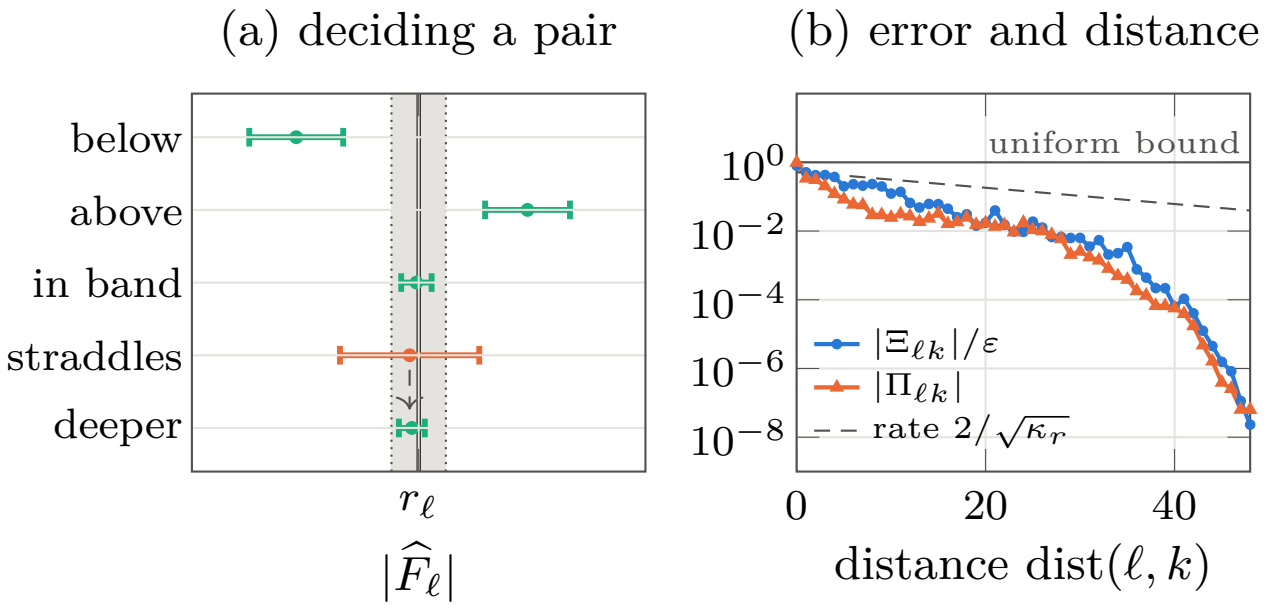}
\caption{When a certificate decides a pair, and how the filter error falls with distance. (a) A schematic of the rule
\eqref{eq:decided}, with positions chosen for illustration. Each bar is the interval $|\widehat F_\ell| \pm E_\ell$
around a screened post-outage flow (dot), the black line is the rating $r_\ell$, and the grey strip is the band from
$(1 - \beta) r_\ell$ to $(1 + \beta) r_\ell$. The three upper pairs are decided; the fourth straddles the rating outside
the band, and the screen of \cref{prop:adaptive} computes it again with more hops, after which its interval lies inside
the band. (b) On the synthetic ACTIVSg grid of \R{il-dc-n} buses, with $r = \fixed{0.5\%}$ of the buses deflated and the
Chebyshev filter with $\Kb(\fixed{10^{-3}}) = \R{il-dc-k}$ hops, the largest error $|\Xi_{\ell k}|/\varepsilon$ and the
largest exact sensitivity $|\Pi_{\ell k}|$ against the distance $\dist(\ell, k)$, over the pairs of a rated line $\ell$
and a line $k$ of the outage sets of the screening experiments. The proof of \cref{prop:3c} bounds every
$|\Xi_{\ell k}|/\varepsilon$ by one (grey), and the dashed line falls at the Chebyshev rate $2/\sqrt{\kr} =
\R{il-dc-cheb}$ per hop on a natural-log scale. The largest error falls by \R{il-dc-rate} per hop, as fast as the
largest sensitivity, so the bound is loose on lines far from the outage.}
\label{fig:cert}
\end{figure}

To turn a certificate into a decision, we fix for each remaining line a \emph{rating} $r_\ell > 0$, and a \emph{band} of relative width $\beta \in (0, 1)$ around the ratings.
The screened post-outage flow on $\ell$ is $\widehat F_\ell = f_\ell + \Delta\widehat f_\ell$, with $f_\ell$ the exact flow of the intact grid, and, given a certificate $E_\ell$, the pair of $\ell$ and $\mathcal O$ is \emph{decided} when
\begin{equation}\label{eq:decided}
  |\widehat F_\ell| + E_\ell \le r_\ell, \qquad\text{or}\qquad |\widehat F_\ell| - E_\ell > r_\ell, \qquad\text{or}\qquad
  (1 - \beta)r_\ell \le |\widehat F_\ell| - E_\ell \ \text{and}\ |\widehat F_\ell| + E_\ell \le (1 + \beta)r_\ell ,
\end{equation}
that is, when the interval $|\widehat F_\ell| \pm E_\ell$ lies on one side of the rating or inside the band (\cref{fig:cert}(a)).
Since the certificates come from the filter alone, a screen can use them to choose the depth of each outage set instead of fixing $\varepsilon$ in advance. It starts shallow and goes deeper only on the sets it cannot yet decide, those with a pair whose interval contains the rating and reaches outside the band (\cref{fig:cert}(a)).

\begin{proposition}[a depth chosen by the certificate]\label{prop:adaptive}
Assume \eqref{as:dc} to \eqref{as:nocut} for the outage set $\mathcal O$, and let $\varepsilon_1 > \varepsilon_2 >
\dots$ be accuracies in $(0, 1)$. At step $i = 1, 2, \dots$, compute the screened flows from the Chebyshev filter with
$\Kb(\varepsilon_i)$ hops, take $E_\ell$ from \eqref{eq:cert-d} with $\varepsilon = \varepsilon_i$ when the
assumptions of \cref{prop:3c} hold and $E_\ell = \infty$ otherwise, and stop at the first step at which every
remaining line is decided.
\begin{enumerate}[label=(\alph*), ref=(\alph*)]
  \item\label{it:ad-correct} On a pair decided by the first or second condition of \eqref{eq:decided}, the exact
  post-outage flow is within the rating exactly when the screened flow is; on a pair decided by the third, the exact
  flow lies within $\beta r_\ell$ of the rating.
  \item\label{it:ad-when} At every step, a pair is decided if $2E_\ell < \bigl||F_\ell| - r_\ell\bigr|$ or $2E_\ell
  \le \beta r_\ell$, where $F_\ell$ is the exact post-outage flow.
  \item\label{it:ad-stop} If $\varepsilon_i \to 0$, the screen stops after finitely many steps: there is an
  $\varepsilon^\star > 0$, depending on $\mathcal O$, the ratings and $\beta$ but not on the steps, such that it
  stops at the latest at the first step with $\varepsilon_i \le \varepsilon^\star$.
\end{enumerate}
The same holds with \eqref{eq:cert-c}, or with \eqref{eq:cert-d} sharpened by \cref{lem:third}\ref{it:third-y},
in place of \eqref{eq:cert-d}.
\end{proposition}

By \cref{prop:adaptive}\ref{it:ad-correct} and \ref{it:ad-stop}, a screen that chooses its depth in this way makes no wrong decision outside the band and needs a finite depth for every outage set that does not island the grid.
The proposition does not bound $\varepsilon^\star$, which depends on how close the flows run to their ratings, so a practical screen stops at a last accuracy and solves the sets still undecided there exactly.

Two parts of this screen are known, and what is new is how they are joined.
Turitsyn and Kaplunovich \citep{turitsyn2012n2,kaplunovich2016n2} bound the flow after a pair of outages by the distribution factors of single outages, prune the pairs that cannot overload a line, and leave the rest to direct analysis; their bound needs the full matrix of single-outage factors.
Stopping an iterative method once a computable bound on its error is small enough is a common use of a posteriori bounds, such as those of \citet{chen2022lanczos} for Lanczos approximations of matrix functions.
Here the certificate comes from the filter itself, so the computation that screens an outage set also gives the number of hops the set needs.

We checked both certificates against exact post-outage flows on the \R{ct-grids} grids of the screening experiments of \cref{sec:exp}, with the Chebyshev filter at several accuracies and for outages of one, two and three lines.
The number of pairs of a line and an outage set that exceed their certificate is \R{ct-invalid} for \cref{prop:3c} and \R{cd-invalid} for \cref{prop:3d}.
The worst pair of each grid reaches between \R{ct-worst-min} and \R{ct-worst-max} of its certificate \eqref{eq:cert-c}, so this certificate is attained within a factor of three in the worst case.
The median pair reaches between \R{ct-med-min} and \R{ct-med-max} of it, and less on larger grids (Spearman correlation $\R{ct-med-rho}$ with the number of buses), which have more lines far from the outage.
On those lines the error is far below the certificate.
The proof of \cref{prop:3c} bounds $|\Xi_{\ell k}|$ by $\varepsilon$ at every distance, while on the synthetic ACTIVSg grid of \R{il-dc-n} buses the largest $|\Xi_{\ell k}|$ at a given distance falls by \R{il-dc-rate} per hop on a natural-log scale, as fast as the largest exact sensitivity $|\Pi_{\ell k}|$ (\cref{fig:cert}(b)).

A screen can thus decide every pair of a line and an outage set from the filter alone, with no wrong decision outside the band, and choose for each outage set the hops it needs, a finite number for every set that does not island the grid.
How many exact solves the certificates leave depends on the ratings, and \cref{sec:exp} measures it.

\subsection{The locality floor}\label{sec:depth-locality}

By \eqref{eq:kb-def}, $\Kb(\varepsilon)$ hops suffice for a deflated filter with accuracy $\varepsilon$, and \cref{sec:depth-nk,sec:depth-cert} turn that accuracy into a bound on each screened flow.
None of these results says how many hops a filter, or any other model, needs.
\Cref{sec:filters} observed that the output on a line of a network with $K - 1$ updates does not depend on the injections at buses more than $K - 1$ lines from both ends of the line, while the exact flow does.
This subsection turns that observation into a lower bound on the hops of every message-passing model, linear or not, and compares it with the hops a filter needs on the grids.

The theorem makes the models of \cref{sec:filters} precise and compares the output of a model on a line $\ell$ with the exact flow $f_\ell(\bm p) = (\bm\Psi\bm p)_\ell$ for a balanced injection $\bm p$.

\begin{theorem}[locality floor]\label{thm:locality}
Assume \eqref{as:dc} and \eqref{as:positive}. Let $\mathcal F$ be a message-passing model with $K - 1$ layers, and so of depth $K$, in which the initial state of each bus is a function of its injection and of fixed
features that do not depend on $\bm p$, each layer updates the state of each bus from its own state, the states of its
neighbours and fixed features of the connecting lines, and $\mathcal F_\ell(\bm p)$ is a function of the final states
of the two endpoints of $\ell$. Then for every pair of lines with $\dist(\ell, k) \ge K$, every balanced injection
$\bm p$ and every real $t$,
\begin{equation}\label{eq:locality}
  \max\bigl\{|\mathcal F_\ell(\bm p) - f_\ell(\bm p)|,\ |\mathcal F_\ell(\bm p + t\bm c_k) - f_\ell(\bm p + t\bm c_k)|\bigr\}
  \ge \tfrac12|t|\sqrt{b_\ell/b_k}\,|\Pi_{\ell k}| .
\end{equation}
\end{theorem}

\begin{figure*}
\centering
\input{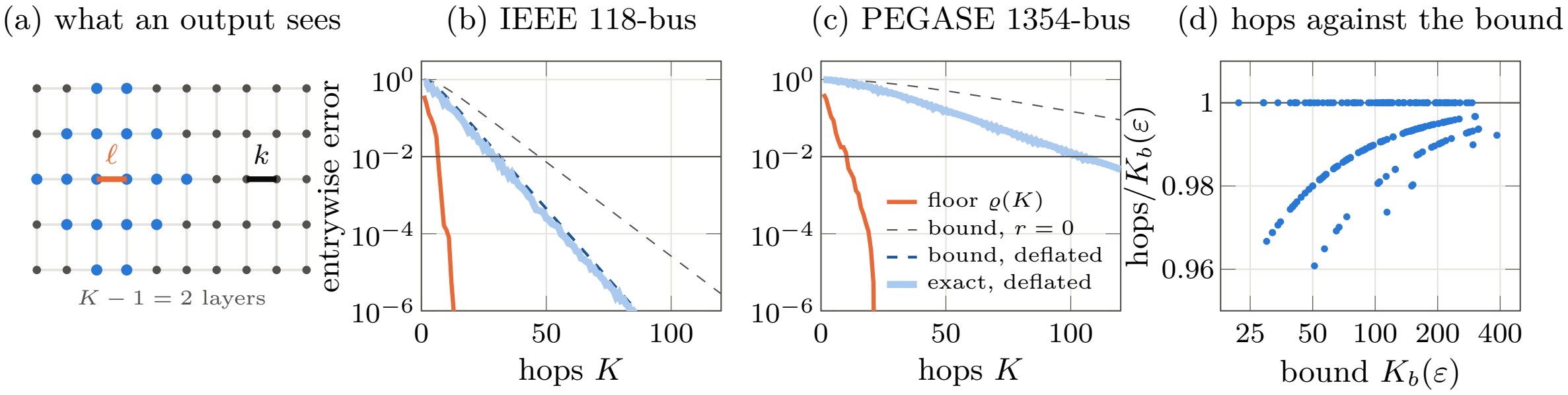}
\caption{The locality floor against the hops a filter needs. (a) The argument of \cref{thm:locality} on a small
lattice. After $K - 1$ layers, the output on line $\ell$ (orange) depends only on the injections at the buses within
$K - 1$ lines of its endpoints (blue), so it cannot see a transfer across line $k$. (b), (c) The largest entrywise
error against the hops $K$ on two grids. The floor $\varrho(K)$ of \eqref{eq:floor} (orange) is the accuracy that no
filter with $K$ hops and no deflated modes can beat, and the grey dashed curve is the Chebyshev bound for $r = 0$,
which bounds the floor from above. The blue curves are the bound (dashed) and the exact error (solid) of the Chebyshev
filter with $r = \fixed{0.5\%}$ of the buses deflated, whose deflated part sees the whole grid, so that the floor
bounds only its polynomial part. The thin line marks $10^{-2}$. (d) For each of the \R{dt-rows} pairs of a grid and a
rank, $r = \fixed{0.5\%}$ and \fixed{1\%} of the buses, and for $\varepsilon = 10^{-2}$, $10^{-3}$ and $10^{-4}$, the
hops the deflated Chebyshev filter needs before the relative error of the column of $\bm\Pi$ of each of \fixed{128}
sampled lines is below $\varepsilon$, divided by $\Kb(\varepsilon)$. The filter needs nearly all of its bound, far more hops
than the floor.}
\label{fig:locality}
\end{figure*}

\Pfref{thm:locality} carries the induction behind \cref{lem:locality} over to nonlinear updates.
A transfer $t\bm c_k$ across a line $k$ at distance $K$ or more leaves the output on $\ell$ unchanged (\cref{fig:locality}(a)), while it changes the exact flow on $\ell$ by $t\sqrt{b_\ell/b_k}\,\Pi_{\ell k}$, so at one of the two injections the error is at least half that change.
For a filter with $K$ hops and no deflated modes, \cref{lem:locality} gives $\widehat\Pi_{\ell k} = 0$ on the same pairs, so
\begin{equation}\label{eq:floor}
  \max_{\ell, k}|\widehat\Pi_{\ell k} - \Pi_{\ell k}| \ge \varrho(K),
  \qquad \varrho(K) = \max_{\dist(\ell, k) \ge K}|\Pi_{\ell k}| ,
\end{equation}
and no such filter reaches an entrywise accuracy below the \emph{locality floor} $\varrho(K)$.
The floor depends on $\bm\Pi$ alone, so $\kr$, which sets $\Kb(\varepsilon)$, does not enter it.
An argument of \citet[Proposition~2.2]{demko1984decay} for the inverse of a banded matrix bounds the floor from above.
The Chebyshev filter with $K$ hops and no deflated modes is zero on every pair at distance $K$ or more, so its error there is $|\Pi_{\ell k}|$, which \cref{lem:error}\ref{it:err-entry} bounds by the accuracy of the filter.
The floor therefore never exceeds that accuracy, and the exact sensitivities decay at least geometrically with the distance between lines (\cref{cor:reach} in \cref{app:depth}).
The floor does not cover the deflated part of \eqref{eq:deflated}, whose $r$ inner products over the whole grid see the injection at every bus, so \cref{thm:locality} applies only to the polynomial part of a deflated filter.

\citet{loukas2019depth} takes the same induction from distributed computing, where it says that a network sees at each node only the neighbourhood whose radius is its depth, the receptive field of the node.
From it, \citet[Corollary~3.1]{loukas2019depth} concludes that a message-passing network with distinct identifiers at the nodes, unbounded width and at least as many layers as the diameter of the graph can compute any computable function of the graph and its features.
Identifiers are fixed features in the sense of \cref{thm:locality}, so such networks are covered by it, and the two results bound the depth from opposite sides.
At the diameter, locality no longer keeps a nonlinear model from computing the flows, and \cref{thm:locality} says nothing there.

We computed the floor from the exact $\bm\Pi$ and compared it with the error of the Chebyshev filter with $r = \fixed{0.5\%}$ of the buses deflated, and with the bound on that error (\cref{fig:locality}(b), (c)).
On the \gridS{}, the floor reaches $10^{-2}$ at \R{il-fl-s-floor} hops, the largest entrywise error of the filter at \R{il-fl-s-actual} hops, and its bound at \R{il-fl-s-chebad} hops; on the \gridP{} the three numbers are \R{il-fl-p-floor}, \R{il-fl-p-actual} and \R{il-fl-p-chebad}.
On \R{bd-grids} grids with up to \R{bd-nmax} buses, the floor reaches $10^{-2}$ at between \R{bd-floor-min} and \R{bd-floor-max} hops; on the grids with more than \fixed{4000} lines the maximum in \eqref{eq:floor} runs over \R{bd-sample} sampled lines, which can only lower it.
The floor is this low because $|\Pi_{\ell k}|$ falls quickly with the distance between lines, as \citet{strake2019nonlocal} found for the outage factors $\Pi_{\ell k}/\tau_k$, whose decay they relate to the field of an electrical dipole.
The filter, by contrast, needs nearly all of its bound on every grid.
For each of \R{dt-rows} pairs of a grid and a rank, $r = \fixed{0.5\%}$ and \fixed{1\%} of the buses, we sampled \fixed{128} lines and counted the hops the deflated Chebyshev filter needs before the relative $\ell_2$ error of the column of $\bm\Pi$ of every sampled line is below $\varepsilon$.
At $\varepsilon = 10^{-2}$, $10^{-3}$ and $10^{-4}$, this count is $\Kb(\varepsilon)$ or at most \R{dt-diff-max} hops fewer, and never below \R{dt-ratio-min} of $\Kb(\varepsilon)$ (\cref{fig:locality}(d)), so $\Kb(\varepsilon)$ is the depth the filter needs.

The accuracy of a filter thus bounds the error of every screened flow, exactly by \cref{thm:nk} and line by line by certificates that also choose the depth of each outage set, and the depth itself lies between two bounds.
Every message-passing model, linear or not and trained or not, needs at least the hops over which the exact sensitivities stay above the target accuracy, and the filter needs nearly all of $\Kb(\varepsilon)$, which \cref{sec:law} predicts from the topology and the weights of the grid.
The two bounds are far apart, since at $10^{-2}$ the floor lies between \R{bd-floor-min} and \R{bd-floor-max} hops on the grids we checked, while the filter needs between \R{dt-hops-min-e2} and \R{dt-hops-max-e2}.
\Cref{thm:locality} does not say whether any local model comes near the floor, and \cref{sec:exp} measures where trained networks fall between the two.

\section{Experiments: trained networks, screening and AC power flow}\label{sec:exp}

\Cref{sec:law} related $\kr$ to the topology and the weights of a grid, and with it the $\Kb(\varepsilon)$ hops
that suffice for a filter with accuracy $\varepsilon$. \Cref{sec:depth} showed that the filter needs nearly all of
these hops and that every message-passing model needs at least the hops set by the locality floor. Two questions
remain before this depth can be used. Nothing proved says where a trained nonlinear network falls between the floor
and $\Kb(\varepsilon)$. The depth also depends on the accuracy, which the sections above leave free. This section
answers both questions by experiment.

Answering them takes three experiments. A network that contains the filter must be trained at depths around
$\Kb(\varepsilon)$, to see whether training lowers the depth. A DC screen must be run with the filter in place of
exact solves, to find which accuracy its decisions need and whether that accuracy follows $\kr$. Last, the screen and
the trained networks must be scored against AC power flow, since the DC model is itself an approximation and the error
of the filter matters only while it is comparable with the error of the DC model.
\begin{itemize}
\item \Cref{sec:exp-gnn} trains the network and compares the depth it needs with $\Kb(\varepsilon)$ and with the
depths of published networks for power flow.
\item \Cref{sec:exp-screen} finds the accuracy the DC screen needs on each grid and counts the exact solves that the
certificates of \cref{sec:depth-cert} leave.
\item \Cref{sec:exp-ac} finds the accuracy from which the error of the DC model outweighs the error of the filter,
and with it the depth a screen needs.
\end{itemize}

\subsection{Trained networks and the depth}\label{sec:exp-gnn}

This subsection asks whether training lets a message-passing network reach a given accuracy with fewer hops than the
filter. By \cref{lem:chebyshev}, a network that can carry out the deflated Chebyshev iteration reaches accuracy
$\varepsilon$ with $\Kb(\varepsilon)$ hops, and by \cref{thm:locality} no message-passing model on the operator
without deflation can beat the locality floor, which lies far below $\Kb(\varepsilon)$ on our grids. A trained
nonlinear network is not a polynomial in $\bm A$, so neither result says how far below $\Kb(\varepsilon)$ it can go.

The task is the one the filter solves. Given a line $\ell$, the network computes $\bm A^+\widetilde{\bm C}\bm e_\ell$,
from which the column of $\bm\Pi$ of line $\ell$ follows (\cref{lem:scaling}), with the $r = \fixed{0.5\%}$ of $n$
smoothest modes applied exactly, as in \eqref{eq:deflated}. Its error is the relative $\ell_2$ error of this column,
the error of \cref{fig:locality}(d), on the worst and on the median of \fixed{128} lines held out from training. The
network is a residual message-passing network. Each layer multiplies the state by $\bm A$ once, which is one hop, and
adds to it a linear map of the state, the product and the input, and the output of a perceptron, shared by all layers,
whose inputs also include fixed features of each bus. The linear part alone can carry out the Chebyshev iteration, so the network
contains the filter with the same number of hops. We start it either at the filter, with the output of the perceptron
set to zero, which we call \emph{warm}, or from small random weights, which we call \emph{cold}, and train it at
\fixed{0.1} to \fixed{1.25} times $\Kb(10^{-2})$ hops. We use \R{tn-grids} grids from six of the seven sources of
\cref{sec:grids}, every source but the \gridS{}, which has too few lines to train on. They include the grids with the
smallest and the largest $\kr$ of the whole set, \R{gt-kappa-min} and \R{gt-kappa-max}, and their $\Kb(10^{-2})$ runs
from \R{tn-kb-min} to \R{tn-kb-max} hops.

\begin{figure*}
\centering
\input{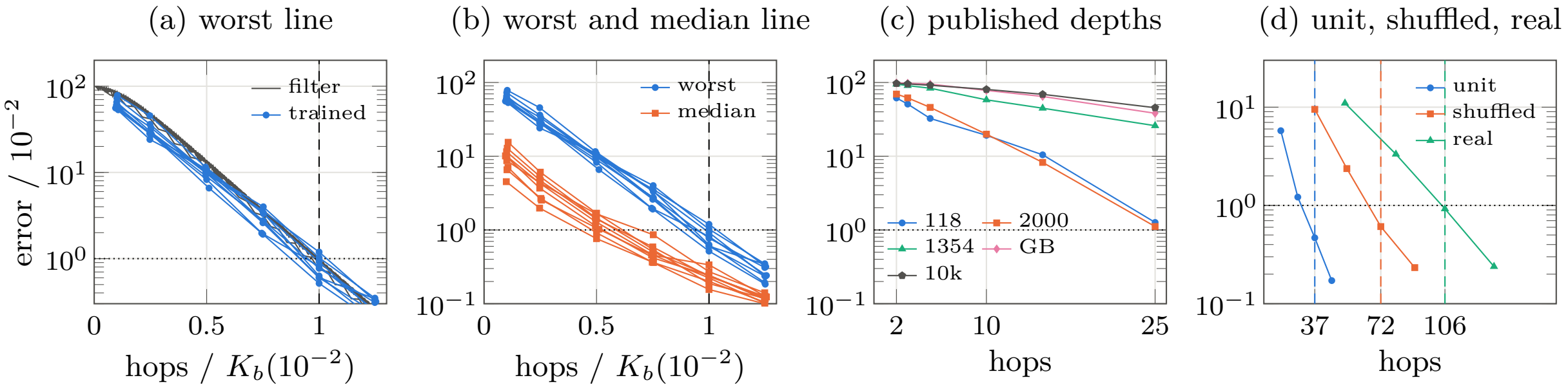}
\caption{The trained network against the depth. All errors are worst or median test errors divided by the target
$10^{-2}$, so that the dotted lines mark the target. (a) The worst error on each of the \R{tn-grids} grids against the
hops as a multiple of $\Kb(10^{-2})$, for the network started warm (blue, one line per grid) and for the deflated
Chebyshev filter (grey). The dashed line is $\Kb(10^{-2})$, from which \cref{lem:chebyshev} puts every grey line below
the target. (b) The worst and the median error of the same networks. (c) The worst error of the network started warm
at the depths of published networks for power flow, on the \gridS{}, \ident{ACTIVSg2000}, the
\gridP{}, the GB network and \ident{ACTIVSg10k}. (d) The worst error on the \gridP{} with unit, shuffled and real line
weights; the dashed lines mark the $\Kb(10^{-2})$ of each weighting.}
\label{fig:trained}
\end{figure*}

Started warm, the network first reaches $10^{-2}$ on the worst test line at $\Kb(10^{-2})$ hops on \R{tn-hit-kb-n} of
the \R{tn-grids} grids, the depth at which the filter reaches it, and at $1.25\,\Kb$ on the other two, to the
resolution of the depths we ran (\cref{fig:trained}(a); \cref{tab:trained-depth} in \cref{app:exp} lists every grid).
At $0.75\,\Kb$ its worst error is \R{tn-w75-min} to \R{tn-w75-max}, and at $\Kb$ it is \R{tn-wkb-ratio-min} to
\R{tn-wkb-ratio-max} times the error of the filter. The bound of \eqref{eq:kb-def} falls by a fixed factor
per hop, and at that rate the largest of these gains, a factor of \R{tn-wkb-ratio-min}, is worth at most
\R{tn-wkb-frac-max}\% of $\Kb$. A single
run could be unlucky, so we also trained the warm network at $0.75\,\Kb$ and $\Kb$ in \R{tn-cfgs} variants, which
differ in the loss, in the random start of the perceptron and in whether each layer has its own. The best variant
reaches $10^{-2}$ at $\Kb$ on every grid, the two above included, and no variant reaches it at $0.75\,\Kb$ on any grid.

Training does improve the typical line. At $\Kb$ the median error of the network is \R{tn-med-gain-min} to
\R{tn-med-gain-max} times below that of the filter (\cref{fig:trained}(b)), so a network judged by its median error can
look accurate at a depth where the worst line, which decides a screen, is still above the target. Started cold, the
network does not reach $10^{-2}$ at any depth we ran, and the lowest of its worst errors is \R{tn-cold-best-min} to
\R{tn-cold-best-max}. It contains the filter, so this is a failure of the optimization, which says nothing about the
depth. Nor does training replace deflation. On \ident{ACTIVSg2000}, the same network on the operator without deflation,
where the smooth modes must travel by message passing, has \R{tp-ratio-at-kb} times the worst error of the deflated
network at its depth of \R{tp-kb-defl} hops, and needs \R{tp-hit-ratio} times as many hops to reach $10^{-2}$.

If a trained network needs $\Kb$ hops, each factor of \eqref{eq:law-factors} should move its depth as it moves $\Kb$. We
trained the same network, started warm, on the \gridP{} and on \ident{ACTIVSg2000} with unit weights and with the
shuffled weights $\bm w^{\mathrm{sh}}$ of \cref{sec:law-factors}, each at multiples of its own $\Kb(10^{-2})$. On the
\gridP{}, $\Kb(10^{-2})$ is \R{tw-kb-pegase1354-unit} hops with unit weights, \R{tw-kb-pegase1354-shuffle} with
shuffled weights and \R{tw-kb-pegase1354-base} with the real ones, and on \ident{ACTIVSg2000} it is
\R{tw-kb-activsg2000-unit}, \R{tw-kb-activsg2000-shuffle} and \R{tw-kb-activsg2000-base} hops. On all \R{tw-n-new} new
weightings the network first reaches $10^{-2}$ at its own $\Kb$ (\cref{fig:trained}(d)). The depth a trained network
needs therefore moves with each factor of $\kr$, in either direction, since on \ident{ACTIVSg2000} the correlation of
the weights with the topology lowers it from \R{tw-kb-activsg2000-shuffle} to \R{tw-kb-activsg2000-base} hops. A depth
chosen from the topology alone would be about a third of what the \gridP{} needs.

Networks for power flow are usually much shallower than $\Kb$. Counted in products with the operator, PowerFlowNet
\citep{lin2023powerflownet}, the tuned networks of the PF$\Delta$ benchmark \citep{rivera2025pfdelta} and the networks
that \citet{clerici2026benchmarking} found best have between two and about twenty-five hops. We trained our network at
\R{pd-hops-min} to \R{pd-hops-max} hops on \R{pd-grids} grids, which shows what these depths allow a network that
contains the filter and says nothing about the published networks themselves. At ten hops its worst error is
\R{pd-w10-min} to \R{pd-w10-max}, \R{pd-r10-min} to \R{pd-r10-max} times its median. At \R{pd-hops-max} hops the worst
error is close to $10^{-2}$ only on \ident{ACTIVSg2000} and the \gridS{}, whose $\Kb(10^{-2})$ is
\R{pd-kb-near-min} and \R{pd-kb-near-max} hops, and \R{pd-w-hi-far-min} to \R{pd-w-hi-far-max} on the other three,
whose $\Kb(10^{-2})$ is \R{pd-kb-far-min} to \R{pd-kb-far-max} hops (\cref{fig:trained}(c)).

These runs measure the depth that one architecture needs, and do not prove it. A network that fails at a smaller depth
may have failed to train, and a network with features at the buses could in principle apply a different polynomial at
each bus, which nothing here rules out. The warm start keeps every run at least as good as the filter on the lines
held out for validation, and the best of the variants still needs $\Kb$. Within these limits a trained network needs
the upper of the two bounds of \cref{sec:depth}, $\Kb(\varepsilon)$ hops, as the filter does, so the depth that
\cref{sec:law} predicts from the topology and the weights is also the depth of the trained network, and what remains
open is the accuracy $\varepsilon$.

\subsection{The accuracy a screen needs}\label{sec:exp-screen}

Every depth so far was computed for the accuracy $10^{-2}$, which nothing in the sections above requires. This
subsection asks which accuracy the decisions of a DC contingency screen need when the filter replaces its exact solves,
and whether that accuracy follows $\kr$. If it did, a grid with a large $\kr$ would need a tighter accuracy as well as
more hops for each accuracy, so its depth would grow with $\kr$ faster than $\Kb(\varepsilon)$ at a fixed
$\varepsilon$ does.
\Cref{prop:adaptive} guarantees that a screen whose certificates decide every pair makes no wrong decision outside the
band, but it does not bound the accuracy at which they decide, and nothing proved says how the accuracy a screen
needs depends on the grid.

We use the long-term ratings (\ident{RATE\_A}) of the MATPOWER case files \citep{zimmerman2011matpower}, which
\R{sc-grids} of our grids carry. On \R{sc-bad} of them the dispatch stored in the file already overloads between
\R{sc-bad-over-min}\% and \R{sc-bad-over-max}\% of the rated lines before any outage, so a screen there would judge a
dispatch that is already insecure, and we report every result below on the other \R{sc-sane}. On each grid we draw
four kinds of outage set: \fixed{256} single lines that are not bridges, \fixed{128} pairs of lines that share a bus,
\fixed{128} random pairs, and \fixed{64} triples of a line and two lines that share a bus with it. The screened flows
of \eqref{eq:screened} come from the filter with $r = \fixed{0.5\%}$ of $n$ and $\Kb(\varepsilon)$ hops, for
$\varepsilon$ from \fixed{0.3} down to \fixed{$10^{-4}$}, and the exact flows from \eqref{eq:glodf}. The monitored
lines of an outage set are the rated lines within their rating before the outage, less the outaged lines and the
bridges, whose flows no outage that keeps the grid connected changes. A pair of a monitored line and an outage set is
a \emph{miss} when the exact post-outage flow exceeds the rating and the screened flow does not, and a \emph{false
alarm} in the opposite case. We count only those outside the band of \eqref{eq:decided} with $\beta = \fixed{2\%}$,
since a screen would check a flow that close to its rating again in any case. The accuracy a grid \emph{needs} is the
loosest $\varepsilon$ we tested from which every tighter one gives a \emph{clean} screen, one with no such miss and no
such false alarm, over the four kinds of outage set together.

\begin{figure*}
\centering
\input{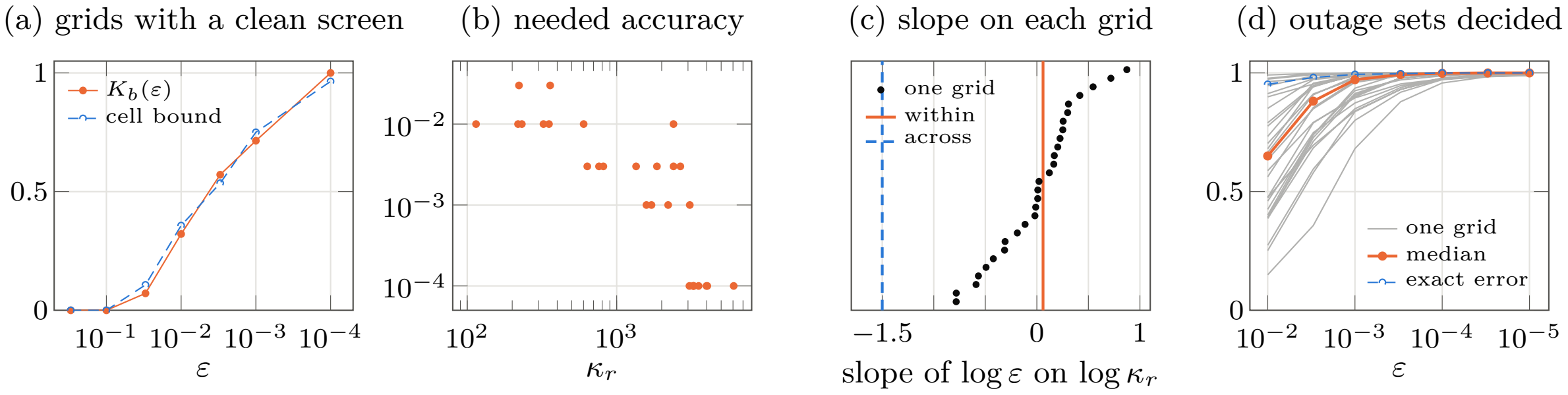}
\caption{The accuracy a DC screen needs, on the \R{sc-sane} grids with line ratings. (a) The share of grids on which
the screen has no miss and no false alarm outside the band at the accuracy $\varepsilon$ and at every tighter one we
tested, with the filter at $\Kb(\varepsilon)$ hops (orange) and at the depth from the cell bound (blue). (b) The
accuracy each grid needs against its $\kr$, with tighter accuracy downward. (c) The slope of the logarithm of the
needed accuracy against that of $\kr$ when the number of deflated modes changes on one grid alone, one point per
grid, sorted. The solid line is the slope fitted with a separate intercept for each grid and the dashed line the slope across grids
of (b). (d) The share of the outage sets of each grid that the certificate of \cref{prop:3d} decides by
$\Kb(\varepsilon)$ hops when each set chooses its depth (grey, one line per grid), its median over grids (orange),
and the median when the exact errors of the filter replace the certificate (blue).}
\label{fig:screen}
\end{figure*}

We expected $10^{-2}$, the accuracy of \cref{sec:law,sec:exp-gnn}, to be enough. It is enough on \R{sc-need-loose} of
the \R{sc-sane} grids, \R{sc-need-3e2} of which need only $3\cdot10^{-2}$, while \R{sc-need-3e3} grids need
$3\cdot10^{-3}$, \R{sc-need-1e3} need $10^{-3}$, and \R{sc-need-1e4}, the seven Polish grids and
\ident{pglib8387pegase}, need $10^{-4}$ (\cref{fig:screen}(a)). The screen is clean on every grid from $10^{-4}$ on. The tighter
accuracy costs few hops, because $\Kb$ grows with $\log(1/\varepsilon)$, and on the median grid $\Kb(3\cdot10^{-3})$,
$\Kb(10^{-3})$ and $\Kb(10^{-4})$ are \R{sc-kratio-3e3}, \R{sc-kratio-1e3} and \R{sc-kratio-1e4} times
$\Kb(10^{-2})$. The misses at $10^{-2}$ come from a few large errors. At that accuracy the \fixed{99}th percentile of
the flow error, divided by the rating, is below \fixed{1\%} on \R{sc-p99-small} of the grids, while the largest error
exceeds the rating itself on \R{sc-max-big} of them.

Across grids, the needed accuracy is tighter where $\kr$ is larger (\cref{fig:screen}(b)), with a Spearman correlation
of $\R{sc-rho-kappa}$ and a least-squares slope of $\R{sc-kappa-slope}$ between the logarithms. On one grid, deflation
changes $\kr$ while the ratings, the dispatch and the outage sets stay fixed, so we repeated the screen with $r =
\fixed{0.1\%}$, \fixed{0.25\%}, \fixed{0.5\%} and \fixed{1\%} of $n$, and at each $r$ recorded the accuracy that
\eqref{eq:kb-def} guarantees at the first number of hops from which the screen stays clean. On each grid $\kr$
then varies by a median factor of \R{sd-kappa-range}, so if the needed accuracy followed the slope across grids, it
would vary by a factor of about \R{sd-eps-pred}. It varies by a median factor of \R{sd-eps-range}, in no consistent
direction. With a separate intercept for each grid, the slope of the logarithm of the needed accuracy
against that of $\kr$ is $\R{sd-slope}$ over \R{sd-points} points, with a \fixed{95\%} bootstrap interval over grids
from $\R{sd-ci-lo}$ to $\R{sd-ci-hi}$, and no single grid has a slope below $-1$ (\cref{fig:screen}(c)). What sets
the accuracy is a constant of each grid, the worst flow error per unit of guaranteed accuracy divided by the rating,
which varies by a median factor of \R{sd-const-spread} across $r$ on a grid but from \R{sd-const-min} to
\R{sd-const-max} across grids. The grids with a large $\kr$ thus also have large constants, and on a fixed grid $\kr$
enters the depth only through $\Kb(\varepsilon)$.

A screen run without the exact flows cannot count its own misses, so it relies on the certificates of
\cref{prop:3c,prop:3d}. A certificate decides a pair when it satisfies \eqref{eq:decided}. An outage set with an undecided pair needs
an exact solve for each of its outaged lines, and we call the columns these solves return its outage columns. Over
\R{bc-pairs} billion pairs of a line and an outage set, at every accuracy we tested and at both loads used below, no
error exceeds the certificate of \cref{prop:3c} or
\cref{prop:3d}, and the largest reaches \R{bc-max-kr} of its certificate. We compare both with the same rule applied
to the actual error of the filter, which decides at least as many pairs as any certificate of this form. At $\varepsilon = 10^{-2}$ they leave a median of
\R{cx-c0-1e2}\%, \R{cx-c1-1e2}\% and \R{cx-c3-1e2}\% of the outage columns to exact solves, for \cref{prop:3c},
\cref{prop:3d} and the actual error, and at $10^{-3}$ they leave \R{cx-c0-1e3}\%, \R{cx-c1-1e3}\% and
\R{cx-c3-1e3}\%. A certified screen with one depth for every outage set therefore runs at $\Kb(10^{-3})$ and solves a
few percent of the outage columns exactly. For outage sets of up to twenty lines, \cref{app:screen-nk} finds that the same depth leaves a minority of the
outage columns to exact solves up to five lines, while sets of ten or twenty lines need $\Kb(10^{-4})$ to save most
of them.

The accuracy a grid needs differs by more than two orders of magnitude between grids and is not known before the
screen runs, so by \cref{prop:adaptive} each outage set can choose its own depth from its certificate. We ran it with
the \R{ad-ladder} accuracies $10^{-2}$, $3\cdot10^{-3}$, $10^{-3}$, $3\cdot10^{-4}$, $10^{-4}$, $3\cdot10^{-5}$ and
$10^{-5}$, with \cref{prop:3d} as the certificate, and solved
exactly only the sets still undecided at $10^{-5}$. To load the screen, we also ran it with every injection scaled by
\fixed{1.25}, which moves many flows close to their ratings. The median grid decides \R{ad-1e2-med}\% of its outage
sets at $\Kb(10^{-2})$ and \R{ad-3e3-med}\% by $\Kb(3\cdot10^{-3})$ (\cref{fig:screen}(d)), and \R{ad-h-1e2-med}\%
and \R{ad-h-3e3-med}\% under the higher load. Of the \R{ad-sets} outage sets, \R{ad-never} remain undecided at
$10^{-5}$, and \R{ad-h-never} under the higher load, against \R{ad-fixed-c1} and \R{ad-h-fixed-c1} that the screen
with one depth leaves to exact solves. No certified decision is wrong at any step or load, as the proposition
guarantees. The hops spent, summed over the outage columns, are a median \R{ad-cost-med} and \R{ad-h-cost-med}
times those of the screen with one depth at the two loads. With the exact errors of the filter in place of the
certificate, the median grid would decide \R{ad-1e2-med-c3}\% of its sets at $\Kb(10^{-2})$, so most of the sets that
go deeper are already screened correctly there, and the extra hops serve only the certificate. \Cref{app:screen-depth} predicts from the certificate the accuracy each outage set
needs, and finds that it varies between sets mainly through the factor of the certificate that depends on the
outage set.

Every screen above computes $\Kb$ from $\kr$, and so from the eigenvalue $\mu_{r+2}$ beyond the deflated modes. With
the cells of \cref{sec:law-topology}, \cref{thm:cells}\ref{it:cells-low} gives $\xi_1 \le \mu_{r+2}$, so by
\cref{lem:chebyshev} the Chebyshev filter on $[\xi_1, \mu_n]$ reaches the accuracy $\varepsilon$ with the
$\Kb(\varepsilon)$ of \eqref{eq:kb-def} computed from $\mu_n/\xi_1$ in place of $\kr$. The certificates use only
$\varepsilon$ and the filtered columns, so they hold for this filter unchanged. We reran the screen at this depth. On
the \R{lw-grids} grids, $\mu_n/\xi_1$ is \R{lw-ratio-min} to \R{lw-ratio-max} times $\kr$, and the depth for
$10^{-3}$ is a median \R{lw-hops-med} times $\Kb(10^{-3})$. No certified decision is wrong, and the needed accuracy
is the same or looser on \R{lw-need-same-looser} of the grids (\cref{fig:screen}(a)). It is tighter on
\R{lw-need-tighter}, and on \ident{pglib8387pegase} false alarms outside the band remain at $10^{-4}$. Both filters
keep every undeflated mode within $\varepsilon$, but they are different polynomials, and whether a pair is a miss
depends on their errors on the modes that carry its flow, which the common bound does not order. The cells thus give a
depth that needs no eigenvalue beyond the deflated modes and at which every certified decision is correct, at the
price of the larger depth.

A DC screen therefore needs an accuracy between $3\cdot10^{-2}$ and $10^{-4}$, set by a constant of each grid that
deflation does not change, at a depth that on the median grid is at most \R{sc-kratio-1e4} times $\Kb(10^{-2})$.
Whichever accuracy a grid needs, every certified decision is correct. Whether an accuracy of $10^{-4}$ matters, when
the DC model itself only approximates AC power flow, is the question of \cref{sec:exp-ac}.

\subsection{Against AC power flow}\label{sec:exp-ac}

The networks of \cref{sec:exp-gnn} and the screens of \cref{sec:exp-screen} were scored against the exact DC model.
A screen must predict the flows of AC power flow, which the DC model only approximates, so a filter far more
accurate than the DC model buys little. This subsection asks from which accuracy the error of the DC model
outweighs the error of the filter, in the screen and in a trained network. Nothing proved covers AC power flow, so
the answers are measured.

We use AC operating points of the three ACTIVSg grids \citep{birchfield2017synthetic}, \ident{ACTIVSg200},
\ident{ACTIVSg2000} and \ident{ACTIVSg10k}, and of the \gridP{}, in which every load of the case file is scaled by a
\emph{common load factor} and by a random factor of its own (\cref{app:ac}). The flows are scored against the AC real
power at either end of a line. Reactive flows and
voltages, which can also violate their limits, lie outside the DC model and are left to the AC studies that follow a
screen. We use \ident{ACTIVSg10k} in the screen alone, since series compensation gives the DC matrix of its AC model negative
weights, which only the reductions of \cref{app:kron} remove.

\begin{figure*}
\centering
\input{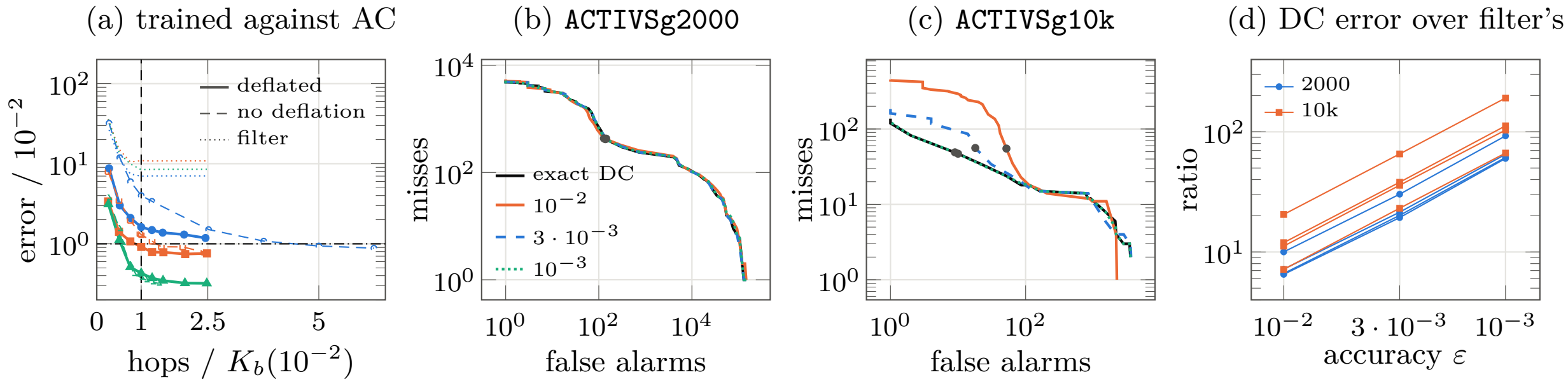}
\caption{The filter and a trained network against AC power flow. (a) The worst test error, divided by $10^{-2}$, of
the network trained to predict the AC voltage angles, against the hops as a multiple of $\Kb(10^{-2})$, on
\ident{ACTIVSg2000} (blue), the \gridP{} (orange) and \ident{ACTIVSg200} (aqua): deflated (solid), without deflation
(dashed), and the untrained deflated filter (dotted), which levels off at the error of the DC model. The dashed
vertical line is $\Kb(10^{-2})$. (b, c) Misses against false alarms, scored against the AC real power, of the exact DC
screen and of the filter at $\Kb(\varepsilon)$ hops for three accuracies, on \ident{ACTIVSg2000} and
\ident{ACTIVSg10k}, as the fraction of the rating above which a screened flow is flagged runs from \R{ac-tau-min}
(right) to \R{ac-tau-max} (left). The dots mark the fraction one, and points with no miss or no false alarm are not
drawn. (d) The \fixed{99}th percentile of the error of the exact DC screen over that of the change the filter makes to
the flows, against the accuracy, one line for each of the four kinds of outage set on each grid.}
\label{fig:ac}
\end{figure*}

For the screen we took \R{ac-points} of these points on each ACTIVSg grid, all with a common load factor between
\fixed{1} and \fixed{1.2}, and solved the AC power flow after each outage of the four kinds of outage
set of \cref{sec:exp-screen}, with the real power of the generators held fixed. An outage set whose power flow does
not converge counts as insecure. A pair of a monitored line and an outage set is a \emph{violation} when the AC real
power at either end of the line exceeds its rating, and misses and false alarms are counted against the violations.
Both the exact DC screen and the filter start from the AC flows before the outage, so that they differ only in their
sensitivities. The exact DC screen misses \R{ac-dc-miss-min}\% to \R{ac-dc-miss-max}\% of the violations on the two
large grids, which have \R{ac-viol-2000} and \R{ac-viol-10k} violations, and the \fixed{99}th percentile of its flow
error is \R{ac-dc-p99-min}\% to \R{ac-dc-p99-max}\% of the rating. For each large grid and kind of outage set, this
percentile is \R{ac-ratio-1e2-min} to \R{ac-ratio-1e2-max} times that of the change the filter makes to the flows at
$\varepsilon = 10^{-2}$, \R{ac-ratio-3e3-min} to \R{ac-ratio-3e3-max} times at $3\cdot10^{-3}$ and
\R{ac-ratio-1e3-min} to \R{ac-ratio-1e3-max} times at $10^{-3}$ (\cref{fig:ac}(d)). Relative to the
exact DC screen, the filter at $3\cdot10^{-3}$ adds at most \R{ac-add-miss-3e3} misses and \R{ac-add-false-3e3} false
alarms for any grid and kind of outage set, and at $10^{-3}$ at most \R{ac-add-miss-1e3} of each. At $10^{-2}$ it adds
at most \R{ac-add-miss-1e2} misses, but up to \R{ac-add-false-1e2} false alarms, while the exact DC screen makes at
most \R{ac-dc-false-max} by itself. On \ident{ACTIVSg200}, with \R{ac-viol-200} violations, the filter changes no
decision at any of the three accuracies.

A screen can trade false alarms for misses by flagging a pair when its screened flow exceeds a fraction of the rating
below one, which leaves a \emph{margin} of one minus that fraction. \Cref{fig:ac}(b, c) plots the misses against the
false alarms of each screen as the fraction runs from \R{ac-tau-min} to \R{ac-tau-max}. On \ident{ACTIVSg2000} the
curves of the exact DC screen and of the filter at the three accuracies coincide over the whole range. On
\ident{ACTIVSg10k}, with \R{ac-pairs-10k} million pairs, they coincide once the screen allows more than about
\fixed{100} false alarms, which a margin of \R{ac-margin-100}\% already gives. With at most \fixed{100} false alarms
the exact DC screen misses \R{ac-sw100-dc} violations, and the filter misses \R{ac-sw100-1e2}, \R{ac-sw100-3e3} and
\R{ac-sw100-1e3} at $10^{-2}$, $3\cdot10^{-3}$ and $10^{-3}$. Below about \fixed{100} false alarms the curves part, and with at
most \fixed{10} the few large errors of the filter cost misses: \R{ac-sw10-1e2} at $10^{-2}$ and
\R{ac-sw10-3e3} at $3\cdot10^{-3}$, against \R{ac-sw10-dc} for the exact DC screen and \R{ac-sw10-1e3} at $10^{-3}$.
From $3\cdot10^{-3}$ on, the error of the DC model thus sets the accuracy of the screen, and the filter adds a few
misses and false alarms to it. To agree with the exact DC screen, \ident{ACTIVSg200} and \ident{ACTIVSg2000} need
\R{sc-need-2000} and \ident{ACTIVSg10k} needs \R{sc-need-10k} (\cref{sec:exp-screen}), so on these grids the needed accuracy
is no tighter than the accuracy worth asking for against AC power flow.

The filter tends to the DC model as the hops grow, while a trained network can also learn the difference between the
DC model and AC power flow. We trained the network of \cref{sec:exp-gnn}, started warm, to predict the AC voltage
angles of the buses from the real-power injections, with the reactive injections as features at the buses, on
\ident{ACTIVSg200}, \ident{ACTIVSg2000} and the \gridP{}. Its error is the relative error of the flows that the angles
imply, in the norm $\sum_{\ell} b_\ell(\delta\theta_i - \delta\theta_j)^2$ over the lines $\ell = (i, j)$, where
$\delta\theta$ is the error in the angles, on the worst of \fixed{128} held-out points. On the sensitivity of the AC
flows to a transfer across a line, a task closer to the screen, no network reaches $5\cdot10^{-2}$ at any depth we ran,
so that task defines no depth (\cref{app:ac}). We trained the deflated
network at \fixed{0.25} to \fixed{2.5} times $\Kb(10^{-2})$ hops, and the network without deflation up to
\fixed{1.25} times the $\Kb(10^{-2})$ computed from $\mu_n/\mu_2$, the value of $\kr$ without deflation. We had
expected the deflated network to reach $10^{-2}$ between \fixed{1.25} and \fixed{2.5} times $\Kb(10^{-2})$ on the two
larger grids.

The untrained filter levels off at the error of the DC model, \R{ta-floor-min} to \R{ta-floor-max} on the worst point,
and the trained network goes far below it (\cref{fig:ac}(a)). At $\Kb(10^{-2})$ the worst error of the deflated
network is \R{ta-gain-min} to \R{ta-gain-max} times that of the filter, so against AC power flow the error of a
trained network is not bounded by that of the filter. Most of the gain still comes within $\Kb(10^{-2})$ hops, and
going on to $2.5\,\Kb(10^{-2})$ lowers the worst error by only another \R{ta-beyond-min}\% to \R{ta-beyond-max}\%.
Deflation still helps at equal depth. At $\Kb(10^{-2})$ the network without deflation has \R{ta-activsg2000-pd} times
the worst error of the deflated one on \ident{ACTIVSg2000} and \R{ta-pegase1354-pd} times on the \gridP{}, while on
\ident{ACTIVSg200}, where a single mode is deflated and $\kr$ barely differs from $\mu_n/\mu_2$, it has
\R{ta-activsg200-pd} times. On the \gridP{} the deflated network reaches $10^{-2}$ earlier than we expected, at
$\Kb(10^{-2})$ itself, \R{ta-pegase1354-defl-hit} hops, against \R{ta-pegase1354-plain-hit} hops without deflation.
On \ident{ACTIVSg2000} it does not reach $10^{-2}$ by $2.5\,\Kb(10^{-2})$, \R{ta-activsg2000-defl-kmax-hops} hops,
where its worst error is \R{ta-activsg2000-defl-kmax}, and in the depths we ran only the network without deflation reaches $10^{-2}$, at
\R{ta-activsg2000-plain-hit} hops, its own $\Kb(10^{-2})$. At \R{ta-activsg2000-plain-half-hops} hops that network
has \R{ta-activsg2000-plain-half}, close to the deflated network at a similar depth.

The depth that a message-passing model needs for a contingency screen is thus set by two quantities. The topology and
the weights of the grid set $\kr$ (\cref{sec:law}). The screen sets the accuracy, between $3\cdot10^{-2}$ and
$10^{-4}$ against the exact DC model (\cref{sec:exp-screen}), and against AC power flow an accuracy tighter than about
$3\cdot10^{-3}$ changes few decisions, because the error of the DC model dominates. From the two follows the depth
$\Kb(\varepsilon)$, of which the filter needs nearly all (\cref{sec:depth}), which a trained network needs as well on
the DC problem (\cref{sec:exp-gnn}), and within which a trained network makes most of its gain against AC power flow. The
accuracy beyond which the DC model dominates is measured on three grids, none of which needs $10^{-4}$ against the
exact DC screen, while the Polish grids and \ident{pglib8387pegase}, which do, have no AC operating points here.

\section{Limitations and conclusion}\label{sec:conclusion}

We asked how many layers a graph neural network on a power grid needs. A linear message-passing network that repeats
the grid's Laplacian is a polynomial filter in it, so its depth is the order of a filter that approximates the inverse
of the Laplacian, and a classical bound shows that $\Kb(\varepsilon)$ hops suffice for accuracy $\varepsilon$ once the
$r$ smoothest modes are deflated (\cref{sec:filters}). We wrote $\kr$, which sets this number, exactly as a part set by the
topology times factors set by the spread of the line weights and by their correlation with the topology, and modelled
each part. On the test grids, the topology law and the effective medium together give between half and twice the exact $\kr$ in every
case (\cref{sec:law-model}). We proved an exact error formula for the generalized LODFs (\cref{thm:nk}), per-line
certificates that also choose the depth of each outage set (\cref{prop:3c,prop:3d,prop:adaptive}), and a floor on the
hops of every message-passing model (\cref{thm:locality}). In the experiments, trained networks that contain the
filter needed close to $\Kb(10^{-2})$ hops on the worst line, and a DC screen needed an accuracy set by a constant of
each grid.

The depth is set by the smooth modes, on which the inverse is largest, so that a polynomial of low degree fits it worst there. Once the $r$ smoothest are treated
exactly, the smoothest mode left varies over a distance of about $(n/r)^{1/d}$ lines, and the hops a filter needs grow
in proportion to that distance. At a fixed share $r/n$ they therefore do not grow with the size of the grid, though the deflated part then grows with the grid. The
line weights change these modes mainly through their spread, in which each line enters the effective medium through
its leverage.
Since $\kr$ is a product and the depth grows as $\sqrt{\kr}$, each factor enters the depth through its square root.
In the experiments each factor moved the depth of a trained network as it moved $\Kb$
(\cref{sec:exp-gnn}).

A network for the DC problem should therefore treat the $r$ smoothest modes exactly, with a global branch of rank $r$ as in
the deflated filter, and leave the rest to local layers, whose number $\Kb(\varepsilon)$ predicts from the grid's data. Without
that branch the trained network on \ident{ACTIVSg2000} needed \R{tp-hit-ratio} times as many
hops to reach $10^{-2}$. Networks for power flow are
usually much shallower than $\Kb(10^{-2})$. What such a depth allows can only be judged on the worst line, since a
network that contains the filter can have a small median error at a depth at which its worst line, which
decides a screen, is still above the target.

Every theorem assumes the DC model. Against AC power flow we have only measurements on
four grids, which show that in the screen the error of the DC model sets the accuracy from about $3\cdot10^{-3}$
on.
That training does not lower the depth was measured for one family of networks, and \cref{thm:locality} leaves room
for a local model with far fewer hops. The models of the factors of $\kr$ rest on approximations checked only against the exact
values on our grids, and the accuracy a screen needs was found grid by grid, with no way yet to predict it before the screen is run.

Three questions remain open. The first is a lower bound on the depth of a trained local model that depends on $\kr$,
which would turn the measured fact that training does not lower the depth into a theorem. The second is a prediction,
from the grid's data, of the constant that sets the accuracy a screen needs. The third is whether the depth
carries over to AC power flow, where the deflated network on \ident{ACTIVSg2000} did not reach $10^{-2}$ in the depths
we ran, and where the grids that need $10^{-4}$ against the exact DC screen are still untested.

\bibliographystyle{abbrvnat}
\bibliography{main}

\begin{thebibliography}{80}
\providecommand{\natexlab}[1]{#1}
\providecommand{\url}[1]{\texttt{#1}}
\expandafter\ifx\csname urlstyle\endcsname\relax
  \providecommand{\doi}[1]{doi: #1}\else
  \providecommand{\doi}{doi: \begingroup \urlstyle{rm}\Url}\fi

\bibitem[Alcántara and Chatzivasileiadis(2026)]{alcantara2026trustworthiness}
A.~Alcántara and S.~Chatzivasileiadis.
\newblock {Trustworthiness Layer for Foundation Models in Power Systems:
  Application to N-k Contingency Screening}.
\newblock arXiv:\href{https://arxiv.org/abs/2602.07995}{2602.07995}, 2026.

\bibitem[Alsaç et~al.(1983)Alsaç, Stott, and Tinney]{alsac1983compensation}
O.~Alsaç, B.~Stott, and W.~F. Tinney.
\newblock {Sparsity-Oriented Compensation Methods for Modified Network
  Solutions}.
\newblock \emph{IEEE Transactions on Power Apparatus and Systems},
  PAS--102\penalty0 (5):\penalty0 1050--1060, 1983.
\newblock \doi{10.1109/tpas.1983.318045}.

\bibitem[Babaeinejadsarookolaee et~al.(2019)Babaeinejadsarookolaee, Birchfield,
  Christie, Coffrin, DeMarco, Diao, Ferris, Fliscounakis, Greene, Huang, Josz,
  Korab, Lesieutre, Maeght, Mak, Molzahn, Overbye, Panciatici, Park, Snodgrass,
  Tbaileh, Van~Hentenryck, and Zimmerman]{babaeinejadsarookolaee2019pglib}
S.~Babaeinejadsarookolaee, A.~Birchfield, R.~D. Christie, C.~Coffrin,
  C.~DeMarco, R.~Diao, M.~Ferris, S.~Fliscounakis, S.~Greene, R.~Huang,
  C.~Josz, R.~Korab, B.~Lesieutre, J.~Maeght, T.~W.~K. Mak, D.~K. Molzahn,
  T.~J. Overbye, P.~Panciatici, B.~Park, J.~Snodgrass, A.~Tbaileh,
  P.~Van~Hentenryck, and R.~Zimmerman.
\newblock {The Power Grid Library for Benchmarking AC Optimal Power Flow
  Algorithms}.
\newblock arXiv:\href{https://arxiv.org/abs/1908.02788}{1908.02788}, 2019.

\bibitem[Barlow et~al.(2005)Barlow, Coulhon, and
  Kumagai]{barlow2005characterization}
M.~T. Barlow, T.~Coulhon, and T.~Kumagai.
\newblock {Characterization of Sub‐Gaussian Heat Kernel Estimates on Strongly
  Recurrent Graphs}.
\newblock \emph{Communications on Pure and Applied Mathematics}, 58\penalty0
  (12):\penalty0 1642--1677, 2005.
\newblock \doi{10.1002/cpa.20091}.

\bibitem[Barrat et~al.(2004)Barrat, Barthélemy, Pastor-Satorras, and
  Vespignani]{barrat2004architecture}
A.~Barrat, M.~Barthélemy, R.~Pastor-Satorras, and A.~Vespignani.
\newblock {The Architecture of Complex Weighted Networks}.
\newblock \emph{Proceedings of the National Academy of Sciences}, 101\penalty0
  (11):\penalty0 3747--3752, 2004.
\newblock \doi{10.1073/pnas.0400087101}.

\bibitem[Berman and Plemmons(1994)]{berman1994nonnegative}
A.~Berman and R.~J. Plemmons.
\newblock {Nonnegative Matrices in the Mathematical Sciences}, 1994.

\bibitem[Birchfield et~al.(2017)Birchfield, Xu, Gegner, Shetye, and
  Overbye]{birchfield2017synthetic}
A.~B. Birchfield, T.~Xu, K.~M. Gegner, K.~S. Shetye, and T.~J. Overbye.
\newblock {Grid Structural Characteristics as Validation Criteria for Synthetic
  Networks}.
\newblock \emph{IEEE Transactions on Power Systems}, 32\penalty0 (4):\penalty0
  3258--3265, 2017.
\newblock \doi{10.1109/tpwrs.2016.2616385}.

\bibitem[Bolz et~al.(2023)Bolz, Rueß, and Zell]{bolz2023gcn}
V.~Bolz, J.~Rueß, and A.~Zell.
\newblock {Data-Driven Graph Convolutional Neural Networks for Power System
  Contingency Analysis}.
\newblock In \emph{IEEE International Conference on Acoustics, Speech and
  Signal Processing (ICASSP)}, pages 1--5, 2023.
\newblock \doi{10.1109/icassp49357.2023.10094619}.

\bibitem[Bruggeman(1935)]{bruggeman1935berechnung}
D.~A.~G. Bruggeman.
\newblock {Berechnung verschiedener physikalischer Konstanten von heterogenen
  Substanzen. I. Dielektrizitätskonstanten und Leitfähigkeiten der
  Mischkörper aus isotropen Substanzen}.
\newblock \emph{Annalen der Physik}, 416\penalty0 (7):\penalty0 636--664, 1935.
\newblock \doi{10.1002/andp.19354160705}.

\bibitem[Chen et~al.(2022)Chen, Greenbaum, Musco, and Musco]{chen2022lanczos}
T.~Chen, A.~Greenbaum, C.~Musco, and C.~Musco.
\newblock {Error Bounds for Lanczos-Based Matrix Function Approximation}.
\newblock \emph{SIAM Journal on Matrix Analysis and Applications}, 43\penalty0
  (2):\penalty0 787--811, 2022.
\newblock \doi{10.1137/21m1427784}.

\bibitem[Chen et~al.(2021)Chen, Wang, Liu, Chen, Khong, Basar, Johansson, and
  Qiu]{chen2021signed}
W.~Chen, D.~Wang, J.~Liu, Y.~Chen, S.~Z. Khong, T.~Basar, K.~H. Johansson, and
  L.~Qiu.
\newblock {On Spectral Properties of Signed Laplacians with Connections to
  Eventual Positivity}.
\newblock \emph{IEEE Transactions on Automatic Control}, 66\penalty0
  (5):\penalty0 2177--2190, 2021.
\newblock \doi{10.1109/tac.2020.3008300}.

\bibitem[Christianson et~al.(2025)Christianson, Cui, Low, Yang, and
  Zhang]{christianson2024icnn}
N.~Christianson, W.~Cui, S.~Low, W.~Yang, and B.~Zhang.
\newblock {Fast and Reliable $N-k$ Contingency Screening with Input-Convex
  Neural Networks}.
\newblock In \emph{Learning for Dynamics and Control Conference (L4DC)}, volume
  283 of \emph{PMLR}, pages 527--539, 2025.

\bibitem[Chung(1996)]{chung1997spectral}
F.~Chung.
\newblock {Spectral Graph Theory}.
\newblock CBMS Regional Conference Series in Mathematics, 1996.

\bibitem[Chung et~al.(1996)Chung, Grigor'yan, and Yau]{chung1996upper}
F.~R.~K. Chung, A.~Grigor'yan, and S.-T. Yau.
\newblock {Upper Bounds for Eigenvalues of the Discrete and Continuous Laplace
  Operators}.
\newblock \emph{Advances in Mathematics}, 117\penalty0 (2):\penalty0 165--178,
  1996.
\newblock \doi{10.1006/aima.1996.0006}.

\bibitem[Chung et~al.(1997)Chung, Grigor'yan, and Yau]{chung1997eigenvalues}
F.~R.~K. Chung, A.~Grigor'yan, and S.-T. Yau.
\newblock {Eigenvalues and Diameters for Manifolds and Graphs}.
\newblock In S.-T. Yau, editor, \emph{Tsing Hua Lectures on Geometry and
  Analysis}, pages 79--105. International Press, 1997.

\bibitem[Clerici et~al.(2026)Clerici, Bohigas-Daranas, Latif-Martínez,
  Prieto-Araujo, Gomis-Bellmunt, and Barlet-Ros]{clerici2026benchmarking}
F.~Clerici, F.~Bohigas-Daranas, H.~Latif-Martínez, E.~Prieto-Araujo,
  O.~Gomis-Bellmunt, and P.~Barlet-Ros.
\newblock {Benchmarking Graph Neural Networks for AC Power Flow: The Role of
  Inductive Biases and Physical Constraints}.
\newblock arXiv:\href{https://arxiv.org/abs/2610.38985}{2610.38985}, 2026.

\bibitem[Courant(1920)]{courant1920eigenwerte}
R.~Courant.
\newblock {Über die Eigenwerte bei den Differentialgleichungen der
  mathematischen Physik}.
\newblock \emph{Mathematische Zeitschrift}, 7\penalty0 (1--4):\penalty0 1--57,
  1920.
\newblock \doi{10.1007/bf01199396}.

\bibitem[Cremer(2025)]{cremer2025polynomial}
J.~L. Cremer.
\newblock {Polynomial Line Outage Distribution Factors for Estimating Expected
  Congestion and Security}.
\newblock \emph{IEEE Transactions on Power Systems}, 40\penalty0 (3):\penalty0
  2532--2544, 2025.
\newblock \doi{10.1109/tpwrs.2024.3463410}.

\bibitem[Defferrard et~al.(2016)Defferrard, Bresson, and
  Vandergheynst]{defferrard2016chebnet}
M.~Defferrard, X.~Bresson, and P.~Vandergheynst.
\newblock {Convolutional Neural Networks on Graphs with Fast Localized Spectral
  Filtering}.
\newblock In \emph{Advances in Neural Information Processing Systems},
  volume~29, pages 3844--3852, 2016.

\bibitem[Delmotte(1999)]{delmotte1999parabolic}
T.~Delmotte.
\newblock {Parabolic Harnack Inequality and Estimates of Markov Chains on
  Graphs}.
\newblock \emph{Revista Matemática Iberoamericana}, 15\penalty0 (1):\penalty0
  181--232, 1999.
\newblock \doi{10.4171/rmi/254}.

\bibitem[Demko et~al.(1984)Demko, Moss, and Smith]{demko1984decay}
S.~Demko, W.~F. Moss, and P.~W. Smith.
\newblock {Decay Rates for Inverses of Band Matrices}.
\newblock \emph{Mathematics of Computation}, 43\penalty0 (168):\penalty0
  491--499, 1984.
\newblock \doi{10.1090/s0025-5718-1984-0758197-9}.

\bibitem[Di~Giovanni et~al.(2024)Di~Giovanni, Rusch, Bronstein, Deac, Lackenby,
  Mishra, and Veličković]{digiovanni2023oversquashing}
F.~Di~Giovanni, T.~K. Rusch, M.~M. Bronstein, A.~Deac, M.~Lackenby, S.~Mishra,
  and P.~Veličković.
\newblock {How Does Over-Squashing Affect the Power of GNNs?}
\newblock \emph{Transactions on Machine Learning Research}, 2024.

\bibitem[Ding et~al.(2019)Ding, Bo, Yang, and Blaabjerg]{ding2019negative}
T.~Ding, R.~Bo, Y.~Yang, and F.~Blaabjerg.
\newblock {Impact of Negative Reactance on Definiteness of B-Matrix and
  Feasibility of DC Power Flow}.
\newblock \emph{IEEE Transactions on Smart Grid}, 10\penalty0 (2):\penalty0
  1725--1734, 2019.
\newblock \doi{10.1109/tsg.2017.2777009}.

\bibitem[Donnot et~al.(2018{\natexlab{a}})Donnot, Guyon, Schoenauer, Marot, and
  Panciatici]{donnot2018anticipating}
B.~Donnot, I.~Guyon, M.~Schoenauer, A.~Marot, and P.~Panciatici.
\newblock {Anticipating Contingengies in Power Grids Using Fast Neural Net
  Screening}.
\newblock In \emph{International Joint Conference on Neural Networks (IJCNN)},
  pages 1--8, 2018{\natexlab{a}}.
\newblock \doi{10.1109/ijcnn.2018.8489626}.

\bibitem[Donnot et~al.(2018{\natexlab{b}})Donnot, Guyon, Schoenauer, Marot, and
  Panciatici]{donnot2018guided}
B.~Donnot, I.~Guyon, M.~Schoenauer, A.~Marot, and P.~Panciatici.
\newblock {Fast Power System Security Analysis with Guided Dropout}.
\newblock In \emph{European Symposium on Artificial Neural Networks (ESANN)},
  pages 249--254, 2018{\natexlab{b}}.

\bibitem[Doyle and Snell(2000)]{doyle2000random}
P.~G. Doyle and J.~L. Snell.
\newblock {Random Walks and Electric Networks}.
\newblock arXiv:\href{https://arxiv.org/abs/math/0001057}{math/0001057}, 2000.

\bibitem[Dykhne(1971)]{dykhne1971conductivity}
A.~M. Dykhne.
\newblock {Conductivity of a Two-Dimensional Two-Phase System}.
\newblock \emph{Soviet Physics JETP}, 32\penalty0 (1):\penalty0 63, 1971.

\bibitem[Dörfler and Bullo(2013)]{dorfler2013kron}
F.~Dörfler and F.~Bullo.
\newblock {Kron Reduction of Graphs with Applications to Electrical Networks}.
\newblock \emph{IEEE Transactions on Circuits and Systems I: Regular Papers},
  60\penalty0 (1):\penalty0 150--163, 2013.
\newblock \doi{10.1109/tcsi.2012.2215780}.

\bibitem[Fischer(1905)]{fischer1905quadratische}
E.~Fischer.
\newblock {Über quadratische Formen mit reellen Koeffizienten}.
\newblock \emph{Monatshefte für Mathematik und Physik}, 16\penalty0
  (1):\penalty0 234--249, 1905.
\newblock \doi{10.1007/bf01693781}.

\bibitem[Fliscounakis et~al.(2013)Fliscounakis, Panciatici, Capitanescu, and
  Wehenkel]{fliscounakis2013contingency}
S.~Fliscounakis, P.~Panciatici, F.~Capitanescu, and L.~Wehenkel.
\newblock {Contingency Ranking with Respect to Overloads in Very Large Power
  Systems Taking into Account Uncertainty, Preventive, and Corrective Actions}.
\newblock \emph{IEEE Transactions on Power Systems}, 28\penalty0 (4):\penalty0
  4909--4917, 2013.
\newblock \doi{10.1109/tpwrs.2013.2251015}.

\bibitem[Foster(1949)]{foster1949average}
R.~M. Foster.
\newblock {The Average Impedance of an Electrical Network}.
\newblock In \emph{Contributions to Applied Mechanics (Reissner Anniversary
  Volume)}, pages 333--340. J. W. Edwards, Ann Arbor, Michigan, 1949.

\bibitem[Frank and Vuik(2001)]{frank2001deflation}
J.~Frank and C.~Vuik.
\newblock {On the Construction of Deflation-Based Preconditioners}.
\newblock \emph{SIAM Journal on Scientific Computing}, 23\penalty0
  (2):\penalty0 442--462, 2001.
\newblock \doi{10.1137/s1064827500373231}.

\bibitem[Geisler et~al.(2024)Geisler, Kosmala, Herbst, and
  Günnemann]{geisler2024spatio}
S.~Geisler, A.~Kosmala, D.~Herbst, and S.~Günnemann.
\newblock {Spatio-Spectral Graph Neural Networks}.
\newblock In \emph{Advances in Neural Information Processing Systems},
  volume~37, pages 49022--49080, 2024.
\newblock \doi{10.52202/079017-1554}.

\bibitem[Gilmer et~al.(2017)Gilmer, Schoenholz, Riley, Vinyals, and
  Dahl]{gilmer2017mpnn}
J.~Gilmer, S.~S. Schoenholz, P.~F. Riley, O.~Vinyals, and G.~E. Dahl.
\newblock {Neural Message Passing for Quantum Chemistry}.
\newblock In \emph{International Conference on Machine Learning (ICML)},
  volume~70 of \emph{PMLR}, pages 1263--1272, 2017.

\bibitem[Grigor'yan et~al.(2004)Grigor'yan, Netrusov, and
  Yau]{grigoryan2004eigenvalues}
A.~Grigor'yan, Y.~Netrusov, and S.-T. Yau.
\newblock {Eigenvalues of Elliptic Operators and Geometric Applications}.
\newblock \emph{Surveys in Differential Geometry}, 9\penalty0 (1):\penalty0
  147--217, 2004.
\newblock \doi{10.4310/sdg.2004.v9.n1.a5}.

\bibitem[Guyan(1965)]{guyan1965reduction}
R.~J. Guyan.
\newblock {Reduction of Stiffness and Mass Matrices}.
\newblock \emph{AIAA Journal}, 3\penalty0 (2):\penalty0 380--380, 1965.
\newblock \doi{10.2514/3.2874}.

\bibitem[Güler and Gross(2007)]{guler2007island}
T.~Güler and G.~Gross.
\newblock {Detection of Island Formation and Identification of Causal Factors
  Under Multiple Line Outages}.
\newblock \emph{IEEE Transactions on Power Systems}, 22\penalty0 (2):\penalty0
  505--513, 2007.
\newblock \doi{10.1109/tpwrs.2006.888985}.

\bibitem[Güler et~al.(2007)Güler, Gross, and Liu]{guler2007glodf}
T.~Güler, G.~Gross, and M.~Liu.
\newblock {Generalized Line Outage Distribution Factors}.
\newblock \emph{IEEE Transactions on Power Systems}, 22\penalty0 (2):\penalty0
  879--881, 2007.
\newblock \doi{10.1109/tpwrs.2006.888950}.

\bibitem[Hammond et~al.(2011)Hammond, Vandergheynst, and
  Gribonval]{hammond2011wavelets}
D.~K. Hammond, P.~Vandergheynst, and R.~Gribonval.
\newblock {Wavelets on Graphs via Spectral Graph Theory}.
\newblock \emph{Applied and Computational Harmonic Analysis}, 30\penalty0
  (2):\penalty0 129--150, 2011.
\newblock \doi{10.1016/j.acha.2010.04.005}.

\bibitem[Hansen(2020)]{hansen2020sheaves}
J.~Hansen.
\newblock \emph{{Laplacians of Cellular Sheaves: Theory and Applications}}.
\newblock PhD thesis, University of Pennsylvania, 2020.

\bibitem[Haynsworth(1968)]{haynsworth1968inertia}
E.~V. Haynsworth.
\newblock {Determination of the Inertia of a Partitioned Hermitian Matrix}.
\newblock \emph{Linear Algebra and its Applications}, 1\penalty0 (1):\penalty0
  73--81, 1968.
\newblock \doi{10.1016/0024-3795(68)90050-5}.

\bibitem[Holenarsipur et~al.(1999)Holenarsipur, Mohan, Albertson, and
  Cristofersen]{holenarsipur1999threewinding}
P.~S.~S. Holenarsipur, N.~Mohan, V.~D. Albertson, and J.~Cristofersen.
\newblock {Avoiding the Use of Negative Inductances and Resistances in Modeling
  Three-Winding Transformers for Computer Simulations}.
\newblock In \emph{IEEE Power Engineering Society Winter Meeting}, pages
  1025--1030 vol.2, 1999.
\newblock \doi{10.1109/pesw.1999.747338}.

\bibitem[Josz et~al.(2016)Josz, Fliscounakis, Maeght, and
  Panciatici]{josz2016acpf}
C.~Josz, S.~Fliscounakis, J.~Maeght, and P.~Panciatici.
\newblock {AC Power Flow Data in MATPOWER and QCQP Format: iTesla, RTE
  Snapshots, and PEGASE}.
\newblock arXiv:\href{https://arxiv.org/abs/1603.01533}{1603.01533}, 2016.

\bibitem[Kaplunovich and Turitsyn(2016)]{kaplunovich2016n2}
P.~Kaplunovich and K.~Turitsyn.
\newblock {Fast and Reliable Screening of N-2 Contingencies}.
\newblock \emph{IEEE Transactions on Power Systems}, 31\penalty0 (6):\penalty0
  4243--4252, 2016.
\newblock \doi{10.1109/tpwrs.2015.2510586}.

\bibitem[Karypis and Kumar(1998)]{karypis1998multilevel}
G.~Karypis and V.~Kumar.
\newblock {A Fast and High Quality Multilevel Scheme for Partitioning Irregular
  Graphs}.
\newblock \emph{SIAM Journal on Scientific Computing}, 20\penalty0
  (1):\penalty0 359--392, 1998.
\newblock \doi{10.1137/s1064827595287997}.

\bibitem[Kato(1995)]{kato1995perturbation}
T.~Kato.
\newblock {Perturbation Theory in a Finite-Dimensional Space}.
\newblock In \emph{Classics in Mathematics}, pages 62--126, 1995.
\newblock \doi{10.1007/978-3-642-66282-9_2}.

\bibitem[Kipf and Welling(2017)]{kipf2017gcn}
T.~N. Kipf and M.~Welling.
\newblock {Semi-Supervised Classification with Graph Convolutional Networks}.
\newblock In \emph{International Conference on Learning Representations
  (ICLR)}, 2017.

\bibitem[Kirkpatrick(1973)]{kirkpatrick1973percolation}
S.~Kirkpatrick.
\newblock {Percolation and Conduction}.
\newblock \emph{Reviews of Modern Physics}, 45\penalty0 (4):\penalty0 574--588,
  1973.
\newblock \doi{10.1103/revmodphys.45.574}.

\bibitem[Kron(1939)]{kron1939tensor}
G.~Kron.
\newblock \emph{{Tensor Analysis of Networks}}.
\newblock General Electric Series. John Wiley \& Sons, New York, 1939.
\newblock Title page and Chapter X checked on the scan at archive.org,
  identifier dli.ernet.8037 (2026-11-29).

\bibitem[Kwok et~al.(2013)Kwok, Lau, Lee, Oveis~Gharan, and
  Trevisan]{kwok2013improved}
T.~C. Kwok, L.~C. Lau, Y.~T. Lee, S.~Oveis~Gharan, and L.~Trevisan.
\newblock {Improved Cheeger's Inequality: Analysis of Spectral Partitioning
  Algorithms Through Higher Order Spectral Gap}.
\newblock In \emph{ACM Symposium on Theory of Computing}, pages 11--20, 2013.
\newblock \doi{10.1145/2488608.2488611}.

\bibitem[Lee et~al.(2014)Lee, Oveis~Gharan, and Trevisan]{lee2014multiway}
J.~R. Lee, S.~Oveis~Gharan, and L.~Trevisan.
\newblock {Multiway Spectral Partitioning and Higher-Order Cheeger
  Inequalities}.
\newblock \emph{Journal of the ACM}, 61\penalty0 (6):\penalty0 1--30, 2014.
\newblock \doi{10.1145/2665063}.

\bibitem[Lin et~al.(2023)Lin, Orfanoudakis, Cardenas, Giraldo, and
  Vergara]{lin2023powerflownet}
N.~Lin, S.~Orfanoudakis, N.~O. Cardenas, J.~S. Giraldo, and P.~P. Vergara.
\newblock {PowerFlowNet: Power Flow Approximation Using Message Passing Graph
  Neural Networks}.
\newblock arXiv:\href{https://arxiv.org/abs/2311.03415}{2311.03415}, 2023.

\bibitem[Livne and Brandt(2012)]{livne2012lamg}
O.~E. Livne and A.~Brandt.
\newblock {Lean Algebraic Multigrid (LAMG): Fast Graph Laplacian Linear
  Solver}.
\newblock \emph{SIAM Journal on Scientific Computing}, 34\penalty0
  (4):\penalty0 B499--B522, 2012.
\newblock \doi{10.1137/110843563}.

\bibitem[Loukas(2019)]{loukas2019coarsening}
A.~Loukas.
\newblock {Graph Reduction with Spectral and Cut Guarantees}.
\newblock \emph{Journal of Machine Learning Research}, 20\penalty0
  (116):\penalty0 1--42, 2019.

\bibitem[Loukas(2020)]{loukas2019depth}
A.~Loukas.
\newblock {What Graph Neural Networks Cannot Learn: Depth vs Width}.
\newblock In \emph{International Conference on Learning Representations
  (ICLR)}, 2020.

\bibitem[Manoharan(2026)]{manoharan2026audited}
J.~Manoharan.
\newblock {Audited Selective Verification for Risk-Controlled N-1 Thermal
  Contingency Screening Under Deployment Shift}.
\newblock arXiv:\href{https://arxiv.org/abs/2607.13221}{2607.13221}, 2026.

\bibitem[Marchant(1979)]{marchant1979effective}
J.~Marchant.
\newblock {Effective-Medium Theory Applied to Resistor Networks: An Electrical
  Network Theory Interpretation}.
\newblock \emph{Journal of Physics C: Solid State Physics}, 12\penalty0
  (13):\penalty0 L517--L520, 1979.
\newblock \doi{10.1088/0022-3719/12/13/006}.

\bibitem[Md~Sami and Naeini(2024)]{sami2024gsp}
N.~Md~Sami and M.~Naeini.
\newblock {GSP and Statistical Analysis of Single Line Failure Impact and
  Spread in Power Systems}.
\newblock In \emph{North American Power Symposium (NAPS)}, pages 1--6, 2024.
\newblock \doi{10.1109/naps61145.2024.10741765}.

\bibitem[Mohar(1991)]{mohar1991laplacian}
B.~Mohar.
\newblock {The Laplacian Spectrum of Graphs}.
\newblock In Y.~Alavi, G.~Chartrand, O.~R. Oellermann, and A.~J. Schwenk,
  editors, \emph{Graph Theory, Combinatorics, and Applications}, volume~2,
  pages 871--898. Wiley, 1991.

\bibitem[Motter et~al.(2005)Motter, Zhou, and Kurths]{motter2005paradox}
A.~E. Motter, C.~Zhou, and J.~Kurths.
\newblock {Network Synchronization, Diffusion, and the Paradox of
  Heterogeneity}.
\newblock \emph{Physical Review E}, 71\penalty0 (1), 2005.
\newblock \doi{10.1103/physreve.71.016116}.

\bibitem[Målqvist and Peterseim(2014)]{malqvist2014localization}
A.~Målqvist and D.~Peterseim.
\newblock {Localization of Elliptic Multiscale Problems}.
\newblock \emph{Mathematics of Computation}, 83\penalty0 (290):\penalty0
  2583--2603, 2014.
\newblock \doi{10.1090/s0025-5718-2014-02868-8}.

\bibitem[Nakiganda and Chatzivasileiadis(2023)]{nakiganda2023gnn}
A.~M. Nakiganda and S.~Chatzivasileiadis.
\newblock {Graph Neural Networks for Fast Contingency Analysis of Power
  Systems}.
\newblock arXiv:\href{https://arxiv.org/abs/2310.04213}{2310.04213}, 2023.

\bibitem[Nicolaides(1987)]{nicolaides1987deflation}
R.~A. Nicolaides.
\newblock {Deflation of Conjugate Gradients with Applications to Boundary Value
  Problems}.
\newblock \emph{SIAM Journal on Numerical Analysis}, 24\penalty0 (2):\penalty0
  355--365, 1987.
\newblock \doi{10.1137/0724027}.

\bibitem[Ramakrishna and Scaglione(2021)]{ramakrishna2021gridgsp}
R.~Ramakrishna and A.~Scaglione.
\newblock {Grid-Graph Signal Processing (Grid-GSP): A Graph Signal Processing
  Framework for the Power Grid}.
\newblock \emph{IEEE Transactions on Signal Processing}, 69:\penalty0
  2725--2739, 2021.
\newblock \doi{10.1109/tsp.2021.3075145}.

\bibitem[Rivera et~al.(2025)Rivera, Bhagavathula, Carbonero, and
  Donti]{rivera2025pfdelta}
A.~K. Rivera, A.~Bhagavathula, A.~Carbonero, and P.~Donti.
\newblock {PF$\Delta{}$: A Benchmark Dataset for Power Flow Under Load,
  Generation, and Topology Variations}.
\newblock arXiv:\href{https://arxiv.org/abs/2510.22048}{2510.22048}, 2025.

\bibitem[Rogers et~al.(2008)Rogers, Pérez~Castillo, Kühn, and
  Takeda]{rogers2008cavity}
T.~Rogers, I.~Pérez~Castillo, R.~Kühn, and K.~Takeda.
\newblock {Cavity Approach to the Spectral Density of Sparse Symmetric Random
  Matrices}.
\newblock \emph{Physical Review E}, 78\penalty0 (3), 2008.
\newblock \doi{10.1103/physreve.78.031116}.

\bibitem[Saad(2003)]{saad2003iterative}
Y.~Saad.
\newblock {Iterative Methods for Sparse Linear Systems}, 2003.

\bibitem[Saad et~al.(2000)Saad, Yeung, Erhel, and Guyomarc'h]{saad2000deflated}
Y.~Saad, M.~Yeung, J.~Erhel, and F.~Guyomarc'h.
\newblock {A Deflated Version of the Conjugate Gradient Algorithm}.
\newblock \emph{SIAM Journal on Scientific Computing}, 21\penalty0
  (5):\penalty0 1909--1926, 2000.
\newblock \doi{10.1137/s1064829598339761}.

\bibitem[Silva and Costa(2012)]{silva2012local}
F.~N. Silva and L.~d.~F. Costa.
\newblock {Local Dimension of Complex Networks}.
\newblock arXiv:\href{https://arxiv.org/abs/1209.2476}{1209.2476}, 2012.

\bibitem[Spielman and Srivastava(2011)]{spielman2011sparsification}
D.~A. Spielman and N.~Srivastava.
\newblock {Graph Sparsification by Effective Resistances}.
\newblock \emph{SIAM Journal on Computing}, 40\penalty0 (6):\penalty0
  1913--1926, 2011.
\newblock \doi{10.1137/080734029}.

\bibitem[Stott et~al.(2009)Stott, Jardim, and Alsaç]{stott2009dc}
B.~Stott, J.~Jardim, and O.~Alsaç.
\newblock {DC Power Flow Revisited}.
\newblock \emph{IEEE Transactions on Power Systems}, 24\penalty0 (3):\penalty0
  1290--1300, 2009.
\newblock \doi{10.1109/tpwrs.2009.2021235}.

\bibitem[Strake et~al.(2019)Strake, Kaiser, Basiri, Ronellenfitsch, and
  Witthaut]{strake2019nonlocal}
J.~Strake, F.~Kaiser, F.~Basiri, H.~Ronellenfitsch, and D.~Witthaut.
\newblock {Non-Local Impact of Link Failures in Linear Flow Networks}.
\newblock \emph{New Journal of Physics}, 21\penalty0 (5):\penalty0 053009,
  2019.
\newblock \doi{10.1088/1367-2630/ab13ba}.

\bibitem[Thurner et~al.(2018)Thurner, Scheidler, Schäfer, Menke, Dollichon,
  Meier, Meinecke, and Braun]{thurner2018pandapower}
L.~Thurner, A.~Scheidler, F.~Schäfer, J.-H. Menke, J.~Dollichon, F.~Meier,
  S.~Meinecke, and M.~Braun.
\newblock {Pandapower—An Open-Source Python Tool for Convenient Modeling,
  Analysis, and Optimization of Electric Power Systems}.
\newblock \emph{IEEE Transactions on Power Systems}, 33\penalty0 (6):\penalty0
  6510--6521, 2018.
\newblock \doi{10.1109/tpwrs.2018.2829021}.

\bibitem[Turitsyn and Kaplunovich(2013)]{turitsyn2012n2}
K.~S. Turitsyn and P.~A. Kaplunovich.
\newblock {Fast Algorithm for N-2 Contingency Problem}.
\newblock In \emph{Hawaii International Conference on System Sciences}, pages
  2161--2166, 2013.
\newblock \doi{10.1109/hicss.2013.233}.

\bibitem[Weiße et~al.(2006)Weiße, Wellein, Alvermann, and
  Fehske]{weisse2006kernel}
A.~Weiße, G.~Wellein, A.~Alvermann, and H.~Fehske.
\newblock {The Kernel Polynomial Method}.
\newblock \emph{Reviews of Modern Physics}, 78\penalty0 (1):\penalty0 275--306,
  2006.
\newblock \doi{10.1103/revmodphys.78.275}.

\bibitem[Weyl(1912)]{weyl1912asymptotische}
H.~Weyl.
\newblock {Das asymptotische Verteilungsgesetz der Eigenwerte linearer
  partieller Differentialgleichungen (mit einer Anwendung auf die Theorie der
  Hohlraumstrahlung)}.
\newblock \emph{Mathematische Annalen}, 71\penalty0 (4):\penalty0 441--479,
  1912.
\newblock \doi{10.1007/bf01456804}.

\bibitem[Wu et~al.(2025)Wu, Scaglione, Miguel, and Arnold]{wu2025universal}
T.~Wu, A.~Scaglione, S.~Miguel, and D.~Arnold.
\newblock {Universal Graph Learning for Power System Reconfigurations: Transfer
  Across Topology Variations}.
\newblock arXiv:\href{https://arxiv.org/abs/2509.08672}{2509.08672}, 2025.

\bibitem[Yang et~al.(2026)Yang, Sheng, Lin, Liu, Wang, Yang, and
  Wu]{yang2026phypro}
X.~Yang, Z.~Sheng, C.~Lin, H.~Liu, Q.~Wang, Y.~Yang, and W.~Wu.
\newblock {PhyPro-FM: A Physics and Prompt-Guided Graph Foundation Model for
  Contingency Analysis}.
\newblock arXiv:\href{https://arxiv.org/abs/2610.26351}{2610.26351}, 2026.

\bibitem[Zhou et~al.(2006)Zhou, Motter, and Kurths]{zhou2006universality}
C.~Zhou, A.~E. Motter, and J.~Kurths.
\newblock {Universality in the Synchronization of Weighted Random Networks}.
\newblock \emph{Physical Review Letters}, 96\penalty0 (3), 2006.
\newblock \doi{10.1103/physrevlett.96.034101}.

\bibitem[Zimmerman et~al.(2011)Zimmerman, Murillo-Sanchez, and
  Thomas]{zimmerman2011matpower}
R.~D. Zimmerman, C.~E. Murillo-Sanchez, and R.~J. Thomas.
\newblock {MATPOWER: Steady-State Operations, Planning, and Analysis Tools for
  Power Systems Research and Education}.
\newblock \emph{IEEE Transactions on Power Systems}, 26\penalty0 (1):\penalty0
  12--19, 2011.
\newblock \doi{10.1109/tpwrs.2010.2051168}.

\end{thebibliography}

\appendix

\section{Proofs of the standard results}\label{app:proofs-setup}

This appendix proves the results of \cref{sec:setup} in the order in which the body uses them, first those about the
projector $\bm\Pi$ and the outage formula \eqref{eq:glodf}, then those about the normalized operator $\bm A$ and the
filters. Throughout, the proofs use that the null space of $\bm L$ is spanned by $\mathbf 1$, by \eqref{as:positive}
and \eqref{as:connected}, so that the range of $\bm L$ is $\mathbf 1^\perp$ and two solutions of $\bm L\bm y = \bm x$
differ by a multiple of $\mathbf 1$, and that $\bm C^\top$ annihilates this multiple, because every column of $\bm C$
sums to zero.

\begin{proposition}[the symmetric sensitivity; after \citet{spielman2011sparsification}]\label{prop:projector}
Under \eqref{as:positive} and \eqref{as:connected}, $\bm\Pi$ is the orthogonal projector onto the cut space, and its
rank is $n - 1$. Consequently, for all lines $\ell$ and $k$,
\begin{equation}\label{eq:pi-entries}
  0 \le \Pi_{kk} \le 1, \qquad |\Pi_{\ell k}| \le \sqrt{\Pi_{\ell\ell}\Pi_{kk}} \le 1, \qquad
  \sum_{\ell \in \mathcal E} \Pi_{\ell k}^2 = \Pi_{kk} .
\end{equation}
\end{proposition}
\begin{proof}[Proof of \cref{prop:projector}]\pflabel{prop:projector}
We show that $\bm\Pi$ is symmetric and idempotent and that its range is the cut space, the range of
$\bm B^{1/2}\bm C^\top$. Symmetry is clear from \eqref{eq:pi-def}, and since
$\bm C\bm B^{1/2}\bm B^{1/2}\bm C^\top = \bm L$ and $\bm L^+\bm L\bm L^+ = \bm L^+$,
\[
  \bm\Pi^2 = \bm B^{1/2}\bm C^\top\bm L^+\bigl(\bm C\bm B\bm C^\top\bigr)\bm L^+\bm C\bm B^{1/2}
  = \bm B^{1/2}\bm C^\top\bm L^+\bm C\bm B^{1/2} = \bm\Pi .
\]
The range of $\bm\Pi$ lies in the cut space, and it contains the cut space because, for $\bm y =
\bm B^{1/2}\bm C^\top\bm\theta$, the vector $\bm L^+\bm L\bm\theta$ is the orthogonal projection of $\bm\theta$ onto
$\mathbf 1^\perp$ and so differs from $\bm\theta$ by a multiple of $\mathbf 1$, which $\bm C^\top$ annihilates; hence
$\bm\Pi\bm y = \bm B^{1/2}\bm C^\top\bm L^+\bm L\bm\theta = \bm y$. The rank of $\bm\Pi$ is therefore that of
$\bm B^{1/2}\bm C^\top$, which equals the rank $n - 1$ of $\bm L$. For the entries, let $\mathbf 1_k \in \Reals^m$ be
the indicator vector of line $k$. Since $\bm\Pi$ is symmetric and idempotent, $\Pi_{\ell k} = (\bm\Pi\mathbf
1_\ell)^\top\bm\Pi\mathbf 1_k$, so $\Pi_{kk} = \|\bm\Pi\mathbf 1_k\|_2^2$, which lies in $[0, 1]$ because an
orthogonal projector does not increase the Euclidean norm. The middle relation of \eqref{eq:pi-entries} is the
Cauchy--Schwarz inequality for $\bm\Pi\mathbf 1_\ell$ and $\bm\Pi\mathbf 1_k$, and summing $\Pi_{\ell k}^2$ over
$\ell$ gives $\|\bm\Pi\mathbf 1_k\|_2^2 = \Pi_{kk}$, the last relation.
\end{proof}

The complementary projector $\bm I - \bm\Pi$ projects onto the orthogonal complement of the cut space, the
\emph{cycle space} $\bm B^{-1/2}\ker\bm C$. It holds the scaled flows that satisfy Kirchhoff's current law with no
injection and is spanned by the scaled circulations around the cycles of the grid, each of which is nonzero on
exactly the lines of its cycle. The next lemma shows that the margin $\tau_k$ is the squared length of the part of
the indicator vector of line $k$ that lies in this space.

\begin{lemma}[margins]\label{lem:margin}
Under \eqref{as:positive} and \eqref{as:connected}, $\tau_k = \|(\bm I - \bm\Pi)\mathbf 1_k\|_2^2$, and $\tau_k = 0$
exactly when line $k$ is a bridge. If $k$ is not a bridge and $\Omega_k$ is the effective resistance between the
endpoints of $k$ in the grid without $k$, then
\begin{equation}\label{eq:margin-resistance}
  \tau_k = \frac{1}{1 + b_k \Omega_k} .
\end{equation}
\end{lemma}
\begin{proof}[Proof of \cref{lem:margin}]\pflabel{lem:margin}
Applied to the projector $\bm I - \bm\Pi$, the computation of $\Pi_{kk}$ in the proof of \cref{prop:projector} gives
$\tau_k = 1 - \Pi_{kk} = \|(\bm I - \bm\Pi)\mathbf 1_k\|_2^2$. This vanishes exactly when $\mathbf 1_k$ is orthogonal
to the cycle space, that is, when no cycle passes through $k$, which happens exactly when removing $k$ disconnects
the grid. For \eqref{eq:margin-resistance}, \eqref{eq:pi-def} gives $\Pi_{kk} = b_k\bm c_k^\top\bm
L^+\bm c_k$, where $\bm c_k^\top\bm L^+\bm c_k$ is the effective resistance between the endpoints of $k$. That
resistance is that of the line itself, $1/b_k$, in parallel with the rest of the grid, $\Omega_k$, so it equals
$\Omega_k/(1 + b_k\Omega_k)$, and therefore $\Pi_{kk} = b_k\Omega_k/(1 + b_k\Omega_k)$, whose complement is
\eqref{eq:margin-resistance}.
\end{proof}

Since $\bm M_{\{k\}} = \tau_k$, \cref{lem:margin} is the single-line case of a criterion that holds for every outage
set. \Citet[Sections~II and~III]{alsac1983compensation} applied the
matrix inversion lemma to a change in several lines at once, which gives \eqref{eq:glodf}, and remarked that the
matrix the formula inverts can be singular only if the change cuts some bus off from the rest of the grid.
\Citet{guler2007glodf} wrote the formula for line flows, deriving it by induction on the number of outaged lines, and
\citet[Theorem~2]{guler2007island} proved that the matrix is singular if and only if the outage set contains a cut
set. In the scaling of \eqref{eq:pi-def} that matrix is $\bm M_{\mathcal O}$, and \cref{prop:glodf} proves both
results again in this form.

\begin{proposition}[generalized LODFs; after \citet{alsac1983compensation}, \citet{guler2007glodf} and \citet{guler2007island}]\label{prop:glodf}
Assume \eqref{as:dc} to \eqref{as:connected}, and let $\mathcal O$ be an outage set. Then
$\bm 0 \preceq \bm M_{\mathcal O} \preceq \bm I$, and $\bm M_{\mathcal O}$ is positive definite exactly when
$\mathcal O$ contains no cut set. In that case the flows on the remaining lines after the outage are
$\bm f_{\mathcal R} + \Delta\bm f_{\mathcal R}$, with $\Delta\bm f_{\mathcal R}$ given by \eqref{eq:glodf}.
\end{proposition}
\begin{proof}[Proof of \cref{prop:glodf}]\pflabel{prop:glodf}
We first prove the criterion for $\bm M_{\mathcal O} \succ \bm 0$ and then build the state after the outage from the
intact grid. Let $\bm J$ be the $m \times |\mathcal O|$ matrix that pads a vector on $\mathcal O$ with zeros to a
vector on $\mathcal E$. Then $\bm M_{\mathcal O} = \bm J^\top(\bm I - \bm\Pi)\bm J$, and since $\bm I - \bm\Pi$ is an
orthogonal projector, $\bm x^\top\bm M_{\mathcal O}\bm x = \|(\bm I - \bm\Pi)\bm J\bm x\|_2^2$ lies between $0$ and
$\|\bm x\|_2^2$, which gives $\bm 0 \preceq \bm M_{\mathcal O} \preceq \bm I$. The form vanishes for some
$\bm x \ne \bm 0$ exactly when a nonzero vector of the cut space is supported on $\mathcal O$, that is, when there are
angles $\bm\theta$ for which $\bm C^\top\bm\theta$ is nonzero on some line of $\mathcal O$ and zero on every line of
$\mathcal R$. Such angles are constant on each connected component of the graph $(\mathcal V, \mathcal R)$ and differ
between two of them, so they exist exactly when removing $\mathcal O$ disconnects the grid, that is, when
$\mathcal O$ contains a cut set.

Now let $\mathcal O$ contain no cut set, and let $\bm C_{\mathcal O}$ and $\bm C_{\mathcal R}$ hold the columns of
$\bm C$ for the lines in $\mathcal O$ and in $\mathcal R$. Adding the transfers $\bm C_{\mathcal O}\bm t$ to the
injections of the intact grid, for some $\bm t \in \Reals^{|\mathcal O|}$, changes the flows to
$\bm f' = \bm f + \bm\Psi\bm C_{\mathcal O}\bm t$. If $\bm t$ is chosen so that $\bm f'_{\mathcal O} = \bm t$, the
outaged lines carry exactly these transfers, and the angles $\bm\theta'$ of this state satisfy
\[
  \bm C_{\mathcal R}\bm B_{\mathcal R}\bm C_{\mathcal R}^\top\bm\theta'
  = \bm p + \bm C_{\mathcal O}\bm t - \bm C_{\mathcal O}\bm f'_{\mathcal O} = \bm p ,
\]
the DC power-flow equations of the grid without $\mathcal O$. That grid is connected, so its angles are unique up to
a common shift and $\bm f'_{\mathcal R}$ are its flows. By \eqref{eq:pi-def},
$(\bm\Psi\bm C)_{\mathcal O\mathcal O} = \bm B_{\mathcal O}^{1/2}\bm\Pi_{\mathcal O\mathcal O}\bm B_{\mathcal
O}^{-1/2}$, so the condition $\bm f'_{\mathcal O} = \bm t$, which reads $(\bm I - (\bm\Psi\bm C)_{\mathcal O\mathcal
O})\bm t = \bm f_{\mathcal O}$, has the solution $\bm t = \bm B_{\mathcal O}^{1/2}\bm M_{\mathcal O}^{-1}\bm
B_{\mathcal O}^{-1/2}\bm f_{\mathcal O}$. The change on the remaining lines is then $\Delta\bm f_{\mathcal R} =
(\bm\Psi\bm C)_{\mathcal R\mathcal O}\bm t = \bm B_{\mathcal R}^{1/2}\bm\Pi_{\mathcal R\mathcal O}\bm B_{\mathcal
O}^{-1/2}\bm t$, which is \eqref{eq:glodf}.
\end{proof}

The remaining results concern the normalized operator, and the first of them shows that a diagonal scaling of the
buses leaves $\bm\Pi$ and the flows unchanged, which is what allows a filter to work with $\bm A$ in place of $\bm L$.

\begin{lemma}[diagonal scaling]\label{lem:scaling}
Assume \eqref{as:positive} and \eqref{as:connected}, let $\bm Q$ be an $n \times n$ diagonal matrix with positive
diagonal, and set $\widetilde{\bm C}_{\bm Q} = \bm Q^{-1/2}\bm C\bm B^{1/2}$ and $\bm A_{\bm Q} =
\widetilde{\bm C}_{\bm Q}\widetilde{\bm C}_{\bm Q}^\top = \bm Q^{-1/2}\bm L\bm Q^{-1/2}$. Then
\begin{equation}\label{eq:scaling}
  \bm\Pi = \widetilde{\bm C}_{\bm Q}^\top\bm A_{\bm Q}^+\widetilde{\bm C}_{\bm Q},
  \qquad
  \bm\Psi\bm p = \bm B^{1/2}\widetilde{\bm C}_{\bm Q}^\top\bm A_{\bm Q}^+\bm Q^{-1/2}\bm p
  \quad \text{for every } \bm p \text{ with } \mathbf 1^\top\bm p = 0 .
\end{equation}
The choice $\bm Q = \bm I$ gives $\bm L$ itself, and $\bm Q = \bm D$ gives $\bm A$ and $\widetilde{\bm C}$.
\end{lemma}
\begin{proof}[Proof of \cref{lem:scaling}]\pflabel{lem:scaling}
We show that $\bm Q^{-1/2}\bm A_{\bm Q}^+\bm Q^{-1/2}$ acts as $\bm L^+$ on balanced vectors, up to a multiple of
$\mathbf 1$ that $\bm C^\top$ annihilates. Since $\bm A_{\bm Q}\bm y = \bm 0$ exactly when $\bm L\bm Q^{-1/2}\bm y =
\bm 0$, the null space of $\bm A_{\bm Q}$ is spanned by $\bm Q^{1/2}\mathbf 1$. For $\bm x$ with
$\mathbf 1^\top\bm x = 0$, the vector $\bm Q^{-1/2}\bm x$ is orthogonal to $\bm Q^{1/2}\mathbf 1$ and so lies in the
range of $\bm A_{\bm Q}$, where $\bm A_{\bm Q}\bm A_{\bm Q}^+$ acts as the identity. Hence
$\bm y = \bm Q^{-1/2}\bm A_{\bm Q}^+\bm Q^{-1/2}\bm x$ satisfies
\[
  \bm L\bm y = \bm Q^{1/2}\bm A_{\bm Q}\bm A_{\bm Q}^+\bm Q^{-1/2}\bm x = \bm x ,
\]
so $\bm y$ and $\bm L^+\bm x$ differ by a multiple of $\mathbf 1$ and $\bm C^\top\bm y = \bm C^\top\bm L^+\bm x$.
Taking $\bm x = \bm C\bm B^{1/2}\mathbf 1_k$ for each line $k$ gives the first identity in \eqref{eq:scaling}, and
taking $\bm x = \bm p$ and multiplying by $\bm B$ gives the second, since $\bm\Psi\bm p = \bm B\bm C^\top\bm L^+\bm
p$.
\end{proof}

With $\bm Q = \bm D$, expanding $\bm A^+ = \sum_{j \ge 2}\mu_j^{-1}\bm v_j\bm v_j^\top$ in the first identity of
\eqref{eq:scaling} gives \eqref{eq:pi-modes}. The line vectors $\bm u_j$ of \eqref{eq:pi-modes} are orthonormal, since $\bm u_i^\top\bm u_j =
(\mu_i\mu_j)^{-1/2}\bm v_i^\top\bm A\bm v_j$ is one for $i = j$ and zero otherwise, so the terms of \eqref{eq:pi-modes}
are mutually orthogonal projectors of rank one. The eigenvalues $\mu_j$ of these terms lie in $(0, 2]$, as the next
lemma shows.

\begin{lemma}[spectrum of $\bm A$; after \citet{chung1997spectral}]\label{lem:spectrum}
Under \eqref{as:positive} and \eqref{as:connected}, the eigenvalues of $\bm A$ satisfy $0 = \mu_1 < \mu_2 \le \dots
\le \mu_n \le 2$, the eigenvalue $\mu_1 = 0$ has the eigenvector $\bm D^{1/2}\mathbf 1$ up to scaling, and
$\mu_j = \lambda_j(\bm L, \bm D)$ for every $j$.
\end{lemma}
\begin{proof}[Proof of \cref{lem:spectrum}]\pflabel{lem:spectrum}
The first two statements follow from the Rayleigh quotient \eqref{eq:rayleigh}, whose denominator is positive because
$\bm D$ is positive definite under \eqref{as:positive} and \eqref{as:connected}. Its numerator is nonnegative, so
$\bm A \succeq \bm 0$, and since $\bm A\bm v = \bm 0$ exactly when $\bm L\bm D^{-1/2}\bm v = \bm 0$, the null space of
$\bm A$ is spanned by $\bm D^{1/2}\mathbf 1$, which gives $\mu_1 = 0 < \mu_2$. For the upper bound,
$(x_i - x_k)^2 \le 2x_i^2 + 2x_k^2$ on every line, and summing with the weights $b_e$ gives
$\bm x^\top\bm L\bm x \le 2\sum_i x_i^2\sum_{e \ni i} b_e = 2\,\bm x^\top\bm D\bm x$, so the quotient, and with it
$\mu_n$, never exceeds $2$. Finally, multiplying $\bm A\bm v = \mu\bm v$ by $\bm D^{1/2}$ turns it into
$\bm L\bm x = \mu\bm D\bm x$, so the eigenvalues of $\bm A$ are those of the pencil $(\bm L, \bm D)$.
\end{proof}

The locality of polynomial filters, \cref{lem:locality}, follows from the sparsity pattern of $\bm A$ alone.

\begin{proof}[Proof of \cref{lem:locality}]\pflabel{lem:locality}
The entry $(\bm A^s)_{ij}$ is a sum over sequences of buses $i = i_0, i_1, \dots, i_s = j$ in which consecutive buses
are equal or joined by a line, since $A_{ij} = 0$ otherwise, so it vanishes when no path of at most $s$ lines joins
$i$ and $j$. Hence $h(\bm A)_{ij} = 0$ when the buses are more than $K - 1$ lines apart. The column of
$\widetilde{\bm C}$ for line $k$ is nonzero only at the two endpoints of $k$, so the entry $(\ell, k)$ of
$\widetilde{\bm C}^\top h(\bm A)\widetilde{\bm C}$ combines the entries $h(\bm A)_{ij}$ with $i$ an endpoint of
$\ell$ and $j$ an endpoint of $k$, all of which vanish when $\dist(\ell, k) > K - 1$.
\end{proof}

How many hops suffice follows from the classical bound on Chebyshev residuals, which we state for the residuals
$\delta$ of \cref{sec:filters}, polynomials of degree $K$ with $\delta(0) = -1$.

\begin{lemma}[Chebyshev residual; \citet{saad2003iterative}]\label{lem:chebyshev}
Let $0 < \mu_- < \mu_+$, let $\kappa = \mu_+/\mu_-$, and let $T_K$ be the Chebyshev polynomial of the first kind of
degree $K$.
\begin{enumerate}[label=(\roman*), ref=(\roman*)]
  \item\label{it:cheb-min} Among polynomials $\delta$ of degree at most $K$ with $\delta(0) = -1$, the largest value
  of $|\delta|$ on $[\mu_-, \mu_+]$ is smallest for
  \[
    \delta^\star(\mu) = -\frac{T_K\bigl((\mu_+ + \mu_- - 2\mu)/(\mu_+ - \mu_-)\bigr)}{T_K\bigl((\kappa + 1)/(\kappa - 1)\bigr)},
  \]
  and that value is $1/T_K\bigl((\kappa + 1)/(\kappa - 1)\bigr)$.
  \item\label{it:cheb-k} For $0 < \varepsilon < 1$, this value is at most $\varepsilon$ exactly when
  $K \ge \operatorname{arccosh}(1/\varepsilon)/\operatorname{arccosh}\bigl((\kappa + 1)/(\kappa - 1)\bigr)$.
\end{enumerate}
\end{lemma}
\begin{proof}[Proof of \cref{lem:chebyshev}]\pflabel{lem:chebyshev}
Part \ref{it:cheb-min} is \citet[Theorem~6.25]{saad2003iterative} for polynomials equal to one at the point $0$
outside $[\mu_-, \mu_+]$, applied to $-\delta$. That theorem writes the minimizer as
$T_K(1 + 2(\mu - \mu_+)/(\mu_+ - \mu_-))/T_K(1 + 2(0 - \mu_+)/(\mu_+ - \mu_-))$, which equals $-\delta^\star$ because
$T_K$ is even or odd, and its largest modulus on the interval is the reciprocal of the denominator, since $T_K$ has
largest modulus one on $[-1, 1]$. Dividing the numerator and the denominator of $(\mu_+ + \mu_-)/(\mu_+ - \mu_-)$ by
$\mu_-$ gives $(\kappa + 1)/(\kappa - 1)$. For part \ref{it:cheb-k}, $T_K(x) = \cosh(K\operatorname{arccosh}x)$ for
$x \ge 1$ \citep[Equation~(6.110)]{saad2003iterative}, and $\cosh$ increases on $[0, \infty)$, so
$1/T_K((\kappa + 1)/(\kappa - 1)) \le \varepsilon$ exactly when $K\operatorname{arccosh}((\kappa + 1)/(\kappa - 1))
\ge \operatorname{arccosh}(1/\varepsilon)$.
\end{proof}

With $\mu_- = \mu_{r+2}$ and $\mu_+ = \mu_n$, so that $\kappa = \kr$, the filter $h = (1 + \delta^\star)/\mu$ is a
polynomial of degree $K - 1$, because $\delta^\star(0) = -1$, and its spectral errors are values of $\delta^\star$ on
$[\mu_{r+2}, \mu_n]$. By \cref{lem:chebyshev}\ref{it:cheb-min}, its accuracy is at most $1/T_K((\kr + 1)/(\kr -
1))$, and by \cref{lem:chebyshev}\ref{it:cheb-k} this is at most $\varepsilon$ once $K$ reaches $\Kb(\varepsilon)$ of
\eqref{eq:kb-def}. The approximation in \eqref{eq:kb-def} follows from
$\operatorname{arccosh}x = \ln(x + \sqrt{x^2 - 1})$. With $x = (\kappa + 1)/(\kappa - 1)$ this gives
$\operatorname{arccosh}((\kappa + 1)/(\kappa - 1)) = \ln\bigl((\sqrt\kappa + 1)/(\sqrt\kappa - 1)\bigr) = 2/\sqrt\kappa
+ O(\kappa^{-3/2})$, and with $x = 1/\varepsilon$ it gives $\operatorname{arccosh}(1/\varepsilon) = \ln(2/\varepsilon) +
O(\varepsilon^2)$, so the ratio in \eqref{eq:kb-def} is $\tfrac12\sqrt{\kr}\ln(2/\varepsilon)$ up to a relative error of
order $1/\kr + \varepsilon^2$.

\section{The grids and their reductions}\label{app:grids}

This appendix describes the grids of \cref{sec:grids} and the exact reduction that brings the grids with negative
reactances under the assumptions of \cref{sec:setup}. It first lists the grids and says how their eigenvalues are
computed. It then shows where the negative reactances occur and how Kron reduction eliminates them, proves that each group
of eliminated buses becomes a set of generalized branches, describes the one change we make to a grid, and closes with
the form in which the results of \cref{sec:setup,sec:depth} hold for the reduced grids.

\subsection{The grids and their eigenvalues}\label{app:exact}

\begin{table}[p]
\centering
\footnotesize
\caption{The grids, one row per grid, grouped by family and sorted by size. The first four numeric columns describe the
file: buses, in-service lines, lines with a negative reactance and lines with zero reactance. The next two describe the
reductions of \cref{app:kron,app:repair}: buses removed by Kron reduction, and transformers whose negative reactance was
changed. The last four describe the DC model on which every result is checked: buses $n$, edges (pairs of adjacent
buses, so that parallel lines count once), edges with a negative weight left by the Kron reduction, and the condition
number $\kr$ with $r/n = \fixed{0.5\%}$ deflated modes, rounded to three significant figures. The grids with no negative
or zero reactance are used as they are, apart from the restriction to the largest connected component, which drops a few
buses on two PGLib-OPF grids.}
\label{tab:grids}
\gridtabsep
\pgfplotstabletypeset[
  col sep=comma,
  columns={famshow,label,n_file,m_file,neg_x,zero_x,kron,nonpassive,n,edges,neg_edges,kappa},
  column type=r,
  grids layout,
  columns/famshow/.style={string type, column name={Family}, column type=l},
  columns/label/.style={string type, column name={Grid}, column type=l},
  columns/n_file/.style={column name={Buses}},
  columns/m_file/.style={column name={Lines}},
  columns/neg_x/.style={column name={$x < 0$}},
  columns/zero_x/.style={column name={$x = 0$}},
  columns/kron/.style={column name={Kron}},
  columns/nonpassive/.style={column name={Repaired}},
  columns/n/.style={column name={$n$}},
  columns/edges/.style={column name={Edges}},
  columns/neg_edges/.style={column name={Negative}},
  columns/kappa/.style={column name={$\kr$}, grids kappa},
  every last row/.style={after row=\bottomrule},
]{\figdata{grids}}
\end{table}

\Cref{tab:grids} lists the \R{gt-grids} grids, with the size of each reduction and the condition number $\kr$ of the
model on which every result is checked. The denominator $\mu_{r+2}$ of $\kr$ is located by bisection on a shift $t$,
with the number of eigenvalues of $\bm A$ below $t$ counted by the law of inertia from the signs of the pivots of a
symmetric factorization of $\bm A - t\bm I$, and the numerator $\mu_n$ comes from the Lanczos method. Both meet the
relative tolerance of $\fixed{10^{-3}}$ that \cref{sec:grids} calls exact.

\subsection{Kron reduction of the negative reactances}\label{app:kron}

\begin{figure}[tbp]
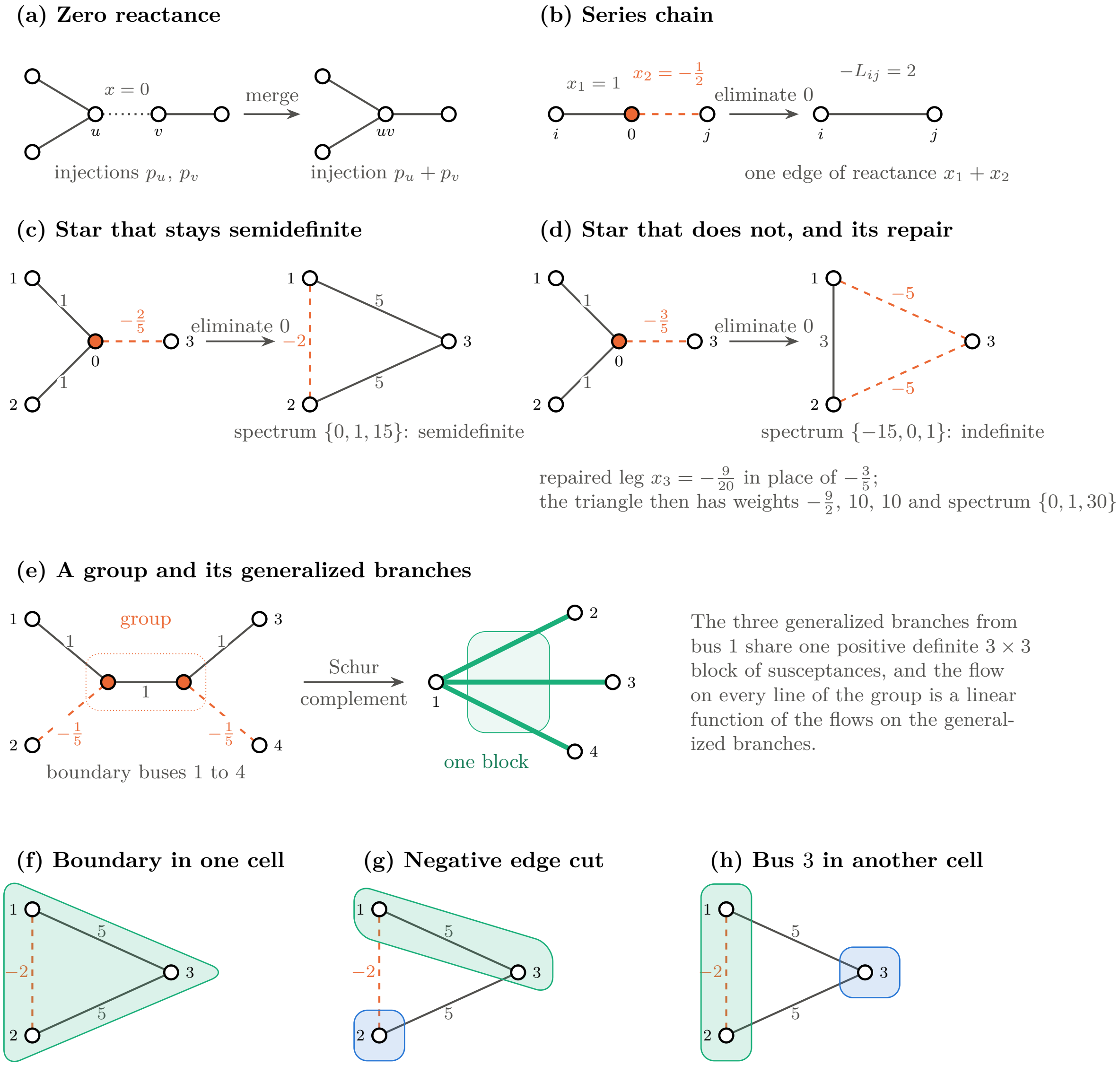

\centering
\resizebox{\linewidth}{!}{\tikzfigpad{21.8pt}{3.8pt}}
\caption{The reductions of \cref{app:grids} on toy graphs. White buses are kept and orange buses are eliminated; solid
grey lines have a positive reactance, and dashed orange ones a negative reactance or, after a reduction, a negative
weight. Labels before an arrow are reactances $x$ in per unit, and labels after it are the edge weights $-L_{ij}$ of the
reduced Laplacian. (a)~A line of zero reactance ties its buses to one angle, so we merge them and add their injections.
(b)~A series chain with a negative line reduces to one positive edge when its total reactance is positive. (c)~A star
with one negative leg becomes a triangle with one negative weight, between the terminals of its two positive legs, and
the Laplacian of the triangle is still positive semidefinite. (d)~With a more negative leg the triangle has a negative
eigenvalue, and the repair shortens the negative leg until the Laplacian is semidefinite. (e)~A group of two eliminated
buses with four boundary buses becomes three generalized branches from bus~$1$ that share one positive definite block,
although two of the lines of the group are negative. (f)--(h)~Three ways a partition into the cells of
\cref{thm:cells}\ref{it:cells-low} can treat the triangle of (c). (f)~A cell that holds all three buses keeps the whole
triangle, whose Laplacian is semidefinite. (g)~A partition that cuts the negative edge violates the sign condition of
\cref{thm:cells}\ref{it:cells-low}. (h)~A cell that holds the negative edge but not bus~$3$ keeps the negative weight
without the positive ones that offset it, and its internal Laplacian is indefinite.}
\label{fig:reductions}
\end{figure}

With a negative susceptance, $\bm B^{1/2}$ is not real, so the matrix $\bm\Pi$ of \eqref{eq:pi-def} is not defined.
On the large ACTIVSg grids, $\bm L$ grounded at one bus, that is, with the row and column of that bus removed, also has
one negative eigenvalue for each line of negative susceptance, as the signs of the pivots of its symmetric factorization
show. As \cref{sec:grids} notes, almost all of these lines have an endpoint that carries no injection. They fall into two
patterns, and \cref{fig:reductions} shows each step of their reduction on a toy graph small enough to check by hand.

The first pattern is the model of a three-winding transformer as a \emph{star}, an internal bus with no load and no
generator joined by three transformer lines, the \emph{legs}, to the buses at the three voltage levels. Because the
internal bus carries no injection, the current that enters through one leg leaves through another, so the reactance
between two windings is the sum of two legs. The three sums determine the three legs and conversely, and models of
three-winding transformers often have a negative leg \citep{holenarsipur1999threewinding}. \Citet{ding2019negative}
report negative reactances in the IEEE 300-bus and Polish cases and trace them to series compensation or to the coupling
between the windings of three-winding transformers. On the ACTIVSg grids, the Polish grids and one PGLib-OPF grid, every
negative line is a star leg, and stars with a negative leg also occur on the RTE grids and on a second PGLib-OPF grid. Of
the \R{na-stars} stars with a negative leg, all but \R{na-badpair} have a positive sum for every two legs. In each of the
remaining \R{na-badpair}, two windings have a negative reactance between them, which no transformer has, and we read
these entries as errors in the files.

The second pattern is a \emph{series chain}, a path through buses with exactly two lines each. On the RTE grids and one
PGLib-OPF grid, every such chain consists of transformer lines in series between the same two voltage levels, exactly one
of them negative, which we read as one transformer split into several lines. On the PEGASE grid, every chain is a
$400$~kV transmission line split into sections in series, some of them negative, and the file does not say what the
negative sections represent. The total reactance of each of the \R{na-chains} chains is positive. Apart from the
\R{na-badpair} stars above, the reactance that a transformer or a transmission line presents to the rest of the grid is
therefore positive in both patterns, and the negative reactances come from the way the files model these elements. The remaining
\R{na-neither} negative lines, transformers on \R{na-neither-grids} RTE grids, fit neither pattern, and the inertia test
below decides which of their buses to eliminate.

Before the reduction we remove the \R{gt-zero-total} lines of zero reactance, which occur on one PGLib-OPF grid. Such a
line forces its two buses to the same angle, so it carries whatever flow the rest of the grid assigns to it and
contributes no term to $\bm L$. We merge its two buses into one, add their injections and drop the line, which is exact
(\cref{fig:reductions}(a)). Lines of very small but nonzero reactance, which some files use for bus ties, stay in the
model, because they contribute their own terms to $\bm L$.

Let $\bm L^\circ$ be the Laplacian of the grid as the file gives it, negative susceptances included, on the bus set
$\mathcal V^\circ$, and let $\mathcal I \subset \mathcal V^\circ$ be a set of buses with no injection. If the block
$\bm L^\circ_{\mathcal I\mathcal I}$ is nonsingular, eliminating the angles at $\mathcal I$ from
$\bm L^\circ\bm\theta^\circ = \bm p^\circ$ leaves $\bm L\bm\theta = \bm p$ on the kept buses
$\mathcal V = \mathcal V^\circ \setminus \mathcal I$, with the Schur complement
\begin{equation}\label{eq:kron}
  \bm L = \bm L^\circ_{\mathcal V\mathcal V} - \bm L^\circ_{\mathcal V\mathcal I}\bigl(\bm L^\circ_{\mathcal I\mathcal I}\bigr)^{-1}
  \bm L^\circ_{\mathcal I\mathcal V} ,
\end{equation}
which is the Kron reduction of the grid onto $\mathcal V$ \citep{dorfler2013kron}. The angles at $\mathcal V$ are those
of the full grid, and the angles at $\mathcal I$ follow from them, so every flow of the full grid is recovered. A series
chain with a positive total reactance reduces to one positive edge (\cref{fig:reductions}(b)).

We choose $\mathcal I$ in two steps. It first contains the internal bus of every star, recognized as an endpoint of a
negative line that has no load, no generator and only transformer lines, and otherwise the endpoints of each negative
line that carry no injection. We accept $\mathcal I$ only if the reduced Laplacian \eqref{eq:kron}, grounded at one kept
bus, is positive definite. By the inertia additivity of \citet{haynsworth1968inertia}, the numbers of positive, negative
and zero eigenvalues of a symmetric matrix with a nonsingular leading block are the sums of those of the block and of
its Schur complement. The grounded reduced matrix is therefore positive definite exactly when
$\bm L^\circ_{\mathcal I\mathcal I}$ has as many negative eigenvalues as the grounded $\bm L^\circ$ and the reduced
matrix is nonsingular, which we test from the signs of the pivots of the two factorizations. If the test fails, we enlarge $\mathcal I$
along the series chain of each negative line and test again. On the \R{gt-neg-grids} grids with negative lines this eliminates \R{gt-kron-total} buses in
all, at most \R{gt-reduced-max-frac}\% of the buses of any grid, and every negative line has an endpoint in
$\mathcal I$. \Citet{chen2021signed} use the same additivity to relate the inertia of a signed Laplacian to that of its
Kron reduction, and \citet{ding2019negative} decide whether a Laplacian with negative lines is positive semidefinite by
a Schur complement against the Laplacian of its positive lines; here the additivity serves only to accept a choice of
$\mathcal I$.

An accepted reduction makes $\bm L$ positive semidefinite, but it does not make its off-diagonal entries nonpositive.
When the internal bus of a star is eliminated, its three terminal buses become joined pairwise by edges whose weights
are products of two leg susceptances divided by the sum of all three. With one negative leg this sum can be negative,
and then the edge between the terminals of the two positive legs has a negative weight (\cref{fig:reductions}(c)).
Negative edges remain on \R{gt-negedge-grids} of the \R{gt-neg-grids} grids, so $\bm L$ is still not of the form
$\bm C\bm B\bm C^\top$ with a positive diagonal $\bm B$. The next subsection shows that it has this form with a
block-diagonal $\bm B$, which is all that the results of \cref{sec:setup,sec:depth} need.

\subsection{Generalized branches}\label{app:genbranch}

Split $\mathcal I$ into its \emph{groups} $\mathcal I_c$, the connected components of the graph formed by the lines with
both endpoints in $\mathcal I$. The \emph{boundary} $\partial_c$ of group $c$ is the set of kept buses joined to
$\mathcal I_c$ by a line, and $d_c = |\partial_c|$. Let $\bm H_c$ be the Laplacian, on $\mathcal I_c \cup \partial_c$,
of the lines with an endpoint in $\mathcal I_c$. With its blocks indexed by $\mathcal I = \mathcal I_c$ and
$\partial = \partial_c$, its Schur complement onto the boundary,
\[
  \bm T_c = \bm H_{c,\partial\partial} - \bm H_{c,\partial\mathcal I}\bm H_{c,\mathcal I\mathcal I}^{-1}\bm H_{c,\mathcal I\partial} ,
\]
is a $d_c \times d_c$ matrix that describes the group as the kept buses see it.

\begin{proposition}[generalized branches]\label{prop:genbranch}
Assume \eqref{as:dc}, let $\mathcal I$ be a set of buses with no injection that contains an endpoint of every line with
a negative susceptance, and suppose that $\bm L^\circ_{\mathcal I\mathcal I}$ is nonsingular. Then the following hold.
\begin{enumerate}[label=(\roman*), ref=(\roman*)]
  \item\label{it:gb-sum} $\bm T_c\mathbf 1 = \bm 0$ for every group, and the reduced Laplacian is
  $\bm L = \sum_e b_e\bm c_e\bm c_e^\top + \sum_c \bm J_c\bm T_c\bm J_c^\top$, where the first sum runs over the lines
  with both endpoints kept, each with $b_e > 0$, and $\bm J_c$ pads a vector on $\partial_c$ with zeros to a vector on
  $\mathcal V$.
  \item\label{it:gb-factor} If $\bm T_c$ is positive semidefinite with $\ker\bm T_c = \operatorname{span}\{\mathbf 1\}$,
  then for any bus $j_c \in \partial_c$, $\bm T_c = \bm C_c\bm G_c\bm C_c^\top$, where $\bm C_c$ is the
  $d_c \times (d_c - 1)$ incidence matrix with the columns $\mathbf 1_i - \mathbf 1_{j_c}$ for
  $i \in \partial_c \setminus \{j_c\}$ and $\bm G_c$ is the principal submatrix of $\bm T_c$ on these buses $i$, which
  is positive definite.
  \item\label{it:gb-proj} Suppose that \ref{it:gb-factor} applies to every group and that the graph on $\mathcal V$ that
  joins the endpoints of every kept line and every two buses of each boundary is connected. Then
  $\bm L = \bm C\Bg\bm C^\top$, where $\bm C$ holds the incidence columns of the kept lines and the columns of every
  $\bm J_c\bm C_c$, and $\Bg$ is block diagonal with the blocks $b_e$ and $\bm G_c$, so that $\Bg \succ 0$. The null
  space of $\bm L$ is spanned by $\mathbf 1$, and with $\Bg^{1/2}$ the symmetric square root of $\Bg$,
  $\bm\Pi = \Bg^{1/2}\bm C^\top\bm L^+\bm C\Bg^{1/2}$ is the orthogonal projector of rank $n - 1$ onto the range of
  $\Bg^{1/2}\bm C^\top$.
  \item\label{it:gb-flows} For the angles $\bm\theta$ of the reduced grid, let
  $\bm f_c = \bm G_c\bm C_c^\top\bm\theta_{\partial_c}$, the block of the flows $\bm f = \Bg\bm C^\top\bm\theta$ that
  belongs to group $c$. The net flow from a boundary bus $i \ne j_c$ into $\mathcal I_c$ is the entry of $\bm f_c$ at
  $i$, the net flow from $j_c$ is minus the sum of the entries, and the flow on every line with an endpoint in
  $\mathcal I_c$ is a fixed linear function of $\bm f_c$.
  \item\label{it:gb-choice} Another choice of the buses $j_c$, or of the square roots of the blocks $\bm G_c$, replaces
  $\bm\Pi$ by $\bm W^\top\bm\Pi\bm W$ with $\bm W$ block diagonal and orthogonal, the identity on the kept lines. It
  leaves unchanged the entries of $\bm\Pi$ between kept lines, the eigenvalues of $\bm M_{\mathcal O}$ for every outage
  set $\mathcal O$ that is a union of blocks of $\Bg$, and every flow on a line.
\end{enumerate}
\end{proposition}

We call the $d_c - 1$ columns of $\bm C_c$ the generalized branches of group $c$. By
\cref{prop:genbranch}\ref{it:gb-flows}, the generalized branch from $i$ to $j_c$ carries the net flow from $i$ into the
group, and the susceptances of the generalized branches of a group are coupled through the block $\bm G_c$
(\cref{fig:reductions}(e), with bus~$1$ as $j_c$). Part \ref{it:gb-factor} is the multiport description of the group
used by \citet{chen2021signed}, with a port from each boundary bus to $j_c$ and the conductance matrix $\bm G_c$. The
projector of part \ref{it:gb-proj} is the orthogonal projector onto the range of a factor $\Bg^{1/2}\bm C^\top$ of
$\bm L$, the form that \citet[Section~5.3.1]{hansen2020sheaves} uses for the Laplacian of a weighted cellular sheaf.

\begin{proof}[Proof of \cref{prop:genbranch}]\pflabel{prop:genbranch}
We split the lines by group, which gives \ref{it:gb-sum}, factor each boundary matrix, which gives \ref{it:gb-factor},
and then transfer the arguments of \cref{app:proofs-setup}. For a single group we drop the index $c$ and write the
blocks of $\bm H$ as $\bm H_{\mathcal I\mathcal I}$, $\bm H_{\mathcal I\partial}$, $\bm H_{\partial\mathcal I}$ and
$\bm H_{\partial\partial}$.

\emph{Part \ref{it:gb-sum}.} Every line either has both endpoints kept or has an endpoint in exactly one group, because a
line with both endpoints in $\mathcal I$ joins them, so that they lie in the same connected component. The other
endpoint of a line with an endpoint in $\mathcal I_c$ lies in $\mathcal I_c$ or, if it is kept, in $\partial_c$ by
definition. Hence $\bm L^\circ$ is the Laplacian $\bm L_{\mathcal K}$ of the lines with both endpoints kept, plus the
matrices $\bm H_c$ placed on the rows and columns $\mathcal I_c \cup \partial_c$, and these placements overlap only on
kept buses. It follows that $\bm L^\circ_{\mathcal I\mathcal I}$ is block diagonal with the blocks
$\bm H_{c,\mathcal I\mathcal I}$, each of which is therefore nonsingular, that the columns of
$\bm L^\circ_{\mathcal V\mathcal I}$ that belong to $\mathcal I_c$ are $\bm J_c\bm H_{c,\partial\mathcal I}$, and that
$\bm L^\circ_{\mathcal V\mathcal V} = \bm L_{\mathcal K} + \sum_c\bm J_c\bm H_{c,\partial\partial}\bm J_c^\top$.
Substituting into \eqref{eq:kron} and inverting the block-diagonal matrix block by block gives
\[
  \bm L = \bm L_{\mathcal K} + \sum_c \bm J_c\bigl(\bm H_{c,\partial\partial}
  - \bm H_{c,\partial\mathcal I}\bm H_{c,\mathcal I\mathcal I}^{-1}\bm H_{c,\mathcal I\partial}\bigr)\bm J_c^\top
  = \sum_e b_e\bm c_e\bm c_e^\top + \sum_c\bm J_c\bm T_c\bm J_c^\top ,
\]
the first sum running over the kept lines. Each of these has a positive susceptance, because every line with a negative
susceptance has an endpoint in $\mathcal I$. For $\bm T_c\mathbf 1 = \bm 0$, drop the index $c$. Since a Laplacian
annihilates $\mathbf 1$, the rows of $\bm H$ on $\mathcal I$ give
$\bm H_{\mathcal I\mathcal I}\mathbf 1 + \bm H_{\mathcal I\partial}\mathbf 1 = \bm 0$, so
$\bm H_{\mathcal I\mathcal I}^{-1}\bm H_{\mathcal I\partial}\mathbf 1 = -\mathbf 1$, and the rows on $\partial$ then
give $\bm T\mathbf 1 = \bm H_{\partial\partial}\mathbf 1 + \bm H_{\partial\mathcal I}\mathbf 1 = \bm 0$.

\emph{Part \ref{it:gb-factor}.} Write $j$ for $j_c$ and $\bm C$ for $\bm C_c$. Since $\bm T$ is symmetric and
$\bm T\mathbf 1 = \bm 0$, subtracting a multiple of $\mathbf 1$ from either vector leaves the bilinear form unchanged,
so $\bm y^\top\bm T\bm z = (\bm y - y_j\mathbf 1)^\top\bm T(\bm z - z_j\mathbf 1)$ for all $\bm y$ and $\bm z$. The
vector $\bm y - y_j\mathbf 1$ vanishes at $j$, and its entry at $i \ne j$ is $y_i - y_j = (\bm C^\top\bm y)_i$. Hence
$\bm y^\top\bm T\bm z = (\bm C^\top\bm y)^\top\bm G(\bm C^\top\bm z)$, where $\bm G$ is the principal submatrix of
$\bm T$ on the buses $i \ne j$, and so $\bm T = \bm C\bm G\bm C^\top$. The matrix $\bm G$ is positive semidefinite, as a
principal submatrix of a positive semidefinite matrix. If $\bm G\bm y = \bm 0$, the vector $\hat{\bm y}$ that extends
$\bm y$ by a zero at $j$ satisfies $\hat{\bm y}^\top\bm T\hat{\bm y} = \bm y^\top\bm G\bm y = 0$, so $\hat{\bm y}$ lies
in $\ker\bm T = \operatorname{span}\{\mathbf 1\}$. It vanishes at $j$, so $\hat{\bm y} = \bm 0$ and $\bm y = \bm 0$.
Thus $\bm G \succ 0$. When $d = 1$, $\bm T$ is the zero matrix of order one, the group contributes no term to $\bm L$,
and it has no generalized branches.

\emph{Part \ref{it:gb-proj}.} By \ref{it:gb-sum} and \ref{it:gb-factor},
$\bm L = \sum_e b_e\bm c_e\bm c_e^\top + \sum_c(\bm J_c\bm C_c)\bm G_c(\bm J_c\bm C_c)^\top = \bm C\Bg\bm C^\top$, and
$\Bg \succ 0$ because each of its blocks is. Every column of $\bm C$ is a difference of two indicator vectors, so
$\bm C^\top\mathbf 1 = \bm 0$. The quadratic form $\bm x^\top\bm L\bm x = \|\Bg^{1/2}\bm C^\top\bm x\|_2^2$ vanishes
exactly when $\bm C^\top\bm x = \bm 0$, that is, when $\bm x$ takes equal values at the two endpoints of every kept
line and of every generalized branch. The generalized branches of a group join $j_c$ to every other bus of its boundary,
so $\bm x$ is then constant across every kept line and on every boundary, hence on the connected graph of the
hypothesis, and $\bm x \in \operatorname{span}\{\mathbf 1\}$. The null space of $\bm L$ is therefore spanned by
$\mathbf 1$. \Pfref{prop:projector} uses only this, $\bm C^\top\mathbf 1 = \bm 0$ and
$\bm C\bm B^{1/2}\bm B^{1/2}\bm C^\top = \bm L$, so it applies with $\bm B^{1/2}$ replaced by $\Bg^{1/2}$.

\emph{Part \ref{it:gb-flows}.} Drop the index $c$. A row of $\bm L^\circ$ at a bus of $\mathcal I_c$ involves only the
lines with an endpoint in $\mathcal I_c$, and the bus has no injection, so
$\bm H_{\mathcal I\mathcal I}\bm\theta_{\mathcal I} + \bm H_{\mathcal I\partial}\bm\theta_\partial = \bm 0$. No line of
the group joins two boundary buses, so the net flow from the boundary buses into the group is the boundary part of
$\bm H$ applied to the angles,
\[
  \bm H_{\partial\partial}\bm\theta_\partial + \bm H_{\partial\mathcal I}\bm\theta_{\mathcal I}
  = \bigl(\bm H_{\partial\partial} - \bm H_{\partial\mathcal I}\bm H_{\mathcal I\mathcal I}^{-1}
  \bm H_{\mathcal I\partial}\bigr)\bm\theta_\partial = \bm T\bm\theta_\partial = \bm C\bm f_c .
\]
The entry of $\bm C\bm f_c$ at $i \ne j$ is the entry of $\bm f_c$ at $i$, and at $j$ it is minus the sum of the
entries. The flow on a line of the group is its susceptance times the difference of the angles at its endpoints, which by
the elimination above is a linear function $\bm\phi^\top\bm\theta_\partial$ of the boundary angles. The angles
$\bm\theta_\partial = \mathbf 1$ give $\bm\theta_{\mathcal I} = -\bm H_{\mathcal I\mathcal I}^{-1}\bm H_{\mathcal
I\partial}\mathbf 1 = \mathbf 1$ and hence no flow, so $\bm\phi^\top\mathbf 1 = 0$. The null space of $\bm C^\top$ is
spanned by $\mathbf 1$, so $\bm\phi$ lies in the range of $\bm C$, say $\bm\phi = \bm C\bm a$, and the flow is
$\bm a^\top\bm C^\top\bm\theta_\partial = \bm a^\top\bm G^{-1}\bm f_c$.

\emph{Part \ref{it:gb-choice}.} Two factors $\bm F$ and $\bm F'$ with $\bm F\bm F^\top = \bm F'\bm F'^\top = \bm G$
and $\bm G \succ 0$ satisfy $\bm F' = \bm F\bm W$ with $\bm W = \bm F^{-1}\bm F'$, and
$\bm W\bm W^\top = \bm F^{-1}\bm G\bm F^{-\top} = \bm I$. If the bus $j$ is replaced by $j'$, the new columns
$\mathbf 1_i - \mathbf 1_{j'}$ lie in $\mathbf 1^\perp$, which is the range of $\bm C$, and $\bm C$ has full column
rank, so $\bm C' = \bm C\bm N$ for a unique matrix $\bm N$, which is invertible because $\bm C'$ also has full column
rank. Part \ref{it:gb-factor} gives $\bm C\bm N\bm G'\bm N^\top\bm C^\top = \bm T = \bm C\bm G\bm C^\top$, hence
$\bm N\bm G'\bm N^\top = \bm G$, and with any square roots, $\bm C'\bm G'^{1/2} = \bm C\bm G^{1/2}\bm W$ for
$\bm W = \bm G^{-1/2}\bm N\bm G'^{1/2}$, which satisfies
$\bm W\bm W^\top = \bm G^{-1/2}\bm N\bm G'\bm N^\top\bm G^{-1/2} = \bm I$. In both cases the factor $\bm C\Bg^{1/2}$ of
$\bm L$ becomes $\bm C\Bg^{1/2}\bm W$ with $\bm W$ block diagonal, orthogonal and the identity on the kept lines, so
$\bm L$ is unchanged and $\bm\Pi$ becomes $\bm W^\top\bm\Pi\bm W$. The entries between kept lines are those of
$\bm\Pi$. For an outage set $\mathcal O$ that is a union of blocks, $\bm W_{\mathcal O\mathcal O}$ is orthogonal, and
$\bm M_{\mathcal O}$ becomes $\bm W_{\mathcal O\mathcal O}^\top\bm M_{\mathcal O}\bm W_{\mathcal O\mathcal O}$, which
has the same eigenvalues. The angles solve $\bm L\bm\theta = \bm p$, so they and every flow on a line are unchanged.
\end{proof}

For the commonest group, a single star with one negative leg, the hypothesis of
\cref{prop:genbranch}\ref{it:gb-factor} has a closed form.

\begin{corollary}[passive stars]\label{cor:star}
Let a group be one internal bus joined to three boundary buses by legs with reactances $x_1, x_2 > 0$ and $x_3 < 0$,
and let $\varsigma = x_1x_2 + x_1x_3 + x_2x_3$. If $\varsigma > 0$, then $\bm T_c$ is positive semidefinite of rank two
with kernel $\operatorname{span}\{\mathbf 1\}$, and the star is a pair of generalized branches. If $\varsigma < 0$, then
$\bm T_c$ has a negative eigenvalue, and if $\varsigma = 0$, then the internal bus cannot be eliminated.
\end{corollary}

\begin{proof}[Proof of \cref{cor:star}]\pflabel{cor:star}
We compute the two nonzero eigenvalues of $\bm T = \bm T_c$ from their sum and their product. Index each leg by its
boundary bus, let $b_i = 1/x_i$ be its susceptance, and label the internal bus $0$, so that its diagonal entry in
$\bm L^\circ$ is $L^\circ_{00} = b_1 + b_2 + b_3 = \varsigma/(x_1x_2x_3)$, where $x_1x_2x_3 < 0$. If $\varsigma = 0$,
then $L^\circ_{00} = 0$, the block $\bm L^\circ_{\mathcal I\mathcal I}$ of the internal bus is zero, and the bus cannot
be eliminated. Otherwise eliminating it gives $T_{ii} = b_i - b_i^2/L^\circ_{00}$ and $T_{ij} = -b_ib_j/L^\circ_{00}$
for $i \ne j$, so $\bm T$ is the Laplacian of the triangle on the three boundary buses with the edge weights
$w_{ij} = b_ib_j/L^\circ_{00}$. Its characteristic polynomial is $t^3 - (\operatorname{tr}\bm T)\,t^2 + e_2t - \det\bm
T$, where $e_2$ is the sum of the three principal minors of order two, and $\det\bm T = 0$ because
$\bm T\mathbf 1 = \bm 0$. The two other roots $t_1$ and $t_2$ therefore satisfy $t_1 + t_2 = \operatorname{tr}\bm T$
and $t_1t_2 = e_2$. The principal minor on buses $i$ and $j$, with $h$ the third bus, is
$(w_{ij} + w_{ih})(w_{ij} + w_{jh}) - w_{ij}^2 = w_{ij}w_{ih} + w_{ij}w_{jh} + w_{ih}w_{jh}$, the same for all three
choices, hence
\begin{align*}
  t_1t_2 &= 3\,\frac{b_1^2b_2b_3 + b_1b_2^2b_3 + b_1b_2b_3^2}{(L^\circ_{00})^2} = \frac{3\,b_1b_2b_3}{L^\circ_{00}},\\
  t_1 + t_2 &= \frac{2(b_1b_2 + b_1b_3 + b_2b_3)}{L^\circ_{00}} = \frac{2\,b_1b_2b_3}{L^\circ_{00}}\,(x_1 + x_2 + x_3).
\end{align*}
If $\varsigma < 0$, then $L^\circ_{00} > 0$ and $b_1b_2b_3 < 0$, so the product is negative and $\bm T$ has a negative
eigenvalue. If $\varsigma > 0$, then $L^\circ_{00} < 0$ and the product is positive. Moreover
$\varsigma = x_1x_2 + x_3(x_1 + x_2) > 0$ gives $x_3 > -x_1x_2/(x_1 + x_2)$, so
\[
  x_1 + x_2 + x_3 > x_1 + x_2 - \frac{x_1x_2}{x_1 + x_2} = \frac{x_1^2 + x_1x_2 + x_2^2}{x_1 + x_2} > 0 ,
\]
and the sum is positive too. Both nonzero eigenvalues are then positive, so $\bm T$ is positive semidefinite of rank two
with kernel $\operatorname{span}\{\mathbf 1\}$, and \cref{prop:genbranch}\ref{it:gb-factor} applies.
\end{proof}

We call a star with $\varsigma > 0$ \emph{passive}. Its leg susceptances sum to
$L^\circ_{00} = \varsigma/(x_1x_2x_3) < 0$, so the edge between the terminals of its two positive legs has the negative
weight $w_{12} = b_1b_2/L^\circ_{00}$. Every passive star with one negative leg therefore leaves a negative edge in the
reduced $\bm L$.

\subsection{Stars that are not passive, and the checks}\label{app:repair}

By \cref{cor:star}, a star with $\varsigma < 0$ keeps a negative eigenvalue after the reduction, and no exact
transformation of the DC equations removes it. These are the \R{gt-nonpassive} transformers on
\R{gt-nonpassive-grids} grids whose reactance \cref{sec:grids} changes. We move the negative reactance to
$x_3 = -(1 - \alpha)x_1x_2/(x_1 + x_2)$, which gives $\varsigma = \alpha x_1x_2$, with $\alpha = \fixed{0.1}$, so that
the star becomes passive while its negative leg stays as close to the value in the file as this margin allows
(\cref{fig:reductions}(d)). The choice of $\alpha$ barely affects the spectral results. We compare spectral quantities on a set of \R{v-grids} reduced grids. On those of them with a repaired star, the product $\kr r/n$ at
$r/n = \fixed{1\%}$ changes by at most \R{v-pass5-dev}\% when $\alpha = \fixed{0.5}$. We have not measured how much the repair changes the flows near the
repaired transformers, and the screening results of \cref{sec:exp} on these grids are results for the repaired grids.

\Cref{prop:genbranch} needs the boundary matrix $\bm T_c$ of every group to be positive semidefinite with kernel
$\operatorname{span}\{\mathbf 1\}$, and the inertia test of \cref{app:kron} does not by itself guarantee this for each
group. We therefore checked it group by group, from the eigenvalues of each $\bm T_c$ after the repair. The
\R{gt-kron-total} eliminated buses form \R{gt-clusters} groups, and all \R{gt-blocks-ok} pass. On the three largest ACTIVSg grids, with \R{genb-blocks} blocks in all, we also checked the
construction against the unreduced grid. There $\bm C\Bg\bm C^\top$ agrees with the Kron reduction \eqref{eq:kron} to a
relative error of \R{genb-kron}, $\bm\Pi^2 = \bm\Pi$ holds to \R{genb-proj}, the leg flows of the transformers agree
with \cref{prop:genbranch}\ref{it:gb-flows} to \R{genb-legs}, and the flows after \R{genb-n1-count} single outages of
lines at transformer terminals, computed with \cref{prop:glodf} on the reduced model, agree with a direct solve of the
unreduced grid to \R{genb-n1}. On these grids every three-winding transformer has a terminal that no other line
reaches, so the outage of a whole transformer islands that bus and is excluded by \eqref{as:nocut}, and the outages of
whole blocks that \cref{prop:genbranch}\ref{it:gb-choice} allows are not exercised there.

Some of the buses added with the series chains carry an injection, \R{gt-loaded} buses on \R{gt-loaded-grids} grids.
The reduced $\bm L$ of \eqref{eq:kron} does not involve the injections, so \cref{prop:genbranch} holds for it unchanged,
and eliminating these buses is still exact if their injection is moved onto the kept buses,
$\bm p = \bm p^\circ_{\mathcal V} - \bm L^\circ_{\mathcal V\mathcal I}(\bm L^\circ_{\mathcal I\mathcal I})^{-1}
\bm p^\circ_{\mathcal I}$. This vector is again balanced, since
$\bm L^\circ_{\mathcal I\mathcal V}\mathbf 1 = -\bm L^\circ_{\mathcal I\mathcal I}\mathbf 1$ gives
$\mathbf 1^\top\bm p = \mathbf 1^\top\bm p^\circ = 0$. The screening
experiments of \cref{sec:exp} keep the injections of the kept buses only and drop the others. The filters and the exact
solution use the same injections, so the comparison between them is unaffected, but on these grids the operating point
differs slightly from the one in the file.

\subsection{How the results carry over}\label{app:carry}

The results of \cref{sec:setup,sec:depth} use $\bm B$ only through three facts, $\bm B \succ 0$,
$\bm L = \bm C\bm B\bm C^\top$ and $\bm C^\top\mathbf 1 = \bm 0$, which hold for $\Bg$ by
\cref{prop:genbranch}\ref{it:gb-proj}, and the locality results use in addition that $\bm L$ couples only buses joined
by a line. On a reduced grid, call two kept buses adjacent when a kept line joins them or both lie in one boundary
$\partial_c$. Every generalized branch joins two adjacent buses, and every nonzero off-diagonal entry of $\bm L$ is an
edge of the graph of adjacent buses. Under the hypotheses of \cref{prop:genbranch}\ref{it:gb-proj}, every result holds
for the reduced model with $\bm B$ replaced by $\Bg$ and with three provisos. An outage set must be a union of blocks of
$\Bg$, since removing one generalized branch of a group removes no physical element. Distances between lines are
measured in the graph of adjacent buses. The statements about a single line, such as the margin $\tau_k$ and the
certificates of \cref{sec:depth-cert}, are about the lines with both endpoints kept. The outage of one line inside a
group changes $\bm T_c$ itself and is not covered. We go through the results in order.

\Cref{prop:projector} is \cref{prop:genbranch}\ref{it:gb-proj}, which also gives the null space that
\eqref{as:connected} states. In \cref{lem:margin} the line $k$ is a kept line with a scalar susceptance, and the proof
applies unchanged. In \cref{lem:spectrum}, every bus has a positive absolute degree, because a kept bus with no kept
line lies in some boundary with $d_c \ge 2$, and a zero row of $\bm T_c$ would put an indicator vector in
$\ker\bm T_c$. The upper bound $\mu_n \le 2$ follows as before once the quadratic form is written through the entries
of $\bm L$. Since $\bm L\mathbf 1 = \bm 0$,
\[
  \bm x^\top\bm L\bm x = \sum_{i < j}(-L_{ij})(x_i - x_j)^2 \le \sum_{i < j}|L_{ij}|\,(2x_i^2 + 2x_j^2)
  = 2\,\bm x^\top\bm D\bm x ,
\]
with $D_{ii} = \sum_{j \ne i}|L_{ij}|$, the absolute degree of \cref{sec:grids}. The signed degree $D_{ii} = L_{ii}$ loses this bound, because a bus with a negative edge then has a degree smaller than the
sum of its absolute weights, and on the ACTIVSg grids it gives $\mu_n$ up to \R{v-signed-mumax-max}. On the grids of
\cref{sec:law} with negative edges it also gives a value of $\kr$ larger by a factor between \R{v-absdeg-min} and
\R{v-absdeg-max}. Since $\Kb(\varepsilon)$ grows as $\sqrt{\kr}$ by \eqref{eq:kb-def}, the absolute degree saves
roughly \R{v-absdeg-hops-min} to \R{v-absdeg-hops-max}\% of the hops that the bound asks for with the signed degree.
\Cref{lem:scaling} uses only $\bm L = \bm C\Bg\bm C^\top$ and $\Bg \succ 0$, so on the reduced grids, too, $\bm\Pi$
does not depend on the choice of the degree. The filters of \cref{sec:filters} and
\cref{lem:error,lem:chebyshev,lem:onesided} use only the spectrum of $\bm A$ and the matrix
$\widetilde{\bm C} = \bm D^{-1/2}\bm C\Bg^{1/2}$, with
$\widetilde{\bm C}^\top\bm D^{1/2}\mathbf 1 = \Bg^{1/2}\bm C^\top\mathbf 1 = \bm 0$.

\Cref{prop:glodf} holds for every outage set $\mathcal O$ that is a union of blocks of $\Bg$, with $\bm f_{\mathcal O}$
the block on $\mathcal O$ of the flows $\bm f = \Bg\bm C^\top\bm\theta$, generalized branches included, and with
$\bm B_{\mathcal O}^{-1/2}$ and $\bm B_{\mathcal R}^{1/2}$ replaced by the corresponding blocks of $\Bg^{-1/2}$ and
$\Bg^{1/2}$. In the first step of \pfref{prop:glodf}, $\bm C^\top\bm\theta$ vanishes on $\mathcal R$ exactly when
$\bm\theta$ is constant on the components of the graph formed by the lines and generalized branches of $\mathcal R$,
which is the cut-set criterion for that graph. In the second step, the union-of-blocks condition gives
$\bm L = \bm C_{\mathcal R}\Bg_{\mathcal R}\bm C_{\mathcal R}^\top + \bm C_{\mathcal O}\Bg_{\mathcal O}\bm C_{\mathcal
O}^\top$, which is the only identity that the construction of the state after the outage uses. The flows on the lines
inside a remaining group follow from \cref{prop:genbranch}\ref{it:gb-flows}. \Cref{thm:nk} uses \cref{lem:error} and
\cref{prop:glodf} and holds under the same condition on $\mathcal O$. In \cref{lem:locality,thm:locality}, a product
with $\bm A$ couples only adjacent buses, the transfer $t\bm c_k$ across a kept line $k$ is supported on its two
endpoints, and the inductive argument is unchanged; the identity
$f_\ell(\bm p + t\bm c_k) - f_\ell(\bm p) = t\sqrt{b_\ell/b_k}\,\Pi_{\ell k}$ holds for kept lines $\ell$ and $k$.
Finally, \cref{prop:3c,prop:3d} bound the error on a monitored line through its scalar susceptance, and they hold for
kept monitored lines and for outage sets of kept lines.

The reductions are not the source of the large condition numbers in \cref{tab:grids}. On the same \R{v-grids} grids,
replacing every weight by one gives $\kr r/n$ between \R{v-unit-min}
and \R{v-unit-max} at $r/n = \fixed{1\%}$, whatever the grid, while the actual weights give between \R{v-base-min} and
\R{v-base-max}. The topology after the reduction is therefore as well conditioned as that of the grids that needed no
reduction, and the spread in $\kr$ comes from the susceptances, which is the subject of \cref{sec:law}.

\section{The condition number: proofs and methods}\label{app:law}

\subsection{The topology}\label{app:law-topology}

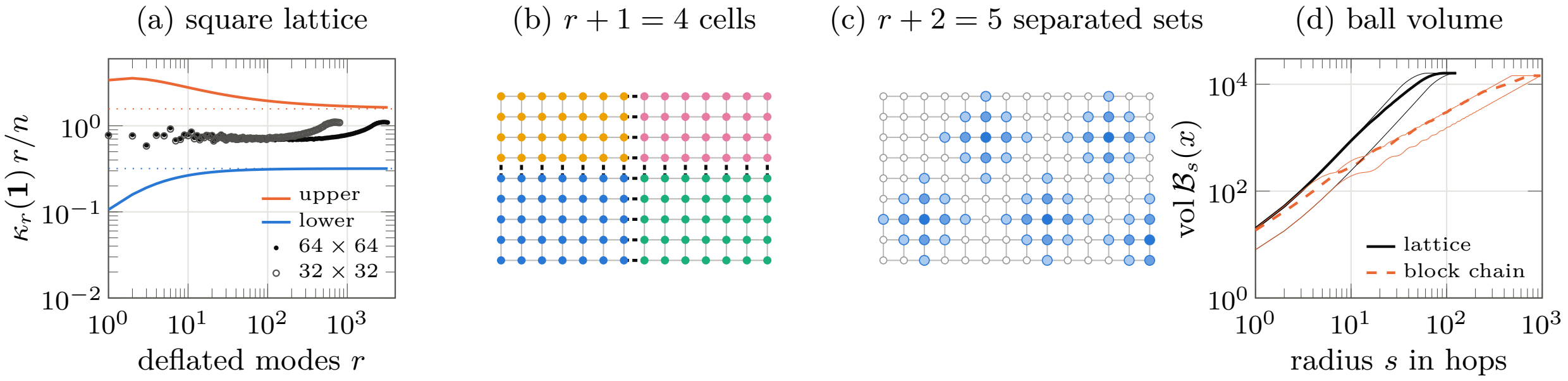
\begin{figure*}[tbp]
\centering
\tikzexternaldisable %
\newcommand{\cellof}[2]{\pgfmathtruncatemacro\cx{#1 < 7 ? 0 : 1}\pgfmathtruncatemacro\cy{#2 < 4.5 ? 0 : 1}%
  \pgfmathtruncatemacro\cid{\cx + 2*\cy}}
\newcommand{\tent}[2]{\pgfmathtruncatemacro\tf{max(0, 3 - abs(#1-2) - abs(#2-2), 3 - abs(#1-8) - abs(#2-2),
  3 - abs(#1-5) - abs(#2-6), 3 - abs(#1-11) - abs(#2-6), 3 - abs(#1-13) - abs(#2-1))}}
\begin{tikzpicture}[lat/.style={line width=0.35pt, cGrid!70!cInkTwo},
  cut/.style={line width=0.9pt, cInk, dash pattern=on 1.5pt off 1pt}]
\begin{groupplot}[group style={scoregroup, group name=f}, subpanel]
\nextgroupplot[title={(a) square lattice}, xmode=log, ymode=log, ymin=0.01, ymax=6, xmin=1, xmax=4000,
  xtick={1,10,100,1000}, ytick={0.01,0.1,1}, xlabel={deflated modes $r$}, ylabel={$\kr(\mathbf 1)\, r/n$},
  legend style={at={(0.98,0.02)}, anchor=south east}]
\addplot[cOrange, line width=0.8pt] table[col sep=comma, x=r, y=hi] {\figdata{topo_band_64}};
\addlegendentry{upper}
\addplot[cBlue, line width=0.8pt] table[col sep=comma, x=r, y=lo] {\figdata{topo_band_64}};
\addlegendentry{lower}
\addplot[only marks, mark=*, mark size=0.5pt, cInk] table[col sep=comma, x=r, y=C] {\figdata{topo_band_64}};
\addlegendentry{$64 \times 64$}
\addplot[only marks, mark=o, mark size=0.9pt, cInkTwo] table[col sep=comma, x=r, y=C] {\figdata{topo_band_32}};
\addlegendentry{$32 \times 32$}
\addplot[cOrange, dotted, domain=1:4000, samples=2, forget plot] {pi/2};
\addplot[cBlue, dotted, domain=1:4000, samples=2, forget plot] {1/pi};
\nextgroupplot[title={(b) $r + 1 = 4$ cells}, hide axis, xmin=0, xmax=1, ymin=0, ymax=1]
\nextgroupplot[title={(c) $r + 2 = 5$ separated sets}, hide axis, xmin=0, xmax=1, ymin=0, ymax=1]
\nextgroupplot[title={(d) ball volume}, xmode=log, ymode=log, xmin=1, xmax=1000, ymin=1, ymax=3e4, xtick={1,10,100,1000},
  xlabel={radius $s$ in hops}, ylabel={$\operatorname{vol}\mathcal B_s(x)$}, legend style={at={(0.98,0.02)}, anchor=south east}]
\addplot[cInk, line width=0.8pt] table[col sep=comma, x=s, y=med] {\figdata{topo_growth_grid}};
\addlegendentry{lattice}
\addplot[cOrange, line width=0.8pt, dashed] table[col sep=comma, x=s, y=med] {\figdata{topo_growth_block}};
\addlegendentry{block chain}
\addplot[cInk, very thin, forget plot] table[col sep=comma, x=s, y=min] {\figdata{topo_growth_grid}};
\addplot[cInk, very thin, forget plot] table[col sep=comma, x=s, y=max] {\figdata{topo_growth_grid}};
\addplot[cOrange, very thin, forget plot] table[col sep=comma, x=s, y=min] {\figdata{topo_growth_block}};
\addplot[cOrange, very thin, forget plot] table[col sep=comma, x=s, y=max] {\figdata{topo_growth_block}};
\end{groupplot}
\begin{scope}[shift={($(f c2r1.south west) + (0.107cm, 0.393cm)$)}, x=0.2143cm, y=0.2143cm]
  \foreach \x in {0,...,13}{\foreach \y in {0,...,8}{%
    \ifnum\x<13 \pgfmathtruncatemacro\xx{\x+1}%
      \ifnum\x=6 \draw[cut] (\x,\y) -- (\xx,\y); \else \draw[lat] (\x,\y) -- (\xx,\y); \fi\fi
    \ifnum\y<8 \pgfmathtruncatemacro\yy{\y+1}%
      \ifnum\y=4 \draw[cut] (\x,\y) -- (\x,\yy); \else \draw[lat] (\x,\y) -- (\x,\yy); \fi\fi}}
  \foreach \x in {0,...,13}{\foreach \y in {0,...,8}{%
    \cellof{\x}{\y}%
    \ifcase\cid \def\cc{cBlue}\or \def\cc{cAqua}\or \def\cc{cYellow}\or \def\cc{cMagenta}\fi
    \fill[\cc] (\x,\y) circle (0.2);}}
\end{scope}
\begin{scope}[shift={($(f c3r1.south west) + (0.107cm, 0.393cm)$)}, x=0.2143cm, y=0.2143cm]
  \foreach \x in {0,...,13}{\foreach \y in {0,...,8}{%
    \ifnum\x<13 \pgfmathtruncatemacro\xx{\x+1}\draw[lat] (\x,\y) -- (\xx,\y);\fi
    \ifnum\y<8 \pgfmathtruncatemacro\yy{\y+1}\draw[lat] (\x,\y) -- (\x,\yy);\fi}}
  \foreach \x in {0,...,13}{\foreach \y in {0,...,8}{%
    \tent{\x}{\y}%
    \ifnum\tf=0 \fill[white, draw=cInkTwo!60, line width=0.3pt] (\x,\y) circle (0.17);
    \else \pgfmathtruncatemacro\sh{\tf*30+10}\fill[cBlue!\sh!white, draw=cBlue, line width=0.3pt] (\x,\y) circle (0.24);\fi}}
\end{scope}
\end{tikzpicture}
\tikzexternalenable
\caption{The results of \cref{app:law-topology} on small graphs. (a)~\Cref{prop:lattice} at every admissible $r$.
The dots are the exact $\kr(\mathbf 1)\,r/n$ of the $64 \times 64$ lattice ($n = \R{tl-band-n}$) and the circles those
of the $32 \times 32$ lattice. The solid curves are the two sides of \eqref{eq:lattice} and the dotted lines their limits
$\pi/2$ and $1/\pi$. The exact values lie inside the band at every $r$ and vary between \R{tl-band-c-min} and
\R{tl-band-c-max}, so the proposition fixes the scale $n/r$ but not the constant. (b)~The cells of
\cref{thm:cells}\ref{it:cells-low} on a $14 \times 9$ lattice with $r = 3$. The lines between cells (dashed) are
dropped, which can only lower the spectrum, so $\mu_{r+2}$ is at least the smallest nonzero eigenvalue of any cell.
(c)~The separated sets of \cref{thm:cells}\ref{it:cells-up} on the same lattice, $r + 2 = 5$ balls of radius two that
no line joins. The shading is the tent on each set, a vector that is three at the centre and falls by one per hop.
(d)~The volume of the ball of radius $s$, median over all centres (thick) and smallest and largest (thin), on the
$64 \times 64$ lattice and on a block chain of $64$ copies of the $8 \times 8$ lattice in a row, each joined to the next
by one line, both of \R{tl-sq-g-n} buses. At radius one the median balls hold almost the same volume, \R{tl-sq-g1} and
\R{tl-bc-g1}. A ball wider than one copy can grow only along the chain, so at radius $16$ the median ball of the chain
holds \R{tl-bc-g16} against \R{tl-sq-g16} on the lattice.}
\label{fig:cells}
\end{figure*}

This subsection proves the results of \cref{sec:law-topology} in the order in which the section uses them, lists the
constants of the topology law fitted to each grid, and describes how the cells and separated sets behind
\cref{fig:law}(d) are built. On the square lattice the count of smooth modes holds exactly, up to constants
(\cref{fig:cells}(a)).

\begin{proposition}[square lattice]\label{prop:lattice}
Let $\mathcal G$ be the $N \times N$ square lattice with $N \ge 2$, $n = N^2$ buses and unit weights, and let
$1 \le r$ with $r + 2 < \pi n/4$. Then
\begin{equation}\label{eq:lattice}
  \frac{n}{\pi(r + 2)} \le \kr(\mathbf 1) \le \frac{\pi^2 n}{2\bigl(\sqrt{4 + \pi(r + 1)} - 2\bigr)^2},
\end{equation}
so that $\kr(\mathbf 1)\,r/n$ lies between $1/\pi$ and $\pi/2$ as $r$ grows.
\end{proposition}

\begin{proof}[Proof of \cref{prop:lattice}]\pflabel{prop:lattice}
We compute the spectrum of the lattice Laplacian exactly, compare the pencil $(\bm L, \bm D)$ with it, and count
lattice points in a quarter disc. Let $\bm L_{\mathrm{path}}$ be the Laplacian of the path on $N$ buses. For
$k = 0, \dots, N - 1$, the vector with entries $\cos\bigl(\pi k(i - \tfrac12)/N\bigr)$, $i = 1, \dots, N$, is an
eigenvector of $\bm L_{\mathrm{path}}$ with eigenvalue $4\sin^2\bigl(\pi k/(2N)\bigr)$, as one checks by substitution.
At an interior bus $i$, the sum of the entries at $i - 1$ and $i + 1$ is $2\cos(\pi k/N)$ times the entry at $i$, so
the row of $i$ returns $2\bigl(1 - \cos(\pi k/N)\bigr) = 4\sin^2\bigl(\pi k/(2N)\bigr)$ times that entry. At the two end
buses the cosine takes equal values at $i = 0$ and $i = 1$, and at $i = N$ and $i = N + 1$, so the missing neighbour
contributes nothing. The lattice Laplacian is $\bm L = \bm L_{\mathrm{path}} \otimes \bm I + \bm I \otimes
\bm L_{\mathrm{path}}$, so its eigenvalues are $\lambda_{ab} = 4\sin^2\bigl(\pi a/(2N)\bigr) +
4\sin^2\bigl(\pi b/(2N)\bigr)$ for $a, b \in \{0, \dots, N - 1\}$. On $[0, \pi/2]$ the sine lies between its chord
through the origin and $(\pi/2, 1)$ and its tangent at the origin, so
\[
  \frac{4}{N^2}(a^2 + b^2) \le \lambda_{ab} \le \frac{\pi^2}{N^2}(a^2 + b^2),
\]
and if $\vartheta_k$ is the $k$-th smallest value of $a^2 + b^2$ over the same pairs, the $k$-th smallest eigenvalue
of $\bm L$ satisfies $4\vartheta_k/N^2 \le \lambda_k(\bm L) \le \pi^2\vartheta_k/N^2$.

Every bus of the lattice has degree two, three or four, so $2\bm I \preceq \bm D \preceq 4\bm I$, and the Rayleigh
quotient of the pencil, $\bm x^\top\bm L\bm x/\bm x^\top\bm D\bm x$, lies between
$\bm x^\top\bm L\bm x/(4\bm x^\top\bm x)$ and $\bm x^\top\bm L\bm x/(2\bm x^\top\bm x)$. By \cref{lem:spectrum},
$\mu_k = \lambda_k(\bm L, \bm D)$, and the min--max theorem turns these pointwise inequalities into
$\lambda_k(\bm L)/4 \le \mu_k \le \lambda_k(\bm L)/2$ for every $k$. The lattice is bipartite, and the vector equal to
$+1$ on one colour class and $-1$ on the other has the quotient $4|\mathcal E|/(2|\mathcal E|) = 2$, so $\mu_n = 2$,
the largest value that \cref{lem:spectrum} allows.

For the lower bound on $\kr(\mathbf 1)$ we bound $\vartheta_{r+2}$ from above. The unit squares
$[a, a + 1) \times [b, b + 1)$ with $a^2 + b^2 \le 4(r + 2)/\pi$ cover the quarter disc of radius
$\sqrt{4(r + 2)/\pi}$ around the origin in the positive quadrant, since rounding both coordinates of a point down does
not move it away from the origin, and every such pair has $a, b \le N - 1$, because $4(r + 2)/\pi < n = N^2$. So at
least $r + 2$ pairs have $a^2 + b^2 \le 4(r + 2)/\pi$, which gives $\vartheta_{r+2} \le 4(r + 2)/\pi$. Hence
$\mu_{r+2} \le \pi^2\vartheta_{r+2}/(2N^2) \le 2\pi(r + 2)/n$ and $\kr(\mathbf 1) = 2/\mu_{r+2} \ge n/(\pi(r + 2))$.
For the upper bound we bound $\vartheta_{r+2}$ from below. The pairs with $a, b \ge 1$ and
$a^2 + b^2 \le \vartheta_{r+2}$ index disjoint unit squares $[a - 1, a] \times [b - 1, b]$ inside the quarter disc of
radius $\sqrt{\vartheta_{r+2}}$, so there are at most $\pi\vartheta_{r+2}/4$ of them, and at most
$2\sqrt{\vartheta_{r+2}} + 1$ pairs have $a = 0$ or $b = 0$. At least $r + 2$ pairs satisfy
$a^2 + b^2 \le \vartheta_{r+2}$, so $\pi\vartheta_{r+2}/4 + 2\sqrt{\vartheta_{r+2}} - (r + 1) \ge 0$, and
$\sqrt{\vartheta_{r+2}}$ is at least the positive root of this quadratic in $\sqrt{\vartheta_{r+2}}$, which is
$(2/\pi)\bigl(\sqrt{4 + \pi(r + 1)} - 2\bigr)$. Hence $\mu_{r+2} \ge \lambda_{r+2}(\bm L)/4 \ge \vartheta_{r+2}/N^2$,
and $\kr(\mathbf 1) \le 2N^2/\vartheta_{r+2}$ is the upper bound in \eqref{eq:lattice}. As $r$ grows,
$\bigl(\sqrt{4 + \pi(r + 1)} - 2\bigr)^2 = \pi r + O(\sqrt r)$, which gives the limits stated.
\end{proof}

On the $64 \times 64$ lattice the exact $\kr(\mathbf 1)\,r/n$ stays inside the band at every $r$ and varies between
\R{tl-band-c-min} and \R{tl-band-c-max} (\cref{fig:cells}(a)), so the proposition fixes the scale $n/r$ and leaves the
constant to the graph.

A real grid is not a lattice, and the bounds that hold on any graph rest on the min--max theorem alone, applied to the
pencil $(\bm L, \bm D)$ with weights of either sign. On a small lattice (\cref{fig:cells}(b),
(c)), the lower bound is strongest when the $r + 1$ cells are small and round, and the upper bound when the $r + 2$
sets are large and far apart.

\begin{proof}[Proof of \cref{thm:cells}]\pflabel{thm:cells}
By \eqref{eq:a-def}, multiplying $\bm A\bm v = \mu\bm v$ by $\bm D^{1/2}$ gives $\bm L\bm x = \mu\bm D\bm x$ with
$\bm x = \bm D^{-1/2}\bm v$, so $\mu_k = \lambda_k(\bm L, \bm D)$ whenever $\bm D$ has a positive diagonal, whatever the
signs of the weights. By the min--max theorem, $\mu_k$ is therefore the minimum over $k$-dimensional subspaces
$\mathcal X$ of the largest value of $\bm x^\top\bm L\bm x/\bm x^\top\bm D\bm x$ over the nonzero $\bm x \in \mathcal X$.

For \ref{it:cells-low} we prove that $\mu_{r+2+j} \ge \xi_{j+1}$ for every $j \ge 0$, where $\xi_1 \le \xi_2 \le \dots$
is the list of all the eigenvalues of the pairs $(\bm L^{\mathrm{in}}_{\mathcal P_i}, \bm D_{\mathcal P_i\mathcal P_i})$
with $r + 1$ zeros removed; the case $j = 0$ is the statement. Write $\bm L = \bm L_{\mathrm{in}} + \bm L_{\mathrm{cut}}$,
where $\bm L_{\mathrm{in}}$ is block diagonal with the blocks $\bm L^{\mathrm{in}}_{\mathcal P_i}$ and
$\bm L_{\mathrm{cut}}$ is the sum of $w_e(\mathbf 1_u - \mathbf 1_v)(\mathbf 1_u - \mathbf 1_v)^\top$ over the edges
$e$ between buses $u$ and $v$ of different cells. Every such $w_e$ is nonnegative, so $\bm L_{\mathrm{cut}} \succeq
\bm 0$ and $\bm x^\top\bm L\bm x \ge \bm x^\top\bm L_{\mathrm{in}}\bm x$ for every $\bm x$, and the min--max theorem
gives $\mu_k \ge \lambda_k(\bm L_{\mathrm{in}}, \bm D)$ for every $k$. Since $\bm D$ is diagonal, the pencil
$(\bm L_{\mathrm{in}}, \bm D)$ is block diagonal, and its eigenvalues are those of the pairs of the cells taken
together. Each pair has the constant vector of its cell in its kernel, because $\bm L^{\mathrm{in}}_{\mathcal P_i}$
has zero row sums, so the combined list holds at least $r + 1$ zeros. Removing any $r + 1$ entries from a sorted list
leaves a list whose $k$-th entry is at most the $(r + 1 + k)$-th entry of the full list, so
$\xi_k \le \lambda_{r+1+k}(\bm L_{\mathrm{in}}, \bm D) \le \mu_{r+1+k}$, which is the claim with $k = j + 1$. If a cell
$\mathcal P$ is connected and every edge inside it has a nonnegative weight, the quadratic form of
$\bm L^{\mathrm{in}}_{\mathcal P}$ is the sum of $w_e(x_u - x_v)^2$ over the edges inside $\mathcal P$, which vanishes
only at the vectors constant on $\mathcal P$. Since $\bm D_{\mathcal P\mathcal P}$ is positive definite, the pair of
the cell then has a simple zero eigenvalue and positive other eigenvalues. When every cell is of this kind, each
contributes exactly one zero to the list, and $\xi_1$ is the smallest $\lambda_2$ of the cells with at least two buses,
which is positive.

For \ref{it:cells-up}, let $\bm h_i$ be an eigenvector of $(\bm L_{\mathcal S_i\mathcal S_i},
\bm D_{\mathcal S_i\mathcal S_i})$ for $\theta_i$, extended by zero to all buses, and let $\mathcal X$ be the span of
$\bm h_1, \dots, \bm h_{r+2}$, which has dimension $r + 2$ because the supports are disjoint. For
$\bm x = \sum_i c_i\bm h_i$, a cross term $\bm h_i^\top\bm L\bm h_k$ with $i \ne k$ involves only entries $L_{uv}$
with $u \in \mathcal S_i$ and $v \in \mathcal S_k$, which vanish because the sets are separated, and the cross terms of
$\bm D$ vanish because $\bm D$ is diagonal. Since $\bm h_i$ vanishes off $\mathcal S_i$, $\bm h_i^\top\bm L\bm h_i$
involves only $\bm L_{\mathcal S_i\mathcal S_i}$ and equals $\theta_i\,\bm h_i^\top\bm D\bm h_i$. Hence
\[
  \frac{\bm x^\top\bm L\bm x}{\bm x^\top\bm D\bm x}
  = \frac{\sum_i c_i^2\,\theta_i\,\bm h_i^\top\bm D\bm h_i}{\sum_i c_i^2\,\bm h_i^\top\bm D\bm h_i}
  \le \max_i \theta_i ,
\]
and the min--max theorem gives $\mu_{r+2} \le \max_i\theta_i$. No condition on the signs of the weights is used.
\end{proof}

The idea of \cref{thm:cells}\ref{it:cells-up}, test functions on separated sets in the min--max theorem, is older than
the lemma of \citet{kwok2013improved}. \Citet[Introduction]{chung1996upper} apply the min--max theorem to functions
close to the indicators of disjoint sets, and \citet[Section~1]{grigoryan2004eigenvalues} begin their method with test
functions whose supports are disjoint. The converse, that $k$ functions with disjoint supports and Rayleigh quotients
within a factor of order $k^6$ of the $k$-th eigenvalue always exist, is due to \citet[Theorem~1.5 of the arXiv
version]{lee2014multiway}; it asserts that such functions exist, while \cref{thm:cells}\ref{it:cells-up} uses sets
that are constructed on each grid.

On a reduced grid, \cref{prop:genbranch}\ref{it:gb-sum} writes $\bm L$ as the sum of the terms
$b_e\bm c_e\bm c_e^\top$ of the kept lines, each with $b_e > 0$, and of the boundary matrices $\bm T_c$ of the groups,
so every negative edge of $\bm L$ comes from some $\bm T_c$ and joins two buses of its boundary $\partial_c$.

\begin{lemma}[groups of eliminated buses in cells]\label{lem:kron-cells}
Let every $\bm T_c$ be positive semidefinite with $\ker\bm T_c = \operatorname{span}\{\mathbf 1\}$, and let every
$\partial_c$ lie inside one cell of the partition $\mathcal P_1, \dots, \mathcal P_{r+1}$. Then every edge between
two cells has a nonnegative weight, and every $\bm L^{\mathrm{in}}_{\mathcal P_i}$ is positive semidefinite, with a
kernel of the vectors that are constant on each connected component of the graph $\mathcal G_i$ on $\mathcal P_i$
whose edges are the lines inside $\mathcal P_i$ and all pairs of buses of each $\partial_c$ inside $\mathcal P_i$.
If every $\mathcal G_i$ is connected, then $\xi_1 > 0$ in \cref{thm:cells}\ref{it:cells-low}.
\end{lemma}

\begin{proof}[Proof of \cref{lem:kron-cells}]\pflabel{lem:kron-cells}
A term $\bm J_c\bm T_c\bm J_c^\top$ has nonzero entries only between buses of $\partial_c$, which lie in one cell, so
the entry of $\bm L$ between buses of two different cells is minus the sum of $b_e$ over the lines that join them,
and the weight of that edge is nonnegative. Next fix a cell $\mathcal P$. The internal Laplacian keeps the
off-diagonal entries of $\bm L$ inside $\mathcal P$ and sets each diagonal entry so that the row sums are zero, so it
is linear in $\bm L$, and we may apply it term by term. A line with both ends in $\mathcal P$ gives its own term
$b_e\bm c_e\bm c_e^\top$ restricted to $\mathcal P$, and a line with at most one end in $\mathcal P$ gives zero. A
block with $\partial_c \subseteq \mathcal P$ gives $\bm T_c$ itself, embedded in $\mathcal P$, because
$\bm T_c\mathbf 1 = \bm 0$ already makes its row sums zero, and a block with $\partial_c$ outside $\mathcal P$ gives
zero. Hence $\bm L^{\mathrm{in}}_{\mathcal P}$ is a sum of positive semidefinite terms. Its quadratic form vanishes at
$\bm x$ exactly when every term does, that is, when $x_i = x_j$ across every line inside $\mathcal P$ and $\bm x$ is
constant on every $\partial_c$ inside $\mathcal P$; these are the vectors constant on the components of
$\mathcal G_i$. If $\mathcal G_i$ is connected, the kernel is spanned by $\mathbf 1$, and since
$\bm D_{\mathcal P\mathcal P}$ is positive definite, the pencil of the cell has a simple zero eigenvalue and its other
eigenvalues are positive. Each cell then contributes one zero to the list of \cref{thm:cells}\ref{it:cells-low}, and $\xi_1$, the
smallest of the remaining eigenvalues over all cells, is positive.
\end{proof}

Without the condition that every $\partial_c$ lies in one cell, the bound can fail in two ways (\cref{fig:reductions}(f)--(h)). A partition that cuts a negative edge violates the sign
condition of \cref{thm:cells}\ref{it:cells-low}. A cell that holds the negative edge but not the whole of $\partial_c$ keeps a
negative term that the rest of $\bm T_c$ would offset, and its internal Laplacian can be indefinite, so that
$\xi_1 \le 0$ and the bound says nothing.

\begin{proof}[Proof of \cref{cor:scaling}]\pflabel{cor:scaling}
For \ref{it:sc-low} we bound each $\theta_i$ by the Rayleigh quotient of a tent. Let $\bm x$ have the entries
$x_u = \max\bigl(0, \rho - \dist(o_i, u)\bigr)$. It vanishes outside $\mathcal B_{\rho-1}(o_i) \subseteq
\mathcal S_i$, so its restriction to $\mathcal S_i$ is admissible for $\theta_i$, and $\bm x^\top\bm L\bm x$ is the same
whether computed with $\bm L$ or with $\bm L_{\mathcal S_i\mathcal S_i}$. The distance to $o_i$ changes by at most one
along an edge, so $|x_u - x_v| \le 1$ on every edge, and an edge with $x_u \ne x_v$ has an end in
$\mathcal B_{\rho-1}(o_i)$. With unit weights, $\bm x^\top\bm L\bm x$ is the sum of $(x_u - x_v)^2$ over the edges, which
is therefore at most the number of edges with an end in the ball, and that number is at most
$\operatorname{vol}\mathcal B_{\rho-1}(o_i)$. On $\mathcal B_{\lfloor\rho/2\rfloor}(o_i)$ the tent is at least
$\rho - \rho/2 = \rho/2$, so $\bm x^\top\bm D\bm x \ge (\rho/2)^2\operatorname{vol}\mathcal B_{\lfloor\rho/2\rfloor}(o_i)$.
Hence $\theta_i \le 4\eta/\rho^2$ for every $i$, and \cref{thm:cells}\ref{it:cells-up} gives
$\kr(\mathbf 1) \ge \mu_n\rho^2/(4\eta)$. For \ref{it:sc-up}, every cell is connected and has unit weights, so by the
proof of \cref{thm:cells} its pair contributes one zero, and $\xi_1$ is the smallest $\lambda_2$ over the cells with at
least two buses, which is at least $1/(c_PR^2)$. \Cref{thm:cells}\ref{it:cells-low} then gives
$\kr(\mathbf 1) \le \mu_n/\xi_1 \le c_P\,\mu_nR^2$.
\end{proof}

The tents also give the lower bound from the growth of balls alone, once enough balls fit into the grid.

\begin{proof}[Proof of \cref{prop:growth}]\pflabel{prop:growth}
We place $r + 2$ balls that no edge joins and apply \cref{cor:scaling}\ref{it:sc-low}. Let $\mathcal Y$ be a maximal set
of buses whose pairwise distances are at least $2\rho$. By maximality every bus lies within $2\rho - 1$ of
$\mathcal Y$, so
\[
  \operatorname{vol}\mathcal V \le \sum_{o \in \mathcal Y}\operatorname{vol}\mathcal B_{2\rho-1}(o)
  \le |\mathcal Y|\,c_g(2\rho)^\gamma ,
\]
and the hypothesis gives $|\mathcal Y| \ge r + 2$. Take $r + 2$ of its buses $o_i$ and the sets
$\mathcal S_i = \mathcal B_{\rho-1}(o_i)$. Two buses in different sets are at distance at least
$2\rho - 2(\rho - 1) = 2$, so they are distinct and not adjacent, and the sets are separated. Since
$\rho - 1 \le 2\lfloor\rho/2\rfloor$, one doubling step with $s = \lfloor\rho/2\rfloor \ge 1$ gives
$\operatorname{vol}\mathcal B_{\rho-1}(o_i) \le \eta\operatorname{vol}\mathcal B_{\lfloor\rho/2\rfloor}(o_i)$, and
\cref{cor:scaling}\ref{it:sc-low} gives the first claim. For the second, let $\rho$ be the largest integer with
$2\rho \le \bigl(\operatorname{vol}\mathcal V/(c_g(r + 2))\bigr)^{1/\gamma}$. The right side is at least $8$ by
assumption, so $\rho$ is at least half of it minus one, hence at least a quarter of it and at least $2$, and
$(r + 2)\,c_g(2\rho)^\gamma \le \operatorname{vol}\mathcal V$. The first claim then gives
$\kr(\mathbf 1) \ge \mu_n\rho^2/(4\eta) \ge \mu_n\bigl(\operatorname{vol}\mathcal V/(c_g(r + 2))\bigr)^{2/\gamma}/(64\eta)$.
\end{proof}

No argument of this kind gives the upper bound, because a grid can have upper growth of dimension two and be doubling
while being one-dimensional at large scales. A chain of small lattices is such a grid. Its balls grow like those of the
lattice until they are wider than one copy, and then only along the chain (\cref{fig:cells}(d)), so that at radius
$16$ the median ball holds \R{tl-bc-g16} against \R{tl-sq-g16} on a lattice of the same size.

\begin{proposition}[growth does not give the upper bound]\label{prop:chain}
Let $N \ge 2$, and form the \emph{block chain} of $N^2$ copies of the $N \times N$ square lattice in a row, with one
edge from the last corner of each copy to the first corner of the next, so that $n = N^4$. With unit weights and
$r + 2 \le N^2$,
\[
  \kr(\mathbf 1) \ge \frac{8\,(N^2 - N)\,N^4}{\pi^2(r + 1)^2} ,
\]
so that $\kr(\mathbf 1)\,r/n \ge 8\bigl(\sqrt n - n^{1/4}\bigr)\,r/\bigl(\pi^2(r + 1)^2\bigr)$, which grows without
bound as $n$ grows at a fixed $r$.
\end{proposition}

\begin{proof}[Proof of \cref{prop:chain}]\pflabel{prop:chain}
We use vectors that are constant on each copy. Number the copies $k = 1, \dots, N^2$, let $\bm\psi$ be a vector on the
copies, and lift it to the buses by giving every bus of copy $k$ the value $\psi_k$. Only the $N^2 - 1$ joining edges
have different values at their ends, so $\bm x^\top\bm L\bm x = \bm\psi^\top\bm L_{\mathrm{path}}\bm\psi$, where
$\bm L_{\mathrm{path}}$ is now the Laplacian of the path on $N^2$ nodes. Each copy has $2N(N - 1)$ internal edges, so
its volume is at least $4N(N - 1)$, and $\bm x^\top\bm D\bm x \ge 4N(N - 1)\,\bm\psi^\top\bm\psi$. The lifts of the
first $r + 2$ eigenvectors of $\bm L_{\mathrm{path}}$ span a space of dimension $r + 2$ on which the Rayleigh quotient
is at most $\lambda_{r+2}(\bm L_{\mathrm{path}})/(4N(N - 1))$, and by the eigenvalues of the path found in the proof of
\cref{prop:lattice}, now with $N^2$ nodes, $\lambda_{r+2}(\bm L_{\mathrm{path}}) = 4\sin^2\bigl(\pi(r + 1)/(2N^2)\bigr)
\le \pi^2(r + 1)^2/N^4$. The min--max theorem gives $\mu_{r+2} \le \pi^2(r + 1)^2/(4N(N - 1)N^4)$. The block chain is
bipartite, since each copy is and the copies form a path, so $\mu_n = 2$ as on the lattice, and the bound follows.
\end{proof}

The block chain has upper growth of dimension two and is doubling. On the chains we computed, the largest value of
$\operatorname{vol}\mathcal B_s(i)/s^2$ over all buses and radii is \R{tl-bc-vol-max} and the largest doubling ratio
is \R{tl-bc-doubling}, so \cref{prop:growth} applies, and its lower bound grows as $n/r$. A ball whose radius exceeds
$N$, however, holds a volume of the order of $N$ times its radius, the smallest value of
$\operatorname{vol}\mathcal B_s(i)/s^2$ falls to \R{tl-bc-vol-min}, and a cell of $n/(r + 1)$ buses is far longer than
$\sqrt{n/r}$. From \R{tl-bc-n-min} to \R{tl-bc-n-max} buses, $\kappa_2(\mathbf 1)/(n/2)$ rises from \R{tl-bc-c-first}
to \R{tl-bc-c-last}, and the slope of $\ln\kr(\mathbf 1)$ against $\ln n$ is \R{tl-bc-slope-r2} at $r = 2$ and
\R{tl-bc-slope-r8} at $r = 8$, against the slope of one that a growth dimension of two would give. Both slopes exceed
the exponent $3/2$ of \cref{prop:chain}, which is a lower bound.

\paragraph{The Sierpinski gasket.} The Sierpinski gasket graph is built by joining three copies of the previous level
at their corners. Its balls grow with dimension $d_f = \ln 3/\ln 2$ and bounded doubling, so \cref{prop:growth} makes
$\kr(\mathbf 1)$ grow at least as $(n/r)^{2/d_f}$, and bounded constants in \cref{cor:scaling}\ref{it:sc-up} would make it
grow no faster. The gasket's walk dimension is $\ln 5/\ln 2$, larger than two
\citep[Theorem~1.3 with Proposition~5.4]{barlow2005characterization}, and a Poincar\'e inequality on balls with
doubling would make it two \citep[Theorems~1.7 and~2.1]{delmotte1999parabolic}, so the cells of
\cref{cor:scaling}\ref{it:sc-up} at the scale of the topology law need a constant $c_P$ that grows with the level. Each level
multiplies $\kr(\mathbf 1)$ at fixed $r$ by \R{tl-gk-ratio} while it multiplies $n$ by three, a slope of $\ln\kr$ against $\ln n$ of
\R{tl-gk-slope-r2} $\approx \ln 5/\ln 3$, steeper than the $2/d_f$ that
bounded constants would give.

\paragraph{The constants of the topology law.}
If the smooth end of the spectrum with unit weights follows a power law in the share of modes below it,
$\mu_{r+2} \approx c\,(r/n)^{2/d}$, then $\mu_n \approx 2$ gives \eqref{eq:topo-law} with $C_0 = 2/c$. On the square
lattice $d = 2$, up to the constants of \cref{prop:lattice}. The exponent $d$ is thus defined by the spectrum, and it
can differ from the dimension of the growth of balls. Upper growth of dimension $\gamma$ gives
$\kr(\mathbf 1) \gtrsim (n/r)^{2/\gamma}$ by \cref{prop:growth}, so $d$ is at most $\gamma$ up to constants, and the
gasket above shows that the two can differ. \Cref{tab:dims} lists both constants for every grid. Half the grids have
$d$ between \R{dim-q1} and \R{dim-q3}, and the median $C_0$ is \R{dim-c0-med}. The \gridS{}
has only two points, at $r = 1$ and $2$, too few and too low in the spectrum for a slope, and we leave it
out. Each fit rests on four to seven points, so the standard errors in the table are rough, and they serve to show
which differences between grids exceed the scatter of a single fit. Over the narrow range of $r$ on one grid, a larger
$d$ can be traded for a larger $C_0$ with almost the same fit, so the two columns should be read together.

\begin{table}[p]
\centering
\footnotesize
\caption{The effective dimension $d$ and the constant $C_0$ of the topology law \eqref{eq:topo-law} on each grid, with
unit weights. The points are the logged values of $r$ with $r/n \le 5\%$ used in the fit, whose range is the next
column. The slope is the least-squares slope of $\ln\kr(\mathbf 1)$ against $\ln r$, with its standard error,
$d = -2/\text{slope}$, and the interval in brackets is $d$ at the slope plus and minus one standard error. The grids
are in the order and carry the labels of \cref{tab:grids}.}
\label{tab:dims}
\gridtabsep
\pgfplotstabletypeset[
  col sep=comma,
  columns={famshow,label,n,k,rrange,slope,d,Czero},
  dims layout,
  columns/famshow/.style={string type, column name={Family}, column type=l},
  columns/label/.style={string type, column name={Grid}, column type=l},
  columns/n/.style={column name={$n$}, column type=r},
  columns/k/.style={column name={Points}, column type=r},
  columns/rrange/.style={string type, column name={Range of $r$}, column type=r},
  columns/slope/.style={string type, column name={Slope}, column type=r},
  columns/d/.style={string type, column name={$d$}, column type=r},
  columns/Czero/.style={string type, column name={$C_0$}, column type=r},
]{\figdata{topo_dims}}
\end{table}

\paragraph{Cells and separated sets.}
\Cref{thm:cells} holds for any partition into $r + 1$ connected cells with no negative edge between two cells, so the
construction of the cells behind \cref{fig:law}(d) affects only how tight the bound from below is. We take the
cells from a graph partitioner, make each of them connected, and then split and merge cells while that raises the
smallest $\lambda_2(\bm L^{\mathrm{in}}_{\mathcal P_i}, \bm D_{\mathcal P_i\mathcal P_i})$; on a reduced grid with
negative edges each boundary $\partial_c$ stays inside one cell, as \cref{lem:kron-cells} asks. The separated sets of
\cref{thm:cells}\ref{it:cells-up} come from a partition into somewhat more than $r + 2$ parts, with one end of every
edge between two parts removed, and the bound is $\max_i\theta_i$ over the $r + 2$ sets with the smallest
$\theta_i$.

\paragraph{The rank-shifted cell bound.} With $\xi_1 \le \xi_2 \le \dots$ the list defined in the proof of
\cref{thm:cells}, that proof gives $\mu_{r+2+j} \ge \xi_{j+1}$ for every $j \ge 0$, so that
$\kappa_{r+j} \le \mu_n/\xi_{j+1}$. A cell whose first $k$ nonzero eigenvalues are small lowers $\xi_1, \dots,
\xi_k$ but not $\xi_{k+1}$, so a few poorly connected cells cost a few ranks instead of the whole bound. Allowing a
shift of $j$ equal to $10\%$ of the $r + 1$ cells, the bound on $\kappa_{r+j}$ lies between \R{tl-sh-min} and
\R{tl-sh-max} times the exact value on the test grids, with median \R{tl-sh-med}. We have not found this form stated elsewhere.

\subsection{The spread of the weights}\label{app:law-weights}

This subsection proves the second-order result behind the exponent of \cref{sec:law-weights} and the properties of
the leverage medium, and records how the medium is applied to the grids and where it fails. Throughout, $\bm L$,
$\bm D$, $\mu_l$ and $\bm\varphi_l$ belong to the unit-weight pencil, and a line $e$ runs from bus $i$ to bus $j$.

\paragraph{The window.}
The measurements take $\mathcal W$ in one of two ways, both ending at $r + 2$ as \cref{sec:law-weights} requires. The
predicted exponent $2\langle\pi\rangle_\nu$ uses every index from $2$ to $r + 2$, and the medium \eqref{eq:medium-phi}
uses the band of indices whose eigenvalues lie in $\bigl(\mu_{r+2}/2, \mu_{r+2}\bigr]$. On the grids where the smooth
modes are not computed exactly, $\nu$, $\omega$ and the leverages are estimated with random vectors, through a
low-pass polynomial filter of $\bm A$ \citep{weisse2006kernel} and through random projections
\citep{spielman2011sparsification}.

\begin{proposition}[the smooth eigenvalues at second order]\label{prop:second-order}
Assume \eqref{as:connected}, let $\mathcal W$ be as in \cref{sec:law-weights}, with relative gap
$\Gamma = \min\{|\mu_l - \mu_a|/\mu_a : a \in \mathcal W,\ l \notin \mathcal W,\ l \ge 2\} > 0$, and let
$\bar\mu_{\mathcal W}(\bm w)$ be the mean of the eigenvalues of the pencil with weights $\bm w$ at the indices in
$\mathcal W$. Let $w_e = 1 + \zeta_e$, where the $\zeta_e$ are independent, have mean zero and variance
$\sigma_\zeta^2$, and satisfy $|\zeta_e| \le \bar\zeta$. For $a \in \mathcal W$ and a line $e$ write
$\bm q_{ae} = \varphi_{ia}\mathbf 1_i + \varphi_{ja}\mathbf 1_j$ and
$\bm u_{ae} = (\bm c_e^\top\bm\varphi_a)\,\bm c_e - \mu_a\bm q_{ae}$.
\begin{enumerate}[label=(\alph*), ref=(\alph*)]
\item\label{it:so-exact} As $\bar\zeta \to 0$,
  $\mathbb E\,\bar\mu_{\mathcal W}(\bm w) = \bar\mu_{\mathcal W}(\mathbf 1)\,(1 - c_2\sigma_\zeta^2) + O(\bar\zeta^3)$,
  where the constant in $O(\bar\zeta^3)$ depends on the graph and on $\mathcal W$, and
  \begin{equation}\label{eq:c2-exact}
    c_2 = \frac{1}{\sum_{a\in\mathcal W}\mu_a}\Bigl[\sum_{a \in \mathcal W}\Bigl(\sum_{l \notin \mathcal W}\sum_e
    \frac{(\bm\varphi_l^\top\bm u_{ae})^2}{\mu_l - \mu_a} + \Theta_a\Bigr) + \sum_{\substack{a, a' \in \mathcal W\\ a < a'}}
    \Sigma_{aa'}\Bigr],
  \end{equation}
  with $\Theta_a = \sum_e\bigl[(\bm c_e^\top\bm\varphi_a)^2 - \mu_a\|\bm q_{ae}\|_2^2\bigr]\|\bm q_{ae}\|_2^2$ and
  $\Sigma_{aa'} = \sum_e(\bm\varphi_{a'}^\top\bm q_{ae})\bigl[2(\bm c_e^\top\bm\varphi_a)(\bm c_e^\top\bm\varphi_{a'})
  - (\mu_a + \mu_{a'})\,\bm\varphi_{a'}^\top\bm q_{ae}\bigr]$.
\item\label{it:so-bounds} $c_2 = \langle\pi\rangle_\nu + \Upsilon_{\mathrm{far}} + \Upsilon_{\mathrm{near}} +
  \Upsilon_{\mathrm{mass}} + \Upsilon_\Theta + \Upsilon_{\mathrm{pair}}$, where, with
  $\varphi_\infty = \max_{a \in \mathcal W,\, i}|\varphi_{ia}|$,
  \begin{align*}
    0 \le \Upsilon_{\mathrm{far}} &\le 2\mu_{r+2}\,\langle\pi^{(2)}\rangle_\nu, &
    \pi^{(2)}_e &= \sum_{l \ge 2}\frac{(\bm c_e^\top\bm\varphi_l)^2}{\mu_l^2}, \\
    |\Upsilon_{\mathrm{near}}| &\le \max(1, \Gamma^{-1})\,\langle\pi^{<}\rangle_\nu, &
    \pi^{<}_e &= \sum_{l \ge 2,\ \mu_l < 2\mu_{r+2}}\frac{(\bm c_e^\top\bm\varphi_l)^2}{\mu_l}, \\
    |\Upsilon_\Theta| &\le 2\varphi_\infty^2, & |\Upsilon_{\mathrm{pair}}| &\le 4(|\mathcal W| - 1)\varphi_\infty^2,
  \end{align*}
  and
  \[
    |\Upsilon_{\mathrm{mass}}| \le \frac{\sum_{a\in\mathcal W}\bigl(2\mu_a\sqrt{Y^{\nabla}_aY^{q}_a} +
    \mu_a^2Y^{q}_a\bigr)}{\sum_{a\in\mathcal W}\mu_a},
  \]
  where
  \[
    Y^{\nabla}_a = \sum_{l\notin\mathcal W}\sum_e\frac{(\bm c_e^\top\bm\varphi_a)^2(\bm c_e^\top\bm\varphi_l)^2}{|\mu_l -
    \mu_a|}, \quad Y^{q}_a = \sum_{l\notin\mathcal W}\sum_e\frac{(\bm\varphi_l^\top\bm q_{ae})^2}{|\mu_l - \mu_a|}.
  \]
\end{enumerate}
\end{proposition}

\begin{proof}[Proof of \cref{prop:second-order}]\pflabel{prop:second-order}
We expand each eigenvalue of the pencil to second order in $\bm\zeta$, add the levels of $\mathcal W$ so that
degenerate levels cause no trouble, and take the expectation term by term, where independence leaves one sum over the
lines in each term. Part \ref{it:so-bounds} then compares each term with an expansion of the leverage. The weights
give $\bm L(\bm w) = \bm L + \bm L'$ and $\bm D(\bm w) = \bm D + \bm D'$ with
$\bm L' = \sum_e\zeta_e\bm c_e\bm c_e^\top$ and $\bm D' = \sum_e\zeta_e(\mathbf 1_i\mathbf 1_i^\top + \mathbf 1_j\mathbf
1_j^\top)$, both linear in $\bm\zeta$. Replace $\bm\zeta$ by $h\bm\zeta$, and suppose first that $\mu_a$ is a simple
eigenvalue, with $\bm\varphi_a + h\bm\varphi^{(1)} + h^2\bm\varphi^{(2)}$ and $\mu_a + h\mu^{(1)} + h^2\mu^{(2)}$ the
start of the expansions of its eigenvector and eigenvalue. Collecting the powers of $h$ in the eigenvalue equation
gives
\begin{align*}
  (\bm L - \mu_a\bm D)\bm\varphi^{(1)} &= (\mu^{(1)}\bm D + \mu_a\bm D' - \bm L')\bm\varphi_a, \\
  (\bm L - \mu_a\bm D)\bm\varphi^{(2)} &= (\mu^{(1)}\bm D + \mu_a\bm D' - \bm L')\bm\varphi^{(1)} + (\mu^{(2)}\bm D +
  \mu^{(1)}\bm D')\bm\varphi_a .
\end{align*}
Write $V_{la} = \bm\varphi_l^\top(\bm L' - \mu_a\bm D')\bm\varphi_a$. Multiplying the first equation on the left by
$\bm\varphi_a^\top$ makes its left side vanish and gives $\mu^{(1)} = V_{aa}$, and multiplying it by $\bm\varphi_l^\top$
with $l \ne a$ gives $\bm\varphi_l^\top\bm D\bm\varphi^{(1)} = V_{la}/(\mu_a - \mu_l)$. Multiplying the second equation
by $\bm\varphi_a^\top$ and expanding $\bm\varphi^{(1)}$ in the $\bm D$-orthonormal basis of the $\bm\varphi_l$, the
component of $\bm\varphi^{(1)}$ along $\bm\varphi_a$ cancels, and
\begin{equation}\label{eq:rs2}
  \mu^{(2)} = \sum_{l \ne a}\frac{V_{la}^2}{\mu_a - \mu_l} - \mu^{(1)}\,\bm\varphi_a^\top\bm D'\bm\varphi_a .
\end{equation}
The last term has no counterpart for a single matrix, and it is there because the mass matrix moves too.

Let $a \ne a'$ both lie in $\mathcal W$, and write $L'_{a'a} = \bm\varphi_{a'}^\top\bm L'\bm\varphi_a$ and
$D'_{a'a} = \bm\varphi_{a'}^\top\bm D'\bm\varphi_a$. Then $V_{a'a} = L'_{a'a} - \mu_aD'_{a'a}$ and
$V_{aa'} = L'_{a'a} - \mu_{a'}D'_{a'a}$, and the two terms of \eqref{eq:rs2} that pair $a$ with $a'$ add to
\[
  \frac{(L'_{a'a} - \mu_aD'_{a'a})^2 - (L'_{a'a} - \mu_{a'}D'_{a'a})^2}{\mu_a - \mu_{a'}}
  = -D'_{a'a}\bigl(2L'_{a'a} - (\mu_a + \mu_{a'})D'_{a'a}\bigr) .
\]
The denominator has cancelled, so the sum of the second-order coefficients over $\mathcal W$ is a polynomial in the
unit-weight eigenpairs that stays finite when levels in $\mathcal W$ coincide. This agrees with perturbation theory for
an isolated group of eigenvalues, whose sum is an analytic function of $h$ near $h = 0$ even where single eigenvalues of
the group cross \citep[Ch.~II]{kato1995perturbation}, so the formula derived for simple levels holds in general by
continuity. For a single matrix $\bm D' = \bm 0$, so $D'_{a'a} = 0$ and the pairs cancel exactly, but for the pencil
they do not.

Every term of the second-order coefficient is a quadratic form in $\bm\zeta$, and $\mathbb E\,\zeta_e\zeta_{e'}$ is
$\sigma_\zeta^2$ for $e = e'$ and zero otherwise, so each expectation is $\sigma_\zeta^2$ times a sum over single lines.
Since $\bm\varphi_l^\top\bm c_e\bm c_e^\top\bm\varphi_a = (\bm c_e^\top\bm\varphi_l)(\bm c_e^\top\bm\varphi_a)$ and
$\bm\varphi_l^\top(\mathbf 1_i\mathbf 1_i^\top + \mathbf 1_j\mathbf 1_j^\top)\bm\varphi_a = \bm\varphi_l^\top\bm q_{ae}$,
we have $V_{la} = \sum_e\zeta_e\,\bm\varphi_l^\top\bm u_{ae}$, hence $\mathbb E\,V_{la}^2 =
\sigma_\zeta^2\sum_e(\bm\varphi_l^\top\bm u_{ae})^2$. Next, $\bm\varphi_a^\top\bm q_{ae} = \|\bm q_{ae}\|_2^2$, so
$\mu^{(1)} = \sum_e\zeta_e\bigl[(\bm c_e^\top\bm\varphi_a)^2 - \mu_a\|\bm q_{ae}\|_2^2\bigr]$ and
$\bm\varphi_a^\top\bm D'\bm\varphi_a = \sum_e\zeta_e\|\bm q_{ae}\|_2^2$, and the expectation of their product is
$\sigma_\zeta^2\Theta_a$. Finally $L'_{a'a} = \sum_e\zeta_e(\bm c_e^\top\bm\varphi_a)(\bm c_e^\top\bm\varphi_{a'})$ and
$D'_{a'a} = \sum_e\zeta_e\,\bm\varphi_{a'}^\top\bm q_{ae}$, so the expectation of the pair term is
$-\sigma_\zeta^2\Sigma_{aa'}$. The first-order term has expectation zero. Adding over $a \in \mathcal W$ and dividing by
$\sum_{a\in\mathcal W}\mu_a$ gives \eqref{eq:c2-exact}, where the sum over $l \notin \mathcal W$ includes $l = 1$. The
remainder is the third-order Taylor remainder of a function that is analytic in $\bm\zeta$ on a neighbourhood of zero,
which is $O(\bar\zeta^3)$, and this proves \ref{it:so-exact}.

For \ref{it:so-bounds} we need the leverage in terms of the modes. With unit weights,
$\bm L = \sum_l\mu_l\bm D\bm\varphi_l\bm\varphi_l^\top\bm D$, so $\sum_{l \ge 2}\bm\varphi_l\bm\varphi_l^\top/\mu_l$ is
a generalized inverse of $\bm L$, and since $\bm c_e$ lies in the range of $\bm L$,
\begin{equation}\label{eq:leverage-modes}
  \pi_e = \bm c_e^\top\bm L^+\bm c_e = \sum_{l \ge 2}\frac{(\bm c_e^\top\bm\varphi_l)^2}{\mu_l} .
\end{equation}
Split $\bm\varphi_l^\top\bm u_{ae}$ into its energy part $(\bm c_e^\top\bm\varphi_a)(\bm c_e^\top\bm\varphi_l)$ and its
mass part $\mu_a\bm\varphi_l^\top\bm q_{ae}$, and expand the square in the first sum of \eqref{eq:c2-exact}. By
\eqref{eq:energy-mass} and \eqref{eq:leverage-modes},
\[
  \langle\pi\rangle_\nu\sum_{a\in\mathcal W}\mu_a = \sum_{a\in\mathcal W}\sum_{l \ge 2}\sum_e\frac{(\bm c_e^\top\bm
  \varphi_a)^2(\bm c_e^\top\bm\varphi_l)^2}{\mu_l} ,
\]
and the square of the energy part gives the same sum with $1/\mu_l$ replaced by $1/(\mu_l - \mu_a)$ for
$l \notin \mathcal W$ and by $0$ for $l \in \mathcal W$; the term $l = 1$ is zero, since $\bm c_e^\top\bm\varphi_1 = 0$.
The difference of the two weights is $\mu_a/(\mu_l(\mu_l - \mu_a))$ for $l \notin \mathcal W$ and $-1/\mu_l$ for
$l \in \mathcal W$. Let $\Upsilon_{\mathrm{far}}$ be the part of the difference with $\mu_l \ge 2\mu_{r+2}$ and
$\Upsilon_{\mathrm{near}}$ the part with $\mu_l < 2\mu_{r+2}$, both divided by $\sum_a\mu_a$. Every $a \in \mathcal W$
has $\mu_a \le \mu_{r+2}$, so when $\mu_l \ge 2\mu_{r+2}$ we have $\mu_l - \mu_a \ge \mu_l/2$ and
$0 \le \mu_a/(\mu_l(\mu_l - \mu_a)) \le 2\mu_{r+2}/\mu_l^2$, and summing gives the bound on $\Upsilon_{\mathrm{far}}$.
When $\mu_l < 2\mu_{r+2}$ and $l \notin \mathcal W$, the definition of $\Gamma$ gives $\mu_a/|\mu_l - \mu_a| \le
\Gamma^{-1}$, and for $l \in \mathcal W$ the factor is one, so each weight is at most $\max(1, \Gamma^{-1})/\mu_l$ in
size, which bounds $\Upsilon_{\mathrm{near}}$.

The cross term and the square of the mass part make $\Upsilon_{\mathrm{mass}}$. By the Cauchy--Schwarz inequality over
the pairs $(l, e)$ with the weights $1/|\mu_l - \mu_a|$, the cross term for level $a$ is at most
$2\mu_a\sqrt{Y^\nabla_aY^q_a}$ in size, and the square of the mass part is at most $\mu_a^2Y^q_a$. The terms
$\Theta_a$ give $\Upsilon_\Theta$. Since $\|\bm q_{ae}\|_2^2 = \varphi_{ia}^2 + \varphi_{ja}^2 \le 2\varphi_\infty^2$,
the two parts of $\Theta_a$, $\sum_e(\bm c_e^\top\bm\varphi_a)^2\|\bm q_{ae}\|_2^2$ and
$\mu_a\sum_e\|\bm q_{ae}\|_2^4$, both lie in $[0, 2\mu_a\varphi_\infty^2]$, because
$\sum_e(\bm c_e^\top\bm\varphi_a)^2 = \mu_a$ and $\sum_e\|\bm q_{ae}\|_2^2 = \bm\varphi_a^\top\bm D\bm\varphi_a = 1$.
Hence $|\Theta_a| \le 2\mu_a\varphi_\infty^2$ and $|\Upsilon_\Theta| \le 2\varphi_\infty^2$. The terms $\Sigma_{aa'}$ give
$\Upsilon_{\mathrm{pair}}$. Here $|\bm\varphi_{a'}^\top\bm q_{ae}| \le 2\varphi_\infty^2$; the Cauchy--Schwarz
inequality gives $\sum_e|(\bm c_e^\top\bm\varphi_a)(\bm c_e^\top\bm\varphi_{a'})| \le \sqrt{\mu_a\mu_{a'}} \le
(\mu_a + \mu_{a'})/2$, and in the inner product of $\bm D$ it gives $\sum_e|\bm\varphi_{a'}^\top\bm q_{ae}| \le
\sum_iD_{ii}|\varphi_{ia}\varphi_{ia'}| \le 1$. So $|\Sigma_{aa'}| \le 4\varphi_\infty^2(\mu_a + \mu_{a'})$, and since
each level of $\mathcal W$ appears in $|\mathcal W| - 1$ pairs, $\sum_{a < a'}(\mu_a + \mu_{a'}) = (|\mathcal W| -
1)\sum_a\mu_a$, which gives the bound on $\Upsilon_{\mathrm{pair}}$.
\end{proof}

The remainders are small at the smooth end of the spectrum: $\Upsilon_{\mathrm{far}}$ carries the factor $\mu_{r+2}$,
$\langle\pi^<\rangle_\nu$ sums over the few levels below $2\mu_{r+2}$, and $\varphi_\infty^2$ is of the order of $1/m$
for a mode spread over the whole grid. The proposition does not give the size of $\bar\zeta$ for which the expansion
holds. The series presumably converges only while the perturbation $\bm L' - \mu_a\bm D'$, whose norm is of the order
of $\bar\zeta$, is smaller than the distance $\Gamma\mu_{r+2}$ to the levels outside $\mathcal W$, and at the smooth end
of a grid's spectrum that distance is small, so the real values of $\sigma$, between about one and two, lie far outside
this range. The exponent $2\langle\pi\rangle_\nu$ at real $\sigma$ is therefore an approximation, which
\cref{sec:law-weights} tests by measurement.

The medium reproduces this coefficient. The proof of \cref{thm:medium} and of the next proposition studies one term
$\mathcal M_e(x) = (w_e - x)/\bigl(x + \pi_e(w_e - x)\bigr)$ of \eqref{eq:medium}, whose denominator
$(1 - \pi_e)x + \pi_ew_e$ is positive for $x > 0$ and $\pi_e \in (0, 1]$.

\begin{proposition}[the medium at second order]\label{prop:medium-second}
In the setting of \cref{thm:medium}, let $w_e = \bar w(1 + \zeta_e)$ with $\bar w > 0$ and $|\zeta_e| \le \bar\zeta <
1$, and let $\tilde\zeta_e = \zeta_e - \langle\zeta\rangle_\nu$.
\begin{enumerate}[label=(\alph*), ref=(\alph*)]
\item\label{it:ms-det} $w^\star/\bar w = 1 + \langle\zeta\rangle_\nu - \langle\pi\tilde\zeta^2\rangle_\nu + \zeta^{(3)}$,
  where $|\zeta^{(3)}| \le 20\bar\zeta^3/(1 - \bar\zeta) + 16\bar\zeta^4/(1 - \bar\zeta)^2$.
\item\label{it:ms-exp} If in addition the $\zeta_e$ are independent with mean zero and variance $\sigma_\zeta^2$, then
  \[
    \mathbb E\,\frac{w^\star}{\bar w} = 1 - \sigma_\zeta^2\Bigl[\langle\pi\rangle_\nu - 2\sum_e\nu_e^2\pi_e +
    \|\bm\nu\|_2^2\,\langle\pi\rangle_\nu\Bigr] + O(\bar\zeta^3),
  \]
  and the bracket differs from $\langle\pi\rangle_\nu$ by a relative amount of at most $2\max_e\nu_e + \|\bm\nu\|_2^2$.
\end{enumerate}
\end{proposition}

With independent weights, $\langle w\rangle_\omega$ has mean $\bar w$, so \eqref{eq:medium-phi} and
\cref{prop:medium-second}\ref{it:ms-exp} give $\ln\Phi_{\mathrm{low}} \approx \sigma_\zeta^2\langle\pi\rangle_\nu$ at
second order, up to that relative correction, which is the exponent of \cref{prop:second-order} without its
remainders.

\begin{proof}[Proof of \cref{thm:medium}]\pflabel{thm:medium}
The partial derivatives of one term are
\[
  \frac{\partial\mathcal M_e}{\partial x} = -\frac{w_e}{\bigl((1 - \pi_e)x + \pi_ew_e\bigr)^2} < 0, \qquad
  \frac{\partial\mathcal M_e}{\partial w_e} = \frac{x}{\bigl((1 - \pi_e)x + \pi_ew_e\bigr)^2} > 0,
\]
\[
  \frac{\partial\mathcal M_e}{\partial\pi_e} = -\frac{(w_e - x)^2}{\bigl((1 - \pi_e)x + \pi_ew_e\bigr)^2} \le 0 ,
\]
and every part of the theorem follows from these signs and from two inequalities. Putting each difference over the
common denominator gives
\[
  \frac{w_e}{x} - 1 - \mathcal M_e(x) = \frac{\pi_e(w_e - x)^2}{x\bigl((1 - \pi_e)x + \pi_ew_e\bigr)} \ge 0, \qquad
  \mathcal M_e(x) - \Bigl(1 - \frac{x}{w_e}\Bigr) = \frac{(1 - \pi_e)(w_e - x)^2}{w_e\bigl((1 - \pi_e)x +
  \pi_ew_e\bigr)} \ge 0 .
\]

For (a), $\mathcal M$ is strictly decreasing because $\partial\mathcal M_e/\partial x < 0$ and some $\nu_e > 0$. As
$x \to 0$, $\mathcal M_e(x) \to 1/\pi_e > 0$, and as $x \to \infty$, $\mathcal M_e(x)$ tends to $-1/(1 - \pi_e) < 0$ if
$\pi_e < 1$ and to $-\infty$ if $\pi_e = 1$, so $\mathcal M$ has exactly one root. At the root, the first inequality
gives $0 = \mathcal M(w^\star) \le \sum_e\nu_e(w_e/w^\star - 1)$, which is $w^\star \le \langle w\rangle_\nu$, and the
second gives $0 \ge \sum_e\nu_e(1 - w^\star/w_e)$, which is $w^\star \ge \langle w^{-1}\rangle_\nu^{-1}$.

For (b), $\mathcal M$ is non-decreasing in each $w_e$, non-increasing in each $\pi_e$ and strictly decreasing in $x$.
If $w_e$ increases, $\mathcal M$ becomes non-negative at the old root, so the new root is not smaller, and if $\pi_e$
increases, the opposite holds.

For (c), if every $\pi_e = 1$, then $\mathcal M_e(x) = 1 - x/w_e$ and the root is $\langle w^{-1}\rangle_\nu^{-1}$. If
every $\pi_e = 0$, then $\mathcal M_e(x) = w_e/x - 1$ and the root is $\langle w\rangle_\nu$, and since $\mathcal M$
depends continuously on the leverages and is strictly decreasing in $x$, the root converges to this value as the
leverages tend to zero. If every $\pi_e = 2/z$, then $\mathcal M_e(x) = (z/2)(w_e - x)/\bigl(w_e + (z/2 - 1)x\bigr)$,
so $\mathcal M(x) = 0$ is the equation $\langle(w - x)/(w + (z/2 - 1)x)\rangle_\nu = 0$ of
\citet[Eq.~(5.4)]{kirkpatrick1973percolation}. If every $\pi_e = 1/2$, then $\mathcal M_e(x) = 2(w_e - x)/(w_e + x)
= 2\tanh\bigl(\tfrac12\ln(w_e/x)\bigr)$, an odd function of $\ln w_e - \ln x$. When the distribution of $\ln w$ under
$\nu$ is symmetric about $\ln g$, the terms at $x = g$ cancel in pairs, so $\mathcal M(g) = 0$ and $w^\star = g$ by
uniqueness.
\end{proof}

\begin{proof}[Proof of \cref{prop:medium-second}]\pflabel{prop:medium-second}
Since $\mathcal M$ is unchanged when $\bm w$ and $x$ are scaled together, we may take $\bar w = 1$. Write
$w^\star = 1 + \zeta^\star$ and $d_e = \zeta_e - \zeta^\star$, so that $\langle d\rangle_\nu = \langle\zeta\rangle_\nu -
\zeta^\star$. By \cref{thm:medium}, $w^\star$ lies between the smallest and the largest weight, so
$|\zeta^\star| \le \bar\zeta$ and $|d_e| \le 2\bar\zeta$. The denominator of $\mathcal M_e$ at the root is
$\upsilon_e = 1 + \zeta^\star + \pi_ed_e = 1 + \pi_e\zeta_e + (1 - \pi_e)\zeta^\star$, a convex combination of
$1 + \zeta_e$ and $1 + \zeta^\star$, so $|\upsilon_e - 1| \le \bar\zeta$. From
$d_e/\upsilon_e = d_e/(1 + \zeta^\star) - \pi_ed_e^2/\bigl((1 + \zeta^\star)\upsilon_e\bigr)$, the root condition
$\sum_e\nu_ed_e/\upsilon_e = 0$ becomes
\[
  \langle d\rangle_\nu = \sum_e\nu_e\frac{\pi_ed_e^2}{\upsilon_e} = \sum_e\nu_e\pi_ed_e^2 -
  \sum_e\nu_e\frac{\pi_ed_e^2(\upsilon_e - 1)}{\upsilon_e} .
\]
The first form gives $|\langle d\rangle_\nu| \le 4\bar\zeta^2/(1 - \bar\zeta)$. In the second, $d_e = \tilde\zeta_e +
\langle d\rangle_\nu$, so $\sum_e\nu_e\pi_ed_e^2 = \langle\pi\tilde\zeta^2\rangle_\nu + 2\langle d\rangle_\nu\langle
\pi\tilde\zeta\rangle_\nu + \langle d\rangle_\nu^2\langle\pi\rangle_\nu$, and therefore
$\zeta^\star = \langle\zeta\rangle_\nu - \langle\pi\tilde\zeta^2\rangle_\nu + \zeta^{(3)}$ with
\[
  \zeta^{(3)} = -2\langle d\rangle_\nu\langle\pi\tilde\zeta\rangle_\nu - \langle d\rangle_\nu^2\langle\pi\rangle_\nu +
  \sum_e\nu_e\frac{\pi_ed_e^2(\upsilon_e - 1)}{\upsilon_e} .
\]
With $|\tilde\zeta_e| \le 2\bar\zeta$ and $\pi_e \le 1$, the three terms are at most $16\bar\zeta^3/(1 - \bar\zeta)$,
$16\bar\zeta^4/(1 - \bar\zeta)^2$ and $4\bar\zeta^3/(1 - \bar\zeta)$ in size, which proves \ref{it:ms-det}. For
\ref{it:ms-exp}, take expectations: $\mathbb E\langle\zeta\rangle_\nu = 0$, $\mathbb E\,\zeta^{(3)} = O(\bar\zeta^3)$
by \ref{it:ms-det}, and $\mathbb E\,\tilde\zeta_e^2 = \sigma_\zeta^2\bigl((1 - \nu_e)^2 + \sum_{e' \ne e}\nu_{e'}^2\bigr)
= \sigma_\zeta^2(1 - 2\nu_e + \|\bm\nu\|_2^2)$, which gives the bracket. Its difference from $\langle\pi\rangle_\nu$ is
$-2\sum_e\nu_e^2\pi_e + \|\bm\nu\|_2^2\langle\pi\rangle_\nu$, and $\sum_e\nu_e^2\pi_e \le \max_e\nu_e\,\langle\pi
\rangle_\nu$.
\end{proof}

\paragraph{The bus-tie merge.}
Some case files join buses by branches of almost no impedance, which stand for bus ties or breakers. On the grid
\ident{24464 goc} of \cref{tab:grids}, branches with a reactance of $10^{-5}$ per unit and no resistance give
\R{tie-n} lines of the reduced grid a weight \R{tie-w-min} to \R{tie-w-max} times the median, far above every other
line. The medium averages each weight into $w^\star$, and a few lines that act as short circuits distort that average:
on this grid, at the three smallest values of $r/n$, the exact $\Phi_{\mathrm{low}}$ is only \R{tie-orig-min} to
\R{tie-orig-max} times the medium's value. Before solving \eqref{eq:medium}, and in the cell graph of
\cref{sec:law-placement}, we therefore merge the two ends of every line heavier than $\fixed{e^{7}}$ times the median
weight, a threshold in the gap between the ties and the other lines, and sum the parallel lines that result. With the
ties merged, the exact $\Phi_{\mathrm{low}}$ is \R{tie-merged-min} to \R{tie-merged-max} times the medium's value. The
rule changes \R{tie-grids} grids, for the real and for the shuffled weights, and the exact $\kr$ is always computed on
the grid as given.

\paragraph{Where the medium fails.}
The step from the conductance to an eigenvalue in \eqref{eq:medium-phi} is not exact even on a star, a tree whose lines all meet at one bus.
For any positive weights the off-diagonal part of $\bm L$ of a star has rank two, and so does $\mathbf I - \bm A$.
Since $\bm A$ has the eigenvalue $0$, one of the two nonzero eigenvalues of $\mathbf I - \bm A$ is $1$, and since the star is bipartite, the other is $-1$.
The eigenvalues of $\bm A$ are therefore $0$ and $2$, once each, and $1$, repeated $n - 2$ times, and $\Phi_{\mathrm{low}} = 1$ for every $r \le n - 3$.
On the smallest star, the path of three buses, take $r = 0$ and $\mathcal W = \{2\}$.
The unit-weight mode $\bm\varphi_2 = (1, 0, -1)/\sqrt 2$ gives $\nu_e = \omega_e = 1/2$ on both lines, so the mass mean of two weights $y_1$ and $y_2$ is their arithmetic mean, the root of \eqref{eq:medium} with $\pi_e = 1$ is their harmonic mean, and \eqref{eq:medium-phi} gives the ratio of the two, which exceeds one whenever $y_1 \ne y_2$.
For the weights $1$ and $4$ it gives $\fixed{1.5625}$ instead of $1$.
The medium also fails when the weights violate the assumptions behind it. For weights whose logarithm has heavy
tails, the second-order theory does not hold. With log-$t_3$ weights, whose logarithm follows Student's $t$ distribution with three degrees of freedom,
scaled so that the standard deviation of $\ln w$ is one, the ratio of the measured to the
predicted exponent has median \R{wt-t3-med} and reaches \R{wt-t3-max}, and it grows as $r/n$ falls and the smooth mode
spans more hops. The cause is presumably the few very weak lines that a heavy tail places on near-bridges, which a
second-order theory weighs only through their variance. When the weights are correlated in space, the low factor nearly
disappears. A smooth log-normal field with a correlation length of about five hops gives measured exponents between
\R{wt-corr-amin} and \R{wt-corr-amax}, because a weight field that varies slowly scales $\bm L$ and $\bm D$ together
over each region that a smooth mode sees, and the pencil divides that scaling out. Real grids lie between these cases,
since the kurtosis of $\ln w$, three for a normal distribution, ranges from \R{wt-kurt-min} to \R{wt-kurt-max} over
the \R{wt-real-all} grids.

\subsection{The correlation of the weights with the topology}\label{app:law-placement}

This subsection proves the Kron--Ritz bound, states and proves the sandwich of cell graphs that
\cref{sec:law-placement} cites, and proves the single-line response on which the homogenized cell graph rests. The
weights are positive throughout and the grid is connected, as \cref{thm:kron-ritz} assumes. A \emph{flow} $\bm f$
assigns a current $f_e$ to each line, counted in the direction of $\bm c_e$, and its divergence $\bm C\bm f$ has at
bus $i$ the net current that leaves $i$. Since $\bm c_e^\top\bm x$ is the difference of a vector $\bm x$ across line
$e$,
\begin{equation}\label{eq:app-pairing}
  \sum_e f_e\,\bm c_e^\top\bm x = \bm x^\top\bm C\bm f
\end{equation}
for every flow $\bm f$ and every vector $\bm x$ on the buses. We also use a fact about grounded Laplacians. Let
$\mathcal S$ be a nonempty proper subset of the buses of a connected graph with positive weights, and $\bar{\mathcal
S}$ its complement. Every component of the graph induced on $\bar{\mathcal S}$ has a line to $\mathcal S$, so on each
such component the block $\bm L_{\bar{\mathcal S}\bar{\mathcal S}}$ is irreducibly diagonally dominant, with a positive
diagonal and nonpositive entries off it. It is therefore a nonsingular M-matrix, positive definite with an entrywise
nonnegative inverse, and that inverse is positive exactly on the pairs of buses that lie in the same component of
$\bar{\mathcal S}$ \citep[Ch.~6]{berman1994nonnegative}.

\begin{proof}[Proof of \cref{thm:kron-ritz}]\pflabel{thm:kron-ritz}
We write $\bm L$, $\bm D$ and $\bm E$ for $\bm L(\bm w)$, $\bm D(\bm w)$ and $\bm E_{\mathcal A}$. If $\bar{\mathcal
A}$ is empty, then $\bm E = \bm I$ and every part is immediate, so let it be nonempty; the fact above then applies with
$\mathcal S = \mathcal A$.

For \ref{it:kr-lap}, the inverse $\bm L_{\bar{\mathcal A}\bar{\mathcal A}}^{-1}$ is entrywise nonnegative and $\bm
L_{\bar{\mathcal A}\mathcal A}$ is nonpositive, so $\bm E \ge 0$ entrywise. Expanding \eqref{eq:kron-ritz-def} gives
$\bm S_{\mathcal A} = \bm L_{\mathcal A\mathcal A} - \bm L_{\mathcal A\bar{\mathcal A}}\bm L_{\bar{\mathcal
A}\bar{\mathcal A}}^{-1}\bm L_{\bar{\mathcal A}\mathcal A}$. Its off-diagonal entries are those of $\bm L_{\mathcal
A\mathcal A}$, which are at most zero, minus those of a product of a nonpositive, a nonnegative and a nonpositive
matrix, which are at least zero, so they are at most zero. The rows of $\bm L$ sum to zero, so $\bm L_{\bar{\mathcal
A}\mathcal A}\mathbf 1 = -\bm L_{\bar{\mathcal A}\bar{\mathcal A}}\mathbf 1$, which gives $\bm E\mathbf 1 = \mathbf 1$
and $\bm S_{\mathcal A}\mathbf 1 = \bm E^\top\bm L\mathbf 1 = \bm 0$. A symmetric matrix with nonpositive entries off
the diagonal and zero row sums is a weighted Laplacian. Finally, $\bm D_{\mathcal A} = \bm E^\top\bm D\bm E$ is
entrywise nonnegative because $\bm D$ is diagonal with a positive diagonal and $\bm E \ge 0$, and it is positive
definite because $\bm E$ contains an identity block and so has full column rank.

For \ref{it:kr-dir}, the rows of $\bm L\bm E$ in $\bar{\mathcal A}$ are $\bm L_{\bar{\mathcal A}\mathcal A} - \bm
L_{\bar{\mathcal A}\bar{\mathcal A}}\bm L_{\bar{\mathcal A}\bar{\mathcal A}}^{-1}\bm L_{\bar{\mathcal A}\mathcal A} =
\bm 0$, so the extension $\bm E\bm g$ injects no current off the anchors. A vector $\bm x$ with $\bm x_{\mathcal A} =
\bm g$ differs from $\bm E\bm g$ by a vector that vanishes on the anchors, the only buses where $\bm L\bm E\bm g$ may be
nonzero, so the cross term drops out of
\[
  \bm x^\top\bm L\bm x = \bm g^\top\bm S_{\mathcal A}\bm g + (\bm x - \bm E\bm g)_{\bar{\mathcal A}}^\top\bm
  L_{\bar{\mathcal A}\bar{\mathcal A}}(\bm x - \bm E\bm g)_{\bar{\mathcal A}} .
\]
The last term is positive unless $\bm x = \bm E\bm g$, because $\bm L_{\bar{\mathcal A}\bar{\mathcal A}}$ is positive
definite.

For \ref{it:kr-ritz}, part \ref{it:kr-dir} gives, for every $\bm g \ne \bm 0$ and $\bm x = \bm E\bm g$,
\begin{equation}\label{eq:app-kr-rayleigh}
  \frac{\bm x^\top\bm L\bm x}{\bm x^\top\bm D\bm x} = \frac{\bm g^\top\bm S_{\mathcal A}\bm g}{\bm g^\top\bm
  D_{\mathcal A}\bm g} .
\end{equation}
Since $\bm E$ is injective, the $k$-dimensional subspaces of its range are the images of the $k$-dimensional subspaces
of $\mathbb R^{n_{\mathcal A}}$, and the min--max theorem for the pair $(\bm S_{\mathcal A}, \bm D_{\mathcal A})$
gives
\begin{equation}\label{eq:app-kr-cf}
  \lambda_k(\bm S_{\mathcal A}, \bm D_{\mathcal A}) = \min_{\substack{\mathcal X\subseteq\operatorname{range}\bm E\\
  \dim\mathcal X = k}}\ \max_{\bm x\in\mathcal X\setminus\{\bm 0\}}\frac{\bm x^\top\bm L\bm x}{\bm x^\top\bm D\bm x} .
\end{equation}
The same theorem for $(\bm L, \bm D)$ takes the minimum over all $k$-dimensional subspaces of $\mathbb R^n$, a larger
set, and gives $\mu_k(\bm w)$, which is therefore at most $\lambda_k(\bm S_{\mathcal A}, \bm D_{\mathcal A})$.

For \ref{it:kr-mono}, let $\bm x = \bm E_{\mathcal A}\bm g$. The vector $\bm x - \bm E_{\mathcal A'}\bm
x_{\mathcal A'}$ vanishes on $\mathcal A'$, and $\bm L$ maps it to a vector that vanishes off $\mathcal A'$, because
neither extension injects current there. Its restriction to $\bar{\mathcal A}'$ is therefore in the kernel of the
nonsingular block $\bm L_{\bar{\mathcal A}'\bar{\mathcal A}'}$, so $\bm x = \bm E_{\mathcal A'}\bm x_{\mathcal A'}$.
The range of $\bm E_{\mathcal A}$ thus lies in that of $\bm E_{\mathcal A'}$, and the minimum in \eqref{eq:app-kr-cf}
for $\mathcal A'$ runs over a larger set of subspaces than for $\mathcal A$.
\end{proof}

The sandwich places one anchor in each cell. Let the cells $\mathcal P_1, \dots, \mathcal P_{n_{\mathcal P}}$
partition the buses, each inducing a connected subgraph, and let $a_p \in \mathcal P_p$ be the anchor of cell $p$, so
that $\mathcal A = \{a_1, \dots, a_{n_{\mathcal P}}\}$ and $\bm S_{\mathcal A}$ and $\bm D_{\mathcal A}$ are indexed by
the cells. Let $\mathcal E^{\mathrm c}$ be the set of lines whose ends lie in two different cells, and $\bm
C^{\mathrm c} = \bm P^\top\bm C_{\mathcal E^{\mathrm c}}$ their incidence matrix on the cells, in which a line from
cell $p$ to cell $q$ has the column $\mathbf 1_p - \mathbf 1_q$. The block $\bm C_{\mathcal P_p\mathcal E^{\mathrm c}}$
of $\bm C$ has, in the column of each line of $\mathcal E^{\mathrm c}$ with an end in cell $p$, the entry $+1$ at that
end if the line leaves the cell and $-1$ if it enters, and zeros elsewhere. Let $\bm K_p$ be the inverse of the
Laplacian $\bm L^{\mathrm{in}}_{\mathcal P_p}$ of the lines inside the cell, with the row and column of $a_p$ removed
before inverting and restored as zeros after. Its column at a bus $i$ is the potential in the cell, with $a_p$
grounded, of a unit current injected at $i$, and $(\bm K_p)_{ii}$ is the effective resistance between $a_p$ and $i$
inside the cell. Let $\deg^{\mathrm c}(i)$ be the number of lines of $\mathcal E^{\mathrm c}$ with an end at bus $i$,
and $\deg^{\mathrm c}(\mathcal P_p)$ its sum over the cell. On the lines between cells we define the resistance matrix
\begin{equation}\label{eq:flow-form}
  \bm\Omega = \diag(\bm w_{\mathcal E^{\mathrm c}})^{-1} + \sum_p\bm\Omega_p, \qquad
  \bm\Omega_p = \bm C_{\mathcal P_p\mathcal E^{\mathrm c}}^\top\bm K_p\bm C_{\mathcal P_p\mathcal E^{\mathrm c}} .
\end{equation}
For a line $e \in \mathcal E^{\mathrm c}$ from bus $i$ in cell $p$ to bus $j$ in cell $q$, the series resistance is
\begin{equation}\label{eq:series-rs}
  \Omega^{\mathrm{ser}}_e = \frac{1}{w_e} + \deg^{\mathrm c}(\mathcal P_p)\,(\bm K_p)_{ii} + \deg^{\mathrm
  c}(\mathcal P_q)\,(\bm K_q)_{jj},
\end{equation}
which charges $i$ as if every line between cells injected a unit current at $i$. With $\bm\Omega_{\mathrm{ser}}$ the
diagonal matrix of these resistances, the two cell graphs are
\[
  \bm L_{\mathrm{Gal}} = \bm C^{\mathrm c}\diag(\bm w_{\mathcal E^{\mathrm c}})\bm C^{\mathrm c\top}, \qquad
  \bm L_{\mathrm{ser}} = \bm C^{\mathrm c}\bm\Omega_{\mathrm{ser}}^{-1}\bm C^{\mathrm c\top} .
\]

\begin{theorem}[cell-graph sandwich]\label{thm:sandwich}
Assume \eqref{as:connected} and $w_e > 0$ for every line, and let the cells and anchors be as above.
\begin{enumerate}[label=(\alph*), ref=(\alph*)]
\item\label{it:sw-gal} $\bm L_{\mathrm{Gal}} = \bm P^\top\bm L(\bm w)\bm P$, and $\mu_k(\bm w) \le \lambda_k(\bm
  L_{\mathrm{Gal}}, \bm P^\top\bm D(\bm w)\bm P)$ for every $k \le n_{\mathcal P}$.
\item\label{it:sw-flow} $\bm\Omega$ is positive definite and $\bm S_{\mathcal A} = \bm C^{\mathrm c}\bm\Omega^{-1}\bm
  C^{\mathrm c\top}$.
\item\label{it:sw-chain} $\bm L_{\mathrm{ser}} \preceq \bm S_{\mathcal A} \preceq \bm L_{\mathrm{Gal}}$, and
  therefore $\lambda_k(\bm L_{\mathrm{ser}}, \bm D_{\mathcal A}) \le \lambda_k(\bm S_{\mathcal A}, \bm D_{\mathcal A})
  \le \lambda_k(\bm L_{\mathrm{Gal}}, \bm D_{\mathcal A})$.
\end{enumerate}
\end{theorem}

The theorem says which local quantities the Kron reduction, and through \eqref{eq:kron-ritz-place} the correlation
factor, can depend on: the weights of the lines between cells and the resistance of each cell behind them. A strong
line inside a cell lowers the resistances $(\bm K_p)_{ii'}$ and raises the lower bound. A strong line between
cells raises the Galerkin bound, but its effect on the reduction is limited by the resistances of the cells in series with it.
Aggregation multigrid takes the same Galerkin graph as its coarse operator, before an energy correction
\citep{livne2012lamg}, and \citet{loukas2019coarsening} chooses cells so that coarsening keeps the spectrum; here the
cells are given, and the question is how the correlation of the weights with the topology changes the spectrum.

\begin{proof}[Proof of \cref{thm:sandwich}]\pflabel{thm:sandwich}
The proof writes the Kron reduction as a maximum over flows, the dual of the minimum over potentials in
\cref{thm:kron-ritz}\ref{it:kr-dir}, and bounds it from above by one potential and from below by a family of flows.
The family contains the optimal flow, which gives \ref{it:sw-flow}, and bounding the blocks $\bm\Omega_p$ by diagonal
matrices then gives the series graph.

For a line of weight $w > 0$ and any reals $f$ and $x$, expanding $(\sqrt w\,x - f/\sqrt w)^2 \ge 0$ gives
\begin{equation}\label{eq:app-thomson}
  wx^2 \ge 2fx - f^2/w,
\end{equation}
with equality exactly when $f = wx$. Fix $\bm g$ on the anchors and let $\bm f$ be any flow whose divergence vanishes
off the anchors. For any $\bm x$ with $\bm x_{\mathcal A} = \bm g$, summing \eqref{eq:app-thomson} over the lines,
with $\bm c_e^\top\bm x$ in place of $x$, and using \eqref{eq:app-pairing} gives $\bm x^\top\bm L\bm x \ge 2\bm g^\top(\bm C\bm
f)_{\mathcal A} - \sum_ef_e^2/w_e$, and taking the minimum over $\bm x$ by \cref{thm:kron-ritz}\ref{it:kr-dir} gives
\begin{equation}\label{eq:app-dual}
  \bm g^\top\bm S_{\mathcal A}\bm g \ge 2\bm g^\top(\bm C\bm f)_{\mathcal A} - \sum_ef_e^2/w_e .
\end{equation}
The current $\bm f^\ast$ of the extension, $f^\ast_e = w_e\bm c_e^\top\bm E_{\mathcal A}\bm g$, has the divergence
$\bm C\bm f^\ast = \bm L\bm E_{\mathcal A}\bm g$, which vanishes off the anchors, and it makes every instance of
\eqref{eq:app-thomson} an equality at $\bm x = \bm E_{\mathcal A}\bm g$. So \eqref{eq:app-dual} is an equality at
$\bm f^\ast$, and the Kron reduction is the maximum of its right side over the flows without divergence off the
anchors. This is Thomson's principle, the dual of the Dirichlet principle \citep[Sec.~1.3.5 and
Exercise~1.3.11]{doyle2000random}. Inside a single cell with its anchor grounded, the same inequality, now summed
with $\bm x$ vanishing at $a_p$, shows that a flow on the lines of the cell whose divergence off $a_p$ is a given
vector has an energy $\sum_ef_e^2/w_e$ of at least the quadratic form of $\bm K_p$ in that vector, with equality only
for the current of the potential that $\bm K_p$ assigns to it.

For \ref{it:sw-gal}, a vector $\bm P\bm g$ is constant on each cell, so its difference across a line inside a cell is
zero and across a line of $\mathcal E^{\mathrm c}$ it is the entry of $\bm C^{\mathrm c\top}\bm g$. Hence $(\bm P\bm
g)^\top\bm L(\bm w)\bm P\bm g = \bm g^\top\bm L_{\mathrm{Gal}}\bm g$ for every $\bm g$, and since $\bm P$ is
injective, the argument of \cref{thm:kron-ritz}\ref{it:kr-ritz} on the range of $\bm P$ gives the eigenvalue bound.

For \ref{it:sw-flow}, take values $\bm f_{\mathcal E^{\mathrm c}}$ on the lines between cells and build the flow $\bm
f$ that carries them on those lines and, inside each cell $p$, the least-energy flow on the lines of the cell whose
divergence at each bus $i \ne a_p$ of the cell is $-(\bm C_{\mathcal P_p\mathcal E^{\mathrm c}}\bm f_{\mathcal
E^{\mathrm c}})_i$. The divergence of $\bm f$ then vanishes at every bus other than an anchor, because the current
that leaves $i$ through lines between cells arrives through the lines of the cell, and at $a_p$ it is the net current
that leaves the cell, $(\bm C^{\mathrm c}\bm f_{\mathcal E^{\mathrm c}})_p$. By the least-energy statement above, the
energy of $\bm f$ is
\[
  \sum_{e\in\mathcal E^{\mathrm c}}\frac{f_e^2}{w_e} + \sum_p(\bm C_{\mathcal P_p\mathcal E^{\mathrm c}}\bm
  f_{\mathcal E^{\mathrm c}})^\top\bm K_p(\bm C_{\mathcal P_p\mathcal E^{\mathrm c}}\bm f_{\mathcal E^{\mathrm c}}) =
  \bm f_{\mathcal E^{\mathrm c}}^\top\bm\Omega\bm f_{\mathcal E^{\mathrm c}} .
\]
The matrix $\bm\Omega$ is a positive diagonal plus positive semidefinite terms, so it is positive definite. Inserting
$\bm f$ in \eqref{eq:app-dual} and maximizing over $\bm f_{\mathcal E^{\mathrm c}}$ gives
\[
  \bm g^\top\bm S_{\mathcal A}\bm g \ge \max_{\bm f_{\mathcal E^{\mathrm c}}}\bigl(2\bm g^\top\bm C^{\mathrm c}\bm
  f_{\mathcal E^{\mathrm c}} - \bm f_{\mathcal E^{\mathrm c}}^\top\bm\Omega\bm f_{\mathcal E^{\mathrm c}}\bigr) = \bm
  g^\top\bm C^{\mathrm c}\bm\Omega^{-1}\bm C^{\mathrm c\top}\bm g .
\]
For the reverse inequality, restrict $\bm f^\ast$ to the lines between cells. Inside each cell, $\bm f^\ast$ is the
current of the potential $\bm E_{\mathcal A}\bm g$, so it is the least-energy flow in the cell with its own
divergence, and that divergence is $-(\bm C_{\mathcal P_p\mathcal E^{\mathrm c}}\bm f^\ast_{\mathcal E^{\mathrm
c}})_i$ at every $i \ne a_p$ because $\bm f^\ast$ has no divergence there. Hence $\bm f^\ast$ belongs to the family,
which therefore contains the maximizer of \eqref{eq:app-dual}, and the two sides are equal for every $\bm g$. Both are
quadratic forms of symmetric matrices, so the matrices are equal.

For \ref{it:sw-chain}, the upper side holds because $\bm P\bm g$ takes the value $g_p$ at every anchor $a_p$, so
\cref{thm:kron-ritz}\ref{it:kr-dir} and \ref{it:sw-gal} give $\bm g^\top\bm S_{\mathcal A}\bm g \le (\bm P\bm
g)^\top\bm L(\bm w)\bm P\bm g = \bm g^\top\bm L_{\mathrm{Gal}}\bm g$. For the lower side, let $\bm\Omega'_p$ be diagonal with $\bm\Omega'_p \succeq \bm\Omega_p$ and vanish on the lines
with no end in cell $p$. Then $\bm\Omega' = \diag(\bm w_{\mathcal E^{\mathrm c}})^{-1} + \sum_p\bm\Omega'_p \succeq
\bm\Omega$, both are positive definite, and so $\bm\Omega'^{-1} \preceq \bm\Omega^{-1}$ and $\bm C^{\mathrm c}\bm
\Omega'^{-1}\bm C^{\mathrm c\top} \preceq \bm S_{\mathcal A}$ by \ref{it:sw-flow}. Since $\bm\Omega'$ is diagonal,
the left side is the cell graph in which the line $e$ from cell $p$ to cell $q$ has the resistance $1/w_e +
(\bm\Omega'_p)_{ee} + (\bm\Omega'_q)_{ee}$.

It remains to find such a majorant that gives the series resistances. For any symmetric $\bm Y$ and any vector $\bm
x$,
\[
  \bm x^\top\bm Y\bm x \le \sum_{e,e'}|Y_{ee'}|\,|x_e|\,|x_{e'}| \le \sum_{e,e'}|Y_{ee'}|\,\frac{x_e^2 + x_{e'}^2}{2}
  = \sum_e x_e^2\sum_{e'}|Y_{ee'}|,
\]
so the diagonal matrix of the row sums of $|\bm Y|$ dominates $\bm Y$, which is Gershgorin's bound in quadratic form.
The entries of $\bm\Omega_p$ are $\pm(\bm K_p)_{ii'}$ for the ends $i$ and $i'$ in cell $p$ of two lines between
cells, and $\bm K_p \ge 0$ entrywise by the fact on grounded Laplacians, so the row sum of $|\bm\Omega_p|$ at a line
with end $i$ is $\sum_{i'\in\mathcal P_p}(\bm K_p)_{ii'}\deg^{\mathrm c}(i')$. The column of $\bm K_p$ at a bus $i \ne
a_p$ is a potential that carries no net current at any bus of the cell other than $i$ and $a_p$, and vanishes at
$a_p$, so by the maximum principle its largest entry is at $i$. Hence $(\bm K_p)_{ii'} \le (\bm K_p)_{ii}$, every row
sum is at most $\deg^{\mathrm c}(\mathcal P_p)(\bm K_p)_{ii}$, and the diagonal matrix of these larger entries also
dominates $\bm\Omega_p$. It gives $\bm\Omega' = \bm\Omega_{\mathrm{ser}}$ and $\bm L_{\mathrm{ser}} \preceq \bm
S_{\mathcal A}$. For the eigenvalues, $\bm X \preceq \bm X'$ makes every Rayleigh quotient with the mass $\bm
D_{\mathcal A}$ at most the corresponding one for $\bm X'$, and the min--max theorem gives $\lambda_k(\bm X, \bm
D_{\mathcal A}) \le \lambda_k(\bm X', \bm D_{\mathcal A})$.
\end{proof}

\begin{figure}[tbp]
\centering
\input{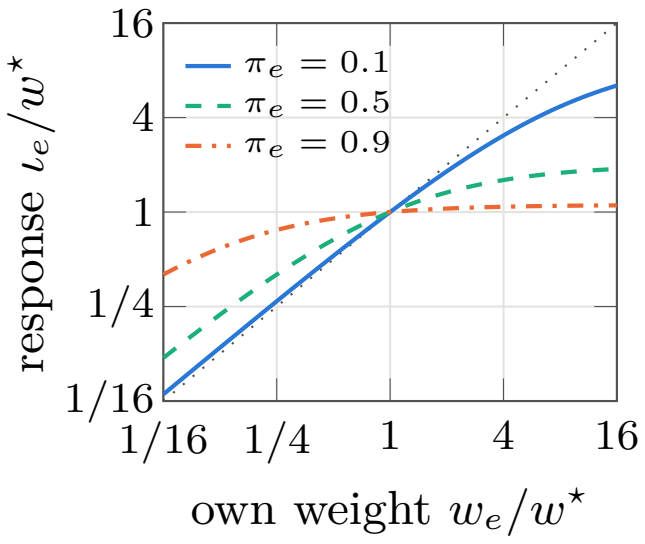}
\caption{The response \eqref{eq:single-line} of a line inside a uniform medium of weight $w^\star$ against its own
weight, for three values of its unit-weight leverage $\pi_e$. All three curves pass through $(1, 1)$, and the dotted
diagonal is a response equal to the line's own weight. Each curve rises as $w_e/(1 - \pi_e)$ for a weak line and levels
off at $w^\star/\pi_e$ for a strong one. A line of small leverage, one of many parallel paths, tracks its own weight over
most of the range. A line of leverage near one, close to a bridge, levels off near $w^\star$, so once it is stronger
than the medium its own weight hardly changes its response.}
\label{fig:response}
\end{figure}

The response \eqref{eq:single-line} of a single line to uniform surroundings follows from a circuit argument. It
rises as $w_e/(1 - \pi_e)$ for a weak line and levels off at $w^\star/\pi_e$ for a strong one (\cref{fig:response}), so
once a line of leverage near one, close to a bridge, is stronger than the medium, its own weight hardly changes its
response.

\begin{proposition}[single-line response]\label{prop:single-line}
Let every line of a connected graph have weight $w^\star$ except a line $e$ from bus $i$ to bus $j$, which has weight
$w_e$ and unit-weight leverage $\pi_e < 1$. Seen from the ends of $e$, the rest of the graph is the resistance
$\Omega_e = \pi_e/(w^\star(1 - \pi_e))$, and a source of unit voltage in series with it, closed through $e$, drives
through $e$ the current $(1 - \pi_e)\,\iota_e$, with $\iota_e$ of \eqref{eq:single-line}.
\end{proposition}

\begin{proof}[Proof of \cref{prop:single-line}]\pflabel{prop:single-line}
With unit weights, the leverage $\pi_e$ is the effective resistance between $i$ and $j$, which is line $e$, of unit
resistance, in parallel with the rest of the graph, whose resistance $\Omega_e(\mathbf 1)$ is the $\Omega_k$ of
\cref{lem:margin} at unit weights. So $\pi_e = \Omega_e(\mathbf 1)/(1 + \Omega_e(\mathbf 1))$, which is
\eqref{eq:margin-resistance} at unit weights, and $\Omega_e(\mathbf 1) = \pi_e/(1 - \pi_e)$, finite because $\pi_e <
1$. Scaling every other weight to $w^\star$ divides this resistance by $w^\star$. A unit voltage across $e$ in series
with $\Omega_e$ drives the current
\[
  \frac{1}{1/w_e + \Omega_e} = \frac{1 - \pi_e}{(1 - \pi_e)/w_e + \pi_e/w^\star} = (1 - \pi_e)\,\iota_e ,
\]
and $\iota_e = w^\star$ at $w_e = w^\star$.
\end{proof}

\section{Exact errors, certificates and a floor: proofs}\label{app:depth}

\begin{lemma}[error of a spectral filter]\label{lem:error}
Assume \eqref{as:connected} and \eqref{as:positive}. Let $h$ be a real function on the eigenvalues of $\bm A$, let
$\widehat{\bm\Pi}$ be either the plain filter $\widetilde{\bm C}^\top h(\bm A)\widetilde{\bm C}$ or the deflated
filter \eqref{eq:deflated} with $r$ deflated modes, and let $\bm U$ be the matrix with orthonormal columns
$\bm u_2, \dots, \bm u_n$ of \eqref{eq:pi-modes}. Then
\begin{equation}\label{eq:error}
  \bm\Xi = \widehat{\bm\Pi} - \bm\Pi = \bm U\bm\Delta\bm U^\top, \qquad \bm\Delta = \diag(\delta_2, \dots, \delta_n),
\end{equation}
with $\delta_j = \mu_j h(\mu_j) - 1$ for the plain filter, and the same $\delta_j$ for $j \ge r + 2$ but $\delta_j = 0$
for $2 \le j \le r + 1$ for the deflated one. Let $\varepsilon \ge \max_j |\delta_j|$. Then, for all lines $\ell$ and
$k$ and every set of lines $\mathcal S$,
\begin{enumerate}[label=(\roman*), ref=(\roman*)]
  \item\label{it:err-cut} $\bm\Xi = \bm\Pi\bm\Xi\bm\Pi$;
  \item\label{it:err-entry} $|\Xi_{\ell k}| \le \varepsilon\sqrt{\Pi_{\ell\ell}\Pi_{kk}}$;
  \item\label{it:err-block} $\|\bm\Xi_{\ell\mathcal S}\|_2 \le \varepsilon\sqrt{\Pi_{\ell\ell}\,\|\bm\Pi_{\mathcal S\mathcal S}\|_2}$
  and $\|\bm\Xi_{\mathcal S\mathcal S}\|_2 \le \varepsilon\|\bm\Pi_{\mathcal S\mathcal S}\|_2$;
  \item\label{it:err-order} $(1 - \varepsilon)\bm\Pi \preceq \widehat{\bm\Pi} \preceq (1 + \varepsilon)\bm\Pi$, and if
  moreover $\delta_j \le 0$ for every $j$, then $(1 - \varepsilon)\bm\Pi \preceq \widehat{\bm\Pi} \preceq \bm\Pi$.
\end{enumerate}
\end{lemma}
\begin{proof}[Proof of \cref{lem:error}]\pflabel{lem:error}
We expand both matrices in the eigenvectors of $\bm A$ and then apply the Cauchy--Schwarz inequality with the weights
$|\delta_j|$. Since $\bm A = \sum_j \mu_j\bm v_j\bm v_j^\top$, the plain filter is
\[
  \widetilde{\bm C}^\top h(\bm A)\widetilde{\bm C}
  = \sum_{j = 1}^n h(\mu_j)\widetilde{\bm C}^\top\bm v_j\bm v_j^\top\widetilde{\bm C}.
\]
The term $j = 1$ vanishes, because $\bm v_1$ is proportional to $\bm D^{1/2}\mathbf 1$ by
\cref{lem:spectrum} and $\widetilde{\bm C}^\top\bm D^{1/2}\mathbf 1 = \bm B^{1/2}\bm C^\top\mathbf 1 = \bm 0$, every
column of $\bm C$ summing to zero. For $j \ge 2$, $\widetilde{\bm C}^\top\bm v_j = \mu_j^{1/2}\bm u_j$ by
\eqref{eq:pi-modes}, so the plain filter is $\sum_{j \ge 2}\mu_jh(\mu_j)\bm u_j\bm u_j^\top$. The second term of
\eqref{eq:deflated} is $\sum_{j = 2}^{r + 1}(1 - \mu_jh(\mu_j))\bm u_j\bm u_j^\top$ by the same substitution, so in
the deflated filter the coefficient of $\bm u_j\bm u_j^\top$ is one for $2 \le j \le r + 1$. Subtracting
$\bm\Pi = \sum_{j \ge 2}\bm u_j\bm u_j^\top$ gives \eqref{eq:error} in both cases.

For \ref{it:err-cut}, $\bm\Pi = \bm U\bm U^\top$ and $\bm U^\top\bm U = \bm I$ give $\bm\Pi\bm U = \bm U$, hence
$\bm\Pi\bm\Xi\bm\Pi = \bm U\bm\Delta\bm U^\top = \bm\Xi$. For \ref{it:err-entry}, write $U_{\ell j}$ for the entry of
$\bm U$ in row $\ell$ and in the column of $\bm u_j$. Then
\[
  |\Xi_{\ell k}| = \Bigl|\sum_j \delta_jU_{\ell j}U_{kj}\Bigr|
  \le \varepsilon\sum_j |U_{\ell j}||U_{kj}|
  \le \varepsilon\Bigl(\sum_j U_{\ell j}^2\Bigr)^{1/2}\Bigl(\sum_j U_{kj}^2\Bigr)^{1/2}
  = \varepsilon\sqrt{\Pi_{\ell\ell}\Pi_{kk}},
\]
since $\sum_j U_{\ell j}^2$ is the diagonal entry $\ell$ of $\bm U\bm U^\top = \bm\Pi$. For \ref{it:err-block}, let
$\bm x$ and $\bm x'$ be unit vectors indexed by $\mathcal S$, and put $\bm y = \bm U_{\mathcal S\cdot}^\top\bm x$ and
$\bm y' = \bm U_{\mathcal S\cdot}^\top\bm x'$, where $\bm U_{\mathcal S\cdot}$ holds the rows of $\bm U$ in
$\mathcal S$. Then $\|\bm y\|_2^2 = \bm x^\top\bm\Pi_{\mathcal S\mathcal S}\bm x \le \|\bm\Pi_{\mathcal S\mathcal
S}\|_2$, and the same Cauchy--Schwarz step gives
$|\bm\Xi_{\ell\mathcal S}\bm x| = |\sum_j\delta_jU_{\ell j}y_j| \le \varepsilon\sqrt{\Pi_{\ell\ell}}\,\|\bm y\|_2$
and $|\bm x'^\top\bm\Xi_{\mathcal S\mathcal S}\bm x| = |\sum_j\delta_jy'_jy_j| \le \varepsilon\|\bm y'\|_2\|\bm
y\|_2$. Taking the maximum over $\bm x$, and over $\bm x$ and $\bm x'$, gives the two norms. For
\ref{it:err-order}, let $\bm x$ be any vector indexed by the lines and $\bm y = \bm U^\top\bm x$. Then
$\bm x^\top\bm\Xi\bm x = \sum_j\delta_jy_j^2$ and $\bm x^\top\bm\Pi\bm x = \sum_jy_j^2$, so
$|\bm x^\top\bm\Xi\bm x| \le \varepsilon\,\bm x^\top\bm\Pi\bm x$, which is the first chain; if every $\delta_j \le 0$,
then also $\bm x^\top\bm\Xi\bm x \le 0$, which is the second.
\end{proof}

\begin{lemma}[one-sided filter]\label{lem:onesided}
Assume \eqref{as:connected} and \eqref{as:positive}. Let $r \ge 0$ and $J \ge 1$, let $q_J$ be the minimizer $q^\star$
of \cref{lem:chebyshev} of degree $J$ on $[\mu_{r+2}, \mu_n]$, and let $\widehat{\bm\Pi}$ be the deflated filter
\eqref{eq:deflated} with $h(\mu) = (1 - q_J(\mu)^2)/\mu$. Then $h$ is a polynomial of degree $2J - 1$, so the filter
has $K = 2J$ hops, and
\begin{equation}\label{eq:onesided}
  (1 - \varepsilon)\bm\Pi \preceq \widehat{\bm\Pi} \preceq \bm\Pi,
  \qquad \varepsilon = T_J\Bigl(\frac{\kr + 1}{\kr - 1}\Bigr)^{-2}.
\end{equation}
Consequently $\widehat\tau_k \ge \tau_k$ for every line $k$, and $\widehat{\bm M}_{\mathcal O} = \bm I -
\widehat{\bm\Pi}_{\mathcal O\mathcal O} \succeq \bm M_{\mathcal O}$ for every outage set $\mathcal O$.
\end{lemma}
\begin{proof}[Proof of \cref{lem:onesided}]\pflabel{lem:onesided}
The filter is built so that every spectral error is a negative square. Since $q_J(0) = 1$, the polynomial
$1 - q_J^2$ of degree $2J$ vanishes at zero, so $h$ is a polynomial of degree $2J - 1$, and the filter has $2J$ hops
by \cref{lem:locality}. For $j \ge r + 2$ the spectral error is $\delta_j = \mu_jh(\mu_j) - 1 = -q_J(\mu_j)^2$, and
$\mu_j$ lies in $[\mu_{r+2}, \mu_n]$, where $|q_J| \le 1/T_J((\kr + 1)/(\kr - 1))$ by \cref{lem:chebyshev}; hence
$-\varepsilon \le \delta_j \le 0$. For $j \le r + 1$, $\delta_j = 0$ by \cref{lem:error}. The second half of
\cref{lem:error}\ref{it:err-order} gives \eqref{eq:onesided}. Its right-hand inequality says that
$\bm\Pi - \widehat{\bm\Pi}$ is positive semidefinite, and so is each of its principal submatrices, which gives
$\Pi_{kk} - \widehat\Pi_{kk} \ge 0$ and $\bm\Pi_{\mathcal O\mathcal O} - \widehat{\bm\Pi}_{\mathcal O\mathcal O}
\succeq \bm 0$, that is, $\widehat\tau_k \ge \tau_k$ and $\widehat{\bm M}_{\mathcal O} \succeq \bm M_{\mathcal O}$.
\end{proof}

The one-sided filter can never move a line closer to being a bridge, and under \eqref{as:nocut} its
$\widehat{\bm M}_{\mathcal O}$ is positive definite, so the approximate generalized LODFs are defined whenever the exact ones
are. The price is a larger $\varepsilon$ at the same number of hops. Write $s_0 = (\kr + 1)/(\kr - 1)$. Since
$T_J(x) = \cosh(J\operatorname{arccosh}x)$ for $x \ge 1$ \citep[Equation~(6.110)]{saad2003iterative} and
$\cosh 2y = 2\cosh^2 y - 1$, we have $T_{2J}(s_0) = 2T_J(s_0)^2 - 1$, so the one-sided filter with $K = 2J$ hops has
$\varepsilon = 2/(T_{2J}(s_0) + 1)$, about twice the value $1/T_{2J}(s_0)$ of the Chebyshev filter with the same hops. To reach a given $\varepsilon$, the one-sided filter needs
$2\operatorname{arccosh}(\varepsilon^{-1/2})/\operatorname{arccosh}(s_0)$ hops and the Chebyshev filter
$\operatorname{arccosh}(1/\varepsilon)/\operatorname{arccosh}(s_0)$. For small $\varepsilon$,
$\operatorname{arccosh}x$ is close to $\ln(2x)$, and the ratio of the two counts is close to
$\ln(4/\varepsilon)/\ln(2/\varepsilon)$, which is below $1.2$ for $\varepsilon \le 10^{-2}$. The one-sided
filter thus needs only a few more hops for the same accuracy.

\begin{proof}[Proof of \cref{thm:nk}]\pflabel{thm:nk}
The identity follows by multiplying out the definitions, and the bounds follow from it and \cref{lem:error}. By
definition $\widehat{\bm\Lambda}_{\mathcal O}\widehat{\bm M}_{\mathcal O} = \widehat{\bm\Pi}_{\mathcal R\mathcal O}
= \bm\Pi_{\mathcal R\mathcal O} + \bm\Xi_{\mathcal R\mathcal O}$, and $\widehat{\bm M}_{\mathcal O} = \bm
M_{\mathcal O} - \bm\Xi_{\mathcal O\mathcal O}$. Hence $\widehat{\bm\Lambda}_{\mathcal O}\bm M_{\mathcal O} -
\widehat{\bm\Lambda}_{\mathcal O}\bm\Xi_{\mathcal O\mathcal O} = \bm\Lambda_{\mathcal O}\bm M_{\mathcal O} +
\bm\Xi_{\mathcal R\mathcal O}$, since $\bm\Pi_{\mathcal R\mathcal O} = \bm\Lambda_{\mathcal O}\bm M_{\mathcal O}$,
and rearranging gives \eqref{eq:nk-error}.

For \ref{it:nk-bound}, \eqref{as:nocut} and \cref{prop:glodf} give $\bm M_{\mathcal O} \succ \bm 0$, so
$\|\bm M_{\mathcal O}^{-1}\|_2 = 1/\lambda_1(\bm M_{\mathcal O})$. Row $\ell$ of \eqref{eq:nk-error}, multiplied on
the right by $\bm M_{\mathcal O}^{-1}$, gives
$\widehat{\bm\Lambda}_{\ell\mathcal O} - \bm\Lambda_{\ell\mathcal O} = (\bm\Xi_{\ell\mathcal O} +
\widehat{\bm\Lambda}_{\ell\mathcal O}\bm\Xi_{\mathcal O\mathcal O})\bm M_{\mathcal O}^{-1}$, and
\cref{lem:error}\ref{it:err-block} with $\mathcal S = \mathcal O$ bounds the two terms in the bracket by
$\varepsilon\sqrt{\Pi_{\ell\ell}\|\bm\Pi_{\mathcal O\mathcal O}\|_2}$ and
$\|\widehat{\bm\Lambda}_{\ell\mathcal O}\|_2\,\varepsilon\|\bm\Pi_{\mathcal O\mathcal O}\|_2$. The flow error is
$\Delta\widehat f_\ell - \Delta f_\ell = \sqrt{b_\ell}\,(\widehat{\bm\Lambda}_{\ell\mathcal O} -
\bm\Lambda_{\ell\mathcal O})\bm g$ by \eqref{eq:glodf}, and the Cauchy--Schwarz inequality gives the claim.

For \ref{it:nk-computable}, \cref{lem:error}\ref{it:err-order} gives $(1 - \varepsilon)\bm\Pi \preceq
\widehat{\bm\Pi}$, and the same order holds for every principal submatrix. On the diagonal this is
$\Pi_{\ell\ell} \le \widehat\Pi_{\ell\ell}/(1 - \varepsilon)$, and $\Pi_{\ell\ell} \le 1$ because $\bm\Pi$ is an orthogonal projector;
on the block $\mathcal O$ it gives $\|\bm\Pi_{\mathcal O\mathcal O}\|_2 \le
\|\widehat{\bm\Pi}_{\mathcal O\mathcal O}\|_2/(1 - \varepsilon)$, and $\|\bm\Pi_{\mathcal O\mathcal O}\|_2 \le 1$
because $\bm M_{\mathcal O} \succeq \bm 0$. For the last inequality, let $\bm x$ be a unit vector indexed by
$\mathcal O$. Since $\bm M_{\mathcal O} = \widehat{\bm M}_{\mathcal O} + \bm\Xi_{\mathcal O\mathcal O}$ and
$\bm x^\top\bm\Xi_{\mathcal O\mathcal O}\bm x \ge -\varepsilon\,\bm x^\top\bm\Pi_{\mathcal O\mathcal O}\bm x \ge
-\varepsilon\gamma_{\mathcal O}$ by \cref{lem:error}\ref{it:err-order},
$\bm x^\top\bm M_{\mathcal O}\bm x \ge \lambda_1(\widehat{\bm M}_{\mathcal O}) - \varepsilon\gamma_{\mathcal O}$, and
the minimum over $\bm x$ is $\lambda_1(\bm M_{\mathcal O})$. The final claim is \cref{lem:onesided}:
$\widehat{\bm M}_{\mathcal O} \succeq \bm M_{\mathcal O} \succ \bm 0$.
\end{proof}

\begin{proof}[Proof of \cref{prop:3c}]\pflabel{prop:3c}
We write every quantity through the factor $\bm U$ of \cref{lem:error} and bound the two parts of the error
separately. Let $\bm Z = \bm U_{\mathcal O\cdot}$ hold the rows of $\bm U$ in $\mathcal O$ and $\bm z_\ell$ be row
$\ell$ of $\bm U$ as a column vector. By \eqref{eq:pi-modes} and \eqref{eq:error}, $\bm\Pi_{\mathcal O\mathcal O} =
\bm Z\bm Z^\top$, $\bm\Pi_{\ell\mathcal O} = \bm z_\ell^\top\bm Z^\top$,
$\widehat{\bm\Pi}_{\ell\mathcal O} = \bm z_\ell^\top(\bm I + \bm\Delta)\bm Z^\top$ and
$\|\bm z_\ell\|_2^2 = \Pi_{\ell\ell}$. Since $\bm M_{\mathcal O} - \widehat{\bm M}_{\mathcal O} =
\bm\Xi_{\mathcal O\mathcal O} = \bm Z\bm\Delta\bm Z^\top$, we have $\widehat{\bm y} - \bm y =
\widehat{\bm M}_{\mathcal O}^{-1}(\bm M_{\mathcal O} - \widehat{\bm M}_{\mathcal O})\bm M_{\mathcal O}^{-1}\bm g =
\widehat{\bm M}_{\mathcal O}^{-1}\bm Z\bm\Delta\bm Z^\top\bm y$, and hence
\[
  \frac{\Delta\widehat f_\ell - \Delta f_\ell}{\sqrt{b_\ell}}
  = \bm z_\ell^\top\bm\Delta\bm Z^\top\widehat{\bm y} + \bm z_\ell^\top\bm Z^\top(\widehat{\bm y} - \bm y)
  = \bm z_\ell^\top\bm\Delta\bm Z^\top\widehat{\bm y}
  + \bm z_\ell^\top\bm Z^\top\widehat{\bm M}_{\mathcal O}^{-1}\bm Z\bm\Delta\bm Z^\top\bm y .
\]
The first term is at most $\varepsilon\|\bm z_\ell\|_2\|\bm Z^\top\widehat{\bm y}\|_2 =
\varepsilon\sqrt{\Pi_{\ell\ell}}\,(\widehat{\bm y}^\top\bm\Pi_{\mathcal O\mathcal O}\widehat{\bm y})^{1/2}$ in
absolute value. For the second, $\|\bm Z\|_2^2 = \|\bm\Pi_{\mathcal O\mathcal O}\|_2$, and
$\|\widehat{\bm M}_{\mathcal O}^{-1}\|_2 = 1/(1 - \|\widehat{\bm\Pi}_{\mathcal O\mathcal O}\|_2)$ because
$\widehat{\bm\Pi}_{\mathcal O\mathcal O} \succeq \bm 0$ by \cref{lem:error}\ref{it:err-order}, so the second term is
at most $\varepsilon\sqrt{\Pi_{\ell\ell}}\,\|\bm\Pi_{\mathcal O\mathcal O}\|_2(\bm y^\top\bm\Pi_{\mathcal O\mathcal O}
\bm y)^{1/2}/(1 - \|\widehat{\bm\Pi}_{\mathcal O\mathcal O}\|_2)$. It remains to remove the exact quantities.
\Cref{lem:error}\ref{it:err-order} on the block $\mathcal O$ gives $\widehat{\bm y}^\top\bm\Pi_{\mathcal O\mathcal
O}\widehat{\bm y} \le \widehat{\bm y}^\top\widehat{\bm\Pi}_{\mathcal O\mathcal O}\widehat{\bm y}/(1 - \varepsilon)$
and $\|\bm\Pi_{\mathcal O\mathcal O}\|_2 \le \gamma_{\mathcal O}$. Finally $\|\bm y\|_2 \le \|\bm g\|_2/(1 -
\|\bm\Pi_{\mathcal O\mathcal O}\|_2) \le \|\bm g\|_2/(1 - \gamma_{\mathcal O})$, so
$(\bm y^\top\bm\Pi_{\mathcal O\mathcal O}\bm y)^{1/2} \le \gamma_{\mathcal O}^{1/2}\|\bm g\|_2/(1 -
\gamma_{\mathcal O})$, and collecting the factors gives \eqref{eq:cert-c}.
\end{proof}

\begin{proof}[Proof of \cref{prop:3d}]\pflabel{prop:3d}
We split the error into three terms, one of which contains only computed quantities. In symmetric units the error is
$\widehat{\bm\Pi}_{\ell\mathcal O}\widehat{\bm y} - \bm\Pi_{\ell\mathcal O}\bm y = \bm\Xi_{\ell\mathcal O}\widehat{\bm
y} + \bm\Pi_{\ell\mathcal O}(\widehat{\bm y} - \bm y)$, and $\widehat{\bm y} - \bm y = \widehat{\bm M}_{\mathcal
O}^{-1}\bm\Xi_{\mathcal O\mathcal O}\bm y$ as in the proof of \cref{prop:3c}. Substituting
$\bm\Pi_{\ell\mathcal O} = \widehat{\bm\Pi}_{\ell\mathcal O} - \bm\Xi_{\ell\mathcal O}$ and
$\widehat{\bm\Pi}_{\ell\mathcal O}\widehat{\bm M}_{\mathcal O}^{-1} = \widehat{\bm\Lambda}_{\ell\mathcal O}$ gives
\[
  \bm\Xi_{\ell\mathcal O}\widehat{\bm y} + \widehat{\bm\Lambda}_{\ell\mathcal O}\bm\Xi_{\mathcal O\mathcal O}\bm y
  - \bm\Xi_{\ell\mathcal O}\widehat{\bm M}_{\mathcal O}^{-1}\bm\Xi_{\mathcal O\mathcal O}\bm y .
\]
By \cref{lem:error}\ref{it:err-entry}, $|\Xi_{\ell k}| \le \varepsilon\sqrt{\Pi_{\ell\ell}\Pi_{kk}} \le
\varepsilon\overline\Pi_{kk}^{1/2}$, using $\Pi_{\ell\ell} \le 1$ and $\Pi_{kk} \le \overline\Pi_{kk}$ from
\cref{thm:nk}\ref{it:nk-computable}; this bounds the first term by $\varepsilon\sum_k\overline\Pi_{kk}^{1/2}|\widehat
y_k|$ and gives $\|\bm\Xi_{\ell\mathcal O}\|_2 \le \varepsilon(\sum_k\overline\Pi_{kk})^{1/2}$. By
\cref{lem:error}\ref{it:err-block}, $\|\bm\Xi_{\mathcal O\mathcal O}\|_2 \le \varepsilon\|\bm\Pi_{\mathcal O\mathcal
O}\|_2 \le \varepsilon\gamma_{\mathcal O}$, and $\|\bm y\|_2 \le \bar g$ as in the proof of \cref{prop:3c}. The second
term is therefore at most $\|\widehat{\bm\Lambda}_{\ell\mathcal O}\|_2\,\varepsilon\gamma_{\mathcal O}\bar g$, and the third at most
$\varepsilon(\sum_k\overline\Pi_{kk})^{1/2}\,\varepsilon\gamma_{\mathcal O}\bar g/(1 - \|\widehat{\bm\Pi}_{\mathcal
O\mathcal O}\|_2)$. Multiplying by $\sqrt{b_\ell}$ gives \eqref{eq:cert-d}.
\end{proof}

Which of the three terms of \eqref{eq:cert-d} is largest depends on the outage set, and for the first and last terms
the answer can be read off the set alone. Both are $\varepsilon\sqrt{b_\ell}$ times a number that does not depend on
$\ell$, so their ratio is the same on every remaining line, and the next lemma bounds it from both sides by how close
the set comes to islanding the grid, measured by $1 - \gamma_{\mathcal O}$ and $1 - \|\widehat{\bm\Pi}_{\mathcal
O\mathcal O}\|_2$. Its second part replaces the worst-case bound $\|\bm y\|_2 \le \bar g$, which carries the factor
$1/(1 - \gamma_{\mathcal O})$ for every right-hand side, by one computed from $\widehat{\bm y}$.

\begin{lemma}[the third term of the second certificate]\label{lem:third}
Under the assumptions of \cref{prop:3d}, let $u_k = \overline\Pi_{kk}^{1/2}$ for $k \in \mathcal O$, let $T_1 =
\sum_{k \in \mathcal O}u_k|\widehat y_k|$ and $T_3 = \varepsilon\gamma_{\mathcal O}\bar g\,\|\bm u\|_2/(1 -
\|\widehat{\bm\Pi}_{\mathcal O\mathcal O}\|_2)$ be the first and last terms in the bracket of \eqref{eq:cert-d}, and
assume $\bm g \ne \bm 0$.
\begin{enumerate}[label=(\alph*), ref=(\alph*)]
  \item\label{it:third-ratio} The ratio of the two terms satisfies
  \begin{equation}\label{eq:third-ratio}
    \frac{\varepsilon\gamma_{\mathcal O}}{1 - \gamma_{\mathcal O}} \le \frac{T_3}{T_1} \le
    \frac{\varepsilon\gamma_{\mathcal O}}{(1 - \gamma_{\mathcal O})(1 - \|\widehat{\bm\Pi}_{\mathcal O\mathcal
    O}\|_2)}\,\frac{\|\bm u\|_2}{\min_k u_k} .
  \end{equation}
  \item\label{it:third-y} If $\varepsilon\gamma_{\mathcal O} < 1 - \|\widehat{\bm\Pi}_{\mathcal O\mathcal O}\|_2$,
  then $\|\bm y\|_2 \le \|\widehat{\bm y}\|_2/(1 - \varepsilon\gamma_{\mathcal O}/(1 - \|\widehat{\bm\Pi}_{\mathcal
  O\mathcal O}\|_2))$, so \eqref{eq:cert-d} remains valid with $\bar g$ replaced by the smaller of $\bar g$ and this
  bound.
\end{enumerate}
\end{lemma}

\begin{proof}[Proof of \cref{lem:third}]\pflabel{lem:third}
For \ref{it:third-ratio}, $\widehat{\bm\Pi}_{\mathcal O\mathcal O} \succeq \bm 0$ by
\cref{lem:error}\ref{it:err-order} and $\|\widehat{\bm\Pi}_{\mathcal O\mathcal O}\|_2 < 1$, so the eigenvalues of
$\widehat{\bm M}_{\mathcal O}^{-1}$ lie between $1$ and $1/(1 - \|\widehat{\bm\Pi}_{\mathcal O\mathcal O}\|_2)$, and
$\|\bm g\|_2 \le \|\widehat{\bm y}\|_2 \le \|\bm g\|_2/(1 - \|\widehat{\bm\Pi}_{\mathcal O\mathcal O}\|_2)$. By
Cauchy--Schwarz, $T_1 \le \|\bm u\|_2\|\widehat{\bm y}\|_2 \le \|\bm u\|_2\|\bm g\|_2/(1 -
\|\widehat{\bm\Pi}_{\mathcal O\mathcal O}\|_2)$, and with $\bar g = \|\bm g\|_2/(1 - \gamma_{\mathcal O})$ this gives
the lower bound. In the other direction, $T_1 \ge \min_k u_k\,\|\widehat{\bm y}\|_1 \ge \min_k u_k\,\|\widehat{\bm
y}\|_2 \ge \min_k u_k\,\|\bm g\|_2$, which gives the upper bound. For \ref{it:third-y}, $\widehat{\bm y} - \bm y =
\widehat{\bm M}_{\mathcal O}^{-1}\bm\Xi_{\mathcal O\mathcal O}\bm y$ as in the proof of \cref{prop:3c}, with
$\|\widehat{\bm M}_{\mathcal O}^{-1}\|_2 = 1/(1 - \|\widehat{\bm\Pi}_{\mathcal O\mathcal O}\|_2)$ and
$\|\bm\Xi_{\mathcal O\mathcal O}\|_2 \le \varepsilon\gamma_{\mathcal O}$ as in the proof of \cref{prop:3d}, so
$\|\bm y\|_2 \le \|\widehat{\bm y}\|_2 + \varepsilon\gamma_{\mathcal O}\|\bm y\|_2/(1 -
\|\widehat{\bm\Pi}_{\mathcal O\mathcal O}\|_2)$; solving for $\|\bm y\|_2$ gives the bound. The proof of
\cref{prop:3d} uses $\bar g$ only as an upper bound on $\|\bm y\|_2$, in the second and third terms.
\end{proof}

By \cref{lem:third}\ref{it:third-ratio}, the last term can exceed the first only when $(1 - \gamma_{\mathcal O})(1 - \|\widehat{\bm\Pi}_{\mathcal O\mathcal
O}\|_2) < \varepsilon\gamma_{\mathcal O}\|\bm u\|_2/\min_k u_k$. Since $\gamma_{\mathcal O} = \|\widehat{\bm\Pi}_{\mathcal O\mathcal O}\|_2/(1 - \varepsilon) \ge
\|\widehat{\bm\Pi}_{\mathcal O\mathcal O}\|_2$, the left side is at least $(1 - \gamma_{\mathcal O})^2$, and
$\gamma_{\mathcal O} < 1$, so the last term can exceed the first only on sets with $1 - \gamma_{\mathcal O} <
\sqrt{\varepsilon\|\bm u\|_2/\min_k u_k}$, and it exceeds the first on every set with $1 - \gamma_{\mathcal O} \le
\varepsilon/(1 + \varepsilon)$. The ratio $\|\bm u\|_2/\min_k u_k$ lies between $\sqrt{|\mathcal O|}$ and
$\sqrt{|\mathcal O|}\max_k u_k/\min_k u_k$, so for a set of a few lines whose $u_k$ are of similar size, the last term
matters only within a small multiple of $\sqrt\varepsilon$ of islanding the grid. On those sets the last term grows like
$\varepsilon^2/(1 - \gamma_{\mathcal O})^2$, one factor $1/(1 - \gamma_{\mathcal O})$ coming from $\bar g$. That
factor is attained only when $\bm g$ lies along the eigenvector of $\widehat{\bm\Pi}_{\mathcal O\mathcal O}$ with the
largest eigenvalue, and \cref{lem:third}\ref{it:third-y} removes it otherwise, because then $\|\widehat{\bm y}\|_2$ is much
smaller than $\|\bm g\|_2/(1 - \|\widehat{\bm\Pi}_{\mathcal O\mathcal O}\|_2)$.

\begin{proof}[Proof of \cref{prop:adaptive}]\pflabel{prop:adaptive}
For \ref{it:ad-correct}, the two flows of the intact grid are the same exact $f_\ell$, so
$\bigl||\widehat F_\ell| - |F_\ell|\bigr| \le |\Delta\widehat f_\ell - \Delta f_\ell| \le E_\ell$ for the exact
post-outage flow $F_\ell$, by \cref{prop:3d}. Under the first condition, $|F_\ell| \le |\widehat F_\ell| + E_\ell \le
r_\ell$ and $|\widehat F_\ell| \le r_\ell$; under the second, $|F_\ell| \ge |\widehat F_\ell| - E_\ell > r_\ell$ and
$|\widehat F_\ell| > r_\ell$; under the third, $|F_\ell|$ lies in an interval contained in $[(1 - \beta)r_\ell, (1 +
\beta)r_\ell]$.

For \ref{it:ad-when}, the interval $|\widehat F_\ell| \pm E_\ell$ lies within $[|F_\ell| - 2E_\ell, |F_\ell| +
2E_\ell]$. If $|F_\ell| < r_\ell$ and $2E_\ell < r_\ell - |F_\ell|$, then $|\widehat F_\ell| + E_\ell < r_\ell$,
the first condition; if $|F_\ell| > r_\ell$ and $2E_\ell < |F_\ell| - r_\ell$, then $|\widehat F_\ell| - E_\ell >
r_\ell$, the second. If $2E_\ell \le \beta r_\ell$ and neither of the first two conditions holds, then $|\widehat
F_\ell| - E_\ell \le r_\ell < |\widehat F_\ell| + E_\ell$, so $|\widehat F_\ell| + E_\ell \le r_\ell + 2E_\ell \le
(1 + \beta)r_\ell$ and $|\widehat F_\ell| - E_\ell > r_\ell - 2E_\ell \ge (1 - \beta)r_\ell$, which is the third.

For \ref{it:ad-stop}, by \ref{it:ad-when} it suffices to show that $E_\ell$ falls to zero with $\varepsilon$. The
Chebyshev filter with $\Kb(\varepsilon)$ hops has $|\delta_j| \le \varepsilon$, so
\cref{lem:error}\ref{it:err-entry} gives $|\widehat\Pi_{\ell k} - \Pi_{\ell k}| \le \varepsilon$ for every pair of
lines, and $\widehat{\bm\Pi} \to \bm\Pi$ as $\varepsilon \to 0$. By \eqref{as:nocut}, $\bm M_{\mathcal O} = \bm I -
\bm\Pi_{\mathcal O\mathcal O} \succ 0$, and $\bm\Pi_{\mathcal O\mathcal O} \succeq 0$ because $\bm\Pi$ is a
projection, so $\|\bm\Pi_{\mathcal O\mathcal O}\|_2 < 1$. Hence for all small $\varepsilon$ the assumption
$\|\widehat{\bm\Pi}_{\mathcal O\mathcal O}\|_2 < 1 - \varepsilon$ holds, $\gamma_{\mathcal O} \to \|\bm\Pi_{\mathcal
O\mathcal O}\|_2$, $\widehat{\bm y} \to \bm y$, $\widehat{\bm\Lambda}_{\ell\mathcal O} \to \bm\Lambda_{\ell\mathcal O}$
and $\overline\Pi_{kk} \to \min\{1, \Pi_{kk}\}$, so the bracket in \eqref{eq:cert-d} converges to a finite limit and
$E_\ell = O(\varepsilon)$ on each of the finitely many remaining lines. Take $\varepsilon^\star$ small enough that
$2E_\ell \le \beta r_\ell$ for every $\ell$ and every $\varepsilon \le \varepsilon^\star$; then every pair is decided
by \ref{it:ad-when}. The bound \eqref{eq:cert-c} is $O(\varepsilon)$ by the same limits.
\end{proof}

\begin{proof}[Proof of \cref{thm:locality}]\pflabel{thm:locality}
We show that the model cannot see a transfer across $k$, while the exact flow on $\ell$ changes by a known amount.
By induction on $s$, the state of bus $i$ after $s$ layers depends on $\bm p$ only through the injections at buses
joined to $i$ by a path of at most $s$ lines: this holds for $s = 0$, and a layer combines the states of $i$ and of
its neighbours, each of which depends on injections within $s$ lines of itself and hence within $s + 1$ lines of $i$.
So $\mathcal F_\ell(\bm p)$ depends only on the injections within $K - 1$ lines of an endpoint of $\ell$. The vector
$t\bm c_k$ is nonzero only at the two endpoints of $k$, which by $\dist(\ell, k) \ge K$ are at least $K$ lines from
both endpoints of $\ell$, so $\mathcal F_\ell(\bm p + t\bm c_k) = \mathcal F_\ell(\bm p)$. The injection
$\bm p + t\bm c_k$ is balanced, because $\mathbf 1^\top\bm c_k = 0$, and the exact flows are linear in the injection,
so $f_\ell(\bm p + t\bm c_k) - f_\ell(\bm p) = t(\bm\Psi\bm C)_{\ell k} = t\sqrt{b_\ell/b_k}\,\Pi_{\ell k}$ by
\eqref{eq:pi-def}. The two errors in \eqref{eq:locality} therefore differ by exactly this amount, and the larger of
their absolute values is at least half of it.
\end{proof}

The upper bound on the floor follows \citet[Proposition~2.2]{demko1984decay}, who bound the entries of the inverse of
a banded positive definite matrix outside a band. A polynomial in the matrix is banded, so outside its band each entry
of the inverse is at most the error of the polynomial, which they bound by Chebyshev's best approximation of $1/x$ on
the spectrum. Here the hops of \cref{lem:locality} play the role of the band, and $\bm\Pi$ that of the inverse. Write
$\kappa_0 = \mu_n/\mu_2$ for the value of $\kr$ with $r = 0$.

\begin{corollary}[reach of the exact sensitivities]\label{cor:reach}
Assume \eqref{as:connected} and \eqref{as:positive}, and let
\[
  \varepsilon_K(\kappa_0) = 1\Big/\cosh\Bigl(K\operatorname{arccosh}\frac{\kappa_0 + 1}{\kappa_0 - 1}\Bigr) .
\]
For every pair of lines with $\dist(\ell, k) \ge K$,
\begin{equation}\label{eq:reach}
  |\Pi_{\ell k}| \le \varepsilon_K(\kappa_0)\sqrt{\Pi_{\ell\ell}\Pi_{kk}}
  \le 2\Bigl(\frac{\sqrt{\kappa_0} - 1}{\sqrt{\kappa_0} + 1}\Bigr)^K ,
\end{equation}
so $\varrho(K) \le \varepsilon_K(\kappa_0)$, and $\varrho(K) \le \varepsilon$ from the depth bound
\eqref{eq:kb-def} computed with $r = 0$.
\end{corollary}

\begin{proof}\pflabel{cor:reach}
We build a filter with $K$ hops and no deflated modes that is zero on the pair and bound its error by
\cref{lem:error}. Let $\delta^\star$ be the residual of \cref{lem:chebyshev}\ref{it:cheb-min} with $\mu_- = \mu_2$ and $\mu_+ =
\mu_n$, whose largest modulus on $[\mu_2, \mu_n]$ is $\varepsilon_K(\kappa_0)$, and put $h(\mu) = (1 +
\delta^\star(\mu))/\mu$. Since $1 + \delta^\star$ vanishes at zero, $h$ is a polynomial of degree $K - 1$, so the filter $\widetilde{\bm C}^\top
h(\bm A)\widetilde{\bm C}$ has $K$ hops and its entry $(\ell, k)$ is zero when $\dist(\ell, k) \ge K$, by
\cref{lem:locality}. Its spectral errors are $\delta_j = \mu_jh(\mu_j) - 1 = \delta^\star(\mu_j)$, of modulus at most
$\varepsilon_K(\kappa_0)$, so on such a pair \cref{lem:error}\ref{it:err-entry} gives $|\Pi_{\ell k}| = |\Xi_{\ell
k}| \le \varepsilon_K(\kappa_0)\sqrt{\Pi_{\ell\ell}\Pi_{kk}}$. For the second inequality, $\bm\Pi$ is an orthogonal
projection, so its diagonal entries are at most one, and with $x = (\kappa_0 + 1)/(\kappa_0 - 1)$ one has
$x + \sqrt{x^2 - 1} = (\sqrt{\kappa_0} + 1)/(\sqrt{\kappa_0} - 1)$, so $\cosh(K\operatorname{arccosh}x) \ge
\tfrac12(x + \sqrt{x^2 - 1})^K$. The statements about $\varrho$ follow by taking the maximum over the pairs, and from
the definition of $\Kb$.
\end{proof}

\section{The trained networks on each grid}\label{app:exp}

\Cref{tab:trained-depth} lists, for each grid of \cref{sec:exp-gnn}, the depth at which the network started warm first
reaches $10^{-2}$ on the worst test line, its errors and those of the filter at $\Kb(10^{-2})$, and the best error of
the network started cold.

\begin{table}
\centering
\footnotesize
\caption{The depth of the trained network on each grid of \cref{sec:exp-gnn}, in order of $\kr$. The column ``First
at $10^{-2}$'' gives the fewest hops among those we ran at which the worst test error of the network started warm is at
most $10^{-2}$, with that depth as a multiple of $\Kb(10^{-2})$ in brackets. The next three columns give the worst test
errors of the Chebyshev filter and of the network at $\Kb$ and their ratio, and the column after them the worst error of
the network at $0.75\,\Kb$. The median gain is the median error of the filter at $\Kb$ divided by that of the network,
and the last column the smallest worst error of the network started cold at any depth we ran. Grids with the labels of
\cref{tab:grids}.}
\label{tab:trained-depth}
\gridtabsep
\pgfplotstabletypeset[
  col sep=comma,
  columns={family,label,kappa,kb,hit,cheb,warm,ratio,wlow,medgain,cold},
  every head row/.style={before row=\toprule, after row=\midrule},
  every last row/.style={after row=\bottomrule},
  columns/family/.style={string type, column name={Family}, column type=l},
  columns/label/.style={string type, column name={Grid}, column type=l},
  columns/kappa/.style={string type, column name={$\kr$}, column type=r},
  columns/kb/.style={string type, column name={$\Kb$}, column type=r},
  columns/hit/.style={string type, column name={\stackhead{First at\\ $10^{-2}$}}, column type=r},
  columns/cheb/.style={string type, column name={\stackhead{Filter\\ at $\Kb$}}, column type=r},
  columns/warm/.style={string type, column name={\stackhead{Network\\ at $\Kb$}}, column type=r},
  columns/ratio/.style={string type, column name={Ratio}, column type=r},
  columns/wlow/.style={string type, column name={\stackhead{At\\ $0.75\,\Kb$}}, column type=r},
  columns/medgain/.style={string type, column name={\stackhead{Median\\ gain}}, column type=r},
  columns/cold/.style={string type, column name={Cold}, column type=r},
]{\figdata{trained_depth}}
\end{table}

\section{The depth of each outage set}\label{app:screen-depth}

\Cref{prop:adaptive} lets each outage set of the screen of \cref{sec:exp-screen} choose its own depth, and while many
sets stop at the first step, a few go to the last. This appendix asks what sets the depth of an outage set. We write
load $1$ for the dispatch of the case files and load $\fixed{1.25}$ for the dispatch with every injection scaled by
$\fixed{1.25}$.

\subsection{A prediction from the certificate}\label{app:screen-law}

For a remaining line $\ell$, let the \emph{set factor} $h_\ell$ be the bracket of \eqref{eq:cert-d}, so that the
certificate is $E_\ell = \varepsilon\sqrt{b_\ell}\,h_\ell$. The bracket changes with $\varepsilon$ only through the
filtered quantities and the factor $\varepsilon$ in its last term. If $h_\ell$ is read off at one accuracy and held
fixed, \cref{prop:adaptive}\ref{it:ad-when} therefore decides the outage set at the first step with
\begin{equation}\label{eq:eps-need}
  \varepsilon_i \le \varepsilon_{\mathrm{need}} = \min_\ell \frac{\max\{\bigl||F_\ell| - r_\ell\bigr|,\ \beta
  r_\ell\}}{2\sqrt{b_\ell}\,h_\ell} ,
\end{equation}
or earlier. At the line that attains the minimum, the \emph{limiting line} of the set, $\varepsilon_{\mathrm{need}}$ is the margin of the line over its
rating, $\max\{||F_\ell| - r_\ell|, \beta r_\ell\}/r_\ell$, divided by $2(\sqrt{b_\ell}/r_\ell)h_\ell$. It is small in
three cases. The first is a post-outage flow close to the edge of the band. The second is a line with a large
$\sqrt{b_\ell}/r_\ell$, a high susceptance and a low rating, which the first term of \eqref{eq:cert-d} penalizes at
any distance from the outage, because that term is the same for every line. The third is a large set factor, which
depends on $\ell$ only through the middle term of \eqref{eq:cert-d}, grows with $\|\bm g\|_2$, and by
\cref{lem:third}\ref{it:third-ratio} grows without limit as the outage set approaches islanding the grid. Since
$h_\ell$ changes with $\varepsilon$, the prediction is not a theorem.

We read $h_\ell$ off the certificate at $\Kb(10^{-3})$ and compared the step that \eqref{eq:eps-need} predicts with
the step at which each set is decided. A set can be decided earlier, because \cref{prop:adaptive}\ref{it:ad-when} is
sufficient but not necessary, and later only when $h_\ell$ grows as $\varepsilon$ falls. On every grid, at least
\R{dl-le-min}\% of the sets at load $1$ and \R{dl-h-le-min}\% at load \fixed{1.25} are decided no later than
predicted, and on the median grid \R{dl-eq-med}\% and \R{dl-h-eq-med}\% are decided exactly at the predicted step
(\cref{fig:screen-depth}(a)). The sets decided early have one cause. \Cref{prop:adaptive}\ref{it:ad-when} keeps a factor of $2$ in
reserve, since a pair is decided once the interval $|\widehat F_\ell| \pm E_\ell$ lies on one side of the rating, and
the error of the screened flow is usually much smaller than $E_\ell$, so a pair is often decided once $E_\ell$
falls below its margin, before $2E_\ell$ does. A set whose $\varepsilon_{\mathrm{need}}$ lies within a factor of $2$
below the next coarser step therefore tends to stop one step early, and \R{ek5-early-hi}\% of these sets do so at
load $1$ and \R{ek5-h-early-hi}\% at load \fixed{1.25}, against \R{ek5-early-lo}\% and \R{ek5-h-early-lo}\% of the
other sets. Successive accuracies differ by factors of $3$ and $10/3$, so on a logarithmic scale a factor of $2$
spans more than half of each step, and this reserve accounts for the early stops.

Every set still undecided at $10^{-5}$ has $\varepsilon_{\mathrm{need}} < 10^{-5}$, so the prediction holds for these
sets as well. Their median set factor is \R{ek5-kap-never} at load $1$ and \R{ek5-h-kap-never} at load
\fixed{1.25}, against \R{ek5-kap-all} and \R{ek5-h-kap-all} over all sets. Of these sets, \R{ek5-never-inf} at load
$1$ and \R{ek5-h-never-inf} at load \fixed{1.25}, all on the Polish grids, have no certificate at $\Kb(10^{-3})$,
because there $\|\widehat{\bm\Pi}_{\mathcal O\mathcal O}\|_2 \ge 1 - \varepsilon$ and $E_\ell = \infty$ in
\cref{prop:adaptive}.

At the limiting line, the logarithm of $\varepsilon_{\mathrm{need}}$ is a sum of three
terms, one for the margin, one for $\sqrt{b_\ell}/r_\ell$ and one for $h_\ell$, and the question is which of them
varies from one set to the next. Over the \R{dl-r2-sets} outage sets of the \R{sc-sane} grids, the set factor
alone accounts for \R{dl-r2-k}\% of the variance of $\log\varepsilon_{\mathrm{need}}$ at load $1$ and
\R{dl-h-r2-k}\% at load \fixed{1.25}, the line factor $\sqrt{b_\ell}/r_\ell$ for \R{dl-r2-s}\% and \R{dl-h-r2-s}\%,
and the margin for \R{dl-r2-m}\% and \R{dl-h-r2-m}\%. The line factor thus varies little at the limiting line, but it
chooses that line. On the median grid, the limiting line has a larger
$\sqrt{b_\ell}/r_\ell$ than \R{dl-rank-med}\% of the monitored lines at load $1$ and \R{dl-h-rank-med}\% at load
\fixed{1.25}. Once the line is chosen, the set factor decides the depth. On \ident{polish3375wp}, the grid with the
tightest median $\varepsilon_{\mathrm{need}}$ at load $1$, \R{dl-need-low} against \R{dl-need-med} on the median grid,
\R{ek5-sets-deeper-low}\% of the sets go deeper than $\Kb(10^{-3})$, and the hops spent are \R{ad-cost-max} times those
of the screen with one depth, the most of any grid. Its limiting lines have a median $\sqrt{b_\ell}/r_\ell$ of
\R{dl-s-low}, against \R{dl-s-med} on the median grid, while its median set factor of \R{dl-kap-low} is the
\R{dl-kap-low-rank}th largest across grids, which range from \R{dl-kap-min} to \R{dl-kap-max}. The prediction
\eqref{eq:eps-need} thus gives the exact depth of most outage sets and a depth that almost no set exceeds, and across sets and grids the set factor varies
most.

\subsection{Where the certificate loses}\label{app:screen-loses}

This subsection asks which term of the bracket of \eqref{eq:cert-d} makes the set factor large on the sets that go
deep. We take the outage sets that \cref{prop:3d} leaves undecided at $\Kb(10^{-3})$ and load
\fixed{1.25}, where the most sets are undecided. Every one of their \R{ek-h-pairs} undecided pairs of a line and an outage set
lies within $\Kb(10^{-3})$ lines of an outaged line, at a median distance of \R{ek-h-dmed}, so a certificate that fell
faster with the distance would not decide them. On the median undecided pair, the last term of \eqref{eq:cert-d}
makes up \R{ek-h-t3-med} of the certificate and the first term \R{ek-h-t1-med}, as medians over grids, but these
pairs are not spread evenly over the outage sets. Counted by set, the last term exceeds the first on only
\R{ek2-h-dom-pct}\% of the \R{ek2-h-sets} undecided sets. These sets come close to islanding the grid. Their $1 -
\gamma_{\mathcal O}$, which tends to zero as a set approaches islanding, has a median of \R{ek2-h-gap-dom-med} and is at most \R{ek2-h-gap-dom-max}, against a median of
\R{ek2-h-gap-rest-med} on the other undecided sets. Each such set leaves many lines undecided at once, so it weighs
heavily in the count by pairs. On the other undecided sets, the first term sets the certificate.

\begin{figure*}
\centering
\input{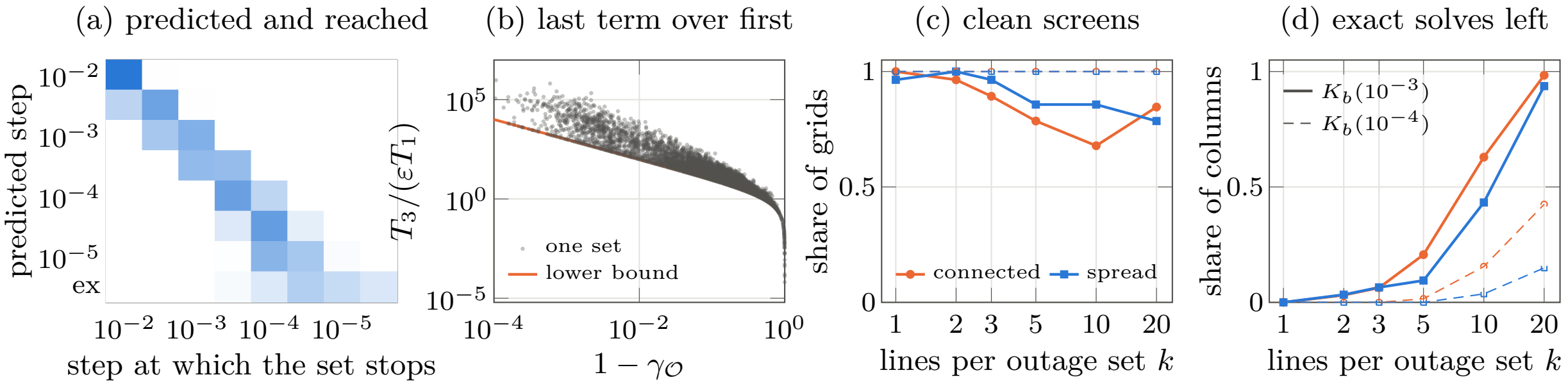}
\caption{The depth of each outage set and outage sets of up to twenty lines. (a) For the outage sets of the
\R{ad-grids} grids at load \fixed{1.25}, the step at which each set is decided against the step that
\eqref{eq:eps-need} predicts from the certificate at $\Kb(10^{-3})$, as the share of each row, from white (none) to
blue (the whole row). The last row (ex) and the last column collect the sets still undecided at $10^{-5}$. Cells left of the
diagonal are sets decided earlier than predicted. (b) The ratio of the last term of \eqref{eq:cert-d} to the first,
divided by $\varepsilon$, for each of the \R{ek3-sand-sets} outage sets of the \R{ek3-sand-grids} rated grids at
$\Kb(10^{-3})$, against $1 - \gamma_{\mathcal O}$, with the lower bound of \cref{lem:third}\ref{it:third-ratio}. No
set falls below it or above the upper bound. (c), (d) Connected (orange) and spread (blue) outage sets of $k$ lines
on the \R{nks-grids} grids at load $1$. (c) The share of grids with a clean screen from $\Kb(10^{-3})$ on (solid)
and from $\Kb(10^{-4})$ on (dashed). (d) The share of the outage columns that \cref{prop:3d} leaves to exact solves,
median over grids, at the same two depths.}
\label{fig:screen-depth}
\end{figure*}

\Cref{lem:third}\ref{it:third-ratio} accounts for this split, because it bounds the ratio of the last term to the
first from both sides through $1 - \gamma_{\mathcal O}$. \Cref{fig:screen-depth}(b) plots that ratio, divided by
$\varepsilon$, for each of the \R{ek3-sand-sets} outage sets of the \R{ek3-sand-grids} rated grids at
$\Kb(10^{-3})$, against $1 - \gamma_{\mathcal O}$. Every set lies between the two bounds of the lemma, and on the
undecided sets the correlation between the logarithms of the ratio and of $1/(1 - \gamma_{\mathcal O})$ is
\R{ek2-h-corr}.

The sharper bound of \cref{lem:third}\ref{it:third-y} shrinks only the second and third terms. At load \fixed{1.25}
it lowers the number of outage sets that the screen with one depth leaves to exact solves only from \R{ad-h-fixed-c1} to
\R{ad-h-fixed-c1y}, although it lowers the sets still undecided at $10^{-5}$ from \R{ad-h-never} to
\R{ad-h-never-c1y}. With the exact errors of the filter in place of the certificate, \R{ad-h-fixed-c3} and
\R{ad-h-never-c3} sets would remain. The accuracy $\varepsilon_{\mathrm{need}}$ of \eqref{eq:eps-need} measures the shortfall. A set undecided at
$\Kb(10^{-3})$ is decided at that depth only if its $\varepsilon_{\mathrm{need}}$ rises to about $10^{-3}$, which
takes a factor of \R{ek5-h-need-med} on the median such set at load \fixed{1.25} and of \R{ek5-need-med} at load $1$,
and only \R{ek5-h-need2-pct}\% and \R{ek5-need2-pct}\% of these sets need a factor of $2$ or less. The sharper bound
raises $\varepsilon_{\mathrm{need}}$ by a median factor of \R{ek5-h-gain-med} at load \fixed{1.25}, because the
first term sets the certificate on most of these sets, and by a factor of \R{ek5-h-gain-p90} at the \fixed{90}th
percentile. On most outage sets that go deep, the first term of \eqref{eq:cert-d} therefore sets the certificate, and
the last term does so only on sets close to islanding the grid, as \cref{lem:third} predicts.

\section{Outage sets of up to twenty lines}\label{app:screen-nk}

The generalized LODFs \eqref{eq:glodf}, \cref{thm:nk} and the certificates of \cref{prop:3c,prop:3d} hold for an outage set of
any size, while the screen of \cref{sec:exp-screen} used sets of one to three lines. This appendix asks whether the
accuracy the screen needs and the share of outage columns it leaves to exact solves change with the number $k$ of
lines in the set. On each grid we drew \R{nks-sets} sets of each size $k = \fixed{1, 2, 3, 5, 10, 20}$ and of two
kinds. A \emph{connected} set grows from a random line by adding, one at a time, a random line that shares a bus with
the set, and a \emph{spread} set is $k$ lines drawn at random from the whole grid. As in \cref{sec:exp-screen}, sets
whose removal islands the grid are left out, and connected sets of twenty lines often island it. No such set remains
on \R{nks-c20-none} grids and fewer than \fixed{10} on \R{nks-c20-few} others, so that size rests on \R{nks-n-c20}
grids and fewer sets. With fewer sets of each size, the counts for one to three lines differ from those of
\cref{sec:exp-screen}.

For connected sets, the screen is clean from $\Kb(10^{-3})$ on for \R{nks-clean-c1-1e3} of the \R{nks-n-c1} grids
with one line, \R{nks-clean-c5-1e3} with five and \R{nks-clean-c10-1e3} with ten, and for spread sets on
\R{nks-clean-r1-1e3}, \R{nks-clean-r5-1e3} and \R{nks-clean-r10-1e3} (\cref{fig:screen-depth}(c)). For connected sets
of twenty lines the share rises again, to \R{nks-clean-c20-1e3} of \R{nks-n-c20}, because on many grids few such sets
remain. From $\Kb(10^{-4})$ on, the screen is clean for every size and kind on every grid. Connected sets need more
depth than spread ones from three to ten lines. At $\Kb(10^{-3})$, \cref{prop:3d} leaves a median of
\R{nks-c3d-c1-1e3}\%, \R{nks-c3d-c3-1e3}\%, \R{nks-c3d-c5-1e3}\%, \R{nks-c3d-c10-1e3}\% and \R{nks-c3d-c20-1e3}\% of
the outage columns to exact solves for connected sets of one, three, five, ten and twenty lines, and
\R{nks-c3d-r1-1e3}\%, \R{nks-c3d-r3-1e3}\%, \R{nks-c3d-r5-1e3}\%, \R{nks-c3d-r10-1e3}\% and \R{nks-c3d-r20-1e3}\% for
spread sets (\cref{fig:screen-depth}(d)). At $\Kb(10^{-4})$ the shares for connected sets of five, ten and twenty
lines fall to \R{nks-c3d-c5-1e4}\%, \R{nks-c3d-c10-1e4}\% and \R{nks-c3d-c20-1e4}\%. No certified decision is wrong at
any size. The first term of \eqref{eq:cert-d} has one summand for each line of the set, which is one reason the
certificate loosens as $k$ grows. A certified screen of sets of up to five lines thus runs at the same
$\Kb(10^{-3})$ as for single outages and solves a minority of the outage columns exactly, while for sets of ten or
twenty lines it needs $\Kb(10^{-4})$ to save most of them.

\section{The AC operating points and the sensitivity task}\label{app:ac}

In each AC operating point of \cref{sec:exp-ac}, the common load factor is drawn uniformly between \fixed{0.7} and
\fixed{1.2}, and the factor of each load is drawn independently from a log-normal distribution with
$\sigma = \fixed{0.1}$. The real
power of the generators follows the common load factor, and the slack bus takes the rest. The operator $\bm A$ is
built from the DC matrix of each AC model in the same way as in \cref{sec:setup}, and its $\kr$ agrees with
\cref{tab:grids} to the digits given there.

We also trained the network of \cref{sec:exp-gnn} on the sensitivity of the AC
flows to a unit transfer across a line at an operating point, which follows from the Jacobian of the AC power flow,
with the voltages, angles and injections of the point as features at the buses, on \ident{ACTIVSg2000}. The DC model
alone has a worst error of \R{ta-sens-floor} on this task, and the best network, started warm on the deflated
operator with \R{ta-sens-best-hops} hops, reaches \R{ta-sens-best}, with a median of \R{ta-sens-best-med}. No network
reaches $5\cdot10^{-2}$ on the worst pair of a line and an operating point at any depth we ran, so the hops needed for
a given accuracy are not defined on this task, and \cref{sec:exp-ac} studies the depth on the task of predicting the
angles.

\end{document}